# Disruptive by Whose Capability? What the Label Credits When a Firm Builds on Another Company's AI Model

Kwan Soo Shin

ComplexSystems Research, Asan, Republic of Korea

ORCID: 0009-0001-5799-7556

Contact: sshin@csresearch.kr

## Abstract

A user found Cursor's model built on Kimi, another company's model, and called it "just" Kimi with reinforcement learning; Kimi's makers confirmed the base and credited Cursor's training. Naming the base opened the real question: when Cursor is called disruptive, whose capability does the label credit? This conceptual article answers with a new typology dimension, capability locus, and two tests: is the capability the firm's, its supplier's, or both, and does the gain recur on another model? With the market effect fixed, a new supplier leaves market-effect labels unchanged; capability locus records whose capability produces the gain. CNBC's Disruptor 50 gives one label to Anthropic, which develops its models, and Cursor, whose model rests on Kimi. Eleven of 18 AI frameworks separate own from supplied AI, fully or in part, as a duty or a supply relation; capability locus makes that line a type of innovation. Extending the resource-based and profiting-from-innovation views, a testable proposition follows: if rivals obtain the model on comparable terms sooner than they copy a firm's additions, the more of an advantage the base supplies, the sooner rivals match. Capability locus turns Cursor's benchmarks into the decisive question: does its gain recur on another model?

## Managerial Summary

Any claim that a firm built on a foundation model, a large AI model trained on broad data, is innovative raises two questions. Where does the value-creating capability sit (firm, supplied model, or both), and would it persist if the model underneath were replaced? Calling such a firm disruptive says what its product does to a market; whose capability does it is a second question. When one coding product's base became known, a user called it "just" the base with reinforcement learning, the base's makers acknowledged the firm's further training, and the firm reported leads over the base of 0.7 to 25.3 points, depending on the benchmark, leaving the firm's own contribution to be measured. Of eight such firms in my sample, five sit on a business-news list of "disruptors," yet that one label covers firms that develop their own models and firms that offer other companies' models. A customer can test today's product; a buyer paying for the team must know whether it could repeat the gain on the next model. A disclosure of model dependence should say which model is underneath, what the firm added, and whether the gain was shown on a second base.

# 1. Introduction

## 1.1 A launch, and accounts of what was underneath

When Cursor, a maker of AI coding tools, released its coding model Composer 2 on 19 March 2026, the launch post credited the gains to "our first continued pretraining run" and to reinforcement learning on top of it (Cursor 2026c), that is, further broad training of an existing model and then training by reward on tasks, but did not say what the model was built on. The same day a user who had found a model identifier beginning "kimi-k2p5-rl" in the product's requests read it as the name of another company's open model, Kimi K2.5, and posted "so composer 2 is just Kimi K2.5 with RL" (fynn 2026). A day later the makers of Kimi congratulated the Cursor team on the launch and wrote that they were proud to see their model "provide the foundation," integrated through Cursor's continued pretraining and high-compute reinforcement learning (Kimi.ai 2026). Two months later CNBC placed Cursor on its 2026 Disruptor 50 list (CNBC 2026). By then the base was public. What does calling Cursor a disruptor say about whose capability made the product valuable, and how much of its gain could the team deliver again on a different base?

On 20 March a Cursor founder also gave the firm's account: Kimi K2.5 had proved the strongest of the base models the firm evaluated on its perplexity-based tests, which measure how well a model predicts text, and "It was a miss to not mention the Kimi base in our blog from the start" (Sanger 2026). The following week Cursor's technical report named the base, described the two phases of training added to it, and compared the finished model with it: Composer 2 leads Kimi K2.5 by 25.3 points on the firm's internal benchmark and by 0.7 to 14.4 points on two public ones, depending on the benchmark and on whose measurement of the base is used (Cursor 2026a; §6.1; Appendix E, Table E.9).

All four accounts that followed the launch (the user's, the makers', the founder's, the report's) agree on which model sits underneath, and not on what follows from it: the user read the product as the base plus one step of training, while the base's makers and the firm described more work on top. Knowing whose model was underneath did not settle how much of the product was the firm's doing.

The difference matters to whoever has to pay. A customer can try Composer 2 on its engineers' work. A company deciding whether to buy the firm has, I argue, a different question, one no trial of the present product answers: whether the firm's people could repeat their gain on a different model. SpaceX, whose acquisition of xAI, maker of the Grok models, had been announced in February, agreed in June 2026 to acquire Cursor; in July Cursor introduced Grok 4.5, a Grok model it describes as jointly trained with SpaceXAI (Cursor 2026d), and in August Cursor announced that the acquisition was complete (Cursor 2026b). SpaceX's quarterly report puts the price at $42.5 billion; in a preliminary allocation, $4.4 billion, about a tenth, goes to existing technology, the code editor Cursor sells, and most of the rest to goodwill (the part of a price not assigned to identifiable assets), which the report attributes to Cursor's assembled workforce and expected operating synergies. Equity awards for the team's service after the closing, valued at a further $23.4 billion at the closing and subject to forfeiture, are outside that price (SpaceX 2026, Note 20). None of these public documents reports whether the gains Cursor reported over Kimi K2.5 recurred on Grok 4.5, or whether the acquirer tested that.

## 1.2 A name, and the question it leaves open

Eleven months before the Composer 2 launch, the same firm had been given a name. "This Tiny AI Startup Is Quietly Disrupting Coding," a trade headline began in April 2025, above an article reporting that Cursor, the coding tool of the startup Anysphere, was powered by models including OpenAI's and Anthropic's alongside its own systems (Abdullahi 2025); I call the firm Cursor, as its later documents do. The headline's word says what the startup was doing to coding, not whose capability was doing it.

The word is not only the journalist's. Innovation typologies use it as a label, the name a typology gives an innovation, in a family that sorts innovations by their effect on a market, on an established firm's skills, or on a product's components or architecture (as my catalog of 122 frameworks, Appendix A, summarizes them: Christensen 1997; Tushman and Anderson 1986; Henderson and Clark 1990). By such criteria the same label can be earned by a firm that trained the model it runs on, by one that post-trained an open model, and by one that serves other companies' models beside its own; what a firm takes from others and what it makes can sit in one product under one label.

The strongest objection is that labels are not meant to say this: a label such as disruptive names an innovation's effect, and who captures the returns is a question for research on profiting from innovation. I accept the premise; it is the reason for the question. Swap the model under a product whose market effect is held fixed, from one the firm trained to one another company supplies: criteria that read market effects give the same label, and a criterion that reads what is new to the firm can differ if the swap requires a competence the firm lacks (Danneels 2002; Table 3). Yet headlines and rankings give the label to firms. Read as a statement about a firm, it can credit the firm with a supplied model's capability, or credit the model with what the firm built on it (§2.4, §7).

The question this paper asks is therefore about labels: do the labels of innovation typologies ask whose capability earns the label, and whether that capability would outlast the models underneath? It is not the older question of whose existing skills an innovation enhances or destroys (§2.1). I propose a labelling dimension, capability locus, with two tests. The locus test asks whether the value-creating capability sits in the firm, in a supplied model, or in their combination; it takes two steps, naming the model underneath and apportioning the advantage between it and the firm's additions. The persistence test asks whether that capability would remain value-creating if the model underneath were improved, diffused (made widely available), or replaced; its most direct form asks whether the firm's gain recurs on another model. Each firm's persistence is a matter of evidence. Without this dimension, a label gives one name to two different things. In model-dependent novelty, the value-creating capability sits in a supplied model; in firm-held capability, it sits in the firm's own organization or architecture and passes the persistence test. Giving the two the same label is what I call misclassification. A combination is sorted by the persistence test: the firm's additions count as firm-held capability only if their gain recurs on another model. Naming the supplier does not settle this: two products on one model can share a label while only one team's gain recurs elsewhere (Figure 1).

### 1.3 What is new: the question asked of labels

What is new is where the question is asked: of the labels by which innovations are named. Questions close to it have been asked elsewhere, and I draw on their answers. Research on profiting from innovation places returns with whoever controls the bottleneck assets and has recently asked this of enabling technologies such as AI (Teece 2018, 10–11, 20). Work on absorptive capacity holds that, for certain types of information, a critical part of the capacity to use outside knowledge is often firm-specific (Cohen and Levinthal 1990, 135), so the capacity to build on a supplied model can itself be the firm's own: locus has a third answer, the combination. Research on AI strategy sorts firms by whether they buy, make, or mix their AI (Jacobides, Brusoni, and Candelon 2021, 8) and applies the profiting-from-innovation lens to generative AI (Azoulay, Krieger, and Nagaraj 2024). Regulation names the distinction in its own vocabulary: a downstream provider integrates an AI model, "regardless of whether the AI model is provided by themselves and vertically integrated or provided by another entity based on contractual relations" (Regulation (EU) 2024/1689, Art. 3(68)).

These literatures explain who profits from an innovation, which firms can use what others know, and how firms source AI, and regulation assigns duties whatever the source; none of the works I draw on supplies the labels by which an innovation is named. Innovation surveys record how far an innovation drew on others (OECD/Eurostat 2018, Table 6.2), and a typology released in November 2026 calls AI put to a use new to the market co-invention when bought and AI innovation when built (Castellacci 2026, 14–15). It sorts cases by who controls the working system, with open weights and fine-tuning, the ingredients of Composer 2, as boundary cases (47). A label can thus record who controls the system, not whose capability earns it or whether that capability would survive a change of model.

### 1.4 What I did and what I found

I answer the question from my classifications of the firms (Table 1), my readings of the AI frameworks (Table 2), and the criteria of the typologies (Table 3). The firm classifications and the readings of the 18 AI frameworks (Table 2) were complete before I began reading the accounts of §1.1 on 21 November 2026; those accounts illustrate the question; the findings rest on the tables (Appendix E, Table E.9; Table 3, note). Of the 23 frameworks in my catalog of 122 that address AI itself, I examined the primary sources of 18, some in full and some by keyword search; in the passages reviewed, 11 draw the own-versus-supplied distinction, fully or in part, mostly as a duty or a supply relation, and none, in my reading, uses it to name a kind of innovation (Table 2). Of the eight firms built around foundation models in my sample of 30 (Section 4), five are on CNBC's 2026 list, Anthropic first and Cursor thirty-seventh (CNBC 2026). Satell's (2017) matrix, this paper's reference typology (Appendix H), as I apply it, places seven, the five on the list among them, in its Sustaining quadrant (Satell's term for a well-defined problem and domain, not Christensen's sustaining innovation). Yet by their own documents OpenAI and Anthropic develop their own models, while Perplexity and Cursor offer other companies' models, Anthropic's among them, beside models of their own (Table 1, Figure 1); still, Anthropic and Cursor are disruptors on CNBC's list and, as I apply Satell's matrix, Sustaining. None of the criteria of the typologies in Table 3, as I read or record them, names who supplied the capability behind a product (§2.1).

I also tested a prediction of my own: I expected no framework in my catalog and no firm to meet my conditions for AI capability built into a firm's architecture, and after outside adjudication one framework did, an AI ethics framework naming no kind of innovation (§5). The evidence for what labels convey comes from Tables 1 to 3. Put to Composer 2, the locus test names the base but not the split: the reported leads do not show how much of the advantage the base and Cursor's training each add (§6.1), and the reports I read leave open whether Composer 2's benchmark gains recur on a second base (§6.2). §6.4 states two testable propositions.

### 1.5 Contribution to research on innovation framing

For research on innovation framing (Reynolds et al. 2025; Graf-Vlachy et al. 2023; §2.4), the contribution is a labelling dimension, capability locus, with two tests that turn a frame into questions with stated evidence (§1.2). The dimension gives hype a testable form (does a claim of disruption credit a firm with a supplied model's capability?), gives authenticity a referent (the capability a firm can truthfully call its own), and extends transparency about generative AI to where the capability behind a product comes from.

For acquirers, and for evaluators reading a report such as Cursor's, which compares a finished model with its base, the persistence test adds one comparison: the firm's additions switched on and off on a second base (§6.2, §6.3). The tests apply to incumbents too, as when Microsoft let customers who opted in switch between two suppliers' models (§6.2).

The paper is a conceptual article. Of the four templates Jaakkola (2020) describes for such articles, it combines theory synthesis and typology: it develops a typology dimension by revising a concept for a purpose, what philosophers call conceptual engineering (Cappelen 2018; Chalmers 2020). Its evidence is documentary; §7 poses the audience question.

## 2. What existing research already answers

Research on typologies, capabilities, AI strategy, and framing comes close to the question of §1.2. Each answers part of what the Composer 2 episode raises; each stops short of the label.

### 2.1 Labels earned by effect

Most typologies in Table 3 name innovations by their effect on an industry, a product, or an established firm's capabilities. Table 3 asks of each criterion whether its label says who supplied the capability, and what else would move it. None, as I read or record them, names the supplier. A change of supplier can move a label only by changing something else a criterion reads, such as a product's components or how they are linked (Henderson and Clark 1990) or, most clearly, what is new to the firm (Danneels 2002); criteria that read effects on markets or on other firms register it only if those effects change.

Debate in product innovation research has sharpened what the disruption label means. Schmidt and Druehl (2008) note that an innovation that dramatically disrupts a market is not necessarily disruptive in Christensen's sense and classify encroachment by diffusion pattern, a classification that reads the market's response, not the entrant's sources. Christensen, Raynor, and McDonald (2015) draw the same line from within the theory: the label is kept for a process that starts in low-end or new-market footholds, and a market-shaking entrant such as Uber need not be disruptive (Appendix J §J.8 answers an objection that draws on this restriction). Danneels (2004) organizes a critique around the definition and predictive use of disruptive technology and the success of incumbents, among other themes; and, analysing 1,078 articles, Hopp et al. (2018) find research on disruptive and on radical innovation forming two increasingly disconnected subnetworks and call for reconciling competing terminologies. By their abstracts, none of the three asks whose capability an entrant's product rests on, and Henderson (2006) looks at the established firm instead, exploring the role of embedded organizational competencies in shaping the innovator's dilemma. Where Hopp et al. ask to reconcile the terms, this paper adds a dimension.

A later statement of disruption theory makes its label relative: an innovation can be disruptive to one firm and sustaining to another, so the label is judged against the business model of the firm the innovation affects (Christensen et al. 2018). In that restatement I found no question about whose capability an entrant's product rests on: what lets an entrant keep its advantage as it moves up-market is called an extendable core, a business model or an underlying technology, without asking whose technology it is, and platform settings, where firms build on one another's products, are marked as contexts where the theory's guidance is still little understood.

Tushman and Anderson come close: the same aircraft advances were competence enhancing for the airlines but not for the aircraft manufacturers, so whose competence is in view already changes the label (1986, 442, 453). Their example asks whose competence an innovation affects, not whose capability produced it (§1.2).

A second near precedent brings the firm's own competences into the classification itself. Danneels (2002, 1105) classifies new product projects by whether they draw on technological and customer competences the firm already has or require competences new to it: a firm "may already have" the competences a product needs, "or it may build these competences" (1104). An earlier article defines innovativeness from the firm's perspective in the same way (Danneels and Kleinschmidt 2001, by its abstract). The rule sorts by what a project requires of the firm, not by where the capability behind the product sits: a project on a model the firm trained and one on a supplied model fall in one class whenever neither requires a competence the firm lacks. The article "did not explicitly consider" alliances and acquisitions as ways of gaining access to competences (1118), and building on a model another firm trained is an arrangement it does not name, so Danneels (2002) is the nearest precedent here, not a direct one.

In measuring innovations, Gatignon et al. (2002) find new competence acquisition and competence enhancement or destruction to be distinct constructs and close their abstract by raising questions about the locus of competence acquisition, internal or external, and innovation outcomes. Where competence comes from has thus been asked of innovations themselves, and their measure of new competence acquisition may move with a change of supplier (Table 3); who supplied the capability, and whether it would outlast a change of supplier, is not named as such in their abstract.

Outside these typologies, von Hippel (1988, 3–4) attributes innovations to a source, classifying the firms and individuals behind an innovation by how they benefit from it, as its users, manufacturers, suppliers, or others; Preißner, Raasch, and Schweisfurth (2024) trace as many disruptive innovations to users as to producers, who innovate to sell. A source names who developed an innovation, not whether the capability that makes an offering valuable sits in the firm that sells it or in a component it obtains: Anthropic and Cursor, which serves Anthropic's models, are both producers, and several firms in Table 1 hold several of these roles at once, a pattern von Hippel marked as still to be studied (1988, 8).

Garcia and Calantone's (2002) reset of the typologies' vocabulary addressed inconsistency in how the labels were used, and Varadarajan (2024) lists among the field's definitional problems the same construct label used for different types of innovation, proposing to define every type by idea, outcome, and value creation; whose capability creates the value is not among those defining characteristics. Across management research, Crossan and Apaydin (2010, 1155, 1166–67) count the adoption as well as the production of a value-added novelty as innovation, and distinguish innovations conceived within a firm from those adopted from elsewhere. Composer 2, which Cursor built by further training Kimi K2.5, combines the two.

## 2.2 The locus of capability in the capability literatures

Where the typologies name effects, the capability literatures name sources. Cohen and Levinthal (1990) define absorptive capacity as a firm-level ability to recognise, assimilate, and apply outside knowledge, often generated as a by-product of the firm's own R&D (129, 138) and often firm-specific in critical part (135), and they point to the difficulties firms face "when the technological basis of an industry changes" (138), a case much like a change of base model. Teece's account of profiting from innovation (1986), extended to enabling technologies (2018), places returns with whoever controls the bottleneck assets and notes that those assets shift over time (Teece 2018, 16, 20); in its Android example, Google captures the rents from mobile advertising, while the makers of Android devices, all running the same supplied operating system, "dissipate their profits by competing against each other" (39), as firms selling one supplied model might. Which firms survive a change also depends on what else they hold: in typesetting, specialized complementary assets buffered incumbents from competence destruction, and an analysis of investment or technical capabilities in isolation would have misled (Tripsas 1997); Rothaermel and Hill (2005) find broad support for a model in which, after a competence-destroying discontinuity, incumbent industry performance declines if the new technology can be commercialized through generic complementary assets and improves if it needs specialized ones. For a firm built on a supplied model, the parallel question is whether what it adds is specialized or generic. Barney (1991) discusses value, rareness, imitability, and substitutability as indicators of a resource's potential for sustained advantage; a supplied model that rivals can obtain on comparable terms, as Proposition 1 in §6.4 assumes, is not rare among them.

The dynamic-capability and core-competence lineages place capability inside the firm (Teece, Pisano, and Shuen 1997; Prahalad and Hamel 1990); Teece (2007) specifies dynamic capability as the firm's capacity to sense and seize opportunities and to reconfigure its assets, and a content-analytic review takes stock of the research that followed (Schilke, Hu, and Helfat 2018). Henderson and Cockburn (1994) distinguish component from architectural competence, which together appear to explain a significant fraction of the variance in research productivity across pharmaceutical firms; a firm that builds on a supplied model may hold the architectural kind while a component comes from elsewhere. Platform research adds the complementor's position (Gawer and Cusumano 2014; Parker, Van Alstyne, and Choudary 2016). Adner and Kapoor (2010) distinguish upstream components that the focal firm bundles from downstream complements that its customers bundle, and find that where external innovation challenges sit shapes the benefits that accrue to technology leaders; a supplied model is such an upstream component, so its maker's progress reaches a product directly only if the product adopts it. Kapoor and Agarwal (2017) find that platform transitions initiated by Apple and Google made it harder for app developers to sustain superior performance, the kind of event the persistence test asks about, and Cutolo and Kenney (2021) call entrepreneurs who depend on digital platforms platform-dependent, a dependence that a label naming only a market effect leaves out. West and Bogers (2014) describe the linear process of leveraging external innovation as obtaining, integrating, and commercializing it, and find the last two less studied; a product built on a supplied model involves all three.

These literatures explain why a firm that builds on another firm's model may hold something of its own, and Cursor's training on top of Kimi K2.5 would not have surprised them. Within what I have read of them, they classify firms, assets, capabilities, and ecosystem positions, not innovations by the locus of the capability behind them, and where they ask whether a capability lasts, the answer depends on the field and on which asset is the bottleneck, which is why persistence enters this paper as a test rather than as a property of a firm.

## 2.3 AI strategy research classifies firms and positions

Strategy research on AI has started to sort firms by where their AI comes from. Jacobides, Brusoni, and Candelon (2021) distinguish three ways of covering AI production needs, purchase, in-house production, and mixed supply, and five kinds of firm from AI giants to AI takers. Krakowski, Luger, and Raisch (2023) locate persistent advantage in the human capabilities that complement easily imitated AI. Azoulay, Krieger, and Nagaraj (2024) apply the profiting-from-innovation lens to generative AI and expect new entrants to remain in the application layer above models controlled by a few firms. Hydari and Muzaffar (2026) ask which parts of the bundle a vertical AI firm should keep inside, and, building on the profiting-from-innovation framework, hold that where appropriability is weak, so that innovations are easily imitated, ownership of complementary assets becomes the dominant source of durable value capture. These studies classify firms, resources, stack layers, and strategic positions. The label a firm receives when its innovation is named is not their object; it is the object of this paper.

Research on AI and product innovation includes studies of AI inside the firm's innovation process. Verganti, Vendraminelli, and Iansiti (2020) observe that as creative problem solving is significantly conducted by algorithms, human design increasingly becomes sensemaking about which problems should or could be addressed; Bouschery, Blažević, and Piller (2023) propose an AI-augmented double diamond for using language models in new product development; and Pescher and Tellis (2025, 958) review AI in opportunity identification, idea generation, and idea screening and selection. There the model is a tool in the firm's process; here it is a supplied part of what the firm sells.

## 2.4 Framing research: who frames, and what a frame leaves out

Research on innovation framing asks how the meaning given to an innovation shapes its fate. In their review of 73 studies, Reynolds et al. (2025) define framing as the process of ascribing meaning to objects and experiences through communication and place the frames of the media, and of others who communicate an innovation to groups, at a middle level, where a frame emphasises some aspects of a complex situation over others and so directs an audience's attention. Sensemaking, interpretive flexibility, and consensus are the mechanisms they identify through which framing leads to an innovation's success, failure, or transformation; in one study they review, regulators presented an innovation as incremental, and so as less risky than a radical one, a typology's label doing a frame's work. Graf-Vlachy et al. (2023) predict and find, across 352 product introductions by incumbents in the automotive and photography industries, that journalists give products based on a discontinuous technology about five times the coverage, and coverage more divided in tenor, than products based on a continuous one. The effect of calling the same product disruptive was not tested.

Other work treats the kind of innovation as an input to its communication: product innovativeness is modeled, and tested in 284 surveys of product managers, as a moderator of how launch communication affects new product performance (Lee and O'Connor 2003); in four experiments, whether an innovation's type, incremental or radical, is seen to serve consumers' goals shapes how a message's frame is received (Ashraf et al. 2025); and communication is organized by source, situation, intentions, and impact (Ludwig et al. 2025). By their abstracts, where the capability behind an innovation sits is not among their dimensions.

In what I have read of these articles, the object of a frame is the innovation: its goals, its novelty, its value, or the kind of technological change it embodies. The episode of §1.1 concerns a further object, the firm's contribution to a release whose base all the accounts identify. In the terms of Reynolds et al. (2025), "disruptor" in a headline or a ranking is a media frame that foregrounds a market effect, and this paper asks what that frame leaves in the background, whose capability produces the effect. Their review, by its own account, offers no propositions linking its constructs; Section 6.4 offers two.

Organization theory studies such words as claims. Executives claim, disassociate from, or hedge the nanotechnology market label, and their firms' technological capabilities alone do not explain which (Granqvist, Grodal, and Woolley 2013); that study asks how and why executives use a label, this paper what a label's criteria ask. A firm's stock price was discounted to the extent that the securities analysts specializing in its industries did not cover it (Zuckerman 1999), so how a firm is categorized bears on how it is valued. Entrepreneurs frame their ventures and tell stories about them to gain legitimacy (Snihur et al. 2022; Lounsbury and Glynn 2001); projective stories can set expectations that later become the source of disappointment and lost legitimacy (Garud, Schildt, and Lant 2014), and new ventures can live up to hype without the deceit and disappointment typically associated with it (Logue and Grimes 2022). Crediting a firm with a supplied model's capability is one way to set expectations beyond what it holds.

Frames also come from intermediaries. In online product rumor communities, consumers, producers, and others debate forthcoming products and so shape the technological frames by which products are evaluated, before release as well as at it (Seidel, Hannigan, and Phillips 2020), as a user's post framed Composer 2 on its launch day (§1.1). In Amazon's early years, financial analysts focused more on the projective growth possibilities of its emerging ecosystem and the media more on the real-world implications of its value proposition (Thomas and Snihur 2025), a split like that between the acquirer's and the customer's questions of §1.1.

Novelty drawn from a shared model can be shared: writers given ideas from generative AI produced stories judged more creative, but more alike (Doshi and Hauser 2024), one reason rivals on the same base may catch up. Concerns raised about innovation claims in the era of generative AI can then be stated as kinds of frame: hype, when the capability it credits sits elsewhere; inauthentic, when the firm speaks beyond what it holds; and incompletely disclosed, when the source of the capability is left out, as the launch post of §1.1 was by a founder's own account. I did not examine where the headline and the ranking of Section 1 got their words, which innovation typologies also use.

### 2.5 The gap, and how far my reading reaches

Within what I have read, the question of whose capability an innovation rests on has been asked by the capability, strategy, and regulatory literatures and answered in the vocabularies of returns, resources, and obligations; the labels by which innovations are named do not carry it, beyond who controls the system (§1.3). I make no claim about works I have not read (Appendices A, D).

## 3. Where the own-versus-supplied distinction already lives

### 3.1 AI-era frameworks name the distinction as obligation, ownership, or procurement

The frameworks that address AI itself do draw the distinction. The EU AI Act's definition of a downstream provider covers both sourcing arrangements (Regulation (EU) 2024/1689, Art. 3(68); quoted in §1.3), and the Act requires providers of general-purpose AI models, apart from some open-source models, to give information on the model's capabilities and limitations to the providers of AI systems that intend to integrate it (Art. 53(1)(b), 53(2)). The Ethics Guidelines for Trustworthy AI extend a testing and documentation requirement to AI systems "not developed in-house but acquired elsewhere" (HLEG 2019, 17). The foundation-model literature asks who owns data and models (Bommasani et al. 2021, 7, 151), a fairness textbook asks who bears liability when a decision-maker's software is built by outside firms (Barocas, Hardt, and Narayanan n.d., 162), and a survey of generative AI in information systems leaves the economics of open versus closed models as a research question (Feuerriegel et al. 2024, 120): the vocabulary of obligation, ownership, responsibility, procurement, or open question.

### 3.2 What eighteen sources say

To see how these frameworks draw the distinction, I read, after the external coding test of Section 5, the primary sources of the 23 catalog entries that take AI systems as their object (the Post-AI entries, whatever their year; Appendix D §D.1). I asked whether each distinguishes a model or other core technology made or held in-house from one obtained from another party (R1), places the value-creating capability at the level of the firm's organization or architecture (R2), says that capability would remain value-creating when the model underneath improves, diffuses, or is replaced (R3), and uses the distinction to name a kind of innovation (R4). R2 and R3 were set before the reading began; R1 was added later and R4 when the readings were tabulated, and both of these were answered from the passages already recorded. For 18 of the 23 the reading went beyond an abstract or a publisher's description, and the counts below are out of those 18 (Appendix A; Appendix D §D.2).

In 11 of the 18 entries read, the passages distinguish, at least in part, what an organization develops or holds itself from what it obtains from another party (R1 yes or partly), some about models and others about whole AI systems, software, or the sourcing of technology; they draw it as an obligation, ownership or responsibility, or procurement (§3.1), and also as supply, a firm's approach to the use of technologies, a hosting option, or an open research question (Table 2). None of the 18 states R3 as a property of a capability, and none uses the distinction to name a kind of innovation (R4 = 0 of 18). Seven answer R2 in part: Reim, Åström, and Eriksson (2020), Feuerriegel et al. (2024), and Anthropic's (2024) agent-building guide (T165) treat sourcing as a strategic choice, a question for research, or advice to those who build on a model, and in four more a sentence naming the supply structure (T143, T157, T161) or a use case (T170) can be read as placing capability in the firm (Appendix D, Table D.2). Four of the 11, AI ethics and governance entries to which Section 5 and Appendix C return, treat the distinction as a duty (T143, T155, T158) or as a supply relation (T157).

## 3.3 The question outside the catalog

Because the catalog is stratified rather than exhaustive, I also put R1 to R4 to eleven of the nearest works outside it (Appendix D §D.3): six were read, one in full, two in the relevant sections, and three by keyword search; three were available only as abstracts or publisher descriptions, and two could not be obtained. The six read, the four strategy studies of §2.3, Teece (2018), and a practitioner guide for technology officers, classify firms, stack layers, resources, kinds of complementary asset, or strategic positions; none uses the distinction to name a kind of innovation (R4 = 0 of 6).

The distinction is therefore already in use, in the vocabularies of duty, supply, and returns, where it assigns obligations and profits, but not yet in the vocabulary of credit, the labels by which an innovation and the firm behind it are named, beyond who controls the system (§1.3). Research on algorithmic accountability points the same way: Cobbe, Veale, and Singh (2023) argue that discussions of accountability must consider supply chains of many actors, in which responsibility is distributed and visibility limited.

# 4. What two labels did with eight firms

The labels can be watched at work on eight firms built around foundation models, taken from a purposive sample of 30 prominent firms across four sectors (Seawright and Gerring 2008; Appendix E): their core architectural stack dates from 2022 or later and depends decisively on a foundation-model architecture (the Post-AI firms). On 19 November 2026 I read their company pages, model documentation, and announcements, recording how each firm describes itself, which innovation words appear on the pages read, and what the documents say about the models behind its products (Table 1; Appendix E §E.7). When I coded the eight firms against Satell's matrix, seven received the label Sustaining and the eighth Multi-Quadrant (spanning quadrants); five of the eight appear, all as disruptors, on the 2026 CNBC Disruptor 50 list.

By their own documents, three of the eight develop their own models (OpenAI, Anthropic, xAI), and one develops its own and also offers other companies' open-weight models (Mistral). Two offer other companies' frontier models in their products beside models of their own, each including one trained further from an open base (Perplexity, Cursor), and one post-trains open models (Character.AI, for its image models). One serves models shared by its community and passes some requests on to other providers, beside a small model it pre-trained itself (Hugging Face). On the pages read, "disruptive" did not appear in any firm's own description of itself; the listed words that did were chiefly frontier, agent, and platform (Appendix E, Table E.7).

Satell's criteria ask how well the problem and the domain are defined, not whose model a product runs on, and the CNBC list was compiled independently of my coding. Nor do the quadrants of the novelty-and-usefulness map of Section 5 sort the eight firms by sourcing (Appendix E). My coding (second quarter of 2026) and CNBC's list (May 2026) both came before my reading of the company documents in November 2026. The labels came from outside the firms, from my coding and a business-news list, and each source gave one name, Sustaining or disruptor, to at least three arrangements of model sourcing.

## 5. A prediction of my own, and how it failed

I first tried to show the gap with a map, before the reading of the frameworks' sources reported in §3.2, and I report it because the prediction it rested on failed. The map places my catalog's 122 frameworks and the 30 firms of Section 4 by their codes on two axes, novelty and usefulness to people, from Stein's (1953) definition of creativity, and reads each combination of codes as a configuration (Ragin 2000; Appendices E and F). I expected one combination, which I call the cell, to be absent from the catalog and from the firms: entries that are new and useful and meet six further coded conditions, among them belonging to the AI era and building capability at the level of a firm's architecture. I would have read an empty cell as a gap in innovation theory; a single match would overturn the prediction (Appendix C §C.1).

Two external coders rated 40 of the frameworks on five of the codes without seeing mine. Their agreement with my codes fell below the level fixed in advance ($\kappa$, agreement corrected for chance, of .60) on four of the five, while they agreed closely with each other, so, under a rule also fixed in advance, I revised my definitions. After an adjudicator settled the disagreements, one framework matched, one of its conditions on my code, which the adjudicator chose over the coders'. Its source is the Ethics Guidelines for Trustworthy AI, whose requirement for systems acquired elsewhere §3.1 quotes. With those 40 kept as adjudicated, recoding the other 82 under my revised definitions brought the total to three, all AI ethics and governance documents already in the catalog before the test, so the test did not select them; both counts hold in all 51 variants of the scoring rules (Appendix G). None of the 30 firms matched under my coding; the coders did not rate the firms.

The match ruled out my original argument. The codes could pick out entries worth reading, but they could not show whose capability makes a product valuable: for frameworks, the condition I used for capability at a firm's architecture is calculated from other codes, and no code records who supplied a firm's model (the map, the cell, and the test in full: Appendix C §C.6). Tables 1 to 3 take up that question.

## 6. Questions for a claim of innovation, and the evidence each needs

Cursor, one of the five firms of Section 4 on the CNBC list, made the product of §1.1, Composer 2. Composer 2 shows how far the public record takes the locus and persistence tests of §1.2: the record names the base model and describes the training Cursor added, but not how much of the advantage each contributes, or whether Cursor's gain would carry over to another base.

### 6.1 The locus test: whose model, and what the firm added

The locus test takes the two steps of §1.2, and the episode separates them. The first, whose model is underneath, was settled within about a day of the launch: a user read it from the product's requests, the base's makers and the firm confirmed it, and every account after the launch post names Kimi K2.5 (Appendix E, Table E.9). The second, what the firm added, was not settled by that. The firm describes its own work as continued pretraining and large-scale reinforcement learning in two phases (Cursor 2026a), and the scores in its report allow three kinds of comparison of the finished product with its base, which do not agree on the size of the lead: on the firm's internal benchmark, 25.3 points; on two public benchmarks with Cursor's own test setup (harness) for the base, 14.4 and 8.6; and on the same two benchmarks with the scores reported by the base's makers, 10.9 and 0.7 (my subtractions from the report's scores; Cursor 2026a). I found no analysis separating the firm's training phases from one another and from the base for Composer 2 itself (for a second, smaller base, see §6.2).

This evidence shows that the product is built from a supplied model and the firm's own training, and that the finished model outperforms its base on the tasks compared, but not how much of the capability that makes the product valuable sits in the base and how much in the firm's additions: a benchmark lead is not such a share, and the leads disagree. Nor is the evidence disinterested: the largest gain is on the firm's own internal benchmark, and four of the five documents on the launch (Table E.9) came from the firm or the base's makers, each with a stake in the answer.

## 6.2 The persistence test: what would settle it

The persistence test asks a counterfactual, so it needs a comparison in which the model underneath changes and the rest is held. The cleanest design fixes the tasks, the criterion of success, and the product version, and compares two bases, each with the firm's additions switched on and off. If the gain from the additions recurs on both bases, the capability carried over within the range tested; if it appears on only one, the gain depends on the pairing tested; if it appears on neither, the tested additions show no gain on either base, and the source of any remaining advantage is open. Each outcome is a dated measurement, not a verdict on ownership or permanence. None of the documents of §1.1 reports such a comparison. Cursor's report applies its pretraining recipe to a second, smaller base only to study how well the model's loss (its prediction error) after pretraining and a short supervised step predicts the reward later reached in reinforcement learning, and it gives no benchmark score for that base (Cursor 2026a, §3.1). Its July announcement of a model trained jointly with SpaceXAI reports neither a gain over a base model nor a comparison with Cursor's own training switched off (Cursor 2026d). Outsiders can run part of the test where users can switch the model themselves, as customers who opted in could between two suppliers' models in Microsoft's Researcher agent (§1.5; Lamanna 2025); I have not measured whether its capability persists across that switch. Where users cannot switch, the test needs an instrument that does not yet exist (Section 7).

## 6.3 For managers, investors, and product teams

For managers, investors, and innovation-portfolio decision makers, the two tests separate judgments that one label runs together: a buyer needs to know how well a product works on the buyer's own tasks today, while an acquirer who pays for a team's ability to repeat the achievement on the next model needs evidence of persistence, which a benchmark of the present product does not supply. New-product-development teams could ask the two questions at the gates of a Stage-Gate process (Cooper 2008) for any project built on a supplied model, a use not tested here; policy makers could use them to distinguish AI-tool adoption from durable capability formation in grants, tax credits, and public R&D programs (§L.6, §L.8).

### 6.4 What the dimension predicts

A labelling dimension earns its place only if products that carry the same label and differ on the dimension go on to fare differently. Each test yields a proposition about such products, stating the dimension in the testable form that a fully specified typology can take (Doty and Glick 1994); neither proposition is tested here. In both, an advantage is a product's margin over rival products on tasks its users care about, measured on a benchmark and a harness fixed in advance (not the gain of §6.2, a model's lead over its own base), and a label is the class that a named labeller (an analyst applying a typology, a ranking, a headline) gives the product or its firm.

Proposition 1 (locus and matching). Compare products that carry the same label and hold equal advantages over their rivals. Suppose that rivals, incumbents included, can obtain the supplied model on comparable terms, and that a firm's additions take longer to copy than a model takes to obtain. An advantage that rests on the base is then a head start rather than a barrier. Then the larger the share of a product's advantage that is attributable to its base, the sooner rivals will match the product. Longer times to matching where that share is larger would reverse the prediction, and a well-estimated absence of any relation would also count against it. How the share and the moment of matching are measured has to be fixed before the times are observed.

Proposition 2 (persistence and change of base). When the supplied model is replaced by a later one, the products whose gain did not recur on a second base will lose their advantage sooner than those whose gain recurred. The persistence test reports what carried over within the range tested (§6.2); the proposition bets that it carries to a later base that the test did not include. It fails if the two kinds of product lose their advantages at the same rate, or in the reverse order. What counts as recurring has to be fixed before the comparison is run.

Neither proposition needs a new mechanism. Proposition 1 follows research on profiting from innovation, which places returns with whoever controls the bottleneck assets (§2.2). A meta-analysis found that the effects of common success factors of new products decreased over time (Evanschitzky et al. 2012); Proposition 2 asks the question at the level of single products: which of them lose their advantage first after a change of base. What both propositions add is what they apply to: products that the typologies of §2.1 give the same name.

## 7. Implications for innovation theory, and a research agenda

The theoretical implication is that innovation theory needs, besides a vocabulary of novelty, the labelling dimension of §1.2, capability locus, with its tests of locus and of persistence (Section 6). Without it, a typology that gives one name to firms with different model sourcing cannot tell model-dependent novelty from firm-held capability; for the firms in Table 1, the tests are built to tell them apart in dated measurements.

The episode of §1.1 adds a second implication: disclosure is necessary to the locus test and does not complete it. In a settled order of January 2025 (neither admitted nor denied), the U.S. Securities and Exchange Commission found a restaurant-technology company's statements about its speech-recognition AI, not a generative product, misleading, partly for not disclosing that a third party had for a period owned and operated the technology in all its deployed units (SEC 2025). Once the base was named, attribution could move either way, from "just" the base to anything from a marginal lead to a large one in the firm's own table, so a label can mislead in two directions, crediting a firm with a supplied model's capability or crediting a supplied model with what a firm built on it. A treatment of disclosure as a yes-or-no matter would miss both.

The proposal would be unnecessary if an existing typology, by its labels or by an explicit rule, already separated the firm, the supplier, and their combination for a product whose market effect is held fixed, or said what remains after a change of the model underneath. Among the typologies characterised in §2.1 I found none that does (§2.5); the nearest I know, Castellacci (2026), outside my catalog, classifies by who controls the working system (§1.3).

Questions follow for research. The first belongs to an agenda that innovation scholars have already set: a literature review combined with a Delphi study of innovation management scholars lists generative AI and innovation types first among its research themes, and generative AI, agency, and ecosystems among the others (Mariani and Dwivedi 2024). First, how should disruption be specified when part of an entrant's capability is supplied by a model? Second, which forms of firm-level control let a capability survive a change of model? This is where the persistence test needs an instrument. Third, when a base model is disclosed, how do audiences divide the credit between the firm and the supplier? A buyer who took the product to be wholly the firm's own may think less of the firm when the base is named, and one who took it for a resold model may think more of it once the added training is shown; evaluations may stay more divided where the comparisons shown disagree, as journalists' coverage was more divided in tone for the products based on discontinuous technology that Graf-Vlachy et al. (2023) studied. Fourth, can the two tests be turned into diagnostics for due diligence, portfolio review, and public funding (Appendix L §L.5)?

## 8. Limitations and Boundary Conditions

This paper offers a conceptual argument with documentary evidence, not a population-level estimate, a causal test, or a completed theory of firm capability (boundary conditions: Appendix C §C.3). The 122-entry catalog is theoretically stratified, a corpus assembled for conceptual work rather than a PRISMA-style systematic review. I conducted the primary coding; the external test covered 40 entries on five of the thirteen positions, author–coder agreement fell below $\kappa = .60$ on four of them (Appendix C §C.4), my revised definitions have not been re-tested against external coders, and no external coder has rated the firms.

Neither the model sourcing in Table 1 nor the distinctions in Table 2 is a coded result; the map does not code capability locus. The firms' Satell labels are my application of the typology, and I did not read how the CNBC list was selected. Several source readings rest on keyword searches, every passage hit read in context (Appendix D). The thirty-firm corpus is a stress test among highly visible candidates, coded from public disclosures under stated coding choices and sensitivity analyses (Appendix G); it cannot show that no firm worldwide occupies the cell.

The episode of §1.1 is one case, resting on three public posts and two company documents read on 21 November 2026 and, for the acquisition and the joint model, on documents read on 22 November 2026; four of the first five come from interested parties (§6.1). It shows that attribution can divide once a base is known, not how often it does or how Composer 2 would perform on another base. I measured no audience response: what it says about hype, authenticity, and disclosure concerns what a frame claims, not what readers took from it.

## 9. Conclusion

Twenty-four years after Garcia and Calantone (2002) showed that innovation research suffered from terminological proliferation, the field faces a different problem under foundation-model conditions. Its established labels give the same name to a firm that trained the model it runs on and to one that serves other companies' models, even though a firm can look new at the interface while the capability behind it is supplied by others, improved upstream, or replaced.

For Composer 2, attribution divided once the base was known; Sustaining and disruptor each gave one name to at least three arrangements of model sourcing among the eight firms; and the 18 AI frameworks read at source drew the own-versus-supplied distinction, where they drew it, as a duty, supply, ownership, or an open question, none as a label of innovation.

What this paper adds is capability locus as a dimension of labels, with two tests: where the value-creating capability sits, in the firm, in a supplied model, or in their combination, and whether it would persist if the model underneath were improved, diffused, or replaced. Research on profiting from innovation and on absorptive capacity has asked where capability sits, and regulation names the distinction, but innovation labels record at most who controls the system, not whose capability earns the label. Managers, investors, product-innovation teams, journalists, and the compilers of lists can put both tests to any venture and to any incumbent adopting foundation models, and they say what a disclosure of model dependence should contain beyond whether generative AI was used: which model is underneath, what the firm added to it, and whether the firm's gain was shown on a second base. Before paying for a team, an acquirer can ask the persistence test plainly: on a different model, could this team deliver the gain again?

## Acknowledgements and Conflict of Interest

I thank the two external coders and the adjudicator for their work on the external coding test. I declare no conflicts of interest.

**Use of generative AI.** The author used Claude (Anthropic) as an assistant for editing, coding and reading sources, and Codex (OpenAI) to re-check the analyses and the reported values. The author conceived and designed the study, made every decision about its content, reviewed every output of these tools, checked every number against the result files and takes full responsibility for the article. No AI tool is an author.

## Data Availability Statement

The final coding tables under both layers of codes, the records of the external coding test (the coders' and the adjudicator's sheets with names removed, the scoring script, and its results), the recoding records, codebooks, analysis and figure scripts, and correction history are provided in the accompanying reproducibility package. A named version of the package is prepared for public archiving, and its DOI will be added to a later version of this preprint.

## References

Works cited in the text and tables. Appendices A to L follow the main text; sources cited only there are listed in Appendix L §L.9, and Appendix A gives each catalog entry's primary source.

Abdullahi, A. 2025. "This Tiny AI Startup Is Quietly Disrupting Coding — And Making Millions." *eWeek*, April 14, 2025. https://www.eweek.com/news/anysphere-cursor-ai-startup/.

Adner, R., and R. Kapoor. 2010. "Value Creation in Innovation Ecosystems: How the Structure of Technological Interdependence Affects Firm Performance in New Technology Generations." *Strategic Management Journal* 31, no. 3: 306–333.

Amodei, D., C. Olah, J. Steinhardt, P. Christiano, J. Schulman, and D. Mané. 2016. "Concrete Problems in AI Safety." arXiv:1606.06565.

Anthropic. 2024. "Building Effective Agents." By E. Schluntz and B. Zhang. *Anthropic*, December 19, 2024. Archived copy of December 20, 2024.

Ashraf, A. R., M. Hultman, N. Thongpapanl, and A. Anwar. 2025. "Telling (Mis)fitting New Product Stories: The Role of Consumer Orientations, Product Innovativeness, and Message Framing on New Product Evaluations." *Journal of Product Innovation Management* 42, no. 3: 557–581.

Azoulay, P., J. Krieger, and A. Nagaraj. 2024. "Old Moats for New Models: Openness, Control, and Competition in Generative AI." NBER chapter c15002, July 2024. Published in 2025 as "Old Moats for New Models: Openness, Control, and Competition in Generative Artificial Intelligence." *Entrepreneurship and Innovation Policy and the Economy* 4: 7–46.

Barney, J. 1991. "Firm Resources and Sustained Competitive Advantage." *Journal of Management* 17, no. 1: 99–120.

Barocas, S., M. Hardt, and A. Narayanan. n.d. *Fairness and Machine Learning: Limitations and Opportunities*. fairmlbook.org.

Bommasani, R., D. A. Hudson, E. Adeli, R. Altman, S. Arora, S. von Arx, M. S. Bernstein, et al. 2021. "On the Opportunities and Risks of Foundation Models." arXiv:2108.07258.

Bouschery, S. G., V. Blažević, and F. T. Piller. 2023. "Augmenting Human Innovation Teams with Artificial Intelligence: Exploring Transformer-Based Language Models." *Journal of Product Innovation Management* 40, no. 2: 139–153.

Cao, Y., S. Li, Y. Liu, Z. Yan, Y. Dai, P. S. Yu, and L. Sun. 2023. "A Comprehensive Survey of AI-Generated Content (AIGC): A History of Generative AI from GAN to ChatGPT." arXiv:2303.04226.

Castellacci, F. 2026. "From the Firm- to the Application-Level: A New Typology of AI Use in Organisations." arXiv:2611.15371.

Cappelen, H. 2018. *Fixing Language: An Essay on Conceptual Engineering*. Oxford: Oxford University Press.

Chalmers, D. J. 2020. "What Is Conceptual Engineering and What Should It Be?" *Inquiry* 68, no. 9: 2902–2919. First published online September 16, 2020.

Christensen, C. M. 1997. *The Innovator's Dilemma: When New Technologies Cause Great Firms to Fail*. Boston: Harvard Business School Press.

Christensen, C. M., M. E. Raynor, and R. McDonald. 2015. "What Is Disruptive Innovation?" *Harvard Business Review* 93, no. 12: 44–53.

Christensen, C. M., R. McDonald, E. J. Altman, and J. E. Palmer. 2018. "Disruptive Innovation: An Intellectual History and Directions for Future Research." *Journal of Management Studies* 55, no. 7: 1043–1078.

Chui, M., E. Hazan, R. Roberts, A. Singla, K. Smaje, A. Sukharevsky, L. Yee, and R. Zemmel. 2023. *The Economic Potential of Generative AI: The Next Productivity Frontier*. McKinsey & Company, June 2023.

CNBC. 2026. "2026 CNBC Disruptor 50: See the Full List of Companies and Rankings." CNBC, May 19, 2026. https://www.cnbc.com/2026/05/19/2026-cnbc-disruptor-50-rankings-full-list-companies.html.

Cobbe, J., M. Veale, and J. Singh. 2023. "Understanding Accountability in Algorithmic Supply Chains." In *Proceedings of the 2023 ACM Conference on Fairness, Accountability, and Transparency*, 1186–1197. New York: ACM.

Cohen, W. M., and D. A. Levinthal. 1990. "Absorptive Capacity: A New Perspective on Learning and Innovation." *Administrative Science Quarterly* 35, no. 1: 128–152.

COM(2021) 206. 2021. *Proposal for a Regulation of the European Parliament and of the Council Laying Down Harmonised Rules on Artificial Intelligence (Artificial Intelligence Act) and Amending Certain Union Legislative Acts*. COM(2021) 206 final. Brussels: European Commission.

Cooper, R. G. 2008. "Perspective: The Stage-Gate® Idea-to-Launch Process: Update, What's New, and NexGen Systems." *Journal of Product Innovation Management* 25, no. 3: 213–232.

Crossan, M. M., and M. Apaydin. 2010. "A Multi-Dimensional Framework of Organizational Innovation: A Systematic Review of the Literature." *Journal of Management Studies* 47, no. 6: 1154–1191.

Cursor. 2026a. "Composer 2 Technical Report." arXiv:2603.24477, version 2, March 26, 2026.

Cursor. 2026b. "Cursor Is Now a Part of SpaceX." Cursor blog, August 14, 2026. https://cursor.com/blog/joining-spacex.

Cursor. 2026c. "Introducing Composer 2." Cursor blog, March 19, 2026. https://cursor.com/blog/composer-2.

Cursor. 2026d. "Introducing Grok 4.5." Cursor blog, July 8, 2026. https://cursor.com/blog/grok-4-5.

Cutolo, D., and M. Kenney. 2021. "Platform-Dependent Entrepreneurs: Power Asymmetries, Risks, and Strategies in the Platform Economy." *Academy of Management Perspectives* 35, no. 4: 584–605.

Danneels, E. 2002. "The Dynamics of Product Innovation and Firm Competences." *Strategic Management Journal* 23, no. 12: 1095–1121.

Danneels, E. 2004. "Disruptive Technology Reconsidered: A Critique and Research Agenda." *Journal of Product Innovation Management* 21, no. 4: 246–258.

Danneels, E., and E. J. Kleinschmidt. 2001. "Product Innovativeness from the Firm's Perspective: Its Dimensions and Their Relation with Project Selection and Performance." *Journal of Product Innovation Management* 18, no. 6: 357–373.

Doshi, A. R., and O. P. Hauser. 2024. "Generative AI Enhances Individual Creativity but Reduces the Collective Diversity of Novel Content." *Science Advances* 10, no. 28: eadn5290.

Doty, D. H., and W. H. Glick. 1994. "Typologies as a Unique Form of Theory Building: Toward Improved Understanding and Modeling." *Academy of Management Review* 19, no. 2: 230–251.

Evanschitzky, H., M. Eisend, R. J. Calantone, and Y. Jiang. 2012. "Success Factors of Product Innovation: An Updated Meta-Analysis." *Journal of Product Innovation Management* 29, no. S1: 21–37.

Feuerriegel, S., J. Hartmann, C. Janiesch, and P. Zschech. 2024. "Generative AI." *Business & Information Systems Engineering* 66, no. 1: 111–126.

Floridi, L., J. Cowls, M. Beltrametti, R. Chatila, P. Chazerand, V. Dignum, C. Luetge, et al. 2018. "AI4People: An Ethical Framework for a Good AI Society: Opportunities, Risks, Principles, and Recommendations." *Minds and Machines* 28, no. 4: 689–707.

fynn (@fynnso). 2026. "was messing with the OpenAI base URL in Cursor and caught this." X, March 19, 2026. https://x.com/fynnso/status/2034706304875602030.

Garcia, R., and R. Calantone. 2002. "A Critical Look at Technological Innovation Typology and Innovativeness Terminology: A Literature Review." *Journal of Product Innovation Management* 19, no. 2: 110–132.

Garud, R., H. A. Schildt, and T. K. Lant. 2014. "Entrepreneurial Storytelling, Future Expectations, and the Paradox of Legitimacy." *Organization Science* 25, no. 5: 1479–1492.

Gatignon, H., M. L. Tushman, W. K. Smith, and P. Anderson. 2002. "A Structural Approach to Assessing Innovation: Construct Development of Innovation Locus, Type, and Characteristics." *Management Science* 48, no. 9: 1103–1122.

Gawer, A., and M. A. Cusumano. 2014. "Industry Platforms and Ecosystem Innovation." *Journal of Product Innovation Management* 31, no. 3: 417–433.

Google. 2018. "AI at Google: Our Principles." By S. Pichai. *Google Blog*, June 7, 2018.

Graf-Vlachy, L., A. König, R. Banfield, M. Rauch, and A. Boutalikakis. 2023. "The Innovator's Media Dilemma: How Journalists Cover Incumbents' Adoption of Discontinuous Technologies." *Journal of Product Innovation Management* 40, no. 1: 3–29.

Granqvist, N., S. Grodal, and J. L. Woolley. 2013. "Hedging Your Bets: Explaining Executives' Market Labeling Strategies in Nanotechnology." *Organization Science* 24, no. 2: 395–413.

Hadfield-Menell, D., A. Dragan, P. Abbeel, and S. J. Russell. 2016. "Cooperative Inverse Reinforcement Learning." In *Advances in Neural Information Processing Systems 29 (NIPS 2016)*.

Henderson, R. M. 2006. "The Innovator's Dilemma as a Problem of Organizational Competence." *Journal of Product Innovation Management* 23, no. 1: 5–11.

Henderson, R. M., and I. Cockburn. 1994. "Measuring Competence? Exploring Firm Effects in Pharmaceutical Research." *Strategic Management Journal* 15, no. S1: 63–84.

Henderson, R. M., and K. B. Clark. 1990. "Architectural Innovation: The Reconfiguration of Existing Product Technologies and the Failure of Established Firms." *Administrative Science Quarterly* 35, no. 1: 9–30.

HLEG (High-Level Expert Group on Artificial Intelligence). 2019. *Ethics Guidelines for Trustworthy AI*. Brussels: European Commission.

Hopp, C., D. Antons, J. Kaminski, and T. O. Salge. 2018. "The Topic Landscape of Disruption Research: A Call for Consolidation, Reconciliation, and Generalization." *Journal of Product Innovation Management* 35, no. 3: 458–487.

Hydari, M. Z., and F. Muzaffar. 2026. "Going Headless? On the Boundaries of Vertical AI Firms." arXiv:2605.17812.

Jaakkola, E. 2020. "Designing Conceptual Articles: Four Approaches." *AMS Review* 10, no. 1–2: 18–26.

Jacobides, M. G., S. Brusoni, and F. Candelon. 2021. "The Evolutionary Dynamics of the Artificial Intelligence Ecosystem." *Strategy Science* 6, no. 4: 412–435. Page numbers cited in the text refer to the accepted manuscript.

Jobin, A., M. Ienca, and E. Vayena. 2019. "The Global Landscape of AI Ethics Guidelines." *Nature Machine Intelligence* 1, no. 9: 389–399.

Kapoor, R., and S. Agarwal. 2017. "Sustaining Superior Performance in Business Ecosystems: Evidence from Application Software Developers in the iOS and Android Smartphone Ecosystems." *Organization Science* 28, no. 3: 531–551.

Kimi.ai (@Kimi_Moonshot). 2026. "Congrats to the @cursor_ai team on the launch of Composer 2!" X, March 20, 2026. https://x.com/Kimi_Moonshot/status/2035074972943831491.

Krakowski, S., J. Luger, and S. Raisch. 2023. "Artificial Intelligence and the Changing Sources of Competitive Advantage." *Strategic Management Journal* 44, no. 6: 1425–1452.

Lamanna, C. 2025. "Expanding Model Choice in Microsoft 365 Copilot." *Microsoft Copilot Blog*, September 24, 2025. https://www.microsoft.com/en-us/copilot/blog/2025/09/24/expanding-model-choice-in-microsoft-365-copilot/.

Lee, Y., and G. C. O'Connor. 2003. "The Impact of Communication Strategy on Launching New Products: The Moderating Role of Product Innovativeness." *Journal of Product Innovation Management* 20, no. 1: 4–21.

Lewis, P., E. Perez, A. Piktus, F. Petroni, V. Karpukhin, N. Goyal, H. Küttler, et al. 2020. "Retrieval-Augmented Generation for Knowledge-Intensive NLP Tasks." In *Advances in Neural Information Processing Systems 33 (NeurIPS 2020)*, 9459–9474.

Liang, P., R. Bommasani, T. Lee, D. Tsipras, D. Soylu, M. Yasunaga, Y. Zhang, et al. 2023. "Holistic Evaluation of Language Models." *Transactions on Machine Learning Research*, August 2023. arXiv:2211.09110.

Liu, P., W. Yuan, J. Fu, Z. Jiang, H. Hayashi, and G. Neubig. 2021. "Pre-train, Prompt, and Predict: A Systematic Survey of Prompting Methods in Natural Language Processing." arXiv:2107.13586.

Logue, D., and M. Grimes. 2022. "Living Up to the Hype: How New Ventures Manage the Resource and Liability of Future-Oriented Visions within the Nascent Market of Impact Investing." *Academy of Management Journal* 65, no. 3: 1055–1082.

Long, D., and B. Magerko. 2020. "What Is AI Literacy? Competencies and Design Considerations." In *Proceedings of the 2020 CHI Conference on Human Factors in Computing Systems*, 1–16. New York: ACM.

Lounsbury, M., and M. A. Glynn. 2001. "Cultural Entrepreneurship: Stories, Legitimacy, and the Acquisition of Resources." *Strategic Management Journal* 22, no. 6–7: 545–564.

Ludwig, S., D. Herhausen, L. De Luca, and D. Grewal. 2025. "Communication Design Logics and Innovation Management." *Journal of Product Innovation Management* 42, no. 5: 850–873.

Mariani, M. M., and Y. K. Dwivedi. 2024. "Generative Artificial Intelligence in Innovation Management: A Preview of Future Research Developments." *Journal of Business Research* 175: 114542.

Microsoft. 2018. *The Future Computed: Artificial Intelligence and Its Role in Society*. Redmond, WA: Microsoft Corporation.

NIST. 2019. *U.S. Leadership in AI: A Plan for Federal Engagement in Developing Technical Standards and Related Tools*. Gaithersburg, MD: National Institute of Standards and Technology.

OECD. 2019. *Recommendation of the Council on Artificial Intelligence*. OECD/LEGAL/0449 (amended 2024). Paris: Organisation for Economic Co-operation and Development.

OECD/Eurostat. 2018. *Oslo Manual 2018: Guidelines for Collecting, Reporting and Using Data on Innovation*. 4th ed. Paris: OECD Publishing; Luxembourg: Eurostat.

Ouyang, L., J. Wu, X. Jiang, D. Almeida, C. L. Wainwright, P. Mishkin, C. Zhang, et al. 2022. "Training Language Models to Follow Instructions with Human Feedback." arXiv:2203.02155.

Parker, G. G., M. W. Van Alstyne, and S. P. Choudary. 2016. *Platform Revolution: How Networked Markets Are Transforming the Economy and How to Make Them Work for You*. New York: W. W. Norton.

Pescher, C., and G. J. Tellis. 2025. "The Role of Artificial Intelligence in the Ideation Process." *Journal of Product Innovation Management* 42, no. 5: 958–982.

Prahalad, C. K., and G. Hamel. 1990. "The Core Competence of the Corporation." *Harvard Business Review* 68, no. 3: 79–91.

Preißner, S., C. Raasch, and T. Schweisfurth. 2024. "When Necessity Is the Mother of Disruption: Users versus Producers as Sources of Disruptive Innovation." *Journal of Product Innovation Management* 41, no. 1: 62–85.

Ragin, C. C. 2000. *Fuzzy-Set Social Science*. Chicago: University of Chicago Press.

Regulation (EU) 2024/1689. 2024. "Regulation (EU) 2024/1689 of the European Parliament and of the Council of 13 June 2024 Laying Down Harmonised Rules on Artificial Intelligence (Artificial Intelligence Act)." *Official Journal of the European Union*, L series, July 12, 2024. http://data.europa.eu/eli/reg/2024/1689/oj.

Reim, W., J. Åström, and O. Eriksson. 2020. "Implementation of Artificial Intelligence (AI): A Roadmap for Business Model Innovation." *AI* 1, no. 2: 180–191.

Reynolds, O., A. O'Dochartaigh, E. Secchi, D. Marshall, and A. Prothero. 2025. "Framing Innovation Success, Failure, and Transformation: A Systematic Literature Review." *Journal of Product Innovation Management* 42, no. 1: 194–219.

Rothaermel, F. T., and C. W. L. Hill. 2005. "Technological Discontinuities and Complementary Assets: A Longitudinal Study of Industry and Firm Performance." *Organization Science* 16, no. 1: 52–70.

Sanger, A. (@amanrsanger). 2026. "We've evaluated a lot of base models on perplexity-based evals and Kimi k2.5 proved to be the strongest!" X, March 20, 2026. https://x.com/amanrsanger/status/2035079293257359663.

Satell, G. 2017. *Mapping Innovation: A Playbook for Navigating a Disruptive Age*. New York: McGraw-Hill Education.

Schilke, O., S. Hu, and C. E. Helfat. 2018. "Quo Vadis, Dynamic Capabilities? A Content-Analytic Review of the Current State of Knowledge and Recommendations for Future Research." *Academy of Management Annals* 12, no. 1: 390–439.

Schmidt, G. M., and C. T. Druehl. 2008. "When Is a Disruptive Innovation Disruptive?" *Journal of Product Innovation Management* 25, no. 4: 347–369.

Seawright, J., and J. Gerring. 2008. "Case Selection Techniques in Case Study Research: A Menu of Qualitative and Quantitative Options." *Political Research Quarterly* 61, no. 2: 294–308.

SEC (U.S. Securities and Exchange Commission). 2025. "SEC Charges Restaurant-Technology Company Presto Automation for Misleading Statements About AI Product." Administrative Proceeding File No. 3-22413, January 14, 2025. https://www.sec.gov/enforcement-litigation/administrative-proceedings/33-11352-s.

Seidel, V. P., T. R. Hannigan, and N. Phillips. 2020. "Rumor Communities, Social Media, and Forthcoming Innovations: The Shaping of Technological Frames in Product Market Evolution." *Academy of Management Review* 45, no. 2: 304–324.

Snihur, Y., L. D. W. Thomas, R. Garud, and N. Phillips. 2022. "Entrepreneurial Framing: A Literature Review and Future Research Directions." *Entrepreneurship Theory and Practice* 46, no. 3: 578–606.

SpaceX (Space Exploration Technologies Corp.). 2026. Form 10-Q for the Quarterly Period Ended September 30, 2026, Note 20, "Acquisitions." U.S. Securities and Exchange Commission. https://www.sec.gov/Archives/edgar/data/1181412/000162828026066880/R29.htm.

Stein, M. I. 1953. "Creativity and Culture." *The Journal of Psychology* 36, no. 2: 311–322.

Teece, D. J. 1986. "Profiting from Technological Innovation: Implications for Integration, Collaboration, Licensing and Public Policy." *Research Policy* 15, no. 6: 285–305.

Teece, D. J. 2007. "Explicating Dynamic Capabilities: The Nature and Microfoundations of (Sustainable) Enterprise Performance." *Strategic Management Journal* 28, no. 13: 1319–1350.

Teece, D. J. 2018. "Profiting from Innovation in the Digital Economy: Enabling Technologies, Standards, and Licensing Models in the Wireless World." *Research Policy* 47, no. 8: 1367–1387. Page numbers cited in the text refer to the accepted manuscript.

Teece, D. J., G. Pisano, and A. Shuen. 1997. "Dynamic Capabilities and Strategic Management." *Strategic Management Journal* 18, no. 7: 509–533.

Thomas, L. D. W., and Y. Snihur. 2025. "Ecosystem Framing and Infomediary Resonance: Amazon's Early Years (1995–2003)." *Technovation* 140: 103159.

Tripsas, M. 1997. "Unraveling the Process of Creative Destruction: Complementary Assets and Incumbent Survival in the Typesetter Industry." *Strategic Management Journal* 18, no. S1: 119–142.

Tushman, M. L., and P. Anderson. 1986. "Technological Discontinuities and Organizational Environments." *Administrative Science Quarterly* 31, no. 3: 439–465.

Varadarajan, R. 2024. "Mitigating the Definitional Quagmire in Innovation Research: An Inclusive Definition of Innovation as a Template for Defining Various Types of Innovations Uniformly." *Journal of Product Innovation Management* 41, no. 4: 703–723.

Verganti, R., L. Vendraminelli, and M. Iansiti. 2020. "Innovation and Design in the Age of Artificial Intelligence." *Journal of Product Innovation Management* 37, no. 3: 212–227.

von Hippel, E. 1988. *The Sources of Innovation*. New York: Oxford University Press.

West, J., and M. Bogers. 2014. "Leveraging External Sources of Innovation: A Review of Research on Open Innovation." *Journal of Product Innovation Management* 31, no. 4: 814–831.

Wooldridge, M., and N. R. Jennings. 1995. "Intelligent Agents: Theory and Practice." *The Knowledge Engineering Review* 10, no. 2: 115–152.

Zuckerman, E. W. 1999. "The Categorical Imperative: Securities Analysts and the Illegitimacy Discount." *American Journal of Sociology* 104, no. 5: 1398–1438.

Table 1. Eight firms built around foundation models (the Post-AI firms of Section 4): labels and model sourcing by the firms' own documents

| Firm | Satell label (my coding) | CNBC Disruptor 50, 2026 | Models behind the product, by own documents |
| --- | --- | --- | --- |
| **OpenAI** | Sustaining | 2nd | develops its own |
| **Anthropic** | Sustaining | 1st | develops its own |
| **Mistral** | Sustaining | 7th | develops its own; also offers other companies' open-weight models |
| **Perplexity** | Sustaining | 31st | serves other companies' models (OpenAI, Anthropic, Google, and others); its own Sonar is fine-tuned from Llama 3.1 70B |
| **Cursor** | Sustaining | 37th | serves other companies' frontier models (OpenAI, Anthropic, Google, and others); its own Composer is trained further from an open base (Kimi K2.5); Grok models trained jointly with SpaceXAI (§1.1) |
| **Character.AI** | Sustaining | not listed | post-trains open models (its image models) |

| Firm | Satell label (my coding) | CNBC Disruptor 50, 2026 | Models behind the product, by own documents |
| --- | --- | --- | --- |
| **xAI** | Sustaining | not listed | develops its own |
| **Hugging Face** | Multi-Quadrant | not listed | serves models shared by its community and passes some requests on to other providers; a small model it pre-trained itself |

Note. Satell labels: my coding, second quarter of 2026 (Satell's Sustaining quadrant is not Christensen's sustaining trajectory); CNBC: the list published on 19 May 2026. Sourcing: the firms' own pages, read on 19 November 2026 (Hugging Face's SmolLM3 post of July 2025 on 20 November; Cursor's models page again on 22 November). A firm may do more than one, so the counts in the text are floors. Passages, addresses, and the firms' self-descriptions ("disruptive" did not appear on the pages read): Appendix E, Table E.7.

Table 2. Where the catalog entries that address AI name the distinction (the Post-AI entries of §3.2; 18 read). R1: own or supplied? R2: firm-level capability? R3: persists after a model change? R4: names an innovation type?

| Entry and source | Read | R1 | R2 | R3 | R4 | Named as |
| --- | --- | --- | --- | --- | --- | --- |
| **T143 Regulation (EU) 2024/1689** | sections + search | yes | partly | no | no | obligation |
| **T158 COM(2021) 206** | Art. 14 + search | yes | no | no | no | suppliers "should" cooperate |
| **T161 Bommasani et al. 2021** | sections + search | yes | partly | no | no | ownership and responsibility |
| **T157 Microsoft 2018** | search | yes | partly | no | no | supply relation |
| **T156 Barocas, Hardt, and Narayanan n.d.** | search | yes | no | no | no | the procurer's responsibility |
| **T155 HLEG 2019** | search | yes | no | no | no | duty for acquired systems |
| **T162 Feuerriegel et al. 2024** | sections + search | partly | partly | no | no | hosting option; research question |
| **T160 Reim, Åström, and Eriksson 2020** | full text | partly | partly | no | no | approach to the use of technologies (first developer or follower) |
| **T165 Anthropic 2024** | search | partly | partly | no | no | supply relation: advice to those who build on a model |
| **T170 Chui et al. 2023** | sections + search | partly | partly | no | no | supply relation (use cases) |

| Entry and source | Read | R1 | R2 | R3 | R4 | Named as |
| --- | --- | --- | --- | --- | --- | --- |
| **T168 Liang et al. 2023** | search, abstract | partly | no | no | no | supply relation (described) |
| **The other seven read** | search; T166 also in full | no | no | no | no | does not appear |

Note. R1 to R4 are my judgements from the recorded passages; Appendix D, Table D.2 gives each entry's pages, kind of reading, and closest passage. Read: the full text, named sections, or a keyword search of the full text with every passage hit read. T143, T155, T157, and T158 are AI ethics and governance entries; T162 asks about the economic implications of open- and closed-source generative AI systems. Also read, by keyword search: Floridi et al. 2018 and Jobin, Ienca, and Vayena 2019 (T143), NIST 2019 (T155), Google 2018 (T157), and OECD 2019 (T158). Sources of the seven entries without the distinction: T134 (Long and Magerko 2020), T159 (Amodei et al. 2016; Hadfield-Menell et al. 2016), T163 (Liu et al. 2021), T164 (Lewis et al. 2020), T166 (Wooldridge and Jennings 1995), T167 (Ouyang et al. 2022), and T169 (Cao et al. 2023). Not read beyond an abstract or description, and not counted: T131, T132, T133, T176, T178.

Table 3. Does the label say who supplied the capability? What else would move it?

| Source (how I read it) | Labels, and what decides them | What else must change |
| --- | --- | --- |
| **Tushman and Anderson 1986 (pp. 441, 442, 453)** | competence destroying, enhancing: the effect on the competence of the existing firms in view | that effect |
| **Christensen 1997 (catalog record); Christensen et al. 2018 (text and notes)** | disruptive, sustaining: an entrant's trajectory against incumbents' mainstream customers, judged against the business model of the firm affected | the trajectory, or the firm affected |
| **Henderson and Clark 1990 (catalog record)** | architectural, modular: a change in the components or in how they are linked | the components, or how they are linked |
| **Garcia and Calantone 2002 (catalog record; abstract)** | radical, incremental: technological and marketing discontinuity, macrolevel and microlevel | not settled |
| **Gatignon et al. 2002 (abstract)** | measures, among them new competence acquisition apart from competence enhancement or destruction | not settled |
| **Danneels 2002 (full text)** | new product projects: technological and customer competences the firm has, or new ones | what is new to the firm |
| **Satell 2017 (catalog summary)** | quadrants: whether the problem and the domain are well defined | their definition |

Note. None of these classifications names who supplied the capability; where a change of supplier moves a label, the label records the other change, not the supplier. Catalog record or summary: the criterion as my catalog has it (Appendices A and H). Not settled: what I read does

not fix what else must change. Garcia and Calantone's abstract names a microlevel perspective without defining it. Christensen et al. and Danneels were read on 22 November 2026, after the accounts of §1.1.

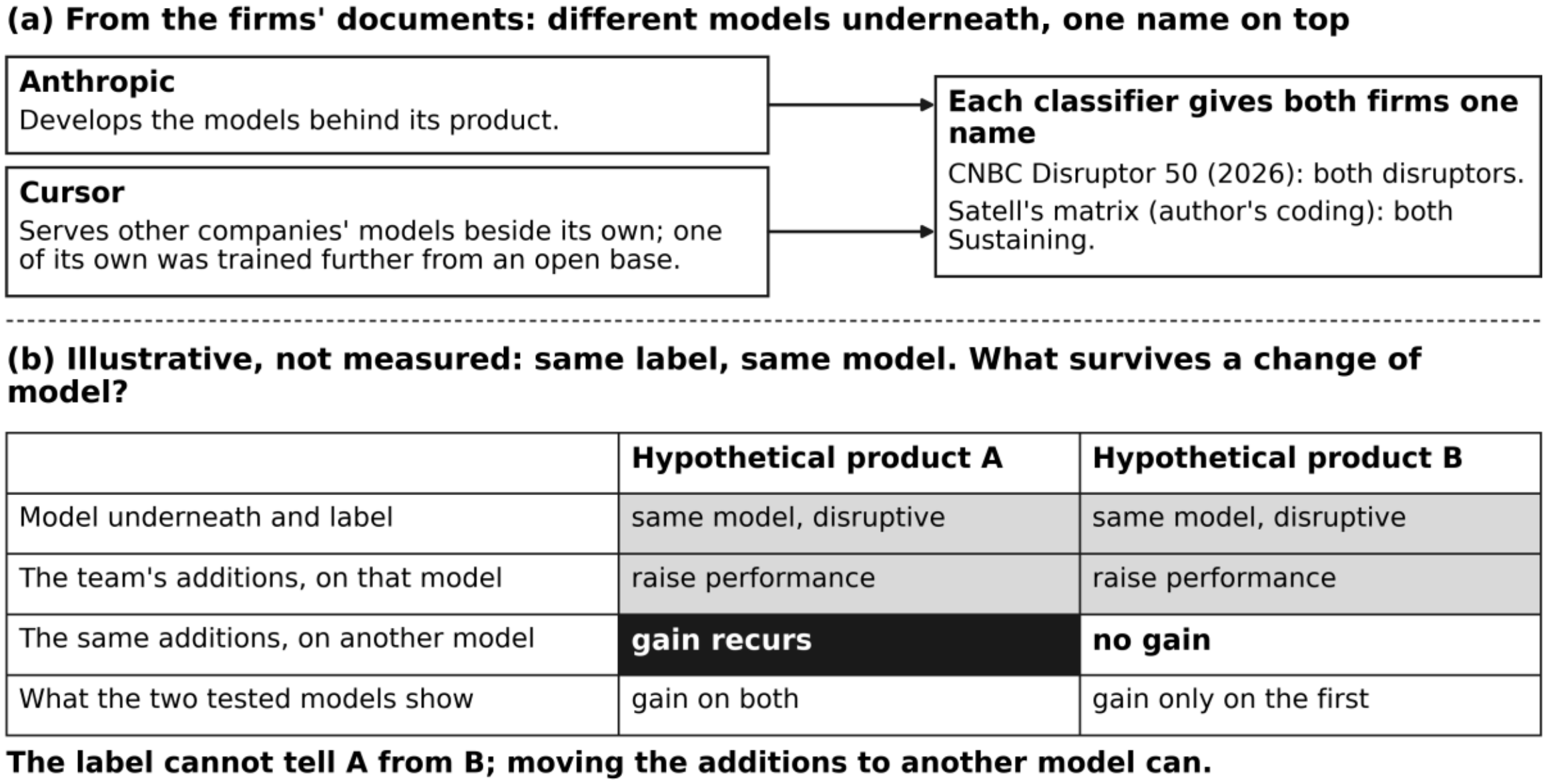

| | Hypothetical product A | Hypothetical product B |
|---|---|---|
| Model underneath and label | same model, disruptive | same model, disruptive |
| The team's additions, on that model | raise performance | raise performance |
| The same additions, on another model | **gain recurs** | **no gain** |
| What the two tested models show | gain on both | gain only on the first |

*Figure 1. One name, whatever the model underneath. (a) Two firms by their own documents, classified alike by a business-news list and by an innovation typology (author's coding). (b) Illustrative outcomes, not measurements: two hypothetical products on one supplied model with one label; on another model only A's gain recurs (the persistence test, §6.2).*

# Appendix A: Full 122-Theory Catalog with Dimensional Codings

> **Companion data**: the two layer files of the coding table in the reproducibility deposit, taxonomy_mapping_v10_H_scored.csv (layer H: the adjudicated codes for the 40 externally coded entries, my original codes for the other 82) and taxonomy_mapping_v10_Vc_scored.csv (layer V: the same 40, the other 82 recoded under the revised codebook): 122 entries × 13 coding positions, with the Novelty and Human-Usefulness scores and the quadrant > **This document**: Human-readable reference with standardized definitional summaries

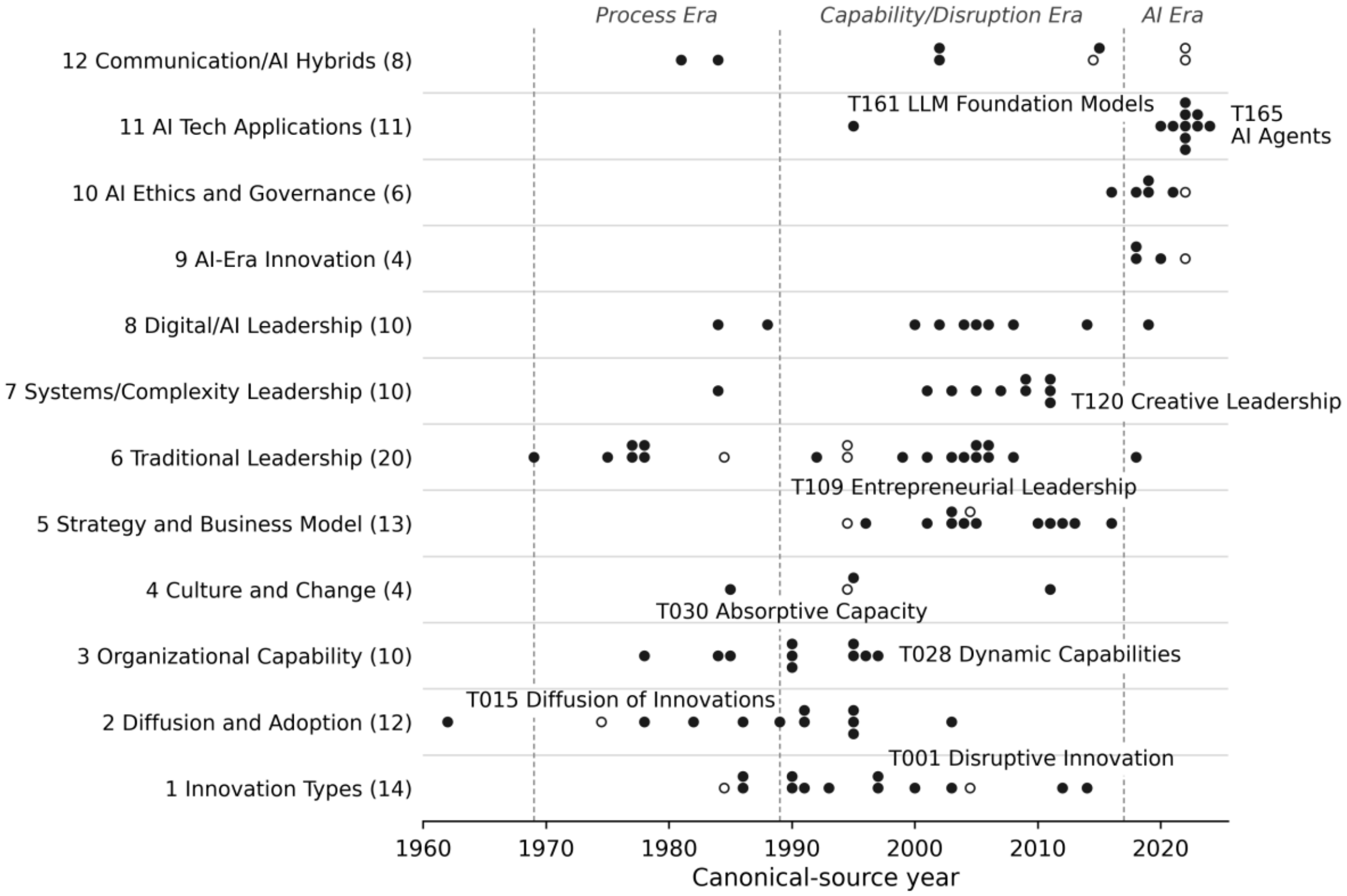

*Figure A.1. Catalog Scope: 122 Theories Across 12 Categories, 1962 to 2024. Each point is one catalog theory at its canonical-source year; the 14 theories dated only by decade are drawn hollow at the decade's midpoint (2022 for the 2020s), and theories of the same category and year are stacked. Rows: the 12 categories of §A.2 to §A.13 with their theory counts. Dashed lines mark three epoch bands: Process Era (1969–1989), Capability/Disruption Era (1989–2017), and AI Era (2017–2024); the one theory dated before 1969 is Diffusion of Innovations (T015, 1962). Annotated: T015 Diffusion of Innovations (1962), T030 Absorptive Capacity (1990), T001 Disruptive Innovation (1997), T028 Dynamic Capabilities (1997), T109 Entrepreneurial Leadership (2004), T120 Creative Leadership (2011), T161 LLM Foundation Models (2021), and T165 AI Agents (2024). The catalog extends the typology tradition of Garcia and Calantone (2002) and Crossan and Apaydin (2010) (Appendix H §H.2).*

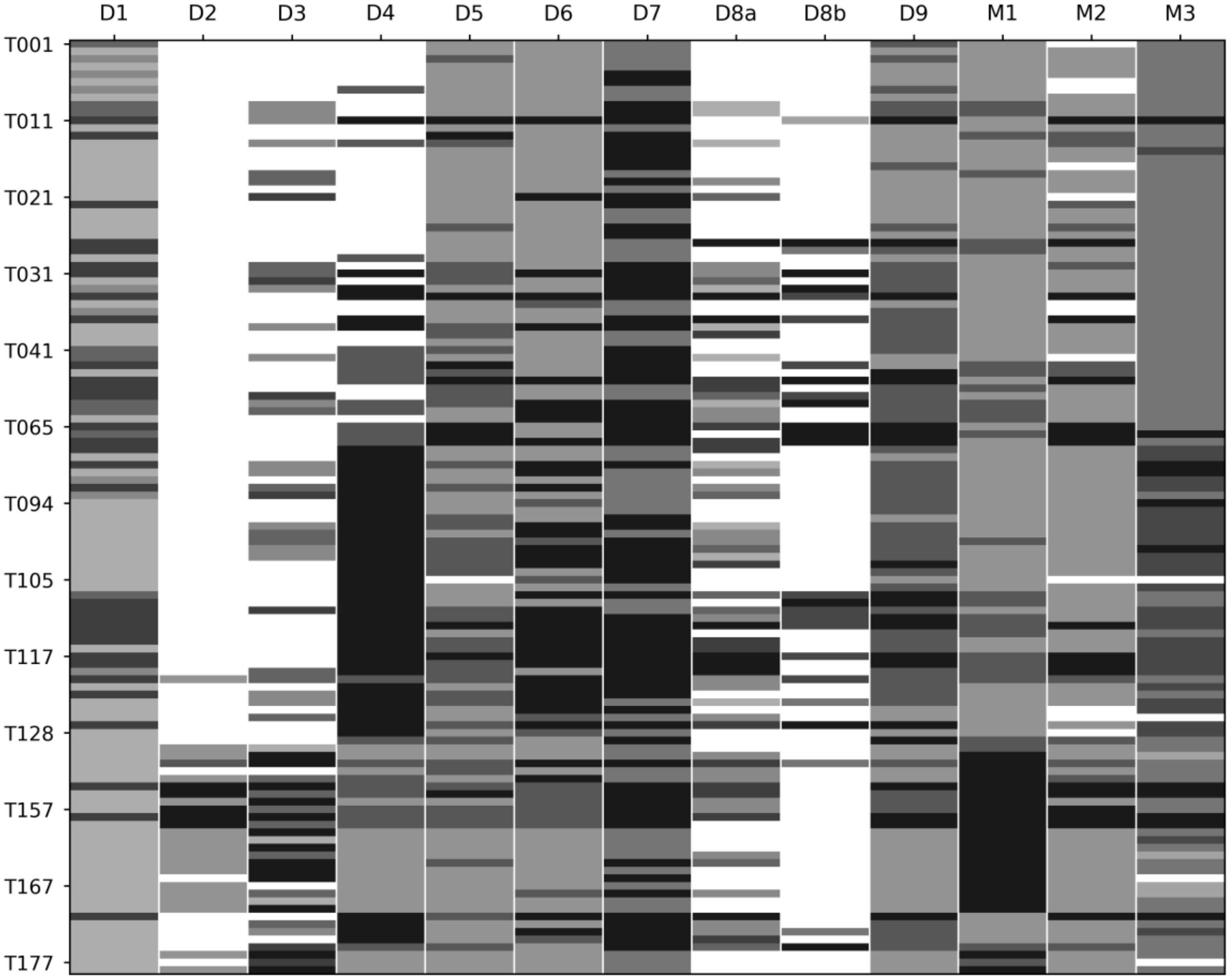

*White = N/A. Within each column, lighter to darker follows the order below (adjudicated codes, layer H).*
D1 Satell Quadrant: Sustaining → Breakthrough → Disruptive → Multi-Quadrant → Basic Research
D2 Euclidean-Escape Locus: Convex-Hull Bound → Manifold-Crossing → Multi-Regime
D3 Cognitive Ontological Constraint: Symbol Grounding → Embodied → Metacognition → Temporal → Multiple
D4 Immunity Status: Susceptible → Vulnerable → Immune
D5 Pushout Cardinality: 1 → 2 → 3+
D6 Failure Definition Mode: Success → Non-failure → Both
D7 Entity-Type: Hierarchical → Networked
D8a C-Dimension Primary: C1 Embodied → C2 Metacognitive → C3 Temporal → Cross-cutting → C4 Integrative
D8b C-Dimension Secondary: C1 Embodied → C2 Metacognitive → Cross-cutting → C4 Integrative
D9 Override Capacity Level: Weak → Moderate → Strong
M1 Narrative Position: Pre-AI → Transitional → Post-AI
M2 Investment Type (derived): Euclidean-Bound → Mixed → Euclidean-Escape
M3 Human-Centered Orientation: Trend-Driven → Instrumental → Partial Human-Centric → Deep Human-Centric

*Figure A.2. Full Coding Heatmap: 122 Entries × 13 Coding Positions = 1,586 Cells, Adjudicated Codes (Layer H). Rows: the 122 catalog entries in ID order (T001–T178 with reserved gaps; every tenth row labeled). Columns: the 13 coding positions (D1 to D9 with D8a and D8b, and M1 to M3). White marks a position that is not coded (N/A); within each column, shading runs from light to dark in the level order printed beneath the heatmap (legacy D2 labels are shown as the codebook levels they are scored as, D3 combinations as Multiple, and M2 is the derived investment type). Most entries do not engage the escape axis: the D2 column is mostly white (99 of 122, 81% N/A). The D5 column holds 11 darkest cells (Cardinality 3+, 9%: the integration gap reviewed by Schilke et al. 2018). The 23 Post-AI entries (the darkest M1 cells, all between T131 and T178) include no D1 = Disruptive code (the FC-2 baseline); 1 of the 23*

*reaches Cardinality 3+ under the adjudicated codes and 5 under the revised codebook (FC-3, Appendix C §C.1). The heatmap shows the H layer; the V layer is in the deposited catalog, and each entry's codes on both layers are listed below.*

## A.0 Catalog Summary

- **Total theories**: 122 (Theory 001 through Theory 178, with some intermediate numbers reserved)
- **Categories**: 12 (innovation type; diffusion; organizational capability; culture/change; strategy/BM; traditional, systems/complexity, and digital/AI leadership; AI-era; AI ethics; AI tech; communication-AI)
- **Period coverage**: 1962 (Diffusion of Innovations, Rogers) through 2024 (AI Agents), by canonical-source year; Figure A.1 plots all 122 theories.
- **Origin**: assembled and refined over successive uses in graduate teaching, with participant feedback, and complete at 122 entries by April 2026, six months before the external coding test (§C.6.1; §A.0.2).

### A.0.1 Canonical-Source Attribution for Catalog Theories

The catalog entries below cite each theory by a compact author/year tag (e.g., "Burns/Bass 1978") for typographical compression. Where the tag names no single publication ("Various", a decade, or a school) or a different work or edition from the one read for the summary, the entry adds that publication after "source read" (§A.1). The canonical monographs and articles drawn on for the definitional cores of the leadership, organizational-learning, innovation-system, social-innovation, and design-method theories include: organizational learning (Argyris & Schön, 1978), transformational-leadership monograph (Bass, 1985), ethical leadership (Brown & Treviño, 2006), leader-member exchange relationship-based approach (Graen & Uhl-Bien, 1995), self-management and self-leadership (Manz & Sims, 1980), open-innovation business-model linkage (Chesbrough & Rosenbloom, 2002), social innovation (Mulgan, 2006), outcome-driven innovation operationalization of JTBD (Ulwick, 2005), Origins of Genius creativity-research synthesis (Simonton, 1999), creative-analogy neural correlates (Green, Kraemer, Fugelsang, Gray, & Dunbar, 2012), digital-transformation maturity (Kane, Phillips, Copulsky, & Andrus, 2019), Mastering the Hype Cycle technology-adoption framework (Fenn & Raskino, 2008), and Storytelling with Data practitioner-communication conventions (Knaflic, 2015).

### A.0.2 Catalog Construction: Full Main-Text Statement

Appendix C §C.6.1 summarizes the catalog construction; the full statement follows.

The corpus comprises 122 theories of innovation, leadership, and AI application. It was built iteratively as a theoretically stratified integrative-review corpus, assembled and refined across successive uses rather than as a single research artifact. Candidate identification drew on three source classes: canonical innovation-management textbooks (Tidd-Bessant; Trott; Schilling); high-citation review articles in JPIM, Research Policy, Technovation, and adjacent journals; and the AI-applications literature in Nature Machine Intelligence, NeurIPS, and major industry releases. Inclusion required (i) publication in a peer-reviewed management, leadership, or strategy venue with more than 500 Google Scholar citations, or (ii) canonical practitioner treatment (e.g., Satell 2017; Moore 1991) that shapes vocabulary across peer-reviewed research and graduate curricula. Each theory was assigned to one of twelve categories by substantive content, not by disciplinary venue. Of 175 candidate frameworks screened, 122 satisfied inclusion; 53 fell below the citation threshold or the canonical-practitioner bar as of the 2026 cutoff (notably Agrawal et al. 2018, *Prediction Machines*, on the boundary, and the rapidly evolving literature on LLM-based multi-agent systems) and remain candidates for later work. The catalog was complete at 122 entries by April 2026, six months before the external coding test, so the test did not select its entries (§C.6.1). It extends the typology tradition of Garcia and Calantone (2002) and Crossan and Apaydin (2010) (Appendix H §H.2), and its scope claim is coherence rather than exhaustive coverage: it spans the theoretical apparatus an entrepreneurship scholar or practitioner is likely to meet across standard graduate curricula. A boundary case: admitting the most consequential excluded candidate, *Prediction Machines*, would not change who occupies the cell (§C.6.1), because its unit of analysis is the economics of prediction rather than capability located in a firm's architecture. Each entry's definitional summary, a one-sentence core construct and a one- to two-sentence operationalization, was written from the material I could open for its source, which ranges from the full text to the publisher's description; the original source record covers 115 of the 122 entries, and with its supplement of 19 November 2026 all 122 have a source record and 121 a quoted passage (§A.1).

### A.0.3 Reading Depth of the Post-AI Entries

For 18 of the 23 Post-AI entries I examined material beyond an abstract or description in this revision: the full text (2 entries), named sections read in order (4), an open book searched with a fixed list of terms and every passage hit read (1), and the full text searched the same way (11). A keyword search is not page-by-page reading; a "no" from it means that no passage hit by the terms states the condition. The other five could not be obtained or read beyond an abstract, a first paragraph, or a publisher's description; they stay in the catalog and in Table 2 of the body but are not counted as read. Table A.1 gives the reading depth entry by entry; Appendix D (Table D.2) gives the pages, the list of 41 search terms, and the closest passage for each entry.

Table A.1. Reading depth of the 23 Post-AI entries

| Entry | Source read | Reading depth |
| --- | --- | --- |
| **T160 AI Business Model Innovation** | Reim et al. 2020 | Full text |
| **T162 Generative AI Applications** | Feuerriegel et al. 2024 | Sections |
| **T165 AI Agents** | Anthropic 2024 (archived copy) | Keyword search |
| **T166 Multi-Agent Systems** | Wooldridge and Jennings 1995 | Full text |
| **T143 AI Ethics & Governance** | Regulation (EU) 2024/1689; Floridi et al. 2018; Jobin, Ienca, and Vayena 2019 | Sections (the regulation); keyword search (the other two) |
| **T157 Responsible AI** | Microsoft 2018; Google 2018 | Keyword search |
| **T161 LLM Foundation Models** | Bommasani et al. 2021 | Sections |
| **T170 Generative AI Strategy** | McKinsey & Company 2023 (Chui et al.) | Sections |
| **T156 Algorithmic Fairness** | Barocas, Hardt, and Narayanan | Open book, keyword search |

| Entry | Source read | Reading depth |
| --- | --- | --- |
| | (open book) | |
| **T134 AI Literacy for Leaders** | Long and Magerko 2020 | Keyword search |
| **T155 AI Ethics Framework** | High-Level Expert Group on AI 2019; NIST 2019 | Keyword search |
| **T158 AI Governance** | European Commission 2021; OECD 2019 (2024 consolidated text) | Keyword search; Art. 14 of the proposal in full |
| **T159 AI Safety** | Amodei et al. 2016; Hadfield-Menell et al. 2016 | Keyword search |
| **T163 Prompt Engineering** | Liu et al. 2021 | Keyword search |
| **T164 RAG (Retrieval-Augmented Generation)** | Lewis et al. 2020 | Keyword search |
| **T167 LLM Fine-tuning** | Ouyang et al. 2022 | Keyword search |
| **T168 LLM Evaluation** | Liang et al. 2023 | Keyword search and abstract |
| **T169 AI Content Generation** | Cao et al. 2023 | Keyword search |
| **T131 AI-Augmented Decision Making** | Davenport 2018 (book) | Publisher's description only; not counted as read |
| **T132 Human-AI Teaming** | McNeese et al. 2018 | Abstract only; not counted as read |
| **T133 AI Change Management** | Fountaine et al. 2019 | First paragraph only; not counted as read |
| **T176 AI-Powered Product Development** | Cooper 2024 | Abstract only; not counted as read |
| **T178 AI-Powered Customer Experience** | Hoyer et al. 2020 | Abstract only; not counted as read |

## A.1 Definitional Summary Format

Each theory entry includes:

- **ID + Name** (Theory ###: Name)
- **Scholar (Year)**: the catalog attribution; where it names no single publication or a different work or edition from the one read for the summary, "source read" names the publication read
- **Core construct** (1 sentence)
- **Canonical operationalization** (1-2 sentences)
- **Thirteen-dimensional coding** (D1–D9 with D8a/D8b separately, M1, M2, M3) on the human layer H used throughout the paper: for the 40 entries in the external coding sample, marked "externally adjudicated", the adjudicated codes (§C.6.2), and for the other 82 my original codes. Where the revised codebook (layer V) codes an entry differently, its codes follow in parentheses; the two layers agree on the 40 sampled entries. M2 is listed as the raw investment code (I_A, I_C, Mixed); the derived Euclidean-Bound or Euclidean-Escape variable, one of the faces of the cell, is computed from it with the escape dimensions by the rule of Appendix F §F.11, with my anchor judgments, and is listed in the layer files. M3 is the rule-based first coding adjusted by my anchor judgments (rule and anchors in Appendix F §F.12).

The Core and Operationalization lines state what the material opened on 25 September 2026 says, which ranges from the full text to the publisher's description; the source record (docs/APPENDIX_A_DEFINITION_SOURCES.md in the reproducibility deposit) names that material for 115 entries and copies one passage from each verbatim. Its supplement of 19 November 2026 adds the seven missing records (Theory 001 still without a quoted passage) and records, for the Post-AI entries re-examined in this revision, the documents, pages, readers, and search procedures (§A.0.3; Appendix D); it is the record of this revision's reading, not of the September definitions. For two of the books (Theories 020 and 025) and one magazine article (Theory 023) the passage was read in a scanned copy, and Theory 025 in a later printing of the 1995 book; for Theory 031 the 1978 text was read in a text transcription, and its wording at pp. 2-3 matches verbatim quotations by other authors that give that page.

## A.2 Category 1: Innovation Types (14 theories)

**Theory 001: Disruptive Innovation**

- Christensen (1997)
- Core: New-market or low-end entrants displace incumbents by serving underserved segments with simpler/cheaper offerings that eventually improve to mainstream quality.
- Operationalization: Low-end disruption + new-market disruption; trajectory analysis over time.
- Codings (externally adjudicated): D1=Disruptive, D2=N/A, D3=N/A, D4=N/A, D5=1, D6=Success, D7=Hierarchical, D8a=N/A, D8b=N/A, D9=Moderate, M1=Pre-AI, M2=N/A, M3=Instrumental

**Theory 002: Sustaining Innovation**

- Christensen (1997)
- Core: Most new technologies are sustaining: whether incremental or radical in character, they improve the performance of established products along the dimensions that mainstream customers in major markets have historically valued.
- Operationalization: Contrasted with disruptive technologies that initially worsen performance; traced through industry histories such as hard disk drives and mechanical excavators, where even the most difficult sustaining technologies rarely precipitated the failure of leading firms.
- Codings (externally adjudicated): D1=Sustaining, D2=N/A, D3=N/A, D4=N/A, D5=1, D6=Success, D7=Hierarchical, D8a=N/A, D8b=N/A, D9=Weak, M1=Pre-AI, M2=I_A, M3=Instrumental

**Theory 003: Radical Innovation**

- Leifer/O'Connor (2000)
- Core: A radical innovation project delivers a product, process or service with unprecedented performance features, or with familiar features that enable market transformation through significant performance improvements or cost reductions, and is nurtured inside the established organization to explore entirely new lines of business.
- Operationalization: Seven managerial challenges for creating and sustaining radical innovation: the fuzzy front end, new project management models, learning about unfamiliar markets, business model uncertainty, resource and competency gaps, transition to operating status, and individual initiative; derived from a five-year real-time study of twelve projects in ten large corporations.

- Codings: D1=Breakthrough, D2=N/A, D3=N/A, D4=N/A, D5=2, D6=Success, D7=Hierarchical, D8a=N/A, D8b=N/A, D9=Moderate, M1=Pre-AI, M2=I_C, M3=Instrumental

**Theory 004: Incremental Innovation**

- March/Henderson&Clark (1991); source read: Henderson and Clark (1990)
- Core: Incremental innovation introduces relatively minor changes to an existing product, exploits the potential of the established design, and often reinforces the dominance of established firms.
- Operationalization: Placed in a two-by-two matrix of core design concepts (reinforced or overturned) and component linkages (unchanged or changed): incremental innovation reinforces core concepts and leaves linkages unchanged, in contrast to modular, architectural and radical innovation.
- Codings (externally adjudicated): D1=Sustaining, D2=N/A, D3=N/A, D4=N/A, D5=1, D6=Success, D7=Hierarchical, D8a=N/A, D8b=N/A, D9=Weak, M1=Pre-AI, M2=I_A, M3=Instrumental

**Theory 005: Architectural Innovation**

- Henderson & Clark (1990)
- Core: Architectural innovations change the way the components of a product are linked together into a system without changing the components themselves, and they destroy the usefulness of established firms' architectural knowledge.
- Operationalization: Distinguishes component knowledge from architectural knowledge; because architectural knowledge is embedded in organizational structure and information-processing procedures, its destruction is hard to recognize and correct; illustrated with the semiconductor photolithographic alignment equipment industry.
- Codings (externally adjudicated): D1=Breakthrough, D2=N/A, D3=N/A, D4=N/A, D5=1, D6=Success, D7=Networked, D8a=N/A, D8b=N/A, D9=Weak, M1=Pre-AI, M2=N/A, M3=Instrumental

**Theory 006: Modular Innovation**

- Henderson & Clark (1990)
- Core: Modular innovation changes the core design concepts of a technology without changing the product's architecture, that is, the linkages between components.
- Operationalization: One cell of a two-by-two matrix crossing core concepts (reinforced or overturned) with linkages between core concepts and components (unchanged or changed); illustrated by replacing analog with digital telephone dialing devices.
- Codings: D1=Sustaining, D2=N/A, D3=N/A, D4=N/A, D5=1, D6=Success, D7=Networked, D8a=N/A, D8b=N/A, D9=Weak, M1=Pre-AI, M2=N/A, M3=Instrumental

**Theory 007: Competence-Destroying Innovation**

- Tushman & Anderson (1986)
- Core: Competence-destroying technological discontinuities require fundamentally new skills, abilities and knowledge, so that mastery of the new technology alters the set of relevant competences within a product class.
- Operationalization: Product discontinuities that create a new product class or substitute for an existing product, and process discontinuities that introduce a new way of making a given product; tested on longitudinal data from the minicomputer, cement and airline industries, where they were initiated by new firms and increased environmental turbulence.

- Codings: D1=Breakthrough, D2=N/A, D3=N/A, D4=Vulnerable, D5=1, D6=Success, D7=Hierarchical, D8a=N/A, D8b=N/A, D9=Moderate, M1=Pre-AI, M2=N/A, M3=Instrumental

**Theory 008: Competence-Enhancing Innovation**

- Tushman & Anderson (1986)
- Core: Competence-enhancing technological discontinuities are order-of-magnitude improvements in price and performance that build on existing know-how within a product class and do not render obsolete the skills required to master the old technology.
- Operationalization: Product and process discontinuities that substitute for older technologies while building on existing know-how (for example IBM 360 series); in the minicomputer, cement and airline data they were initiated by existing firms and decreased environmental turbulence.
- Codings: D1=Sustaining, D2=N/A, D3=N/A, D4=N/A, D5=1, D6=Success, D7=Hierarchical, D8a=N/A, D8b=N/A, D9=Weak, M1=Pre-AI, M2=I_A, M3=Instrumental

**Theory 009: Frugal Innovation**

- Radjou & Prabhu (2014); source read: Radjou and Prabhu (2015)
- Core: Frugal innovation is a way for companies to create high-quality products with limited resources, a practice once confined to firms in poor markets and now pursued by Western companies serving cost-conscious and environmentally aware consumers.
- Operationalization: Mass customization using low-cost robotics, inexpensive product design and virtual prototyping software; product development with consumers and other external partners; sustainable practices such as waste-free production; and a more frugal corporate culture.
- Codings: D1=Disruptive, D2=N/A, D3=Embodied, D4=N/A, D5=1, D6=Success, D7=Networked, D8a=C1, D8b=N/A, D9=Moderate, M1=Transitional, M2=I_C, M3=Instrumental (revised codebook: D8a=N/A)

**Theory 010: Reverse Innovation**

- Govindarajan & Trimble (2012)
- Core: Reverse innovation means developing innovations in emerging markets first, instead of scaling down rich-world products, and then taking them global.
- Operationalization: Illustrated through strategies of firms such as EMC, Deere and Company, P&G, Logitech and GE; the book offers a guide to changing both the mindset and the management model of the company in order to execute reverse innovation.
- Codings: D1=Disruptive, D2=N/A, D3=Embodied, D4=N/A, D5=1, D6=Success, D7=Networked, D8a=C1, D8b=N/A, D9=Moderate, M1=Transitional, M2=I_C, M3=Instrumental (revised codebook: D8a=N/A)

**Theory 011: Social Innovation**

- Drayton/Mulgan (1980s); source read: Mulgan et al. (2007)
- Core: Social innovation refers to new ideas that work in meeting social goals, more narrowly innovative activities and services motivated by meeting a social need and diffused mainly through organisations whose primary purposes are social.
- Operationalization: Stages of generating ideas by understanding needs and identifying potential solutions; developing, prototyping and piloting ideas; assessing, scaling up and diffusing the good ones; and learning and evolving; carried by social organisations, movements, government, markets, academia and philanthropy.

- Codings (externally adjudicated): D1=Multi-Quadrant, D2=N/A, D3=Embodied, D4=Immune, D5=3+, D6=Both, D7=Networked, D8a=N/A, D8b=C1, D9=Strong, M1=Pre-AI, M2=I_C, M3=Deep Human-Centric

**Theory 012: Process Innovation**

- Davenport (1993)
- Core: Process innovation is an approach that fuses information technology and human resource management to redesign business processes and so improve business performance, going beyond formulating strategy to designing the processes that implement it.
- Operationalization: Information technology acts as the key enabler, together with new organizational structures and human resource programs; the framework runs from identifying processes and enablers through creating a process vision, understanding existing processes, and designing and implementing the new process.
- Codings: D1=Sustaining, D2=N/A, D3=N/A, D4=N/A, D5=1, D6=Success, D7=Hierarchical, D8a=N/A, D8b=N/A, D9=Weak, M1=Pre-AI, M2=I_A, M3=Instrumental (revised codebook: D5=2, M1=Transitional)

**Theory 013: Business Model Innovation**

- Chesbrough/Osterwalder (2003); source read: Osterwalder and Pigneur (2010)
- Core: Business model innovation means systematically understanding, designing and implementing a game-changing business model, or analysing and renovating an old one.
- Operationalization: The Business Model Canvas as a tool for describing and designing business models across customers, distribution channels, partners, revenue streams, costs and the value proposition; common business model patterns; and practical design techniques.
- Codings: D1=Multi-Quadrant, D2=N/A, D3=N/A, D4=N/A, D5=3+, D6=Success, D7=Networked, D8a=N/A, D8b=N/A, D9=Weak, M1=Transitional, M2=Mixed, M3=Instrumental (revised codebook: D5=2)

**Theory 014: Service Innovation**

- Service Marketing (2000s); source read: den Hertog (2000)
- Core: Services innovation is modelled in four dimensions that stress non-technological factors such as new service concepts, client interfaces and service delivery systems, with knowledge-intensive business services acting as facilitators, carriers, sources or co-producers of innovation.
- Operationalization: A four-dimensional model of services innovation and five basic service innovation patterns that map the roles of service firms in innovation processes, applied to knowledge-intensive business services.
- Codings: D1=Sustaining, D2=N/A, D3=Embodied, D4=Vulnerable, D5=2, D6=Success, D7=Networked, D8a=C1, D8b=N/A, D9=Weak, M1=Pre-AI, M2=Mixed, M3=Instrumental (revised codebook: D8a=N/A)

## A.3 Category 2: Diffusion and Adoption (12 theories)

**Theory 015: Diffusion of Innovations**

- Rogers (1962); source read: Rogers (2003, 5th ed.)
- Core: New ideas spread via communication channels over time, as people reduce the uncertainty of an innovation by turning to others like themselves who have already adopted it.

- Operationalization: A few individuals first adopt an innovation and then spread the word among their circle of acquaintances; the book analyses the innovation-decision process, attributes of innovations and their rate of adoption, adopter categories and diffusion networks.
- Codings: D1=Sustaining, D2=N/A, D3=N/A, D4=N/A, D5=1, D6=Success, D7=Networked, D8a=N/A, D8b=N/A, D9=Weak, M1=Pre-AI, M2=I_A, M3=Partial Human-Centric

**Theory 016: Technology Adoption Lifecycle**

- Rogers/Moore (1991)
- Core: The technology adoption life cycle divides the market for a new technology into five distinct customer segments, from innovators to laggards, through which a product must pass from early adopters to a profitable mainstream market.
- Operationalization: Identification of the five segments, with the gap between visionaries (early adopters) and pragmatists (early majority) identified as the point of greatest failure.
- Codings (externally adjudicated): D1=Sustaining, D2=N/A, D3=N/A, D4=N/A, D5=1, D6=Success, D7=Networked, D8a=N/A, D8b=N/A, D9=Weak, M1=Pre-AI, M2=I_A, M3=Instrumental

**Theory 017: Crossing the Chasm**

- Moore (1991)
- Core: High-technology ventures fail when they fall into the chasm, the gap between the first wave of visionary early adopters and the pragmatic mainstream market.
- Operationalization: Select a single beachhead segment big enough to matter but small enough to win; assemble the whole product through tactical alliances with partners; and define the battle through competitive positioning for pragmatic buyers.
- Codings (externally adjudicated): D1=Sustaining, D2=N/A, D3=N/A, D4=N/A, D5=1, D6=Success, D7=Networked, D8a=N/A, D8b=N/A, D9=Moderate, M1=Pre-AI, M2=N/A, M3=Instrumental

**Theory 018: Technology Acceptance Model (TAM)**

- Davis (1989)
- Core: Perceived usefulness and perceived ease of use are fundamental determinants of user acceptance of information technology, with ease of use possibly acting as a causal antecedent of usefulness.
- Operationalization: Two validated six-item scales (reliabilities .98 for usefulness and .94 for ease of use) tested in two studies of 152 users and four application programs and correlated with current and predicted system usage.
- Codings (externally adjudicated): D1=Sustaining, D2=N/A, D3=Metacognition, D4=N/A, D5=1, D6=Success, D7=Hierarchical, D8a=N/A, D8b=N/A, D9=Weak, M1=Transitional, M2=I_A, M3=Instrumental

**Theory 019: UTAUT**

- Venkatesh et al. (2003)
- Core: The Unified Theory of Acceptance and Use of Technology integrates elements of eight prominent acceptance models into one model with four core determinants of intention and usage and up to four moderators of key relationships.
- Operationalization: Eight models compared empirically on data from four organizations over six months with three measurement points; the unified model was formulated, tested on the original data (adjusted R squared 69 percent) and confirmed with data from two new organizations (70 percent).

- Codings: D1=Sustaining, D2=N/A, D3=Metacognition, D4=N/A, D5=1, D6=Success, D7=Networked, D8a=C2, D8b=N/A, D9=Weak, M1=Pre-AI, M2=I_A, M3=Instrumental (revised codebook: D8a=N/A, M1=Transitional)

**Theory 020: Technology S-Curve**

- Foster (1986)
- Core: The technology S-curve relates the effort put into improving a product or process to the performance results that effort returns; as a technology approaches its limits, further effort yields ever smaller gains.
- Operationalization: Performance is plotted against cumulative development effort rather than time; a technological discontinuity is the period in which one group of products or processes gives way to another on a new S-curve, which is where attackers can overtake incumbents.
- Codings: D1=Sustaining, D2=N/A, D3=N/A, D4=N/A, D5=1, D6=Success, D7=Hierarchical, D8a=N/A, D8b=N/A, D9=Weak, M1=Pre-AI, M2=I_A, M3=Instrumental

**Theory 021: Gartner Hype Cycle**

- Fenn (1995); source read: Fenn and Raskino (2008)
- Core: Innovations follow a recurring hype cycle in which they capture the public imagination with high expectations, fail to deliver immediately, and fall into a trough of disillusionment, so adopters should time their investment decisions to the cycle.
- Operationalization: Gartner's STREET framework (Scope, Track, Rank, Evaluate, Evangelize, Transfer), which orchestrates the steps of the innovation-adoption process from choosing which innovations to take on and when in their life cycle to adopt them, to preparing a successful introduction.
- Codings: D1=Sustaining, D2=N/A, D3=Temporal, D4=N/A, D5=1, D6=Both, D7=Networked, D8a=C3, D8b=N/A, D9=Weak, M1=Pre-AI, M2=N/A, M3=Instrumental (revised codebook: D8a=N/A)

**Theory 022: Technology Push vs Pull**

- Innov Economics (1970s); source read: Di Stefano et al. (2012)
- Core: Technology and market demand are the two sources of innovation, and firms create value when internal competences let them match technological opportunities with demand.
- Operationalization: Bibliometric mapping (factor analysis, multidimensional scaling, pathfinder analysis) of the most influential push and pull studies; separates the role of demand, the competences that match technology with demand, and external versus internally generated sources of innovation.
- Codings: D1=Multi-Quadrant, D2=N/A, D3=N/A, D4=N/A, D5=1, D6=Success, D7=Networked, D8a=N/A, D8b=N/A, D9=Weak, M1=Pre-AI, M2=Mixed, M3=Instrumental (revised codebook: D5=2)

**Theory 023: Dominant Design**

- Abernathy & Utterback (1978)
- Core: Industries move from a fluid phase of frequent product innovation to a phase dominated by process innovation, and the turning point is a dominant design that synthesizes earlier independent innovations and enforces standardization.
- Operationalization: Traced through the rate and type of major innovation over an industry's history (e.g. Tilton's semiconductor data, the Ford Model T): after the dominant design, competition shifts to cost as well as product performance and production becomes automated and equipment-intensive.

- Codings (externally adjudicated): D1=Sustaining, D2=N/A, D3=N/A, D4=N/A, D5=1, D6=Success, D7=Hierarchical, D8a=N/A, D8b=N/A, D9=Weak, M1=Pre-AI, M2=I_A, M3=Instrumental

**Theory 024: Technology Trajectory**

- Dosi (1982)
- Core: Technologies are organized, like science, by technological paradigms (research programmes): continuous change is progress along a technological trajectory defined by a paradigm, and discontinuities are associated with the emergence of a new paradigm.
- Operationalization: The emergence and selection of new paradigms is explained by the interplay of scientific advances, economic factors, institutional variables and unsolved difficulties on established technological paths rather than by market demand alone; new paradigms are often tied to new Schumpeterian firms and their establishment to oligopolistic stabilization.
- Codings: D1=Sustaining, D2=N/A, D3=N/A, D4=N/A, D5=1, D6=Success, D7=Hierarchical, D8a=N/A, D8b=N/A, D9=Weak, M1=Pre-AI, M2=I_A, M3=Instrumental (revised codebook: D5=3+)

**Theory 025: Bowling Alley Strategy**

- Moore (1995)
- Core: The bowling alley is the stage of the Technology Adoption Life Cycle in which a new product gains acceptance from niches within the mainstream market before it achieves general, widespread adoption.
- Operationalization: Adoption is driven by niche customers with compelling needs and by vendors building niche-specific whole products; the strategy is to move from niche to niche, building momentum toward the tornado of mass-market adoption.
- Codings: D1=Sustaining, D2=N/A, D3=N/A, D4=N/A, D5=2, D6=Success, D7=Networked, D8a=N/A, D8b=N/A, D9=Moderate, M1=Pre-AI, M2=Mixed, M3=Instrumental (revised codebook: D5=1)

**Theory 026: Tornado Strategy**

- Moore (1995)
- Core: The tornado is the market development phase, the opposite of the chasm, in which pragmatist customers rush to adopt a new innovation and buy from the market leader around which the ecosystem rallies.
- Operationalization: A distinct go-to-market playbook for winning the leadership position, or failing that a local position of strength, set in parallel with the playbooks for market creation that precedes it and installed-base marketing that follows.
- Codings: D1=Sustaining, D2=N/A, D3=N/A, D4=N/A, D5=1, D6=Success, D7=Networked, D8a=N/A, D8b=N/A, D9=Weak, M1=Pre-AI, M2=I_A, M3=Instrumental

## A.4 Category 3: Organizational Capability (10 theories)

**Theory 027: Ambidextrous Organization**

- Tushman & O'Reilly (1996)
- Core: Managers must adapt culture and strategy to the current environment without undermining the ability to adjust to radical change, by building an organization capable of simultaneously pursuing incremental and discontinuous innovation.

- Operationalization: Organizations evolve through periods of incremental or evolutionary change punctuated by discontinuous or revolutionary change; the ambidextrous organization manages both kinds of change at once.
- Codings (externally adjudicated): D1=Multi-Quadrant, D2=N/A, D3=N/A, D4=N/A, D5=1, D6=Success, D7=Hierarchical, D8a=C4, D8b=C4, D9=Strong, M1=Transitional, M2=I_C, M3=Instrumental

**Theory 028: Dynamic Capabilities**

- Teece (1997)
- Core: Dynamic capabilities are the firm's ability to integrate, build, and reconfigure internal and external competences to address rapidly changing environments.
- Operationalization: Competitive advantage rests on managerial and organizational processes (routines of coordinating, combining and learning), shaped by the firm's specific asset positions and the evolutionary paths it has adopted or inherited: processes, positions, and paths.
- Codings (externally adjudicated): D1=Multi-Quadrant, D2=N/A, D3=N/A, D4=N/A, D5=1, D6=Success, D7=Hierarchical, D8a=N/A, D8b=C2, D9=Moderate, M1=Transitional, M2=I_C, M3=Instrumental

**Theory 029: Core Competence**

- Prahalad & Hamel (1990)
- Core: Core competencies are the collective learning in the organization, especially how to coordinate diverse production skills and integrate multiple streams of technologies.
- Operationalization: Three tests: a core competence provides potential access to a wide variety of markets, makes a significant contribution to the perceived customer benefits of the end product, and is difficult for competitors to imitate.
- Codings: D1=Sustaining, D2=N/A, D3=N/A, D4=Vulnerable, D5=1, D6=Success, D7=Hierarchical, D8a=N/A, D8b=N/A, D9=Weak, M1=Pre-AI, M2=I_C, M3=Instrumental

**Theory 030: Absorptive Capacity**

- Cohen & Levinthal (1990)
- Core: Absorptive capacity is a firm's ability to recognize the value of new, external information, assimilate it, and apply it to commercial ends, and it is largely a function of the firm's level of prior related knowledge.
- Operationalization: Built from individual members' absorptive capacity, prior related knowledge and diversity of expertise within the organization; history- or path-dependent, and modeled through R&D investment, which contributes to absorptive capacity.
- Codings: D1=Multi-Quadrant, D2=N/A, D3=Metacognition, D4=N/A, D5=2, D6=Success, D7=Networked, D8a=C2, D8b=N/A, D9=Moderate, M1=Pre-AI, M2=I_C, M3=Instrumental

**Theory 031: Organizational Learning**

- Argyris & Schön (1978)
- Core: Organizational learning is the detection and correction of error; single-loop learning corrects error in ways that let the organization carry on its present policies or achieve its present objectives, and double-loop learning corrects error by modifying the organization's underlying norms, policies, and objectives.
- Operationalization: Learning episodes are classified by what the correction changes: single-loop learning modifies strategies and assumptions so as to keep performance within the range set by organizational norms, which remain unchanged (pp. 18-19); double-loop learning resolves incompatible norms by setting new priorities and weightings of norms, or by restructuring the norms themselves together with their strategies and assumptions (p. 24).

- Codings: D1=Multi-Quadrant, D2=N/A, D3=Metacognition, D4=Immune, D5=2, D6=Both, D7=Networked, D8a=C2, D8b=C4, D9=Moderate, M1=Pre-AI, M2=I_C, M3=Instrumental (revised codebook: D5=1)

**Theory 032: Knowledge Management**

- Nonaka/Davenport (1995); source read: Davenport and Prusak (1998)
- Core: Knowledge is the only sustainable source of competitive advantage, and organizations must understand, analyze, measure, and manage their intellectual assets to turn corporate knowledge into market value.
- Operationalization: Addresses the cultural and behavioral issues in using knowledge, the incorporation of technology into knowledge work, and how to recognize a successful knowledge project; the human qualities of knowledge (experience, intuition, beliefs) are the most valuable and the hardest to manage.
- Codings: D1=Sustaining, D2=N/A, D3=Temporal, D4=N/A, D5=2, D6=Success, D7=Networked, D8a=C3, D8b=N/A, D9=Moderate, M1=Pre-AI, M2=I_C, M3=Instrumental

**Theory 033: Knowledge Creation SECI**

- Nonaka & Takeuchi (1995)
- Core: Organizational knowledge creation, the ability to create new knowledge and embody it in successful products and technologies, rests on transforming tacit knowledge, learned by experience, into explicit knowledge.
- Operationalization: Distinguishes explicit knowledge (manuals, procedures) from tacit knowledge (communicated indirectly through metaphor and analogy); tacit-to-explicit conversion is traced in firm case studies, with middle-up-down management in which middle managers bridge top-management ideals and frontline realities.
- Codings (externally adjudicated): D1=Breakthrough, D2=N/A, D3=Embodied, D4=Immune, D5=1, D6=Success, D7=Networked, D8a=C1, D8b=C4, D9=Moderate, M1=Pre-AI, M2=I_C, M3=Instrumental

**Theory 034: Learning Organization**

- Senge (1990)
- Core: A learning organization is one in which new and expansive patterns of thinking are nurtured, collective aspiration is set free, and people are continually learning how to create the results they truly desire.
- Operationalization: Companies remove the learning blocks that threaten their productivity and success by mastering the disciplines the book sets out.
- Codings: D1=Multi-Quadrant, D2=N/A, D3=N/A, D4=Immune, D5=3+, D6=Both, D7=Networked, D8a=C4, D8b=Cross-cutting, D9=Strong, M1=Pre-AI, M2=I_C, M3=Instrumental

**Theory 035: Structural Inertia**

- Hannan & Freeman (1984)
- Core: Structural inertia is a consequence of selection rather than a precondition for it: selection in populations of organizations favors forms with reliable performance and accountability, which require highly reproducible structures that in turn generate strong inertial pressures.

- Operationalization: Stated as assumptions and theorems derived from an explicit evolutionary model, with propositions on how the strength of inertial forces varies with organizational age, size and complexity, for example that organizational death rates decrease with age.
- Codings: D1=Sustaining, D2=N/A, D3=N/A, D4=N/A, D5=1, D6=Non-failure, D7=Hierarchical, D8a=N/A, D8b=N/A, D9=Weak, M1=Pre-AI, M2=N/A, M3=Instrumental

**Theory 036: Punctuated Equilibrium**

- Tushman & Romanelli (1985)
- Core: Organizations evolve through long convergent periods of incremental change and adaptation, punctuated by short reorientations in which strategy, power, structure and controls are fundamentally transformed toward a new alignment.
- Operationalization: A punctuated equilibrium model with hypotheses on the existence and frequency of reorientations, the evolutionary patterns that separate alternative fates, and the role of executive leadership, which mediates between forces for inertia and forces for fundamental change.
- Codings: D1=Breakthrough, D2=N/A, D3=N/A, D4=N/A, D5=1, D6=Success, D7=Hierarchical, D8a=N/A, D8b=N/A, D9=Moderate, M1=Pre-AI, M2=N/A, M3=Instrumental

## A.5 Category 4: Culture and Change (4 theories)

**Theory 037: Innovation DNA**

- Dyer/Gregersen/Christensen (2011)
- Core: Innovative entrepreneurs and executives are distinguished from ordinary managers by five discovery skills, which can be mastered to generate ideas and build innovation capability.
- Operationalization: Associating, questioning, observing, networking and experimenting; a self-assessment rates the individual's innovator's DNA, and the skills are built into the organization's people, processes and guiding philosophies to earn an innovation premium.
- Codings (externally adjudicated): D1=Multi-Quadrant, D2=N/A, D3=N/A, D4=Immune, D5=1, D6=Success, D7=Networked, D8a=C4, D8b=Cross-cutting, D9=Moderate, M1=Pre-AI, M2=I_C, M3=Instrumental

**Theory 038: Organizational Culture**

- Schein (1985); source read: Schein (2004, 3rd ed.)
- Core: The culture of a group is a pattern of shared basic assumptions learned as the group solved problems of external adaptation and internal integration, taught to new members as the correct way to perceive, think, and feel.
- Operationalization: Culture is studied at three levels: artifacts, espoused beliefs and values, and basic underlying assumptions; the essence of culture lies in the pattern of basic underlying assumptions.
- Codings: D1=Sustaining, D2=N/A, D3=Embodied, D4=Immune, D5=2, D6=Both, D7=Networked, D8a=C1, D8b=N/A, D9=Moderate, M1=Pre-AI, M2=I_C, M3=Instrumental

**Theory 039: Change Management**

- Kotter/Lewin (1990s); source read: Lewin (1947)
- Core: Planned social change consists of unfreezing the present level of group life, moving to a new level, and freezing group life on the new level.

- Operationalization: Each level is held by a force field, so permanence requires making the new force field relatively secure against change; group decision is examined as the procedure for carrying out all three steps.
- Codings: D1=Sustaining, D2=N/A, D3=N/A, D4=N/A, D5=2, D6=Success, D7=Hierarchical, D8a=Cross-cutting, D8b=N/A, D9=Moderate, M1=Pre-AI, M2=I_C, M3=Instrumental (revised codebook: D5=3+, D8a=N/A, M3=Partial Human-Centric)

**Theory 040: Kotter 8-Step**

- Kotter (1995); source read: Kotter (1996)
- Core: Change efforts in companies fail through a set of common leadership mistakes, which a sequential eight-step process is designed to overcome.
- Operationalization: Establish a sense of urgency; create the guiding coalition; develop a vision and strategy; communicate the change vision; empower others to act; create short-term wins; consolidate gains and produce more change; institutionalize new approaches.
- Codings: D1=Sustaining, D2=N/A, D3=N/A, D4=N/A, D5=1, D6=Success, D7=Hierarchical, D8a=N/A, D8b=N/A, D9=Moderate, M1=Pre-AI, M2=I_C, M3=Instrumental

## A.6 Category 5: Strategy and Business Model (13 theories)

**Theory 041: Blue Ocean Strategy**

- Kim & Mauborgne (2005)
- Core: Blue ocean strategy is the simultaneous pursuit of differentiation and low cost to open up uncontested market space and create new demand, making the competition irrelevant.
- Operationalization: Treats market boundaries and industry structure as reconstructable by industry players; contrasts red oceans (existing industries, known market space) with blue oceans (new market space) and moves from one to the other with systematic tools and a step-by-step process.
- Codings: D1=Disruptive, D2=N/A, D3=N/A, D4=Vulnerable, D5=2, D6=Success, D7=Networked, D8a=N/A, D8b=N/A, D9=Moderate, M1=Pre-AI, M2=I_C, M3=Instrumental (revised codebook: D5=1)

**Theory 042: Jobs to Be Done (JTBD)**

- Christensen/Ulwick (2003); source read: Christensen et al. (2007)
- Core: Customers do not buy products for their own sake but hire them to get a job done, the job being the fundamental problem a customer needs to resolve in a given situation, so the job rather than the product or customer category is the unit of market segmentation.
- Operationalization: Jobs are identified by observing customers in context, interviewing about the circumstances of purchase, and uncovering compensating behaviors and work-arounds that mask the underlying job; offerings are then designed and positioned around that job.
- Codings (externally adjudicated): D1=Disruptive, D2=N/A, D3=Embodied, D4=Vulnerable, D5=1, D6=Success, D7=Networked, D8a=C1, D8b=N/A, D9=Weak, M1=Pre-AI, M2=N/A, M3=Instrumental

**Theory 043: Business Model Canvas**

- Osterwalder (2010)
- Core: The Business Model Canvas is a shared visual tool for describing, analyzing and designing business models so that an organization can systematically understand, design and implement a new business model or renovate an existing one.

- Operationalization: The canvas maps the business model through building blocks covering customers, value proposition, distribution channels, partners, revenue streams and costs, and is complemented by business model patterns, design techniques (customer insight, ideation, visual thinking, prototyping, scenarios) and a generic design process.
- Codings: D1=Multi-Quadrant, D2=N/A, D3=N/A, D4=Vulnerable, D5=3+, D6=Success, D7=Networked, D8a=N/A, D8b=Cross-cutting, D9=Weak, M1=Transitional, M2=Mixed, M3=Instrumental (revised codebook: D5=2)

**Theory 044: Platform Strategy**

- Parker/Van Alstyne (2016)
- Core: Platforms are two-sided markets that create value by connecting distinct groups of users, such as sellers and buyers, hosts and visitors, or drivers and riders, and platform businesses are displacing conventional ways of doing business.
- Operationalization: Platform strategy is made concrete as guidance on starting and running a platform business: identifying prime markets, connecting the sides of the market, and monetizing networks, with explanation of how traditional companies can adapt.
- Codings (externally adjudicated): D1=Sustaining, D2=N/A, D3=N/A, D4=Vulnerable, D5=2, D6=Success, D7=Networked, D8a=N/A, D8b=N/A, D9=Strong, M1=Transitional, M2=Mixed, M3=Instrumental

**Theory 045: Ecosystem Strategy**

- Moore/Iansiti (1996)
- Core: Using biological ecology as a metaphor, firms are seen as members of business ecosystems in which they must coexist and coevolve, so that competition gives way to new cooperative and competitive relationships.
- Operationalization: The ecosystem view is applied through cases of cooperative/competitive relationships (for example IBM and Microsoft) and a framework firms can use to strengthen collaboration with customers, suppliers, investors and communities.
- Codings: D1=Multi-Quadrant, D2=N/A, D3=N/A, D4=Vulnerable, D5=3+, D6=Both, D7=Networked, D8a=Cross-cutting, D8b=C4, D9=Strong, M1=Pre-AI, M2=I_C, M3=Instrumental (revised codebook: D5=2, D8a=N/A)

**Theory 046: Innovation Ambition Matrix**

- Nagji & Tuff (2012)
- Core: Firms achieve steady, above-average returns from innovation by managing a balanced innovation portfolio as an integrated whole across three levels of ambition: core, adjacent and transformational.
- Operationalization: Resources are allocated across the three levels, with outperforming firms typically spending about 70% on core offerings, 20% on adjacent efforts and 10% on transformational initiatives, while returns tend to follow the inverse ratio.
- Codings: D1=Multi-Quadrant, D2=N/A, D3=N/A, D4=N/A, D5=2, D6=Success, D7=Hierarchical, D8a=Cross-cutting, D8b=N/A, D9=Moderate, M1=Transitional, M2=I_C, M3=Instrumental (revised codebook: D8a=N/A)

**Theory 047: Three Horizons**

- McKinsey (1990s); source read: Baghai et al. (1999)
- Core: Sustained profitable growth requires managing business opportunities across three time horizons at once rather than in sequence.

- Operationalization: The three horizons are extending and defending core businesses, building new businesses, and seeding options for the future, with initiatives, capabilities and talent invested across all three concurrently.
- Codings: D1=Multi-Quadrant, D2=N/A, D3=Temporal, D4=N/A, D5=2, D6=Success, D7=Hierarchical, D8a=C3, D8b=Cross-cutting, D9=Moderate, M1=Pre-AI, M2=I_C, M3=Instrumental (revised codebook: D5=1)

**Theory 054: Design Thinking**

- IDEO/Stanford (2000s); source read: Brown (2008)
- Core: Design thinking is a method of meeting people's needs and desires in a way that is technologically feasible and strategically viable.
- Operationalization: It proceeds through close observation of people in real settings, combined with brainstorming and rapid prototyping, to produce new solutions such as procedures and software.
- Codings: D1=Disruptive, D2=N/A, D3=Embodied, D4=Vulnerable, D5=2, D6=Both, D7=Networked, D8a=C1, D8b=C4, D9=Moderate, M1=Transitional, M2=I_C, M3=Instrumental

**Theory 055: Lean Startup**

- Ries (2011)
- Core: A startup is an organization creating something new under conditions of extreme uncertainty, and it should learn what works through validated learning rather than by executing a fixed plan.
- Operationalization: Validated learning is pursued through rapid scientific experimentation and practices that shorten product development cycles, measure actual progress without vanity metrics and learn what customers want, allowing the company to shift direction with agility.
- Codings (externally adjudicated): D1=Disruptive, D2=N/A, D3=Metacognition, D4=Vulnerable, D5=1, D6=Both, D7=Networked, D8a=C2, D8b=N/A, D9=Moderate, M1=Transitional, M2=I_C, M3=Instrumental

**Theory 056: Agile Methodology**

- Agile Manifesto (2001); source read: Beck et al. (2001)
- Core: Software development should value individuals and interactions over processes and tools, working software over comprehensive documentation, customer collaboration over contract negotiation, and responding to change over following a plan.
- Operationalization: Twelve supporting principles make the values concrete, including early and continuous delivery of valuable software, welcoming changing requirements even late in development, and delivering working software frequently on short timescales.
- Codings: D1=Sustaining, D2=N/A, D3=N/A, D4=N/A, D5=1, D6=Both, D7=Networked, D8a=C2, D8b=N/A, D9=Moderate, M1=Transitional, M2=I_A, M3=Instrumental (revised codebook: D8a=N/A)

**Theory 065: Open Innovation**

- Chesbrough (2003)
- Core: The closed, internally focused model of innovation is giving way to open innovation, which strategically uses internal and external sources of ideas and takes them to market through multiple paths.

- Operationalization: Firms use their business model to draw in external ideas and technologies and to commercialize internal ones through several paths to market, illustrated through cases such as Xerox, IBM, Lucent, Intel, Merck and Millennium.
- Codings: D1=Multi-Quadrant, D2=N/A, D3=N/A, D4=Vulnerable, D5=3+, D6=Success, D7=Networked, D8a=Cross-cutting, D8b=C4, D9=Strong, M1=Pre-AI, M2=I_C, M3=Instrumental (revised codebook: D5=2, D8a=N/A)

**Theory 066: Open Innovation 2.0**

- Curley & Salmelin (2013)
- Core: Open Innovation 2.0 is a paradigm of innovation based on integrated collaboration, co-created shared value, cultivated innovation ecosystems, exponential technologies and rapid adoption, in which civil society joins business, academia and government in a quadruple helix.
- Operationalization: It is enacted through diverse multidisciplinary experimentation by many stakeholders, replacement of sectoral silos with shared societal capital, IT-enabled networking among innovators and users, and policy frameworks that support adoption.
- Codings (externally adjudicated): D1=Disruptive, D2=N/A, D3=N/A, D4=Vulnerable, D5=3+, D6=Success, D7=Networked, D8a=N/A, D8b=C4, D9=Strong, M1=Transitional, M2=I_C, M3=Deep Human-Centric

**Theory 076: Ecosystem Innovation**

- Iansiti & Levien (2004)
- Core: Business networks function like biological ecosystems, in which keystone firms play central roles by actively shaping and regulating the ecosystem.
- Operationalization: Keystone strategies simplify the connection of a large, distributed network of firms to customers and provide platforms that other firms leverage to increase productivity, enhance stability and spur innovation.
- Codings: D1=Multi-Quadrant, D2=N/A, D3=N/A, D4=Vulnerable, D5=3+, D6=Both, D7=Networked, D8a=Cross-cutting, D8b=C4, D9=Strong, M1=Pre-AI, M2=I_C, M3=Instrumental (revised codebook: D5=2, D8a=N/A)

## A.7 Category 6: Traditional Leadership (20 theories)

**Theory 087: Transformational**

- Burns/Bass (1978); source read: Bass and Riggio (2006, 2nd ed.)
- Core: Transformational leaders stimulate and inspire followers to achieve extraordinary outcomes and, in the process, develop their own leadership capacity, aligning individual, leader, group and organizational goals.
- Operationalization: Four components: idealized influence, inspirational motivation, intellectual stimulation and individualized consideration, measured with the Multifactor Leadership Questionnaire within the Full Range of Leadership model.
- Codings (externally adjudicated): D1=Multi-Quadrant, D2=N/A, D3=N/A, D4=Immune, D5=1, D6=Success, D7=Hierarchical, D8a=Cross-cutting, D8b=N/A, D9=Moderate, M1=Pre-AI, M2=I_C, M3=Partial Human-Centric

**Theory 088: Transactional**

- Burns/Bass (1978); source read: Bass and Riggio (2006, 2nd ed.)
- Core: Transactional leaders lead through social exchange, rewarding or disciplining followers depending on the adequacy of their performance.

- Operationalization: Contingent reward (agreed rewards in exchange for completing assignments) and management-by-exception, active (monitoring and correcting deviations) or passive (waiting for errors before acting), within the Full Range of Leadership model.
- Codings: D1=Sustaining, D2=N/A, D3=N/A, D4=Immune, D5=1, D6=Success, D7=Hierarchical, D8a=N/A, D8b=N/A, D9=Weak, M1=Pre-AI, M2=I_A, M3=Partial Human-Centric (revised codebook: M3=Instrumental)

**Theory 089: Servant Leadership**

- Greenleaf (1977)
- Core: The servant-leader is servant first: leadership begins with the natural feeling that one wants to serve, and only then does conscious choice lead one to aspire to lead.
- Operationalization: The distinguishing mark is care that other people's highest priority needs are served, tested by whether those served grow as persons and become healthier, wiser, freer, more autonomous and more likely themselves to become servants.
- Codings: D1=Multi-Quadrant, D2=N/A, D3=Embodied, D4=Immune, D5=2, D6=Both, D7=Networked, D8a=C1, D8b=N/A, D9=Moderate, M1=Pre-AI, M2=I_C, M3=Deep Human-Centric (revised codebook: D5=1)

**Theory 090: Authentic Leadership**

- Avolio/Gardner (2005)
- Core: Authentic leadership is developed through leader and follower self-awareness and self-regulation and is linked to veritable, sustainable follower performance.
- Operationalization: Personal histories and trigger events act as antecedents, positive modeling is the main means by which leaders develop authentic followers, and posited outcomes are follower trust, engagement, workplace well-being and sustainable performance, stated as testable propositions.
- Codings (externally adjudicated): D1=Sustaining, D2=N/A, D3=Embodied, D4=Immune, D5=1, D6=Both, D7=Hierarchical, D8a=C2, D8b=N/A, D9=Moderate, M1=Pre-AI, M2=I_C, M3=Deep Human-Centric

**Theory 091: Charismatic Leadership**

- House/Conger (1977); source read: House (1976)
- Core: Charisma is explained psychologically as effects that leaders with high self-confidence, dominance and strong conviction in the moral righteousness of their beliefs produce in followers, under particular situational conditions.
- Operationalization: The theory specifies charismatic effects, leader characteristics, leader behaviors (for example role modeling, articulating a transcendent goal, expressing high expectations and confidence in followers) and situational factors, and states eight testable propositions.
- Codings: D1=Breakthrough, D2=N/A, D3=N/A, D4=Immune, D5=1, D6=Success, D7=Hierarchical, D8a=N/A, D8b=N/A, D9=Moderate, M1=Pre-AI, M2=I_C, M3=Partial Human-Centric (revised codebook: M3=Instrumental)

**Theory 092: Situational Leadership**

- Hersey & Blanchard (1969)
- Core: Effective leadership matches leader behavior to the performance readiness of the person being led for a specific task.

- Operationalization: Performance readiness combines the follower's ability and willingness for a task; four leadership styles (S1 directing, S2 coaching, S3 collaborating, S4 empowering) are matched to readiness levels.
- Codings: D1=Multi-Quadrant, D2=N/A, D3=Metacognition, D4=Immune, D5=2, D6=Both, D7=Hierarchical, D8a=C2, D8b=N/A, D9=Moderate, M1=Pre-AI, M2=I_C, M3=Partial Human-Centric (revised codebook: D5=1, D8a=N/A)

**Theory 093: Visionary Leadership**

- Nanus/Kouzes (1992)
- Core: Vision is the key to leadership: nothing drives an organization like an attractive, worthwhile, achievable vision for the future.
- Operationalization: A logical, step-by-step process covers forming a vision, setting its scope, and implementing it to give the organization a new sense of direction.
- Codings (externally adjudicated): D1=Breakthrough, D2=N/A, D3=Temporal, D4=Immune, D5=1, D6=Success, D7=Hierarchical, D8a=C3, D8b=N/A, D9=Moderate, M1=Pre-AI, M2=I_C, M3=Instrumental

**Theory 094: Ethical Leadership**

- Brown & Treviño (2006)
- Core: Ethical leadership is an emerging leadership construct concerned with the moral dimension of leadership, distinct from related constructs such as spiritual, authentic and transformational leadership.
- Operationalization: Drawing on the ethics and leadership literatures, the review compares ethical leadership with related constructs and offers propositions about its antecedents and outcomes.
- Codings (externally adjudicated): D1=Sustaining, D2=N/A, D3=N/A, D4=Immune, D5=1, D6=Non-failure, D7=Hierarchical, D8a=N/A, D8b=N/A, D9=Moderate, M1=Pre-AI, M2=I_C, M3=Deep Human-Centric

**Theory 095: Level 5 Leadership**

- Collins (2001)
- Core: Companies make the transition from good to great under a Level 5 leader, an executive in whom extreme personal humility is paradoxically combined with intense professional will.
- Operationalization: A five-level hierarchy (highly capable individual, contributing team member, competent manager, effective leader, Level 5 executive) derived from a five-year study of 11 good-to-great companies; Level 5 traits are humility, will, ferocious resolve, and giving credit to others while taking blame.
- Codings: D1=Sustaining, D2=N/A, D3=N/A, D4=Immune, D5=1, D6=Success, D7=Hierarchical, D8a=N/A, D8b=N/A, D9=Moderate, M1=Pre-AI, M2=I_C, M3=Partial Human-Centric (revised codebook: M3=Instrumental)

**Theory 096: LMX**

- Graen & Uhl-Bien (1975); source read: Graen and Uhl-Bien (1995)
- Core: Leadership is a relationship-based process in which leaders develop differentiated exchange relationships of varying quality with each member, and higher-quality leader-member exchanges produce better outcomes for leaders, followers, work units and the organization.
- Operationalization: Four evolutionary stages: discovery of differentiated dyads (Vertical Dyad Linkage), investigation of LMX relationship characteristics and outcomes, description of dyadic partnership building (Leadership Making), and aggregation of dyads to group and network levels; placed in a leader, follower and relationship domain taxonomy.

- Codings: D1=Sustaining, D2=N/A, D3=N/A, D4=Immune, D5=2, D6=Success, D7=Networked, D8a=N/A, D8b=N/A, D9=Weak, M1=Pre-AI, M2=I_C, M3=Partial Human-Centric (revised codebook: D5=1)

**Theory 098: Resonant Leadership**

- Boyatzis & McKee (2005)
- Core: Great leaders are resonant leaders who manage their own and others' emotions and sustain that resonance by breaking the cycle of stress, sacrifice and dissonance.
- Operationalization: A renewal cycle built on three qualities, mindfulness, hope and compassion, practiced through intentional change and specific techniques to combat stress, avoid burnout and renew oneself physically, mentally and emotionally.
- Codings: D1=Sustaining, D2=N/A, D3=Embodied, D4=Immune, D5=2, D6=Both, D7=Networked, D8a=C1, D8b=N/A, D9=Moderate, M1=Pre-AI, M2=I_C, M3=Partial Human-Centric (revised codebook: D8a=C2)

**Theory 099: Self-Leadership**

- Manz & Sims (1980s); source read: Manz (1986)
- Core: Individual self-control systems are the central control mechanisms within organizations, and self-leadership expands self-management to include self-influence drawing on the natural, intrinsic motivational value of the task.
- Operationalization: Two components: self-imposed strategies for managing performance of tasks with low intrinsic motivational potential, and self-influence that capitalizes on the intrinsic motivational value of task activity.
- Codings: D1=Sustaining, D2=N/A, D3=Metacognition, D4=Immune, D5=1, D6=Both, D7=Hierarchical, D8a=C2, D8b=N/A, D9=Moderate, M1=Pre-AI, M2=I_C, M3=Partial Human-Centric (revised codebook: M3=Instrumental)

**Theory 100: Humble Leadership**

- Schein & Schein (2018)
- Core: As organizations face more complex interdependent tasks, leadership must become more personal and based on here-and-now humility, so that open, trusting communication supports collaborative problem solving and innovation.
- Operationalization: Culturally defined levels of relationship, with the leader's work centered on building Level 2 relationships of openness and trust and on attention to group dynamics and collaboration in all working groups.
- Codings: D1=Sustaining, D2=N/A, D3=Metacognition, D4=Immune, D5=2, D6=Non-failure, D7=Networked, D8a=C2, D8b=N/A, D9=Moderate, M1=Transitional, M2=I_C, M3=Partial Human-Centric (revised codebook: M3=Instrumental)

**Theory 101: Spiritual Leadership**

- Fry (2003)
- Core: Spiritual leadership is a causal theory, within an intrinsic motivation model, in which leaders create vision and value congruence so that leader and followers experience spiritual survival through calling and membership.
- Operationalization: Leader values, attitudes and behaviors of vision, hope/faith and altruistic love produce a sense of calling and membership, which in turn raise organizational commitment and productivity across the strategic, empowered team and individual levels.

- Codings (externally adjudicated): D1=Sustaining, D2=N/A, D3=Embodied, D4=Immune, D5=2, D6=Both, D7=Networked, D8a=C3, D8b=N/A, D9=Moderate, M1=Pre-AI, M2=I_C, M3=Deep Human-Centric

**Theory 102: Positive Leadership**

- Cameron (2008)
- Core: Positive leadership comprises atypical leadership strategies that enable positively deviant performance, that is, results that exceed expectations and excel beyond the norm.
- Operationalization: Strategies derived from analyses of organizations with exceptional success, presented with case examples, hands-on tools and guidelines for action.
- Codings: D1=Sustaining, D2=N/A, D3=Embodied, D4=Immune, D5=2, D6=Both, D7=Networked, D8a=C1, D8b=N/A, D9=Moderate, M1=Pre-AI, M2=I_C, M3=Partial Human-Centric (revised codebook: D8a=N/A)

**Theory 103: Inclusive Leadership**

- Nembhard & Edmondson (2006)
- Core: Leader inclusiveness, the words and deeds by which leaders invite and appreciate others' contributions, helps cross-disciplinary teams overcome the inhibiting effects of status differences on psychological safety.
- Operationalization: Survey of 23 neonatal intensive care units testing that professional status predicts psychological safety, that leader inclusiveness predicts psychological safety and moderates the status effect, and that psychological safety mediates the link from leader inclusiveness to engagement in quality improvement.
- Codings: D1=Sustaining, D2=N/A, D3=N/A, D4=Immune, D5=2, D6=Both, D7=Networked, D8a=Cross-cutting, D8b=N/A, D9=Strong, M1=Pre-AI, M2=I_C, M3=Partial Human-Centric (revised codebook: D5=1, D8a=N/A)

**Theory 104: Empowering Leadership**

- Kirkman & Rosen (1999)
- Core: Team empowerment is an experience of work teams that is enhanced by the actions of external leaders, the responsibilities given to teams, team-based human resources policies and team social structure, and more empowered teams are more productive and proactive.
- Operationalization: Study of 111 work teams in four organizations measuring antecedents (external leader actions, production/service responsibilities, team-based HR policies, social structure) and outcomes (productivity, proactivity, customer service, job satisfaction, organizational and team commitment), with empowerment as mediator.
- Codings: D1=Sustaining, D2=N/A, D3=N/A, D4=Immune, D5=2, D6=Success, D7=Networked, D8a=N/A, D8b=N/A, D9=Moderate, M1=Pre-AI, M2=I_C, M3=Partial Human-Centric (revised codebook: D5=1, M3=Instrumental)

**Theory 105: Laissez-Faire**

- Bass (1990s); source read: Bass and Avolio (1995)
- Core: Laissez-faire leadership is the passive-avoidant end of the full range of leadership, in which the leader avoids involvement.
- Operationalization: Measured as the Avoids Involvement (Laissez-Faire) scale of the Passive/Avoidant category of the Multifactor Leadership Questionnaire (MLQ Form 5X), alongside management-by-exception (passive), transactional and transformational scales.

- Codings (externally adjudicated): D1=Sustaining, D2=N/A, D3=N/A, D4=Immune, D5=N/A, D6=Non-failure, D7=Networked, D8a=N/A, D8b=N/A, D9=Weak, M1=Pre-AI, M2=N/A, M3=N/A

**Theory 106: Paternalistic**

- Redding (1990s); source read: Redding (1990)
- Core: Overseas Chinese family businesses are run nepotistically with a benevolent paternalism, rooted in Confucian family values, dependence and loyalty, that yields paternalistic organizational climates and worker dependence.
- Operationalization: Conversations with 72 senior owner-managers in Hong Kong, Taiwan, Singapore and Indonesia, analyzing paternalism, personalism and networking in the Chinese family business and their links to identity, loyalty, commitment and family wealth.
- Codings: D1=Sustaining, D2=N/A, D3=N/A, D4=Immune, D5=1, D6=Success, D7=Hierarchical, D8a=N/A, D8b=N/A, D9=Moderate, M1=Pre-AI, M2=I_C, M3=Partial Human-Centric (revised codebook: D5=2, M3=Instrumental)

**Theory 109: Entrepreneurial Leadership**

- Gupta, MacMillan, and Surie (2004)
- Core: Firms facing turbulent and competitive environments require an entrepreneurial form of leadership, distinct from other behavioral forms of leadership, which is developed as a construct from the entrepreneurship and leadership literatures.
- Operationalization: The construct is measured with data from the GLOBE study, a 62-society cross-cultural sample of over 15,000 middle managers, to test its appeal across cultures and the societal factors behind differences in its perceived effectiveness.
- Codings (externally adjudicated): D1=Disruptive, D2=N/A, D3=N/A, D4=Immune, D5=1, D6=Both, D7=Networked, D8a=C3, D8b=Cross-cutting, D9=Strong, M1=Transitional, M2=I_C, M3=Instrumental

Under my codes before the external coding test, Entrepreneurial Leadership was the only Disruptive theory coded C4 Integrative. In both reported layers it codes C3 at Cardinality 1, and no Disruptive entry is coded C4 Integrative (Figure A.3; Appendix I §I.2).

## A.8 Category 7: Systems/Complexity Leadership (10 theories)

**Theory 110: Innovation Leadership**

- Rosing, Frese, and Bausch (2011)
- Core: Innovation alternates between exploration and exploitation in a nonlinear process, so leadership for innovation must match those changing requirements; ambidextrous leadership combines two complementary sets of leader behavior and switches between them.
- Operationalization: Opening behaviors increase the variance of follower behavior (experimentation, searching for alternatives) to foster exploration; closing behaviors reduce it (adherence to rules, alignment) to foster exploitation; the leader switches flexibly between the two as the current innovation task requires, at the individual and team level.
- Codings (externally adjudicated): D1=Multi-Quadrant, D2=N/A, D3=N/A, D4=Immune, D5=1, D6=Success, D7=Hierarchical, D8a=N/A, D8b=C4, D9=Strong, M1=Transitional, M2=I_C, M3=Instrumental

**Theory 111: Strategic Leadership**

- Hambrick & Mason (1984)

- Core: Organizational outcomes, both strategic choices and performance levels, are partially predicted by the background characteristics of top managers (the upper echelons perspective).
- Operationalization: Propositions linking observable managerial background characteristics of the top management team to strategic choices and performance, with methodological suggestions.
- Codings: D1=Multi-Quadrant, D2=N/A, D3=Temporal, D4=Immune, D5=2, D6=Both, D7=Hierarchical, D8a=C3, D8b=Cross-cutting, D9=Moderate, M1=Pre-AI, M2=I_C, M3=Partial Human-Centric (revised codebook: M3=Instrumental)

**Theory 112: Adaptive Leadership**

- Heifetz (2009)
- Core: Adaptive leadership is the practice of taking people outside their comfort zones to assess and address the toughest challenges when change requires challenging their familiar reality.
- Operationalization: A practical guide of stories, tools, diagrams, cases and worksheets for developing adaptive leadership skills and building organizational cultures of adaptive leadership.
- Codings: D1=Multi-Quadrant, D2=N/A, D3=N/A, D4=Immune, D5=2, D6=Both, D7=Networked, D8a=C2, D8b=Cross-cutting, D9=Strong, M1=Transitional, M2=I_C, M3=Partial Human-Centric

**Theory 113: Complexity Leadership**

- Uhl-Bien et al. (2007)
- Core: Complexity Leadership Theory frames leadership as a complex interactive dynamic from which adaptive outcomes such as learning, innovation and adaptability emerge in complex adaptive systems within knowledge-producing organizations.
- Operationalization: Three entangled leadership roles, adaptive, administrative and enabling leadership, that link the bureaucratic, administrative functions of the organization with the emergent, informal dynamics of complex adaptive systems.
- Codings: D1=Multi-Quadrant, D2=N/A, D3=N/A, D4=Immune, D5=3+, D6=Both, D7=Networked, D8a=C4, D8b=Cross-cutting, D9=Strong, M1=Transitional, M2=I_C, M3=Partial Human-Centric (revised codebook: D5=2, M3=Instrumental)

**Theory 114: Shared Leadership**

- Pearce & Conger (2003)
- Core: Shared leadership is a leadership phenomenon with its own dynamics, moderators, appropriate settings and facilitating factors, carrying both benefits and risks for those who adopt it.
- Operationalization: Examined through its dynamics, moderators, appropriate settings, facilitating factors, contingencies, measurement and practice implications, including the benefits, risks and problems of sharing leadership.
- Codings (externally adjudicated): D1=Multi-Quadrant, D2=N/A, D3=N/A, D4=Immune, D5=1, D6=Both, D7=Networked, D8a=N/A, D8b=N/A, D9=Moderate, M1=Transitional, M2=I_C, M3=Instrumental

**Theory 115: Distributed Leadership**

- Spillane (2005); source read: Spillane (2006)
- Core: Leadership is a practice stretched over leaders, followers and aspects of the situation rather than a property of a single heroic leader.

- Operationalization: Analysis of everyday leadership practice in formal routines and informal interactions, distributed among administrators, specialists and teachers and mediated by tools such as memos, scheduling procedures and evaluation protocols.
- Codings: D1=Multi-Quadrant, D2=N/A, D3=N/A, D4=Immune, D5=2, D6=Both, D7=Networked, D8a=Cross-cutting, D8b=N/A, D9=Moderate, M1=Pre-AI, M2=I_C, M3=Partial Human-Centric (revised codebook: D8a=N/A)

**Theory 116: Team Leadership**

- Hill/Northouse (2001); source read: Hill (2016)
- Core: Team leadership is the leader's job of managing a team by deciding when and how to intervene so that the team is effective.
- Operationalization: A team leadership model linking leadership decisions and leadership actions (internal task, internal relational and external functions) to team effectiveness, with the Team Excellence and Collaborative Team Leader Questionnaire as its instrument.
- Codings: D1=Sustaining, D2=N/A, D3=N/A, D4=Immune, D5=2, D6=Both, D7=Networked, D8a=Cross-cutting, D8b=N/A, D9=Moderate, M1=Pre-AI, M2=I_C, M3=Partial Human-Centric (revised codebook: D5=1, D8a=N/A)

**Theory 117: Collective Leadership**

- Friedrich et al. (2009)
- Core: Collective leadership is the distribution of the leadership role among multiple team members, formally and informally, as a function of selectively using the information and expertise that individuals in the network possess.
- Operationalization: An information and expertise-based framework of the collective leadership process within networks, stated as 55 propositions.
- Codings: D1=Multi-Quadrant, D2=N/A, D3=N/A, D4=Immune, D5=3+, D6=Both, D7=Networked, D8a=C4, D8b=Cross-cutting, D9=Strong, M1=Transitional, M2=I_C, M3=Partial Human-Centric (revised codebook: D5=2, D8a=C2, M3=Instrumental)

**Theory 118: Paradoxical Leadership**

- Smith & Lewis (2011)
- Core: Organizations face persistent contradictory demands, and sustainability depends on cyclical responses to these paradoxical tensions that secure peak performance in the present while enabling success in the future.
- Operationalization: Review and categorization of paradox types plus a dynamic equilibrium model of organizing that depicts cyclical responses to paradoxical tensions.
- Codings: D1=Multi-Quadrant, D2=N/A, D3=N/A, D4=Immune, D5=2, D6=Both, D7=Networked, D8a=C4, D8b=N/A, D9=Strong, M1=Transitional, M2=I_C, M3=Partial Human-Centric (revised codebook: D5=1, M3=Instrumental)

**Theory 120: Creative Leadership**

- Puccio, Mance, and Murdock (2011)
- Core: Creative thinking is a core leadership competence because successful leadership depends on the ability to respond to and proactively drive change.
- Operationalization: A set of creativity-based principles and procedures built on the Creative Problem Solving model; chapters cover diagnostic, visionary, strategic, ideational, evaluative, contextual and tactical thinking with dedicated tools.

- Codings (externally adjudicated): D1=Breakthrough, D2=N/A, D3=Metacognition, D4=Immune, D5=2, D6=Success, D7=Networked, D8a=C4, D8b=N/A, D9=Moderate, M1=Transitional, M2=I_C, M3=Partial Human-Centric

## A.9 Category 8: Digital/AI Leadership (10 theories)

**Theory 121: Digital Leadership**

- Kane et al. (2019)
- Core: Digital disruption is primarily about people, so effective digital transformation requires changing organizational dynamics, culture and how work gets done rather than only selecting technologies.
- Operationalization: Digital maturity, the ability to take advantage of opportunities offered by new technology; built through a digital environment, intentional collaboration and an experimental mindset; based on surveys of more than 16,000 people and manager interviews.
- Codings: D1=Multi-Quadrant, D2=Convex-Hull Bound, D3=Metacognition, D4=Vulnerable, D5=2, D6=Both, D7=Networked, D8a=C2, D8b=Cross-cutting, D9=Moderate, M1=Transitional, M2=Mixed, M3=Instrumental (revised codebook: D2=N/A)

**Theory 122: E-Leadership**

- Avolio (2000)
- Core: E-leadership is leadership in organizations where work is mediated by Advanced Information Technology; its effects emerge from the interaction of the technology with organizational structures of which leadership is a part, and both can be transformed by that interaction.
- Operationalization: Framed with Adaptive Structuration Theory, which pools results from a diverse literature into a research agenda on how technology influences, and is influenced by, leadership.
- Codings: D1=Sustaining, D2=N/A, D3=N/A, D4=Immune, D5=1, D6=Both, D7=Networked, D8a=C2, D8b=N/A, D9=Moderate, M1=Pre-AI, M2=I_A, M3=Partial Human-Centric (revised codebook: D8a=N/A, M1=Transitional)

**Theory 123: Cross-Cultural Leadership**

- House GLOBE (2004)
- Core: Societal culture relates to societal, organizational and leadership effectiveness, which a cross-level integrated theory can conceptualize and test across societies.
- Operationalization: Ten-year GLOBE research program by 160 scholars surveying over 17,000 middle managers in banking, food processing and telecommunications in 62 societies; measures societal and organizational culture dimensions and identifies culturally endorsed leadership profiles.
- Codings (externally adjudicated): D1=Multi-Quadrant, D2=N/A, D3=Embodied, D4=Immune, D5=2, D6=Both, D7=Networked, D8a=N/A, D8b=N/A, D9=Moderate, M1=Pre-AI, M2=I_C, M3=Instrumental

**Theory 124: Neuroleadership**

- Rock/Goleman (2008)
- Core: Social needs are processed by the same brain networks as primary survival needs, so social situations trigger reward or threat responses that shape how people collaborate and are influenced.

- Operationalization: SCARF model of five domains of social experience: Status, Certainty, Autonomy, Relatedness and Fairness; each domain can activate primary reward or threat circuitry, which leaders can reduce or leverage.
- Codings: D1=Sustaining, D2=N/A, D3=Embodied, D4=Immune, D5=2, D6=Both, D7=Hierarchical, D8a=C1, D8b=C2, D9=Moderate, M1=Pre-AI, M2=I_C, M3=Partial Human-Centric

**Theory 125: Followership**

- Kelley (1988)
- Core: Organizational success depends partly on how well followers follow, and effective followership is an active role distinct from leadership rather than passive subordination.
- Operationalization: Two behavioral dimensions, independent critical thinking and passive/active engagement, yield five followership patterns (sheep, yes people, alienated followers, survivors, effective followers); effective followers show self-management, commitment, competence and focus, and courage, honesty and credibility.
- Codings: D1=Sustaining, D2=N/A, D3=N/A, D4=Immune, D5=1, D6=Both, D7=Networked, D8a=N/A, D8b=N/A, D9=Weak, M1=Pre-AI, M2=N/A, M3=Partial Human-Centric (revised codebook: D8a=C2, M3=Instrumental)

**Theory 126: Implicit Leadership**

- Lord (1984)
- Core: Leadership perception is a categorization process: perceivers judge whether someone is a leader by matching observed behaviour against the internal structure of their leadership categories.
- Operationalization: Tested in a series of studies that specify the internal structure of leadership categories (Study 1, 263 subjects), measure how accessible and important individual behaviours are in leadership judgments, and explain leadership ratings in terms of categorization.
- Codings (externally adjudicated): D1=Sustaining, D2=N/A, D3=Metacognition, D4=Immune, D5=1, D6=Non-failure, D7=Hierarchical, D8a=C2, D8b=N/A, D9=Weak, M1=Pre-AI, M2=N/A, M3=N/A

**Theory 127: Responsible Leadership**

- Maak & Pless (2006)
- Core: Responsible leadership is a social-relational and ethical phenomenon in which leaders interact with a multitude of stakeholders inside and outside the corporation, not only with subordinate followers.
- Operationalization: Ethical and stakeholder analysis of leadership responsibilities and required qualities, summarized in a roles model that describes the roles a responsible leader takes in leading stakeholders and business in society.
- Codings (externally adjudicated): D1=Multi-Quadrant, D2=N/A, D3=N/A, D4=Immune, D5=2, D6=Both, D7=Networked, D8a=Cross-cutting, D8b=C4, D9=Strong, M1=Pre-AI, M2=I_C, M3=Partial Human-Centric

**Theory 128: Toxic/Destructive**

- Lipman-Blumen (2005)
- Core: Followers tolerate and remain loyal to destructive leaders because such leaders appeal to deep needs for security, self-esteem, significance, noble enterprises and immortality.

- Operationalization: Follower-side analysis of psychological needs, internalized control myths and external crises that raise susceptibility, plus strategies to confront, reform, undermine, blow the whistle on, or oust a toxic leader.
- Codings: D1=Sustaining, D2=N/A, D3=N/A, D4=Immune, D5=1, D6=Non-failure, D7=Hierarchical, D8a=N/A, D8b=N/A, D9=Weak, M1=Pre-AI, M2=N/A, M3=Partial Human-Centric

**Theory 129: Platform Leadership**

- Gawer & Cusumano (2002)
- Core: Platform leaders provide the technological foundation on which other firms build products and services, and they orchestrate complementary innovation by external firms.
- Operationalization: Four Levers Framework: scope of the firm, product technology design (modularity, open or closed interfaces, disclosure), relationships with external complementors, and internal organizational structure.
- Codings: D1=Sustaining, D2=N/A, D3=N/A, D4=Vulnerable, D5=2, D6=Success, D7=Networked, D8a=N/A, D8b=N/A, D9=Strong, M1=Transitional, M2=Mixed, M3=Instrumental

**Theory 130: Data-Driven Leadership**

- Davenport (2014)
- Core: Big data can create real business value when organizations understand what it means and put it to work in decisions, products, services and customer relationships.
- Operationalization: Technical, consumer and management perspectives on big data, its costs and impact, required technology and people, key success factors for big data projects, and a new approach to managing analytics, illustrated with company examples.
- Codings: D1=Sustaining, D2=Convex-Hull Bound, D3=Symbol_Grounding, D4=Susceptible, D5=1, D6=Success, D7=Hierarchical, D8a=N/A, D8b=N/A, D9=Weak, M1=Transitional, M2=I_A, M3=Instrumental (revised codebook: D2=N/A)

## A.10 Category 9: AI-Era Innovation (4 theories)

**Theory 131: AI-Augmented Decision Making**

- Davenport (2018)
- Core: AI delivers business value by augmenting rather than replacing human workers, with smart machines working alongside people to improve products, processes and decisions.
- Operationalization: AI used to automate structured and repetitive work, analyze data through machine learning, and engage customers and employees via chatbots and intelligent agents; favors incremental low-hanging-fruit projects and steps toward becoming a cognitive corporation.
- Codings: D1=Sustaining, D2=Convex-Hull Bound, D3=Symbol+Metacog, D4=Susceptible, D5=1, D6=Success, D7=Hierarchical, D8a=C2, D8b=N/A, D9=Weak, M1=Post-AI, M2=I_A, M3=Trend-Driven (revised codebook: D2=N/A, D8a=N/A, M3=Instrumental)

**Theory 132: Human-AI Teaming**

- McNeese (2018)
- Core: Human-autonomy teaming treats an autonomous agent as a coordinated teammate of humans, and its team-level dynamics can be compared with those of all-human teams.
- Operationalization: Experimental comparison of three-member teams in an unmanned aerial system task (synthetic pilot, inexperienced human pilot, experienced experimenter pilot) on team performance, target processing efficiency, team situation awareness and team verbal behaviors.

- Codings: D1=Sustaining, D2=Manifold-Crossing, D3=Multiple, D4=Vulnerable, D5=2, D6=Both, D7=Networked, D8a=Cross-cutting, D8b=C2, D9=Moderate, M1=Post-AI, M2=Mixed, M3=Instrumental

**Theory 133: AI Change Management**

- Various (2020s); source read: Fountaine et al. (2019)
- Core: Scaling AI is chiefly an organizational and cultural challenge, so firms must identify and lower the organizational and cultural barriers that AI initiatives face.
- Operationalization: Shift workers away from traditional mindsets such as top-down decision making, convey the urgency and benefits of AI projects, invest in AI education and adoption, and organize work according to AI maturity, business complexity and innovation pace.
- Codings (externally adjudicated): D1=Sustaining, D2=N/A, D3=N/A, D4=Susceptible, D5=2, D6=Success, D7=Hierarchical, D8a=C2, D8b=N/A, D9=Weak, M1=Post-AI, M2=I_A, M3=Instrumental

**Theory 134: AI Literacy for Leaders**

- Long & Magerko (2020)
- Core: AI literacy is the set of competencies users need to interact effectively with AI and to evaluate it critically.
- Operationalization: Core AI literacy competencies synthesized from interdisciplinary literature, plus design considerations for learner-centered AI, organized in a conceptual framework.
- Codings: D1=Sustaining, D2=Convex-Hull Bound, D3=Metacognition, D4=Vulnerable, D5=1, D6=Both, D7=Hierarchical, D8a=C2, D8b=N/A, D9=Weak, M1=Post-AI, M2=Mixed, M3=Instrumental (revised codebook: D2=N/A, D5=2, M3=Partial Human-Centric)

## A.11 Category 10: AI Ethics and Governance (6 theories)

**Theory 143: AI Ethics & Governance**

- Floridi et al. (2018); Jobin, Ienca, and Vayena (2019); European Parliament and Council (2024)
- Core: A family of ethical frameworks and governance instruments that converge on a small set of principles for AI, beneficence, non-maleficence, autonomy and justice from bioethics with explicability added for AI, and that seek to carry those principles into binding obligations on the people and organisations who develop and deploy AI systems.
- Operationalization: AI4People synthesizes six earlier sets of principles into five and turns them into twenty action points to assess, develop, incentivize and support; Jobin, Ienca and Vayena map the guideline landscape and find convergence on principles with divergence on how they are to be implemented; the EU Artificial Intelligence Act of 2024 gives the family a binding form, including obligations for general-purpose models whose capabilities place them in a systemic-risk class. The catalog records the entry as Various, 2020s.
- Codings: D1=Multi-Quadrant, D2=Multi-Regime, D3=Multiple, D4=Vulnerable, D5=2, D6=Non-failure, D7=Networked, D8a=Cross-cutting, D8b=N/A, D9=Strong, M1=Post-AI, M2=I_C, M3=Deep Human-Centric (revised codebook: D5=3+)

**Theory 155: AI Ethics Framework**

- High-Level Expert Group on AI (2019); NIST (2019)

- Core: Trustworthy AI is defined as three components to be met across the system's entire life cycle, lawful, ethical and robust, each necessary but not sufficient in itself, with the ethical component grounded in four principles rooted in fundamental rights (respect for human autonomy, prevention of harm, fairness, explicability).
- Operationalization: The guidelines set the lawful component aside and give guidance on the ethical and robust components, translating the four principles into seven key requirements to be met throughout the life cycle and assessed by a non-binding, non-exhaustive assessment list tailored to the particular application. The catalog records NIST (2019) alongside the guidelines; that document carries the standards and measurement side of the same question, naming accuracy, reliability, resiliency, objectivity, security, explainability, safety and accountability as characteristics of trustworthy AI and stating that the ability to measure trustworthiness is at present limited.
- Codings (externally adjudicated): D1=Sustaining, D2=Multi-Regime, D3=Metacognition, D4=Vulnerable, D5=3+, D6=Non-failure, D7=Networked, D8a=Cross-cutting, D8b=N/A, D9=Moderate, M1=Post-AI, M2=I_C, M3=Deep Human-Centric

**Theory 156: Algorithmic Fairness**

- Barocas, Hardt, and Narayanan (n.d.)
- Core: Fair machine learning seeks to understand when disparities produced by automated decision systems are harmful, unjustified or unacceptable, and to develop interventions that mitigate them.
- Operationalization: Statistical non-discrimination criteria (independence, separation, sufficiency), causal analysis, anti-discrimination law, and methods for testing discrimination in practice.
- Codings: D1=Sustaining, D2=Convex-Hull Bound, D3=Symbol+Metacog, D4=Susceptible, D5=1, D6=Non-failure, D7=Networked, D8a=C2, D8b=N/A, D9=Moderate, M1=Post-AI, M2=I_C, M3=Instrumental (revised codebook: D2=N/A, D5=3+, D8a=N/A, M3=Partial Human-Centric)

**Theory 157: Responsible AI**

- Microsoft (2018); Google (2018)
- Core: A set of corporate principles, six at Microsoft and seven at Google, adopted as standards that are to govern AI research and product development itself rather than as criteria applied to finished products, with Google adding four categories of application it will not pursue.
- Operationalization: The principles are offered to guide development and use across disciplines, and Google's first objective supplies a weighing rule that governs whether an application may proceed. The four exclusions sit outside that weighing and rest on different criteria: overall harm, principal purpose or implementation in the case of weapons, internationally accepted norms in the case of surveillance, and international law and human rights in the fourth.
- Codings: D1=Sustaining, D2=Multi-Regime, D3=Metacognition, D4=Vulnerable, D5=2, D6=Non-failure, D7=Networked, D8a=C2, D8b=N/A, D9=Moderate, M1=Post-AI, M2=I_C, M3=Instrumental (revised codebook: D5=3+, D8a=Cross-cutting, M3=Partial Human-Centric)

**Theory 158: AI Governance**

- European Commission (2021); OECD (2019)

- Core: Governance of AI by classifying uses rather than systems, so that the obligations a system carries follow from the purpose it is put to and the sector it is deployed in, with unacceptable uses prohibited outright and high-risk uses subject to requirements on data, documentation, human oversight, accuracy and robustness.
- Operationalization: The Commission's 2021 proposal fixes the class of a use from its role in a regulated product and its listed application area, then attaches data-governance and robustness duties to that class; the OECD instrument carries the intergovernmental side of the same object, setting principles that adhering states implement through their own national regimes. The catalog records the pair under 2021, the year of the Commission proposal.
- Codings: D1=Multi-Quadrant, D2=Multi-Regime, D3=Multiple, D4=Vulnerable, D5=2, D6=Non-failure, D7=Networked, D8a=Cross-cutting, D8b=N/A, D9=Strong, M1=Post-AI, M2=I_C, M3=Deep Human-Centric (revised codebook: D5=3+)

**Theory 159: AI Safety**

- Amodei et al. (2016); Hadfield-Menell et al. (2016)
- Core: Safety as the prevention of accidents, unintended and harmful behaviour of machine learning systems, sorted by where in the design process they originate: an objective that misstates what the designer intends, an objective too costly to evaluate as often as training requires, and learning from data that does not cover the setting of use.
- Operationalization: Five research problems, each with proposed experiments: negative side effects, reward hacking, scalable oversight, safe exploration and robustness to distributional shift. The value-alignment side is formalized as a cooperative game in which only the human knows the reward and the robot is paid the human's reward, so the objective is learned through interaction rather than written down in advance. The catalog records the pair as Amodei/Russell 2016.
- Codings (externally adjudicated): D1=Sustaining, D2=Multi-Regime, D3=Metacognition, D4=Vulnerable, D5=2, D6=Non-failure, D7=Networked, D8a=N/A, D8b=N/A, D9=Strong, M1=Post-AI, M2=I_C, M3=Deep Human-Centric

## A.12 Category 11: AI Tech Applications (11 theories)

**Theory 160: AI Business Model Innovation**

- Various (2023); source read: Reim et al. (2020)
- Core: AI can act as a catalyst for business model innovation, and firms need structured guidance to implement it in their operations.
- Operationalization: Four-step roadmap from a literature review: understand AI and required organizational capabilities; understand the current business model, innovation potential and ecosystem role; develop capabilities to implement AI; reach organizational acceptance and build internal competencies.
- Codings: D1=Sustaining, D2=Convex-Hull Bound, D3=Multiple, D4=Susceptible, D5=1, D6=Success, D7=Hierarchical, D8a=N/A, D8b=N/A, D9=Weak, M1=Post-AI, M2=I_A, M3=Instrumental (revised codebook: D2=N/A)

**Theory 161: LLM Foundation Models**

- Bommasani (2021)
- Core: Foundation models are models trained on broad data at scale that can be adapted to a wide range of downstream tasks, making them central yet incomplete.

- Operationalization: Account of foundation model capabilities, technical principles, applications and societal impact; scale yields emergent capabilities and effectiveness across tasks incentivizes homogenization.
- Codings (externally adjudicated): D1=Sustaining, D2=Convex-Hull Bound, D3=Symbol_Grounding, D4=Susceptible, D5=1, D6=Success, D7=Hierarchical, D8a=N/A, D8b=N/A, D9=Weak, M1=Post-AI, M2=I_A, M3=Partial Human-Centric

**Theory 162: Generative AI Applications**

- Various (2022); source read: Feuerriegel et al. (2024)
- Core: Generative AI refers to computational techniques that generate seemingly new, meaningful content such as text, images or audio from training data.
- Operationalization: Conceptualization of generative AI as an entity in socio-technical systems, with examples of models, systems and applications, current limitations, and a research agenda for information systems.
- Codings: D1=Sustaining, D2=Convex-Hull Bound, D3=Symbol+Embodied, D4=Susceptible, D5=1, D6=Success, D7=Hierarchical, D8a=N/A, D8b=N/A, D9=Weak, M1=Post-AI, M2=I_A, M3=Instrumental (revised codebook: M3=Partial Human-Centric)

**Theory 163: Prompt Engineering**

- Various (2022); source read: Liu et al. (2021)
- Core: Prompt-based learning reformulates a prediction task so that a pre-trained language model, which models the probability of text directly, completes a textual prompt from which the final output is derived.
- Operationalization: The input is modified by a template into a prompt with unfilled slots that the language model fills probabilistically; methods are organized by the choice of pre-trained model, prompt and tuning strategy, which allows few-shot or zero-shot learning with little labeled data.
- Codings: D1=Sustaining, D2=Convex-Hull Bound, D3=Metacognition, D4=Susceptible, D5=1, D6=Success, D7=Hierarchical, D8a=C2, D8b=N/A, D9=Weak, M1=Post-AI, M2=I_A, M3=Trend-Driven (revised codebook: D8a=N/A)

**Theory 164: RAG**

- Lewis et al. (2020)
- Core: Retrieval-augmented generation combines a pre-trained parametric memory with a non-parametric memory of retrieved documents so that a language generation model can access and use explicit knowledge on knowledge-intensive tasks.
- Operationalization: A pre-trained seq2seq generator is conditioned on passages retrieved by a pre-trained neural retriever from a dense vector index of Wikipedia, either using the same passages for the whole output or different passages per token; the models are fine-tuned and evaluated on knowledge-intensive tasks such as open-domain question answering.
- Codings: D1=Sustaining, D2=Convex-Hull Bound, D3=Symbol+Temporal, D4=Susceptible, D5=2, D6=Success, D7=Networked, D8a=C3, D8b=N/A, D9=Weak, M1=Post-AI, M2=I_A, M3=Instrumental (revised codebook: D5=1, D8a=N/A)

**Theory 165: AI Agents**

- Anthropic (2024)
- Core: Agentic systems built from a language model augmented with retrieval, tools and memory, either as workflows that orchestrate model and tool calls through predefined code paths or as agents in which the model directs its own process and tool use in a loop.

- Operationalization: A small set of composable patterns (prompt chaining, routing, parallelization, orchestrator-workers, evaluator-optimizer) and autonomous agents that act on environmental feedback, with tool interfaces designed to stay close to formats the model has seen in training. The catalog records the entry as Anthropic/LangChain 2024; the source names LangGraph from LangChain among the frameworks it discusses.
- Codings (externally adjudicated): D1=Sustaining, D2=Convex-Hull Bound, D3=Symbol+Embodied+Metacog, D4=Susceptible, D5=1, D6=Success, D7=Hierarchical, D8a=N/A, D8b=N/A, D9=Weak, M1=Post-AI, M2=I_A, M3=Instrumental

**Theory 166: Multi-Agent Systems**

- Wooldridge and Jennings (1995)
- Core: Intelligent agents, a concept central to both artificial intelligence and mainstream computer science, are studied through the theoretical and practical issues of designing and constructing them, including systems of multiple interacting agents.
- Operationalization: The field is divided into agent theory (what an agent is and formalisms for reasoning about its properties), agent architectures (software or hardware designs that satisfy those properties) and agent languages (systems for programming and experimenting with agents), followed by applications such as cooperative problem solving and distributed AI.
- Codings (externally adjudicated): D1=Sustaining, D2=N/A, D3=Multiple, D4=Susceptible, D5=1, D6=Success, D7=Networked, D8a=N/A, D8b=N/A, D9=Weak, M1=Post-AI, M2=I_A, M3=N/A

**Theory 167: LLM Fine-tuning**

- Various (2022); source read: Ouyang et al. (2022)
- Core: Fine-tuning a pre-trained language model on human demonstrations and human feedback aligns its behavior with user intent, which increasing model size alone does not achieve.
- Operationalization: GPT-3 is fine-tuned with supervised learning on labeler-written demonstrations of desired behavior and then further fine-tuned with reinforcement learning from human rankings of model outputs (InstructGPT); outcomes are measured by human preference, truthfulness and toxicity.
- Codings: D1=Sustaining, D2=Convex-Hull Bound, D3=N/A, D4=Susceptible, D5=1, D6=Success, D7=Hierarchical, D8a=N/A, D8b=N/A, D9=Weak, M1=Post-AI, M2=I_A, M3=Trend-Driven (revised codebook: M3=Partial Human-Centric)

**Theory 168: LLM Evaluation**

- HELM/MMLU (2022); source read: Liang et al. (2022)
- Core: Language models should be evaluated holistically, across a broad taxonomy of use-case scenarios and multiple metrics beyond accuracy, under standardized conditions.
- Operationalization: Seven metrics (accuracy, calibration, robustness, fairness, bias, toxicity and efficiency) are measured on 16 core scenarios, supplemented by 7 targeted evaluations; 30 models are benchmarked on 42 scenarios with all prompts and completions released as a living benchmark.
- Codings: D1=Sustaining, D2=Convex-Hull Bound, D3=Metacognition, D4=Susceptible, D5=1, D6=Non-failure, D7=Networked, D8a=C2, D8b=N/A, D9=Weak, M1=Post-AI, M2=I_A, M3=Trend-Driven (revised codebook: D2=N/A, D8a=N/A, M3=Partial Human-Centric)

**Theory 169: AI Content Generation**

- Various (2022); source read: Cao et al. (2023)
- Core: AI-generated content is digital content such as images, music and natural language produced by generative models that extract intent from human instructions and generate content according to their learned knowledge.
- Operationalization: The construct is organized by the history and basic components of generative models and by task type: unimodal generation of text and images and multimodal cross-application between them, with larger data and models improving intent extraction and output quality.
- Codings (externally adjudicated): D1=Sustaining, D2=Convex-Hull Bound, D3=Symbol_Grounding, D4=Susceptible, D5=1, D6=Success, D7=Hierarchical, D8a=N/A, D8b=N/A, D9=Weak, M1=Post-AI, M2=I_A, M3=Instrumental

**Theory 170: Generative AI Strategy**

- McKinsey (2023); source read: Chui et al. (2023)
- Core: Generative AI, built on foundation models, can raise productivity and create economic value by transforming roles and boosting performance across business functions.
- Operationalization: Value is estimated across 63 use cases in 16 business functions, each tied to one or more measurable outcomes, with about 75 percent of the value falling in customer operations, marketing and sales, software engineering and R&D; impact is also estimated by industry and by work activities that can be automated or augmented.
- Codings: D1=Sustaining, D2=Convex-Hull Bound, D3=Multiple, D4=Susceptible, D5=1, D6=Success, D7=Hierarchical, D8a=N/A, D8b=N/A, D9=Weak, M1=Post-AI, M2=I_A, M3=Instrumental (revised codebook: D2=N/A)

## A.13 Category 12: Communication/AI Hybrids (8 theories)

**Theory 171: Principled Negotiation**

- Fisher & Ury (1981)
- Core: Principled negotiation, developed in the Harvard Negotiation Project, is a universally applicable method for reaching mutually satisfying agreements without giving in.
- Operationalization: A step-by-step method: separate the people from the problem, focus on interests rather than positions, work together to find creative and fair options, and negotiate successfully with any party at any level.
- Codings: D1=Multi-Quadrant, D2=N/A, D3=N/A, D4=Immune, D5=2, D6=Both, D7=Networked, D8a=C4, D8b=N/A, D9=Strong, M1=Pre-AI, M2=I_C, M3=Deep Human-Centric (revised codebook: D5=1)

**Theory 172: Persuasion & Influence**

- Cialdini (1984)
- Core: People comply with requests through a small set of universal principles of influence that explain why people say yes.
- Operationalization: Principles of reciprocation, commitment and consistency, social proof, liking, authority and scarcity (with unity added in the newest edition), each to be applied ethically in persuasion and recognized in order to defend against unethical influence attempts.
- Codings (externally adjudicated): D1=Sustaining, D2=N/A, D3=Metacognition, D4=Immune, D5=1, D6=Success, D7=Networked, D8a=C2, D8b=N/A, D9=Moderate, M1=Pre-AI, M2=I_C, M3=Instrumental

**Theory 173: Crucial Conversations**

- Patterson et al. (2002)
- Core: Crucial conversations are discussions in which stakes are high, opinions vary and emotions run strong, and their outcomes depend on the parties' skill at productive dialogue.
- Operationalization: The skills are sequenced into what to do before speaking (choose your topic, start with heart, master my stories), how to speak (learn to look, make it safe, STATE my path, explore others' paths, retake your pen) and how to finish (move to action).
- Codings (externally adjudicated): D1=Sustaining, D2=N/A, D3=Embodied, D4=Immune, D5=1, D6=Both, D7=Networked, D8a=C2, D8b=C2, D9=Moderate, M1=Pre-AI, M2=I_C, M3=Partial Human-Centric

**Theory 174: Five Dysfunctions of a Team**

- Lencioni (2002)
- Core: Team effectiveness is undermined by five behavioral dysfunctions: absence of trust, fear of conflict, lack of commitment, avoidance of accountability and inattention to results.
- Operationalization: Each dysfunction is defined by its cause, from fear of vulnerability that blocks trust and a desire for artificial harmony that stifles ideological conflict to individual goals that erode focus on collective results; teams are assessed with a 42-question online team assessment.
- Codings: D1=Sustaining, D2=N/A, D3=N/A, D4=Immune, D5=1, D6=Non-failure, D7=Networked, D8a=Cross-cutting, D8b=N/A, D9=Moderate, M1=Pre-AI, M2=I_C, M3=Instrumental (revised codebook: D8a=N/A)

**Theory 175: Data Storytelling**

- Knaflic/Duarte (2015)
- Core: Data should be communicated as a story, with visualization designed to make the data the pivotal point of the message for a given audience.
- Operationalization: Understand the context and audience, choose the appropriate type of graph, eliminate clutter, direct attention to the most important parts of the data, apply design concepts, and use storytelling so the message resonates.
- Codings: D1=Sustaining, D2=N/A, D3=Temporal, D4=Vulnerable, D5=2, D6=Success, D7=Networked, D8a=C3, D8b=C4, D9=Moderate, M1=Transitional, M2=Mixed, M3=Instrumental

**Theory 176: AI-Powered Product Development**

- Various (2020s); source read: Cooper (2024)
- Core: Artificial intelligence applied within the new product development process increases innovation performance at the stages where better solutions are most needed.
- Operationalization: AI applications are grouped into three target areas: idea generation and concept creation and testing; building the business case for go-to-development decisions; and design, engineering, development and testing. Adoption is located on the diffusion of innovation curve, with impediments such as a weak business case, perceived cost, organizational readiness, and risk and ethics.
- Codings: D1=Sustaining, D2=Convex-Hull Bound, D3=Multiple, D4=Susceptible, D5=1, D6=Success, D7=Hierarchical, D8a=N/A, D8b=N/A, D9=Weak, M1=Post-AI, M2=I_A, M3=Instrumental (revised codebook: D2=N/A)

**Theory 177: Predictive Analytics Innovation**

- Various (2010s); source read: Shmueli and Koppius (2011)

- Core: Predictive analytics, the empirical methods that generate data predictions and assess predictive power, play a role alongside explanatory modeling in building and testing theory.
- Operationalization: Six roles: new theory generation, measurement development, comparison of competing theories, improvement of existing models, relevance assessment, and assessment of the predictability of empirical phenomena; predictive and explanatory modeling are shown to differ at each step of the modeling process.
- Codings (externally adjudicated): D1=Sustaining, D2=N/A, D3=Temporal, D4=Susceptible, D5=1, D6=Success, D7=Hierarchical, D8a=N/A, D8b=N/A, D9=Weak, M1=Transitional, M2=I_A, M3=N/A

**Theory 178: AI-Powered Customer Experience**

- Various (2020s); source read: Hoyer et al. (2020)
- Core: New technologies typically powered by artificial intelligence, such as the Internet of Things, augmented, virtual and mixed reality, virtual assistants, chatbots and robots, are transforming the customer experience.
- Operationalization: A typology of AI-powered technologies is mapped onto the pre-transaction, transaction and post-transaction stages of the shopper journey, and the technologies are managed along customer experience dimensions to create experiential value.
- Codings: D1=Sustaining, D2=Convex-Hull Bound, D3=Symbol+Embodied, D4=Susceptible, D5=1, D6=Success, D7=Hierarchical, D8a=N/A, D8b=N/A, D9=Weak, M1=Post-AI, M2=I_A, M3=Instrumental (revised codebook: D2=N/A)

## A.14 Catalog Aggregate Statistics

All values are counted for this version from the two layer files of the coding table by the deposited script catalog_marginals.py (option --layer, one label for each coded level): layer H keeps the adjudicated codes for the 40 externally coded entries and my original codes for the other 82; layer V keeps the same 40 and recodes the other 82 under the revised codebook (§C.6.2). D1, D3, D4, D6, D7, D8b, D9, and the raw M2 code are the same in both layers. Earlier versions of this table reported my original codes.

| Metric | Adjudicated codes (H) | Revised codebook (V) |
| --- | --- | --- |
| **Entries mapped** | **122** | **122** |
| **Coding cells** | **1,586** (122 × 13) | **1,586** (122 × 13) |
| **D1 Disruptive** | 9 (7%) | 9 (7%) |
| **D1 Sustaining** | 73 (60%) | 73 (60%) |
| **D1 Multi-Quadrant** | 32 (26%) | 32 (26%) |
| **D1 Breakthrough** | 8 (7%) | 8 (7%) |
| **D1 Basic Research** | 0 | 0 |
| **D2 N/A (no escape level coded)** | 99 (81%) | 109 (89%) |
| **D2 Convex-Hull Bound** | 17 (14%) | 7 (6%) |
| **D2 Manifold-Crossing** | 1 (1%): Human-AI Teaming (T132) | 1 (1%): Human-AI Teaming (T132) |
| **D2 Topology-Shifting** | 0 | 0 |
| **D2 Multi-Regime** | 5 (4%) | 5 (4%) |
| **D4 Immune · Vulnerable · Susceptible · N/A** | 47 (39%) · 23 (19%) · 18 (15%) · 34 (28%) | the same |

| Metric | Adjudicated codes (H) | Revised codebook (V) |
| --- | --- | --- |
| **D5 Cardinality 1** | 68 (56%) | 75 (61%) |
| **D5 Cardinality 2** | 42 (34%) | 36 (30%) |
| **D5 Cardinality 3+** | 11 (9%) | 10 (8%) |
| **D5 N/A** | 1 (1%): Laissez-Faire (T105) | 1 (1%): Laissez-Faire (T105) |
| **D8a C1 Embodied** | 11 (9%) | 6 (5%) |
| **D8a C2 Metacognitive** | 22 (18%) | 16 (13%) |
| **D8a C3 Temporal** | 9 (7%) | 7 (6%) |
| **D8a C4 Integrative** | 8 (7%): four of them systems or complexity leadership theories; none Post-AI | 7 (6%): three of them systems or complexity leadership theories; none Post-AI |
| **D8a Cross-cutting** | 15 (12%) | 7 (6%) |
| **D8a N/A** | 57 (47%) | 79 (65%) |
| **D9 Strong** | 21 (17%) | 21 (17%) |
| **M1 Pre-AI** | 72 (59%) | 69 (57%) |
| **M1 Transitional** | 27 (22%) | 30 (25%) |
| **M1 Post-AI** | 23 (19%) | 23 (19%) |
| **M3 Instrumental** | 74 (61%) | 82 (67%) |
| **M3 Partial Human-Centric** | 29 (24%): 26 of them leadership theories (Categories 6–8) | 24 (20%): 14 of them leadership theories |
| **M3 Deep Human-Centric** | 11 (9%) | 11 (9%) |
| **M3 Trend-Driven** | 4 (3%) | 1 (1%) |
| **M3 N/A** | 4 (3%) | 4 (3%) |
| **M2 raw investment code** | I_C 66 (54%) · I_A 32 (26%) · Mixed 11 (9%) · N/A 13 (11%) | the same |
| **M2 derived investment type (§F.11)** | Euclidean-Escape 18 (15%) · Euclidean-Bound 80 (66%) · Mixed 12 (10%) · N/A 12 (10%) | Euclidean-Escape 17 (14%) · Euclidean-Bound 81 (66%) · Mixed 12 (10%) · N/A 12 (10%) |
| **Post-AI × Disruptive** | **0** (FC-2 baseline) | **0** |
| **Post-AI × Cardinality 3+** | **1 of 23**: AI Ethics Framework (T155) (FC-3) | **5 of 23**: T143, T155, T156, T157, T158 |
| **Q1 True Innovation** | 10 (8%) | 6 (5%) |
| **Q2 High-Novelty / Low-Human-Value** | 2 (2%) | 1 (1%) |
| **Q3 Low-Novelty / Low-Human-Value** | 54 (44%) | 53 (43%) |
| **Q4 Sustaining Excellence** | 56 (46%) | 62 (51%) |
| **Q1 × Post-AI** | 4: T143, T155, T158, T159 | 5: T143, T155, T157, T158, T159 |

| Metric | Adjudicated codes (H) | Revised codebook (V) |
| --- | --- | --- |
| **The cell (all six faces; §C.6.1, Appendix K)** | 1: T155 | 3: T143, T155, T158 |

## A.15 Density Heatmap

| D1 (rows) × D8a (columns) | C1 Embodied | C2 Metacognitive | C3 Temporal | C4 Integrative | Cross-cutting | No code (N/A) | Total |
| --- | --- | --- | --- | --- | --- | --- | --- |
| **Adjudicated codes (layer H)** | | | | | | | |
| Disruptive | 4 | 1 | 1 | 0 | 0 | 3 | 9 |
| Sustaining | 5 | 16 | 5 | 0 | 6 | 41 | 73 |
| Multi-Quadrant | 1 | 5 | 2 | 7 | 9 | 8 | 32 |
| Breakthrough | 1 | 0 | 1 | 1 | 0 | 5 | 8 |
| **Total** | **11** | **22** | **9** | **8** | **15** | **57** | **122** |
| **Revised codebook (layer V)** | | | | | | | |
| Disruptive | 2 | 1 | 1 | 0 | 0 | 5 | 9 |
| Sustaining | 2 | 10 | 3 | 0 | 3 | 55 | 73 |
| Multi-Quadrant | 1 | 5 | 2 | 6 | 4 | 14 | 32 |
| Breakthrough | 1 | 0 | 1 | 1 | 0 | 5 | 8 |
| **Total** | **6** | **16** | **7** | **7** | **7** | **79** | **122** |

*Figure A.3. Entry Density across Satell Quadrant (D1) × C-Dimension (D8a), Both Layers (N = 122). Grayscale tables of the joint D1 × D8a distribution under the adjudicated codes (top block) and the revised codebook (bottom block); cell numerals give entry counts, the last column and the last row of each block give the totals, and darker cells are denser. The Disruptive row holds nine entries in both layers: four C1 Embodied, one C2 Metacognitive, one C3 Temporal, and three without a C-Dimension code under the adjudicated codes; two, one, one, and five under the revised codebook. None of the nine is coded C4 Integrative in either layer, and no Post-AI entry is coded C4 Integrative in either layer: the eight C4 Integrative entries under the adjudicated codes (seven under the revised codebook) are all Pre-AI or Transitional.*

The 122 entries on the updated Satell matrix, by Novelty and Human-Usefulness score in both layers, are plotted in Appendix K, Figure K.1 (earlier versions of this appendix carried that plot, on my original codes, as Figure A.4).

Full machine-readable version: the two layer files taxonomy_mapping_v10_H_scored.csv (layer H) and taxonomy_mapping_v10_Vc_scored.csv (layer V), one row per entry with the thirteen coding positions, the Novelty and Human-Usefulness scores, and the quadrant.

# Appendix B: Derivation of the Coding Positions

The coding positions were derived in three steps: scaffolding from the theoretical pillars, admission of further candidate positions only on external grounding, and pilot coding. Six initial dimensions emerged from the theoretical-pillar scaffolding of Appendix H. Further candidate positions were considered, and no position was admitted unless it was grounded in the five external bodies of work (Appendix H, Table H.6) and specified through public coding rules (Appendix F). A 30-theory pilot mapping preceded the full mapping and refined five dimension definitions (Appendix F §F.0). Every code can be checked against the public rules: any reader can verify the 122-theory by thirteen-position coding matrix (1,586 cells, Appendix A) and re-derive the analytical conclusions independently.

# Appendix C: Falsification Criteria, Mapping Procedure, Boundary Conditions, and the External Coding Test

> **What this appendix holds.** The falsification criteria and their status (§C.1), the mapping procedure (§C.2), the boundary conditions (§C.3), the executed external coding test (FC-4, §C.4), method statements moved from the main text (§C.5), and the map, the cell, and what occupied it (§C.6). The external coding test was executed in October and November 2026 (§C.4): two external coders and a context-blind adjudicator coded the 40-entry sample, and author–coder agreement fell below $\kappa = .60$ on four of the five load-bearing dimensions. M3 remains a human-coded dimension; the executed test shows the two coders agreeing with each other on it ($\kappa = .90$) and both coding Deep Human-Centric more often than I did.

## C.1 Falsification Criteria: Full Statement

Section 5 of the main text states the central prediction (FC-1) and its failure, and §C.6 gives the test; the full statements of all the criteria follow.

The framework is vulnerable to circularity objections (a new dimension always appears "empty" at first introduction). Six falsification criteria are specified, FC-1 through FC-4 at the catalog level, FC-5 cross-paradigm invariance and FC-6 cross-historical pattern at the program level (reserved for companion work). The four catalog-level criteria are:

- FC-1 (the cell, as fixed before any external coding): the Q1 × Post-AI × firm-architecture cell was predicted empty in the 122-entry catalog and in the 30-firm corpus, under the strict (Deep Human-Centric only) and the lenient (Partial or Deep) readings of M3, with the coding dated to the second quarter of 2026. Falsification: independent external coding that places one or more theories or firms in the cell overturns the prediction. Companion threshold: more than 35% of catalog entries coded as substantively engaging D2 (about 1.67 times the 21% rate of my original coding) would overstate the field-absorption gap (Appendix J). Status: the prediction failed at the catalog level (§C.6.1). One entry occupies the cell under the adjudicated codes (AI Ethics Framework, T155); three occupy it under the revised codebook (AI Ethics & Governance, T143; T155; AI Governance, T158), and a fourth (Responsible AI, T157) under its lenient reading of M3. All four are AI ethics and governance entries. No firm occupies the cell under my codes, which no external coder rated (per-face audit: Appendix E §E.5). The companion threshold is not approached: 23 of 122 entries (19%) engage D2 under the adjudicated codes and 13 (11%) under the revised codebook.
- FC-2 (Post-2020 Disruptive quadrant): an independently constructed post-2020 catalog is monitored over a five-year window for ≥3 frameworks consensually coded as Disruptive × C4 Integrative × Post-AI. Each framework is dated by the earliest documented version supporting that coding. Recovery of ≥3 frameworks already available by the original catalog cutoff (§C.6.1) rejects the field-level gap interpretation (Appendix J §J.8), formalizing its invitation to independent replication. Emergence of ≥3 frameworks first qualifying after the cutoff establishes subsequent filling of the gap and rejects its continued absence. The two temporal groups are counted separately: subsequent emergence does not invalidate the original diagnosis. The zero count in the reviewed corpus (Appendix I) remains a dated measurement. Disruptive is a D1 level, not a face of the cell: the FC-2 conjunction supplies D8a and M1 but entails neither Q1 occupancy nor D2, D5, M2, or M3; failure on M3 alone excludes a candidate from the cell. Each candidate is recoded on the full six-face conjunction (§C.6.1). A Q1 occupant satisfying all six faces on evidence available at the original coding date falsifies FC-1; an occupant first satisfying the conjunction afterward documents subsequent entry into the cell.

- FC-3 (Pushout Cardinality 3+ in the Post-AI stratum): if independent external coders identify ≥3 Post-AI theories in the catalog at Pushout Cardinality 3+, the finding that Post-AI theorizing does not reach three-domain integration is rejected. Status: withdrawn. Under the adjudicated codes one Post-AI entry reaches Cardinality 3+ (T155, 1 of 23) and under the revised codebook five do (T143, T155, T156, T157, T158), all AI ethics and governance documents. The revised count is my coding, so the criterion's own condition (independent coders) is not met; the finding is withdrawn all the same, because my own revised definitions no longer support it.
- FC-4 (Inter-rater reliability): for each of the five load-bearing dimensions (D2, D5, D8a, M1, M3), Cohen's $\kappa$ between the author and each of two independent validators must reach $\geq 0.60$ (the substantial threshold of Landis and Koch 1977) on a 40-theory stratified sub-sample under strong blinding, with primary codings, Q1 identifications, and the razor-cell argument all withheld. A context-blind adjudicator resolves 2-of-3 disagreements, and Krippendorff's $\alpha$ is reported as a robustness statistic. ≥3 dimensions below $\kappa = 0.60$ triggers substantive revision of the operational definitions (Appendix F) and re-computation of the §C.6.1 distribution; 1–2 dimensions below triggers provisional flagging with robustness checks excluding the flagged dimensions. The test was executed on the 40-entry sample in October and November 2026 (§C.4). Author–coder $\kappa$ fell below .60 on D2, D5, D8a, and M3 for both coders and reached .81 on M1; the three-or-more rule applied, the operational definitions were revised (Codebook v1.2), and the §C.6.1 distribution was recomputed in two layers (§C.6.2).

Margins. The companion threshold of FC-1 is evaluated on both layers (19% and 11% D2 engagement against 35%). FC-2 observes no post-2020 Post-AI entry coded Disruptive against a threshold of three. FC-3 was withdrawn (above). FC-4 was not met: the margin below the .60 criterion is .13 to .37 across the four dimensions and two coders concerned (Table C.4.2), so the result is not a boundary case. Protocol manifests and replication artefacts: this appendix and the supplementary materials.

Reading the occupied cell. Occupancy, like emptiness, is a measurement and not a mechanism. The joint catalog × firm pattern is read as follows: the conjunction the cell names can be stated, since AI ethics and governance documents state it; it is stated as a duty or a supply relation on whoever integrates a model, not as a kind of innovation (§3.2, Appendix D §D.2); and no framework of innovation and no firm in the corpus states or exhibits it under the codes reported. Three candidate explanations remain in view: a coding-architecture artifact, which the external coding test answers only in part: it filled the cell under unchanged rules, so the cell is not an arithmetically impossible combination, but the test did not check how well the codes measure capability at a firm's architecture; corpus selection, controlled by the sampling rule at the firm level (§C.6.1) and addressed by the challenge set at the catalog level (§3.3, Appendix D §D.3); and the absence of the dimension from the labelling vocabulary, the reading this paper defends (Section 7). The earlier reading of theoretical blindness, which took the emptiness itself as evidence, is withdrawn with the emptiness.

Status. Figure C.1 reports the status of all six criteria after the external coding test: PREDICTION FAILED (FC-1), WITHDRAWN (FC-3), NOT MET (FC-4), and TESTABLE (FC-2, FC-5, FC-6). Each status is a dated measurement under the stated coding rules.

| | Criterion (Appendix C §C.11) | Status | Evidence after the external coding test |
|---|---|---|---|
| **FC-1** | Cell predicted empty: no catalog entry and no firm in Q1 with all six faces (Q1 × Post-AI × firm-architecture) | **PREDICTION FAILED** | Catalog: 1 of 122 entries under the adjudicated codes; 3 of 122 (4 under the lenient M3 reading) under the revised codebook; all AI ethics and governance entries. Firms: 0 of 30 (author's codes) |
| **FC-2** | Post-2020 Disruptive quadrant: ≥3 frameworks coded Disruptive × C4 Integrative × Post-AI in an independent post-2020 catalog | **TESTABLE** | Five-year monitoring window; the present catalog has 0 Post-AI entries coded Disruptive |
| **FC-3** | Pushout Cardinality 3+ in the Post-AI stratum: ≥3 Post-AI entries at Cardinality 3+ by independent coders reject the finding | **WITHDRAWN** | 1 of 23 under the adjudicated codes; 5 of 23 under the revised codebook (the author's coding); all five are AI ethics and governance entries |
| **FC-4** | Inter-rater reliability: κ ≥ .60 on D2, D5, D8a, M1, and M3 between the author and each of two external coders on a 40-entry stratified sample | **NOT MET** | Author–coder κ below .60 on D2, D5, D8a, and M3 for both coders (M1 .81); definitions revised and the map recomputed, as the rule required (§C.6.2) |
| **FC-5** | Cross-paradigm invariance (program level) | **TESTABLE** | Reserved for companion work |
| **FC-6** | Cross-historical pattern (program level) | **TESTABLE** | Reserved for companion work; protocol in Appendix C |

*Figure C.1. Six Falsification Criteria (FC-1 to FC-6): Status after the External Coding Test. Each row gives the criterion as stated in §C.1, its status, and the evidence. PREDICTION FAILED: FC-1 (the cell predicted empty is occupied by 1 of 122 entries under adjudicated external codes and by 3 of 122, or 4 under the lenient human-centric reading, under the author's revised codebook; all occupants are AI ethics and governance entries; 0 of 30 firms under the author's firm codes). WITHDRAWN: FC-3 (Post-AI entries at Cardinality 3+: 1 of 23 under adjudicated codes, 5 of 23 under the revised codebook, against a rejection threshold of 3 by independent coders). NOT MET: FC-4 (author–coder κ below .60 on D2, D5, D8a, and M3 for both coders; M1 .81; definitions revised and map recomputed as the rule required). TESTABLE: FC-2 (three or more post-2020 frameworks coded Disruptive × C4 Integrative × Post-AI within a five-year window; the present catalog has none), FC-5 (cross-paradigm invariance), and FC-6 (cross-historical pattern), the last two reserved for companion work. Full statements: this section; the external coding test: §C.6.2 and §C.4.*

## C.2 Mapping Procedure: Full Statement

§C.6.2 summarizes the external coding test; the full statement of the mapping procedure follows. The author's 122-theory catalog assigns D1–D9 and M1–M3 using the §F operational rules; M2 and the initial M3 assignments are rule-derived, with the author's documented anchors overriding the M3 rule (§F.12). The mapping proceeded in two stages: (a) single-coder primary assignment; (b) cross-dimensional consistency pass. A 30-theory pilot mapping preceded the full mapping and refined five dimension definitions (Appendix F §F.0). Inter-rater reliability was tested under

the FC-4 protocol: two external coders rated the five load-bearing dimensions (D2, D5, D8a, M1, M3) on the stratified sub-sample without seeing my codes, the manuscript, or the selection criteria; author–coder κ fell below .60 on four of them, and the non-unanimous cells were adjudicated context-blind (§C.6.2, §C.4). The protocol is designed to meet the Baker (2016) reproducibility benchmark and operationalizes the FAIR Guiding Principles (Wilkinson et al. 2016) through the supplementary materials package. (Full V7 protocol and execution record: §C.4; all 1,586 cell codings: Appendix A; limitations: Section 8.)

## C.3 Boundary Conditions: Full Statement

Main text Section 8 states each boundary condition in one or two sentences; the full statements follow.

C.3.1 Catalog Scope and Review Design (main text Section 8). The 122-theory catalog is theoretically stratified rather than systematic-exhaustive. It was assembled for a conceptual article in the sense of Jaakkola (2020): the purpose is to map the major typological, capability, leadership, and AI-era frameworks that shape innovation-management vocabulary, not to recover every article that might mention innovation, disruption, or artificial intelligence. This design is appropriate for conceptual cartography, but it means the catalog should be read as a broad canonical corpus rather than as a PRISMA-style systematic review. Future replications can extend the catalog into engineering innovation, design research, scientific-discovery studies, philosophy of technology, and non-Western innovation traditions.

C.3.2 Single-Coder Mapping and Replication (main text Section 8). I conducted the primary coding. Two external coders coded a stratified sample of 40 entries on the five load-bearing dimensions; author–coder agreement fell below $\kappa = .60$ on four of them (§C.6.2), which under the pre-specified rule required the revision of the operational definitions and the two-layer report in §C.6.2 and Appendices I and J. The remaining 82 entries and the 30 firms carry my codes, the former under the revised definitions in the V layer; no external coder has rated the firms.

C.3.3 Coding Rules, Thresholds, and Scoring Sensitivity (main text Section 8). The Updated Satell Matrix depends on explicit coding choices: the Novelty and Human-Usefulness composites, the quadrant threshold at 5, the M1 temporal bins, and the M2 firm-architecture boundary. Alternative reasonable thresholds may alter boundary cases. The claim is therefore not that every individual placement is definitive, but that, under the stated rules and reported sensitivity analyses, the cell is occupied only by AI ethics and governance entries and by no firm. Future work should test whether the diagnostic remains stable under alternative weighting schemes, coding teams, and corpus expansions.

C.3.4 Thirty-Firm Stress-Test Boundary (main text Section 8). The thirty-firm corpus is a most-plausible-candidate stress test, not a representative population sample. The firms were selected because they are prominent, publicly visible, and theoretically likely to reveal whether the cell is already occupied by a firm. This design can show that the cell is not populated among a selected set of highly visible candidate firms; it cannot show that no firm worldwide occupies the cell. In addition, the firm-level coding relies on public disclosures, product architectures, strategy statements, and observable market positions rather than proprietary internal data, so it is a public-disclosure-based diagnostic. Extended replications should broaden the geography, sectoral composition, ownership structures, and evidence base of the firm corpus.

C.3.5 AI-Era Synthesis and Cross-Disciplinary Translation (main text Section 8). The AI-era synthesis of Appendix H §H.5 (formerly the fifth pillar) draws on external work on foundation-model boundary conditions, creative-cognition research, and institutional governance. The source literatures are external and drawn from peer-reviewed or canonical scholarly sources, but the three-layer synthesis and its translation into innovation-management dimensions are original to this paper. This translation is therefore a contribution and a limitation at the same time: the framework should be evaluated not as a formal mathematical theory of AI limits, but as a management-theoretic diagnostic that uses AI-era boundary conditions to distinguish model-dependent novelty from structurally durable innovation.

C.3.6 Candidate-Construct Status of Integrative Capacity (main text Section 8). Integrative Capacity is introduced as a candidate construct implied by the pattern of §C.6.1 and Section 4, not by an empty cell, and not as a validated construct (axioms and propositions: Appendix H §H.3). The present paper specifies why existing absorptive-capacity, dynamic-capability, and combinative-capability vocabularies do not fully capture the cross-domain, firm-architecture configuration required by the diagnostic. It does not yet provide a complete theory of IC microfoundations, measurement, or performance consequences; those tasks remain for subsequent empirical and theoretical work.

C.3.7 Temporal and Cultural Boundary Conditions (main text Section 8). The M1 temporal stratification uses three bins (Pre-AI, Transitional, and Post-AI) anchored in field-visible AI inflection points. This discretization is useful for cartographic comparison, but it cannot capture continuous-time theory adoption, industry-specific inflection points, or delayed institutional recognition. Similarly, the catalog is weighted toward globally canonical management and innovation theories; broader inclusion of non-Western, design-native, engineering-native, and policy-native frameworks may reveal additional sparse cells or alter the distribution of existing ones. These extensions would not weaken the cartography but would test its portability. The manuscript-level falsification criteria (FC-1 through FC-4) are evaluated within this scope; the program-level extensions (FC-5 cross-paradigm invariance and FC-6 cross-historical pattern) are reserved for separate companion work.

The main text's conclusion (Section 9) states the managerial use of the two tests; the earlier conclusion wordings, written when the cell was predicted empty, are preserved in the version history of the reproducibility package.

## C.4 FC-4 Execution Record

This section reports the executed external coding test in the five items of the deposited specification (FC4_Specification §9). §C.6.2 summarizes it.

C.4.1 Execution. Specification fixed before the coders returned their sheets, and included in the reproducibility package (FC4_Specification.md §1–§11). Sample: 40 of 122 entries, category-proportional stratification, seed 42 (27 Pre-AI, 6 Transitional, 7 Post-AI). Coders: two external coders recruited under the specification's §4 criteria (doctoral candidates or post-doctoral researchers in innovation, strategy, or organization; no co-authorship and no shared affiliation with the author in the preceding 24 months as a selection criterion). Materials supplied: the coder guide (Codebook v1.1, coder edition), a definitional summary and a source passage for each of the 40 entries, and an empty sheet. Withheld: the author's codes, the manuscript, the selection criteria and categories, Q1 identifications, and the cell argument. Deviations recorded under §10: no training session and no practice set were used (recorded 2026-09-28); the T110 entry was re-sourced on 2026-09-26. Sheets returned 2026-10-27; scoring run 2026-10-27 21:54 (fc4_results.json).

C.4.2 Primary κ table. Table C.4.2 (formerly Table 1 of the main text) with the deposited computation: Cohen's κ (scikit-learn), unweighted for D2 and D8a, linear-weighted for D5, M1, and M3 (unweighted and quadratic-weighted variants in the results file); percentile bootstrap 95% CI from 1,000 entry-level resamples; Krippendorff's α (krippendorff package, nominal for D2 and D8a, ordinal for D5, M1, M3). Missing ratings: D5 N/A 4 per coder, M3 N/A 7 per coder (treated as missing), D8a DECLINE 1 per coder (C15; one coder gave no reason, the other wrote that cognitive categorization did not map reliably to C1–C4). Krippendorff's α across the three raters: .46 (D2), .49 (D5), .54 (D8a), .87 (M1), and .62 (M3).

Table C.4.2. External coding test (FC-4): agreement on the 40-entry stratified sample

| Dimension (κ variant) | n | Author–Coder A κ [95% CI] | Author–Coder B κ [95% CI] | Coder A–Coder B κ [95% CI] | Krippendorff's α | Below .60 for both coders |
| --- | --- | --- | --- | --- | --- | --- |
| **D2 Euclidean-Escape Locus (unweighted)** | 40 | .36 [.00, .73] | .41 [.00, .74] | .79 [.00, 1.00] | .46 | yes |
| **D5 Pushout Cardinality (linear)** | 36 | .23 [.01, .45] | .23 [.01, .45] | 1.00 [1.00, 1.00] | .49 | yes |
| **D8a Primary C-Dimension (unweighted)** | 39 | .38 [.22, .55] | .38 [.22, .55] | .92 [.79, 1.00] | .54 | yes |
| **M1 Narrative Position (linear)** | 40 | .81 [.62, .94] | .81 [.62, .94] | 1.00 [1.00, 1.00] | .87 | no |
| **M3 Human-Centric Orientation (linear)** | 33 | .44 [.16, .67] | .47 [.17, .71] | .90 [.76, 1.00] | .62 | yes |

Note. κ variants follow the deposited specification (unweighted for nominal D2 and D8a; linear-weighted for ordinal D5, M1, M3). n is the number of entries with a valid rating from both members of the pair: both coders rated N/A on 4 D5 entries and 7 M3 entries, treated as missing, and both declined 1 D8a entry. Confidence intervals are percentile bootstrap intervals from 1,000 entry-level resamples (950 valid resamples for the D2 coder–coder pair). Raw agreement: D2 .85/.85/.98; D5 .50/.50/1.00; D8a .54/.54/.95; M1 .85/.85/1.00; M3 .61/.64/.91 (author–A / author–B / A–B).

C.4.3 Adjudication. Before adjudication the two coders gave the same code in 193 of the 199 cells left after excluding the one cell both declined (a simple count in which matching N/A codes count as agreement), so most non-unanimous cells set my code against a code the coders shared. 74 non-unanimous cells in 36 entries (D2 6, D5 22, D8a 19, M1 6, M3 21). Adjudicator: one, context-blind, received the guide, the entry's materials, and the three codes labelled Coder 1/2/3 in an order shuffled per cell; could select a level outside the three; sheet completed 2026-11-18, returned 2026-11-19. Outcome: two coders' level 54; author's level 17 (12 where the two coders agreed on another level, 3 where the author and one coder agreed, 2 where all three differed); one coder's level 1; outside level 2 (both Partial Human-Centric on M3). Unresolved 0; declined 0. Final codes differ from the author's in 57 cells across 29 entries.

Table C.4.1. Distribution of codes before and after adjudication (40 entries)

| Dimension | Author | Coder A | Coder B | Adjudicated |
| --- | --- | --- | --- | --- |
| **D2** | N/A 32 · Convex-Hull Bound 6 · Multi-Regime 2 | N/A 38 · CHB 1 · Multi-Regime 1 | N/A 37 · CHB 1 · Manifold-Crossing 1 · Multi-Regime 1 | N/A 35 · CHB 3 · Multi-Regime 2 |
| **D5** | 1: 18 · 2: 17 · 3+: 5 | N/A 4 · 1: 24 · 2: 8 · 3+: 4 | same as A | N/A 1 · 1: 29 · 2: 7 · 3+: 3 |
| **D8a** | N/A 13 · C1 6 · C2 7 · C3 2 · C4 4 · Cross-cutting 8 | N/A 23 · C1 2 · C2 4 · C3 3 · C4 3 · Cross-cutting 4 · DECLINE 1 | N/A 23 · C1 2 · C2 6 · C3 3 · C4 2 · Cross-cutting 3 · DECLINE 1 | N/A 23 · C1 2 · C2 6 · C3 3 · C4 3 · Cross-cutting 3 |
| **M1** | Pre-AI 27 · Transitional 6 · Post-AI 7 | Pre-AI 21 · Transitional 12 · Post-AI 7 | same as A | Pre-AI 22 · Transitional 11 · Post-AI 7 |
| **M3** | Trend-Driven 3 · Instrumental 20 · Partial 10 · Deep 7 | N/A 7 · Instrumental 21 · Partial 3 · Deep 9 | N/A 7 · Instrumental 20 · Partial 4 · Deep 9 | N/A 4 · Instrumental 24 · Partial 5 · Deep 7 |

C.4.4 Disagreement taxonomy. Pairwise disagreements on the original responses (N/A and DECLINE counted as values): author–A 6/22/19/6/20 and author–B 6/22/19/6/19 on D2/D5/D8a/M1/M3; A–B 1/0/2/0/3. Patterns among the 74 adjudicated cells: a coder N/A or DECLINE where the author coded a level, 27 (adjudicated to the coders 18, to the author 9); D5 author 2 against coders 1, 10 (coders 10); M1 author Pre-AI against coders Transitional, 6 (coders 5, author 1); M3 author Partial against coders Instrumental, 6 (coders 6); the coders differing from each other, 6 (author with one coder 3, author alone 2, one coder 1); other level differences, 19 (coders 15, author 2, outside 2). Author-to-adjudicated agreement (D2 .74, D5 .36, D8a .44, M1 .84, M3 .57) is reported for reference and is not the FC-4 statistic.

C.4.5 Decision under the pre-specified rule. Four of five dimensions below $\kappa = .60$ for both coders (D2, D5, D8a, M3); M1 above. The rule for three or more applied: the operational definitions were revised (Codebook v1.2) and the §C.6.1 distribution recomputed. Effects on the sample: quadrants of the 40 entries 7/1/14/18 (author) to 2/0/18/20 (adjudicated); author-to-adjudicated reference $\kappa$ D2 .74 [.40, 1.00], D5 .36 [.17, .58], D8a .44 [.26, .61], M1 .84 [.66, .97], M3 .57 [.29, .79]. Effects on the catalog: reported in §C.6.3 and Appendices I and J on the H and V layers; the cell predicted empty is occupied by T155 under the adjudicated codes (D2 Multi-Regime, adjudicated with the author's value; D5 3+ and D8a Cross-cutting, adjudicated with the two coders' values; M1 and M3 unanimous), and the firm corpus is unchanged at 0 of 30 under the author's codes.

C.4.6 Records. Deposited with the reproducibility package: the two coder sheets and the adjudicator sheet (anonymized as A, B, Adj), fc4_results.json, the anonymized adjudication log, the scoring script, and Codebook v1.1 (coder edition) and v1.2. The instructions asked the coders not to discuss the coding with each other, the author or anyone else until data collection closed, and the adjudicator not to discuss the rulings with the author, the coders or anyone else until the adjudication was finished; both were asked to sign an independence and confidentiality form before starting. The instructions are in the package; the forms are not. Coders and adjudicator are named in the acknowledgements only with their consent.

## C.5 Method Statements Moved from the Main Text

Section 5 of the main text and §C.6 state the design. The fuller statements below were in earlier versions of the main text and are kept here in full; section numbers inside them have been updated to the present main text.

C.5.1 Conceptual engineering approach. The methodological orientation is conceptual engineering (Whetten 1989; Chalmers 2020; Cappelen 2018), the systematic design and deployment of theoretical constructs to address phenomena existing constructs do not adequately specify. The catalog × dimension architecture admits a configurational reading (Ragin 2000): each theory is a configuration of dimension-level memberships, which is why occupancy patterns rather than population means carry the diagnostic load. Of the four templates Jaakkola (2020) describes for conceptual articles, the paper combines theory synthesis and typology; it meets Whetten's four canonical requirements, and operationalizes constructive falsifiability through three channels: explicit contestable codings (Appendix A), the propositions of Appendix H §H.3, and public reproducible operational rules (Appendix F).

C.5.2 Framework derivation. The framework derivation combined pillar-based scaffolding and pilot coding (Appendix B), and no dimension was admitted unless it was grounded in the five external bodies of work and specified through public coding rules. A 30-theory pilot refined definitional ambiguities before the full mapping, and any reader can verify the 1,586-cell coding matrix (Appendix A) and re-derive the conclusions.

C.5.3 Researcher reflexivity. A structured cross-domain reframing protocol guarded against single-domain framing bias during dimension derivation; its working notes are not among the submitted materials. It is not part of the coding instrument: the cell test rests on the coding rules (Appendix F), the catalog, the firm corpus, the external coding test (§C.6.2, §C.4), and the sensitivity analyses (Appendix G).

## C.6 The Map, the Cell, and the External Coding Test

Section 5 of the main text reports the prediction I made with this map and how it failed. This section gives the instrument and the test; Appendices A, E, F, G, I, J, and K give the codes, rules, and results in full.

C.6.1 The map and the cell. The map places the 122 entries of the catalog and the 30 firms of the corpus by their codes. The catalog holds theories of innovation, leadership, and AI application in twelve categories, 23 of them in the Post-AI stratum; it was complete at 122 entries by April 2026, six months before the external coding test, so the test did not select its entries, and admitting the most consequential excluded candidate, *Prediction Machines*, would not change who occupies the cell (Appendix A §A.0.2). The 30 firms are a purposive sample of prominent firms across four strata (Big Tech 11, AI Unicorns 8, Non-AI Unicorns 5, Traditional Incumbents 6), chosen as the firms most plausibly able to occupy the cell, following Seawright and Gerring's (2008) case-selection logic (Appendix E §E.6).

Each entry and each firm is coded on thirteen positions, nine substantive dimensions with D8 split into D8a and D8b, and three meta-dimensions (Appendix F, Table F.0), and each is read as a configuration of its codes (Ragin 2000). The positions draw on five bodies of work (Appendix H): Satell's (2017) matrix; the typology tradition of Garcia and Calantone (2002) and Crossan and Apaydin (2010); the capability lineage from Cohen and Levinthal (1990) to Teece (2007) and Schilke, Hu, and Helfat (2018); Stein's (1953) definition of creativity; and the AI-era anchors of Appendix H §H.5. Stein's definition supplies the two axes of the Updated Satell Matrix: a Novelty score from D2, D5, and D8a and a Human-Usefulness score from M3, D4, and D9, each weighted 4, 3, and 3 and each on a 0 to 10 scale, with the quadrant threshold at 5 on both axes; Q1 True Innovation holds the entries at or above both thresholds (coefficients: Appendix K). M1 places entries and firms in three strata, Pre-AI, Transitional, and Post-AI, with boundaries in 2018 and late 2022, by narrative position rather than publication year (Appendix F §F.10); for a firm it records the temporal position of its dominant commercial architecture, not its founding date, so a firm is Post-AI when its core architectural stack dates from 2022 or later and depends decisively on a foundation-model architecture, and NVIDIA and Tesla, whose stacks were established in the 2018 to 2022 window, code Transitional (§E.5; Appendix G §G.7).

The cell is the part of Q1 whose occupants also carry six coded values, its faces (Appendix E §E.5): D2 at an escape level (Manifold-Crossing, Topology-Shifting, or Multi-Regime), D5 Cardinality 3+, a primary D8a of C4 Integrative or Cross-cutting, M1 Post-AI, M2 Euclidean-Escape (capability-building at the level of a firm's architecture), and M3 Deep Human-Centric; the lenient reading also counts M3 Partial. The shorthand is Q1 × Post-AI × firm-architecture. I chose the cell as a place to look for firm-level AI capability. Under my own codes it was empty, and before any external coding I predicted that it would stay empty of frameworks and of firms under both readings of M3; independent external coding that placed one framework or firm there would overturn the prediction (FC-1, §C.1). It did, for frameworks: under the adjudicated codes the cell holds one entry (T155), and under the revised codebook three (T143, T155, T158), with a fourth (T157) under the lenient reading; all are AI ethics and governance documents, and no firm occupies the cell (§C.6.3).

C.6.2 The external coding test. Two external coders, with no co-authorship and no shared affiliation with me in the preceding 24 months, coded a stratified sample of 40 entries without seeing my codes, the manuscript, or the selection criteria (§C.4.1). They rated five positions: D2, D5, D8a, M1, and M3. They did not rate the firm-architecture face, M2; for catalog entries it is derived partly from these ratings and the prior M2 code, by the rule of Appendix F §F.11. Agreement between my codes and each coder's, measured by κ against the threshold of .60 fixed in advance, fell below it on four of the five positions for both coders (.23 to .47) and reached it on M1 (.81); the coders agreed with each other at .79 to 1.00 (Table C.4.2) and gave the same code in 193 of the 199 cells left after excluding the one cell both declined (§C.4.3), so most disagreement was between their codes and mine. Under the rule fixed in advance (FC-4), my operational definitions were revised (Codebook v1.2). An adjudicator blind to whose code was whose settled the 74 cells on which we did not all agree: 54 for the code the coders shared, 17 for mine, 1 for one coder's, and 2 for a level none of us had given (§C.4.3).

I report two layers of codes: the adjudicated layer (H), with the adjudicated codes for the 40 sampled entries and my original codes for the other 82, and the revised layer (V), with the same 40 and my revised codebook applied to the 82, which is my coding. Under H the 122 entries fall 10, 2, 54, and 56 into Q1 to Q4, under V 6, 1, 53, and 62 (Appendix I, Table I.1). The 30 firms carry my codes in both layers and fall 4, 0, 10, and 16 into Q1 to Q4 (Appendix E).

C.6.3 What occupied the cell. The prediction failed for frameworks. Under the adjudicated codes one entry occupies the cell, AI Ethics Framework (T155), whose primary source is the Ethics Guidelines for Trustworthy AI. Under the revised codebook three do: with T155, AI Ethics & Governance (T143) and AI Governance (T158), whose primary sources are the EU AI Act and the Commission's proposal for it; a fourth, Responsible AI (T157), joins under the lenient reading of M3. All four were in the catalog by April 2026, six months before the external coding test, so the test did not select them. Across the 51 configurations of the scoring rules (Appendix G) the cell holds the same entries under the strict reading in every configuration, one under H and three under V, and T157 joins under the lenient reading in 49 of the 51. No firm occupies the cell in any configuration under either reading, but no external coder rated the firms, so the firm half of the prediction rests on my codes alone. NVIDIA, Tesla, and SpaceX come closest, with four of the six faces, each missing M1 Post-AI and M3 Deep Human-Centric (§E.6.4). SpaceX, which announced its acquisition of the model developer xAI in February 2026, is the boundary case: under the M1 rule as fixed it remains Pre-AI, Appendix E §E.6.4 reports the faces it would carry if that rule were read otherwise, and §E.8 lists the change.

Two other criteria fixed in advance are reported apart. Agreement with the coders fell below the prespecified threshold (FC-4, not met). I separately withdrew the finding that Post-AI frameworks stop short of integrating three or more domains (FC-3): one Post-AI entry reaches Cardinality 3+ under the adjudicated codes (1 of 23) and five do under the revised codebook (5 of 23); the criterion's own condition, three such entries found by independent coders, is not met, since the revised count is my coding, but my revised definitions no longer support the finding (§C.1).

Read at the source, the four texts draw the own-versus-supplied distinction as a duty or a supply relation. None fully places the value-creating capability in the firm's organization or architecture (R2 = no for T155 and T158, partly for T143 and T157), and none states the persistence test or names a kind of innovation (R3 and R4 = no for all four; main text Table 2; Appendix D §D.2). Nor does the cell result show that no firm built around foundation models holds durable capability of its own; that is the gap Section 7 of the main text names.

C.6.4 What the map does not show. The map does not measure capability locus. For frameworks the firm-architecture face (M2) is calculated from other codes (Appendix F §F.11), and no coding position records who supplied the model a firm relies on (Appendix F, Table F.0, note). The one occupant under the adjudicated codes holds one of its faces, D2 Multi-Regime, on my code, which the adjudicator chose over the coders' (§C.4.5), and the further occupants rest on my coding. The paper's claims therefore rest on the firms' documents (main text Table 1) and the sources read at the source (main text Table 2), not on the cell. An objection that rests on the redefinition of disruption by Christensen, Raynor, and McDonald (2015) is answered in Appendix J §J.8.

# Appendix D: Reading the Sources (Questions, Records, and the Challenge Set)

This appendix records how the primary sources behind §3.1 to §3.3 and Table 2 were read: the questions put to them and when each was fixed (§D.1), the 23 Post-AI catalog entries (§D.2), the challenge set of the nearest works outside the catalog (§D.3), and the classic sources that Sections 1 and 2 cite by page (§D.4). Page numbers are the printed pages of the edition named unless a table says otherwise. Values are reported as recorded; no row was changed after the counts in the body were taken.

## D.1 The reading questions and when they were fixed

Table D.1. The four reading questions

| Body (Table 2) | Record | Question | Fixed when | Answered by |
| --- | --- | --- | --- | --- |
| **R1** | Q0 | Does the source distinguish a model (or core technology) made or held in-house from one obtained from another party? | Added after the result branches below were fixed | Author |
| **R2** | A2 | Does it place the value-creating capability at the level of the firm's organization or architecture, rather than in individuals or institutional rules? | In the reading instructions, before the reading began | Author |
| **R3** | A3 | Does it say that this capability remains value-creating when the model underneath improves, diffuses, or is replaced? | In the reading instructions, before the reading began | Author |
| **R4** | L | Does it use the distinction to name a kind of innovation? | Put to the challenge set and the classic sources as written; applied to the Post-AI entries when the readings were tabulated, from the passages already recorded | Author, from the passages recorded (Post-AI entries) and from what each work classifies (challenge set) |

R2 and R3 restate two conditions that the September 2026 manuscript attached to a candidate firm-level capability (now Appendix H §H.3); the reading instructions quoted them before any Post-AI source was opened. The result branches, fixed in writing before the readings were finished (after the full text of one entry and parts of three others had been read), were: (1) no read source states R2 and R3 together and none states R3; (2) R3 is stated only in regulatory or practitioner documents; (3) at least one academic framework states both, in which case it is named as a counterexample in the body; (4) some sources could not be read, in which case they are named and kept in the count. Branches 1 and 4 applied.

The count in the record uses a range of 25: the 23 Post-AI entries and two platform theories added as the closest pre-AI comparison (Platform Strategy, T044; Platform Leadership, T129). Of the 25, 18 were read beyond an abstract or a publisher's description and 7 were not (T131, T132, T133, T176, T178, T044, T129). No read source states R2 explicitly, none states R3, and none states both. The body reports the 23 Post-AI entries only (18 read, 5 not).

Two checks on the method. First, the questions can register a source that states the condition: my reading took one working paper outside the catalog to state R3 (Hydari and Muzaffar 2026a, Table D.3). Second, the quoted fragments in the reading record were matched by machine against the source PDFs: 82 of 87 fragments were found verbatim; the other five are two phrases of the manuscript itself copied into the record, one sentence broken by a footnote number (checked by eye), one passage from an HTML source (checked against an archived copy and the live page), and one document title.

## D.2 The 23 Post-AI entries

Kinds of reading: full text (read to the end); sections (named pages read in order); keyword search (the full text searched with a fixed list of terms and every passage hit read, without reading page by page); abstract or description only. The keyword list (41 terms) covers competitive advantage, moat, differentiation, commodity, substitution, switching, vendor, lock-in, proprietary, in-house, own model, third party, downstream provider or developer, application developer, value chain, value capture, appropriability, defensibility, wrapper, business model, start-up, market position, building on top of, reliance or dependence on, model provider, supplier, outsourcing, and procurement.

Table D.2. Readings of the Post-AI entries

| Entry | Source | Kind of reading and pages | R1 · R2 · R3 · R4 | Closest passage |
| --- | --- | --- | --- | --- |
| **T143 AI Ethics & Governance** | Regulation (EU) 2024/1689 (OJ L, 12.7.2024); also Floridi et al. 2018; Jobin, Ienca, and Vayena 2019 | Sections: keyword search of the full text with spacing errors removed, and pp. 26–29, 50, 67–68, 84–85; the other two documents by keyword search | yes · partly · no · no | Art. 3(68), p. 50: a downstream provider integrates an AI model "regardless of whether the AI model is provided by themselves and vertically integrated or provided by another entity based on contractual relations" |
| **T155 AI Ethics Framework** | High-Level Expert Group on AI 2019; NIST 2019 | Keyword search with hit passages | yes (procurement) · no · no · no | HLEG printed p. 17 (PDF p. 19): a testing and |

| Entry | Source | Kind of reading and pages | R1 · R2 · R3 · R4 | Closest passage |
| --- | --- | --- | --- | --- |
| | | | | documentation requirement "should also apply to AI systems that were not developed in-house but acquired elsewhere"; printed p. 24: the assessment list addresses developers and deployers of AI systems "whether self-developed or acquired from third parties" |
| **T158 AI Governance** | COM(2021) 206 final; OECD/LEGAL/0449 (2024 consolidated text) | Art. 14 in full and keyword search | yes (cooperation) · no · no · no | Recital 60 (printed p. 33, PDF p. 35): third parties supplying pre-trained models "should cooperate, as appropriate" with providers |
| **T161 LLM Foundation Models** | Bommasani et al. 2021 | Sections: pp. 5–12, 149–161 and keyword search of pp. 13–148 | yes · partly · no · no | p. 151: "who owns data and models" as a determinant of economic impact; p. 7: application developers who rely on foundation models |
| **T157 Responsible AI** | Microsoft 2018, The Future Computed; | Keyword search of the full text | yes · partly · no · no | Microsoft PDF p. 46: the supplier makes |

| Entry | Source | Kind of reading and pages | R1 · R2 · R3 · R4 | Closest passage |
| --- | --- | --- | --- | --- |
| | Google 2018, AI Principles | | | its AI services available to developers who build their own products |
| **T156 Algorithmic Fairness** | Barocas, Hardt, and Narayanan, Fairness and Machine Learning (open book) | Keyword search with hit passages | yes (responsibility) · no · no · no | Printed p. 162 (PDF p. 172): the decision maker's software is usually built by outside firms; liability rests with the employer |
| **T162 Generative AI Applications** | Feuerriegel et al. 2024, Business & Information Systems Engineering 66(1) | Sections: pp. 119–121 and keyword search | partly · partly · no · no | p. 120: the economic implications of open versus closed models posed as a research question; p. 121: hosted on-premise or rented |
| **T160 AI Business Model Innovation** | Reim et al. 2020, AI 1(2): 180–191 | Full text, 12 pp. | partly · partly · no · no | pp. 185, 188: first developer versus first follower as a technology sourcing choice |
| **T165 AI Agents** | Anthropic 2024, Building effective agents (archived copy of 20 December 2024) | Keyword search | partly · partly · no · no | Advice to developers who build on a model; closest section "Workflow: Routing" |
| **T170 Generative AI Strategy** | McKinsey & Company 2023 (June report) | Sections: printed pp. 26–31, 46–52 and keyword search | partly · partly · no · no | Printed p. 30: use cases built on an off-the-shelf foundation model |

| Entry | Source | Kind of reading and pages | R1 · R2 · R3 · R4 | Closest passage |
| --- | --- | --- | --- | --- |
| **T168 LLM Evaluation** | Liang et al. 2023 | Keyword search and abstract | partly · no · no · no | p. 78: start-ups deploying systems with language models as their foundation |
| **T134 AI Literacy for Leaders** | Long and Magerko 2020 | Keyword search with hit passages | no · no · no · no | Literacy defined as an individual's competencies (p. 2); firms not mentioned |
| **T159 AI Safety** | Amodei et al. 2016; Hadfield-Menell et al. 2016 | Keyword search | no · no · no · no | — |
| **T163 Prompt Engineering** | Liu et al. 2021 | Keyword search | no · no · no · no | — |
| **T164 RAG (Retrieval-Augmented Generation)** | Lewis et al. 2020 | Keyword search | no · no · no · no | — |
| **T166 Multi-Agent Systems** | Wooldridge and Jennings 1995 | Full text (September 2026 source record); keyword search | no · no · no · no | — |
| **T167 LLM Fine-tuning** | Ouyang et al. 2022 | Keyword search | no · no · no · no | — |
| **T169 AI Content Generation** | Cao et al. 2023 | Keyword search | no · no · no · no | p. 29: content generation depends on the choice of foundation model (technical sense) |
| **T131 AI-Augmented Decision Making** | Davenport 2018 (book) | Publisher's description only | — · — · — · — | Not counted as read |
| **T132 Human-AI Teaming** | McNeese et al. 2018 | Abstract only (paywalled) | — · — · — · — | Not counted as read |

| Entry | Source | Kind of reading and pages | R1 · R2 · R3 · R4 | Closest passage |
| --- | --- | --- | --- | --- |
| **T133 AI Change Management** | Fountaine et al. 2019 | First paragraph only (paywalled) | — · — · — · — | Not counted as read |
| **T176 AI-Powered Product Development** | Cooper 2024 | Abstract only (publisher's page blocked automated access) | — · — · — · — | Not counted as read |
| **T178 AI-Powered Customer Experience** | Hoyer et al. 2020 | Abstract only (paywalled) | — · — · — · — | Not counted as read |

Note. Counts as in §3.2: 18 read (full text 2: T160, T166; sections 4: T143, T161, T162, T170; open book by keyword search 1: T156; keyword search 11: T134, T155, T157, T158, T159, T163, T164, T165, T167, T168, T169); R1 yes 6 and partly 5 (11 of 18); R2 stated 0 and partly 7; R3 stated 0; R4 0 of 18. For T143, T157, T161, and T170, R2 is partly because a sentence naming the supply structure, or a use case, can be read as placing capability in the firm. Keyword search is not page-by-page reading; a "no" in those rows means that no passage hit by the terms states the condition.

## D.3 The challenge set: the nearest works outside the catalog

Because the catalog is stratified rather than exhaustive, a reader may object that the works that name capability locus as a kind of innovation lie outside it. The same four questions were put to the nearest works outside the catalog found in a targeted search. Of the eleven works below, six were read, one in full, two in the relevant sections, and three by keyword search with the pages of their closest passages; three were available only as abstracts or publisher descriptions, and two could not be obtained before submission.

Table D.3. Challenge set

| Work | What it classifies or explains | Kind of reading and pages | R1 · R2 · R3 · R4 | Closest passage |
| --- | --- | --- | --- | --- |
| **Jacobides, Brusoni, and Candelon 2021, Strategy Science 6(4) (accepted manuscript)** | Firms and stack layers in the AI ecosystem: whether a firm buys, makes, or mixes its AI, and whether it uses or sells it (five kinds of firm) | Accepted-manuscript pp. 8–10, 30–31 and keyword hits | yes · partly · no · no | p. 8: three ways of covering AI production needs, purchase, in-house production, or mixed supply |
| **Krakowski, Luger, and Raisch 2023,** | Resources and their complements: AI as an easily imitated | pp. 1425–1427; theory and | no · partly · partly · no | p. 1427: human cognitive capabilities as new |

| Work | What it classifies or explains | Kind of reading and pages | R1 · R2 · R3 · R4 | Closest passage |
| --- | --- | --- | --- | --- |
| **Strategic Management Journal 44(6)** | resource, human capabilities as the source of persistent advantage | discussion sections not read | | persistent sources of advantage |
| **Azoulay, Krieger, and Nagaraj 2024, NBER chapter c15002** | Stack layers and firm positions in generative-AI markets, through appropriability and complementary assets | Abstract and keyword hits; printed pp. 1, 3, 5 | yes · partly · partly · no | pp. 3, 5: new entrants expected to stay in the application layer above models that incumbents control |
| **Hydari and Muzaffar 2026a, arXiv 2605.17812 (positive control)** | The strategic position of vertical AI firms: which parts of the bundle to hold inside | Keyword hits; p. 6 | partly · partly · yes · no | p. 6: where appropriability is weak, complementary-asset ownership becomes the dominant source of durable value capture |
| **Teece 2018, Research Policy 47(8) (accepted manuscript; page numbers of that version)** | Who profits from innovation: appropriability regimes, complementary assets, standards, timing; classifies technologies, complements, platforms, and layers of competition, not kinds of innovation | Keyword hits in the accepted manuscript; pp. 10–11, 16, 20, 26, 39 | yes · yes, with qualification · partly · no | pp. 20, 26: the bottleneck asset can change over time; p. 39: firms receiving the same operating system compete their profits away |
| **McKinsey & Company 2023, CIO and CTO guide (July)** | Firms' modes of adoption: taking, shaping, or making models | Full text online (no copy retained) | yes · partly · not established · no | Practitioner guide; not the catalog's representative source for T170 |
| **Hydari and Muzaffar 2026b, arXiv 2605.23179** | Accountability assets in information-systems research | Abstract only | — · — · — · — | Not counted as read |
| **Kemp 2024,** | Firm-specific | Abstract only | — · — · — · — | Not counted as |

| Work | What it classifies or explains | Kind of reading and pages | R1 · R2 · R3 · R4 | Closest passage |
| --- | --- | --- | --- | --- |
| **Academy of Management Review 49(3)** | capability to situate AI (abstract level) | | | read |
| **Barney and Reeves 2024, Harvard Business Review** | Generative AI as an amplifier of firm-specific resources (description level) | Publisher's description only | — · — · — · — | Not counted as read |
| **Teece 1986, Research Policy 15(6)** | Profiting from innovation (original statement) | Not obtained; read through the 2018 restatement | — · — · — · — | Not counted as read |
| **Gawer and Cusumano 2014, Journal of Product Innovation Management 31(3)** | Platforms and complementors (abstract level) | Not obtained (repository rate-limited) | — · — · — · — | Not counted as read |

Among the six read, the distinction between a model made and a model obtained is drawn by Jacobides, Brusoni, and Candelon (2021) and by Azoulay, Krieger, and Nagaraj (2024), in part by Hydari and Muzaffar (2026a), and in the restated profiting-from-innovation framework by Teece (2018) for firms and their returns; Krakowski, Luger, and Raisch (2023) treat AI as an easily imitated resource and locate durable advantage in human capabilities that complement it. What these works classify is firms, stack layers, resources, kinds of complementary asset, the breadth of a technology, or a firm's strategic position. None of the six uses the distinction to name a kind of innovation (R4 = 0 of 6). The one work that states R3 (the positive control) classifies the strategic positions of firms, not kinds of innovation. The result is not extended to the five works not read.

## D.4 Classic sources cited by page in Sections 1 and 2

Table D.4. Classic sources

| Source | Catalog | Pages read (date) | What it classifies | Closest passage |
| --- | --- | --- | --- | --- |
| **Cohen and Levinthal 1990, Administrative Science Quarterly 35(1)** | T030 | pp. 128, 133, 135, 136, 140, 141 (19 November 2026) and p. 138 (22 November 2026) | A firm's capacity to recognize, assimilate, and apply outside knowledge; classifies sources and fields of outside knowledge, not kinds of innovation (R1 yes; | p. 135: a critical part of absorptive capacity for some kinds of information is firm-specific and cannot be bought and quickly |

| Source | Catalog | Pages read (date) | What it classifies | Closest passage |
| --- | --- | --- | --- | --- |
| | | | R2 partly; R3 partly, and closer to the opposite when the technological basis changes, p. 138; R4 no) | integrated |
| **Teece 2018** | — | See Table D.3 | — | — |
| **Tushman and Anderson 1986, Administrative Science Quarterly 31(3)** | T007, T008 | pp. 441, 442, 453 (20 November 2026) | Technological change by its effect on the competence of existing firms in an industry (p. 442) | p. 453: the same aircraft advances were competence enhancing for the air carriers but not for the aircraft manufacturers |
| **von Hippel 1988, The Sources of Innovation, chapter 1** | — (not in the catalog) | pp. 3–8 (20 November 2026, of the chapter posted on the author's MIT page by courtesy of the publisher) | The firms and individuals behind a given innovation by how they benefit from it (users, manufacturers, suppliers of components or materials); the innovator is whoever first develops the innovation to a useful state; the role depends on the innovation (pp. 3–4) | p. 8: firms holding several functional roles within one organization named as a pattern still to be studied |

Not read at the source before submission, and characterized in the body only by their stated criteria as the catalog records them or by a general description: Henderson and Clark 1990 (T005, T006); Christensen 1997 (T001); Garcia and Calantone 2002 (abstract read); Teece 1986; Teece, Pisano, and Shuen 1997 (T028); Prahalad and Hamel 1990 (T029); Chesbrough 2003 (Open Innovation, T065); Parker, Van Alstyne, and Choudary 2016 (T044); Gawer and Cusumano 2002 and 2014 (T129). The body's statements about them are limited to "within what I have read" or "as my catalog records them" (Sections 1 and 2); Table 3 of the body gives the depth of reading for each typology it tests.

# Appendix E: Company Mapping Rationales (N = 30)

This appendix provides the dimensional coding rationale for each of the thirty ventures mapped in Section 4. Entries follow a uniform structure: company name, sector, key coding cells, narrative rationale with public evidence, and the resulting (Novelty, Usefulness) scores and quadrant. Codings are contestable; recoding proposals based on publicly available evidence are welcome.

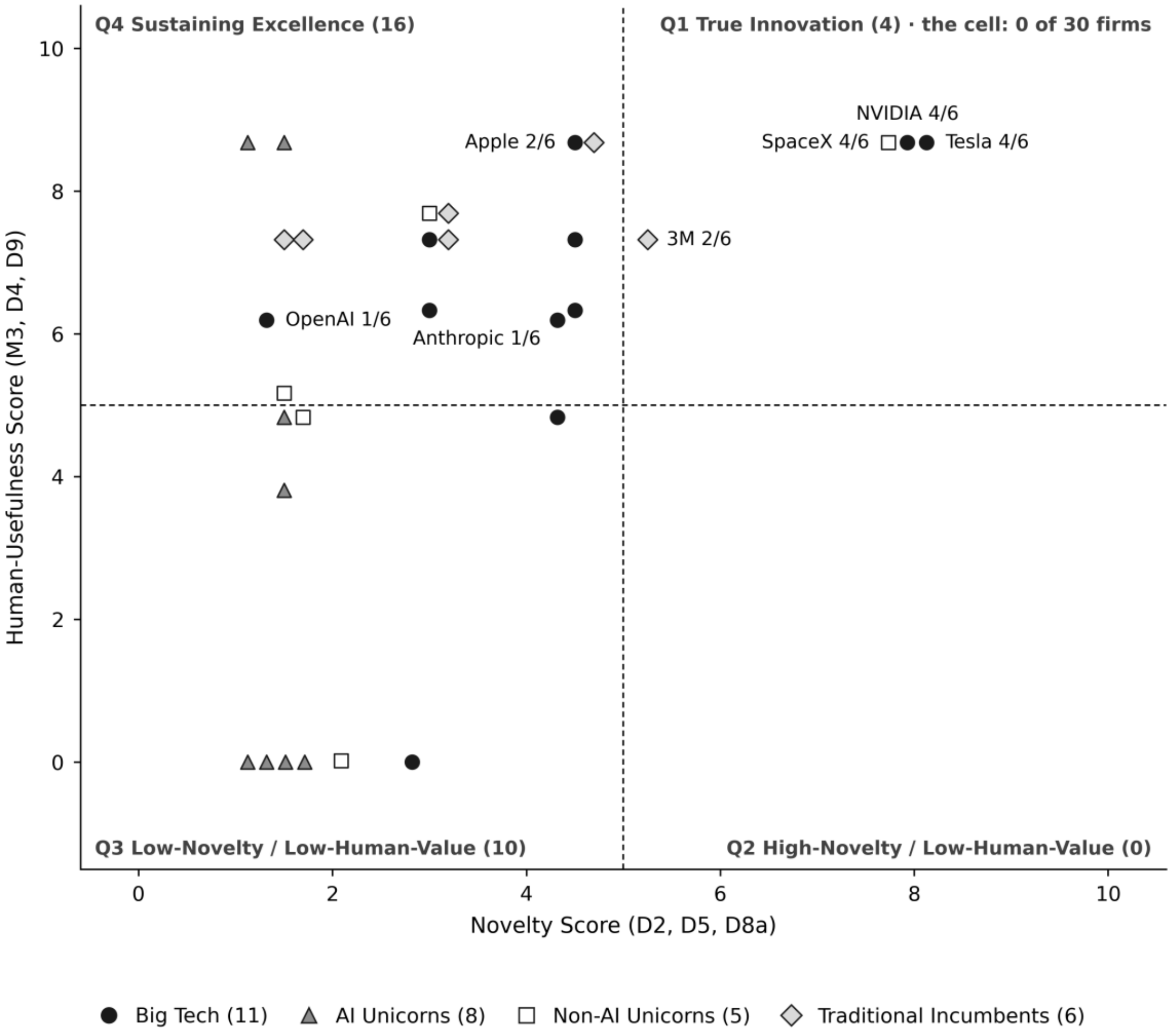

*Figure E.0. Thirty Prominent Firms on the Updated Satell Matrix. Scatter of the 30 firms at their (Novelty, Human-Usefulness) scores; marker shape and fill give the sector (Big Tech 11, AI Unicorns 8, Non-AI Unicorns 5, Traditional Incumbents 6). Labels give the number of the six faces of the cell (§E.5) that each named firm carries: NVIDIA, Tesla, and SpaceX 4/6 (M1 Post-AI and M3 Deep Human-Centric missing), Apple and 3M 2/6, and OpenAI and Anthropic 1/6 each (M1 Post-AI; both in Q4 with Partial Human-Centric M3). No firm carries three faces, so the distribution runs 4/6, then 3/6 (zero), then 2/6, and no firm carries all six faces under the author's codes (0 of 30; SpaceX boundary case, §E.6.4 and §E.8). Firms with identical scores are set side by side, by less than one scale unit and never across a quadrant boundary.*

| Sector | Q1 True Innovation (4) | Q2 High-Novelty / Low-Human-Value (0) | Q3 Low-Novelty / Low-Human-Value (10) | Q4 Sustaining Excellence (16) |
| --- | --- | --- | --- | --- |
| **Big Tech (11)** | **2**<br>NVIDIA, Tesla | **0** | **2**<br>Alphabet/Google, Meta | **7**<br>Samsung Electronics, LG Electronics, Apple, Microsoft, Amazon, OpenAI†, Anthropic† |
| **AI Unicorns (8)** | **0** | **0** | **6**<br>Databricks, Perplexity†, Cursor†, Character.AI†, Scale AI, xAI† | **2**<br>Hugging Face†, Mistral† |
| **Non-AI Unicorns (5)** | **1**<br>SpaceX | **0** | **2**<br>Stripe, ByteDance | **2**<br>Figma, Canva |
| **Traditional Incumbents (6)** | **1**<br>3M | **0** | **0** | **5**<br>POSCO, Hyundai Motor, ExxonMobil, Saudi Aramco, Boeing |

*Figure E.1. 30 Firms: Sector × Quadrant Distribution. Rows: the four sectors (Big Tech 11, AI Unicorns 8, Non-AI Unicorns 5, Traditional Incumbents 6); columns: the four quadrants (Q1 True Innovation 4, Q2 High-Novelty / Low-Human-Value 0, Q3 Low-Novelty / Low-Human-Value 10, Q4 Sustaining Excellence 16). Each cell gives its firm count and the firms; † marks a Post-AI firm (M1), and shading darkens with the count. The four Q1 firms (NVIDIA, Tesla, SpaceX, 3M) are all Pre-AI or Transitional, none Post-AI, so no firm carries all six faces of the cell under the author's codes (0 of 30); Q4 includes OpenAI and Anthropic (Partial Human-Centric M3; one of the six faces each). The figure complements Figure E.0 (scatter plot) by giving the sector-level pattern at a glance.*

## E.1 Big Tech (n = 11)

### Samsung Electronics (Q4 Sustaining Excellence; N=4.50, U=7.32; M1=Pre-AI)

*Sector: BigTech · Country: KR*
Samsung operates a Cardinality 3+ portfolio (memory + foundry + displays + consumer electronics + mobile) with semiconductor and display manufacturing grounded in Embodied-cognition process engineering (D3 = Embodied, D8a = C1). The capability region codes Immune because semiconductor fabrication depends on physical-materials expertise that LLMs cannot substitute. The strong override capacity (D9 = Strong) reflects Samsung's state-backed technology-sovereignty posture. M2 codes Mixed (foundry R&D is Euclidean-Escape; consumer electronics is Euclidean-Bound). The AI-era Novelty score is modest (N = 4.50) because Samsung's structural innovation logic pre-dates the LLM inflection and engages no Euclidean-escape axis directly. Usefulness is high (7.32) through the combination of Immune + Strong Override + Instrumental M3. Samsung exemplifies Q4 sustaining excellence: genuinely useful, historically ratified, but not structurally novel in the AI-era sense.

### LG Electronics (Q4; N=3.00, U=6.33; M1=Pre-AI)

Similar to Samsung at a smaller scale, with narrower Cardinality (gas/displays/auto parts = 2) and Moderate Override. Earns Q4 through Immune D4 on display-hardware moat and long-history Useful M3 ratification.

### NVIDIA (Q1 True Innovation; N=7.93, U=8.68; M1=Transitional)

*Sector: BigTech · Country: US*
NVIDIA shares the corpus's highest Novelty score (7.93) with Tesla and SpaceX through three reinforcing factors. (a) D2 is Manifold-Crossing, read from the annual report current at the coding date: its data-center offerings "feature extreme co-design where the infrastructure's chips, networking, systems, software, and algorithms are holistically architected and optimized to maximize performance and scale", so that "Hundreds of thousands of GPUs can be interconnected to function as a single giant computer" (NVIDIA Corporation 2026, p. 4), and "While our approach starts with powerful chips, what makes it a full-stack computing platform is our large body of software" (p. 6). The co-designed system is one object defined jointly across hardware and software engineering and contained in neither; reading it as the product structure of Appendix F §F.2 is the present paper's analysis. The report gives no ground for a second, Convex-Hull form, so the entry codes Manifold-Crossing rather than the Multi-Regime of earlier versions (source correction of 2026-09-25, recorded in the deposited correction record). (b) Cardinality 3+ integration of hardware + software + developer ecosystem + cloud partners + scientific-computing libraries; (c) Cross-cutting C-Dimension profile covering C2 (metacognitive calibration via developer tooling) and C-dimension-enabling architectures. Immune status follows from the hardware-infrastructure moat: NVIDIA's position as the AI-era production substrate is not LLM-replicable. Strong Override reflects the market-dominance moat against Intel and AMD. M3 codes Partial Human-Centric because the infrastructure enables scientific and medical applications whose Deep-Human-Centric orientation NVIDIA enables rather than directly claims. Q1 position is robust across sensitivity analyses.

### Apple (Q4; N=4.50, U=8.68; M1=Pre-AI)

Cardinality 3+ (HW + OS + App Store + Services + Silicon) with Immune D4 through vertical integration and Embodied UX (D8a = C1). Strong Override on own-silicon independence. Novelty falls short of Q1 threshold because Apple's architecture, while deeply integrated, does not engage Euclidean-escape in Pillar 5's sense. Usefulness is among the highest in the corpus.

### Tesla (Q1; N=7.93, U=8.68; M1=Transitional)

*Sector: BigTech · Country: US*
Tesla's Q1 position derives from Manifold-Crossing integration across automotive-AI + battery chemistry + manufacturing + energy-storage grid + mapping. The D2 code rests on the annual report current at the coding date: "Every Tesla vehicle delivered today is designed for autonomy", the company states that it uses vision-based systems to "train our artificial neural networks, which are accelerated by our own in-house, custom designed inference chips" (Tesla, Inc. 2026, p. 3), and "We leverage many of the component-level technologies from our vehicles in our energy storage products" (p. 4). The vehicle is one designed object joining trained driving software, in-house silicon and the electric powertrain, and the battery technologies it carries reappear in the grid products; reading that joint object as the product structure of Appendix F §F.2 is the present paper's analysis. Cardinality 3+ is robust across all documented product lines.

C3 Temporal engagement reflects Tesla's long-horizon planetary-energy-transition framing, which is not ornamental to the product strategy but integral to the battery and grid programs. Immune through vertical manufacturing, Strong Override through direct-sale infrastructure. M3 Partial Human-Centric captures the climate-response framing without overclaiming Deep. Transitional M1 places Tesla at the AI-era boundary; a Post-AI successor operating at the same profile would meet five of the six faces of the cell, missing only a Deep Human-Centric M3, and would enter the cell under the lenient M3 reading.

### Alphabet/Google (Q3 Low-Novelty / Low-Human-Value; N=4.32, U=4.83; M1=Pre-AI)

*Sector: BigTech · Country: US*
Alphabet sits just below both thresholds in Q3. Cardinality 3+ (Search + YouTube + Android + Cloud + Gemini) lifts Novelty to 4.32, but D2 codes Convex-Hull Bound and no C-Dimension is coded. Usefulness falls just below threshold (4.83) because the aggregate M3 codes Instrumental under the revenue-weighting convention (advertising and search as dominant revenue sources), D4 codes Vulnerable (Gemini's competitive position is contested), and D9 codes Moderate. A shift of M3 toward Partial or Deep Human-Centric, for example through an AI-safety program integrated at firm-architecture level, would lift Usefulness above the threshold (Q4); reaching Q1 would also require a coded C-Dimension or an escape-level D2.

### Microsoft (Q4; N=4.50, U=6.33; M1=Pre-AI)

Immune D4 through enterprise-SW moat (Office, Azure, Teams are not LLM-replicable at firm scale). Cardinality 3+ with Moderate Override. Novelty below Q1 threshold because Microsoft's structural position is incremental augmentation rather than Euclidean-escape. Q4 sustaining excellence.

### Meta (Q3 Low-Novelty / Low-Human-Value; N=2.82, U=0.00; M1=Pre-AI)

*Sector: BigTech · Country: US*
Meta codes Susceptible (social-feed AI is LLM-replicable), Weak Override (platform-dependence on app-store gatekeepers), and Trend-Driven M3 (the Metaverse → AI pivot exemplifies the trend-chasing the M3 coding is designed to identify). Low Cardinality (2: social + VR). The resulting ($N = 2.82$, $U = 0.00$) places Meta in Q3 despite its large market capitalization. The coding is contestable: a reader could argue Immune D4 via the network-effect moat: but the underlying M3 Trend-Driven assessment and Weak Override on app-distribution infrastructure are well-documented.

### Amazon (Q4; N=3.00, U=7.32; M1=Pre-AI)

Cardinality 3+ (e-commerce + AWS + logistics + devices). Immune D4 via AWS-scale infrastructure, Strong Override. Novelty below threshold because the component capabilities do not individually engage Euclidean-escape. Q4.

### OpenAI (Q4 Sustaining Excellence; N=1.32, U=6.19; M1=Post-AI)

*Sector: BigTech · Country: US*
OpenAI's Q4 coding surprises many readers and merits particular attention. The ChatGPT product, OpenAI's dominant commercial vehicle as of 2025, codes at D1 = Sustaining (LLM deployment within established API-platform paradigm), D2 = Convex-Hull Bound (LLM deployment inside the training distribution; no Euclidean-escape engagement at the commercial-vehicle level), D4 = Vulnerable (every foundation-model lab has replicated the capability within 12–18 months), D5 = 1 (mono-domain language generation), D8a = N/A (no C-Dimension is coded at the commercial-vehicle level), D9 = Moderate (dependence on Microsoft infrastructure offset by foundation-model-laboratory differentiator), M2 = Euclidean-Bound, M3 = Partial Human-Centric (foundation-model stewardship framing under Stewardship-leaning rather than Trend-Driven dominant industry interpretation), and M1 = Post-AI. The aggregate scoring (N = 1.32, U = 6.19) places OpenAI in **Q4 Sustaining Excellence**: above the usefulness threshold on the strength of its Partial Human-Centric M3 and far below the novelty threshold, parallel to but distinct from Anthropic, the Post-AI firm closest to Q1. The coding is a structural measurement, not a commercial verdict; OpenAI's revenue and policy influence are considerable. The proposition the coding supplies is that OpenAI's position under Stein's tripartite definition is **Stewardship-leaning yet distant from the cell**: paradigm-creator M3 convergence with Edison/Berners-Lee precedent (Partial Human-Centric M3) but firm-architecture-level structural distance from residence in the cell (the six faces of §C.6.3: D2 Euclidean-Escape × D5 Cardinality 3+ × D8a C4 Integrative or Cross-cutting × M1 Post-AI × M2 firm-architecture-level Euclidean-escape investment × M3 Deep-Human-Centric: are structurally distinct from the Founder paradigm-creation profile that produced the Post-AI baseline). The proposition is falsifiable: a defensible re-coding of D4 toward Immune, of D5 toward Cardinality 3+, or of M3 toward Deep Human-Centric would shift OpenAI's position relative to both the Q1 boundary and the cell.

### Anthropic (Q4; N=4.32, U=6.19; M1=Post-AI)

*Sector: BigTech · Country: US*
Anthropic is the Post-AI firm closest to Q1 (N = 4.32; Q1 in nine of the 51 configurations of Appendix G §G.3). D2 = Convex-Hull Bound (shared with OpenAI), but D8a = C2 Metacognitive captures the Constitutional-AI self-monitoring architecture. Cardinality 2 (LLM + alignment), D6 = Non-failure (the AI-safety mission), D4 = Vulnerable, D9 = Moderate. M3 = Partial Human-Centric under a strict reading: the safety framing is central but institutional-sovereignty and long-horizon harmony framings are partial rather than complete. A modest Novelty increment, such as a Cardinality 3+ extension that integrated constitutional principles with domain decision-frameworks at firm-architecture level, would move Anthropic into Q1 (N = 5.82); the cell would further require an escape-level D2, an integrative D8a code, Euclidean-Escape investment, and a Deep Human-Centric orientation.

## E.2 AI Unicorns (n = 8)

### Databricks (Q3; N=1.50, U=3.81; M1=Transitional)

Data-platform incumbent. Low Novelty (no Euclidean-escape), moderate Usefulness through enterprise entrenchment. Q3.

### Hugging Face (Q4; N=1.50, U=8.68; M1=Post-AI)

The Q4 placement despite low Novelty reflects the Immune D4 (open-source ecosystem cannot be shut down by any single actor) + Strong Override (open-source provides override capacity) +

Partial Human-Centric (open-source ethic). Hugging Face exemplifies the Q4-entry-via-Usefulness path. By its own documents (Hub documentation read 19 November 2026; SmolLM3 post read 20 November 2026), it serves models shared by its community, routes inference to other providers, and also pre-trains small models of its own (SmolLM3, a 3-billion-parameter model released in July 2025; §E.7).

### Perplexity (Q3; N=1.32, U=0.00; M1=Post-AI)

Coded Cardinality 1, Convex-Hull Bound, Susceptible D4, Weak Override, Trend-Driven M3. By its own documents (read 19 November 2026) the product runs on models from third-party providers and on Sonar, a model Perplexity fine-tuned from Llama 3.1 70B (§E.7). An earlier version of this appendix described the firm as an AI-search wrapper; the description is withdrawn and the codes are reported as given.

### Cursor (Q3; N=1.32, U=0.00; M1=Post-AI)

Coded Cardinality 1, Convex-Hull Bound, Susceptible, Weak Override, Trend-Driven. By its own documents (read 19 November 2026) the product serves frontier models from OpenAI, Anthropic, Google, and others alongside Composer, a model Cursor trained further from an open base (Composer 2 technical report, p. 21). Acquired by SpaceX, announced 14 August 2026 (§E.8).

### Character.AI (Q3; N=1.32, U=0.00; M1=Post-AI)

Same codes as Cursor. Post-trains open models; the base named in its documents (Qwen-Image) is for its image models, and the base of its chat models is not named in the pages read. Filed for Chapter 11 on 12 October 2026, citing legal, regulatory, and operational difficulties (§E.8).

### xAI (Q3; N=1.32, U=0.00; M1=Post-AI)

Same codes as Cursor. Develops its own models (the Grok series) on its own compute. The three firms received identical codes on all thirteen dimensions, and an earlier version of this appendix described them as AI-wrapper ventures with identical structural profiles. The firms' own documents show different arrangements, and the description is withdrawn. Because xAI develops its own models, the rule applied to the other model developers in this corpus (OpenAI: D4 Vulnerable, D9 Moderate on the ground that a foundation-model laboratory differentiates it) would also apply to xAI; under that reading its Usefulness score rises from 0.00 to 2.51 ($U = 4 \times M3 + 3 \times D4 + 3 \times D9$ at the Appendix K coefficients, computed by hand and not re-run through the scoring script) and its quadrant remains Q3. The original codes are kept in the data file; the six-face count does not depend on D4 or D9. Acquired by SpaceX, announced 2 February 2026 (§E.8).

### Scale AI (Q3; N=1.50, U=4.83; M1=Transitional)

Data-labeling plus defense-AI contracting. Moderate Override via defense relationships elevates Usefulness above the four identically coded Post-AI ventures, but Novelty remains low. Q3.

### Mistral (Q4; N=1.32, U=8.68; M1=Post-AI)

*Sector: AIUnicorn · Country: EU*

Mistral earns Q4 through an unusual profile: low Novelty (same LLM-technical profile as US peers) combined with Immune D4 (European AI-sovereignty moat), Strong Override (explicitly positioned as Europe's alternative to US frontier-labs), and Partial Human-Centric M3 (sovereignty framing). The profile is the inverse of Q1-adjacent Anthropic: Mistral is high on Usefulness but low on Novelty, whereas Anthropic is modest on both but closer to threshold on Novelty.

## E.3 Non-AI Unicorns (n = 5)

### SpaceX (Q1; N=7.93, U=8.68; M1=Pre-AI)

*Sector: NonAIUnicorn · Country: US*
SpaceX achieves Q1 through Manifold-Crossing physics/materials/software integration, Cardinality 3+ across launch + Starship + Starlink + propulsion + manufacturing, C3 Temporal long-horizon framing (Mars colonization is integral rather than ornamental), Immune D4 (vertical manufacturing of launch infrastructure is not LLM-substitutable), Strong Override (demonstrated substitution of state launch providers). Pre-AI M1 illustrates that Stein's creativity definition is temporally general; AI-era origin is not required for Q1 status. The D2 code rests on the company's Starship page as archived on 3 June 2026 (SpaceX 2026): Starship is "a fully reusable transportation system designed to carry both crew and cargo to Earth orbit, the Moon, Mars and beyond"; its Mars range depends on tanker flights "to refill the Starship spacecraft in low-Earth orbit prior to departing for Mars"; and its factory is "Sized to be capable of building up to 1,000 Starships per year in order to send enough crew and cargo during Mars transfer windows to build a self-sustaining civilization". The Mars capability is defined on vehicle design, orbital logistics and production rate together and is contained in none of them; reading it as the product structure of Appendix F §F.2 is the present paper's analysis. Since the corpus was fixed, SpaceX has acquired two firms in it, xAI (announced 2 February 2026) and Cursor (announced 14 August 2026). Under the M1 rule SpaceX remains Pre-AI; the faces it would carry under another reading are reported in §E.6.4 and in §C.6.3.

### Stripe (Q3; N=1.50, U=4.83; M1=Pre-AI)

Payment infrastructure. Cardinality 2, Vulnerable D4 (LLM-automated accounting will replicate substantial portions), Moderate Override. Useful but not Novel in AI-era structural sense. Q3.

### Figma (Q4; N=3.00, U=7.69; M1=Pre-AI)

Embodied design UX (D8a = C1). Immune D4 through designer-community moat. Moderate Override, Partial Human-Centric. Q4.

### Canva (Q4; N=1.50, U=5.17; M1=Pre-AI)

Design tooling whose core functions (template generation, image composition) are substantially LLM-replicable: Vulnerable D4, Weak Override. The Partial Human-Centric M3 carries Usefulness just above the threshold (U = 5.17), so Canva sits in Q4 at its lower edge.

### ByteDance (Q3; N=1.50, U=0.02; M1=Transitional)

Recommendation-algorithm attention economy. Susceptible D4, Moderate Override, Trend-Driven M3 (short-video-cycle dynamics). Q3.

## E.4 Traditional Incumbents (n = 6)

### POSCO (Q4; N=3.00, U=7.32; M1=Pre-AI)

Steel and hydrogen-transition materials. Immune D4 through metallurgical R&D, Strong Override via national strategic-industry designation. Q4.

### Hyundai Motor (Q4; N=3.00, U=7.69; M1=Pre-AI)

Multi-Quadrant (internal-combustion transition to EV), Embodied design, Immune D4, C3 Temporal (EV-transition long-horizon planning). Partial Human-Centric via environmental-transition framing. Q4.

### ExxonMobil (Q4; N=1.50, U=7.32; M1=Pre-AI)

*Sector: Incumbent · Country: US*
The Q4 placement deserves comment. ExxonMobil earns high Usefulness under the §C.6.1 scoring through Immune D4 (physical-materials and geological-expertise moat) + Strong Override (state-backed energy-infrastructure sovereignty) + Instrumental M3. The coding does not adjudicate climate policy; it measures structural position under Stein's (1953) tenable-or-useful-or-satisfying requirement as currently operationalized. Readers who wish to adjudicate climate-policy considerations should note that the M3 coding captures the Instrumental framing without elevating to Partial or Deep Human-Centric, which climate-ethical objections would support. The Q4 placement is thus neither endorsement nor critique; it is a structural measurement under the current scoring system.

### Saudi Aramco (Q4; N=1.50, U=7.32; M1=Pre-AI)

Parallel to ExxonMobil in structural position. Same climate-policy caveat applies.

### Boeing (Q4; N=4.50, U=8.68; M1=Pre-AI)

Aerospace manufacturing. Cardinality 3+ (mechanical + materials + software + manufacturing), Immune D4, Strong Override. Novelty below Q1 threshold because no individual dimension engages Euclidean-escape; the Cardinality 3+ score drives the approach to threshold without crossing it. Partial Human-Centric through aviation-safety framing.

### 3M (Q1; N=5.25, U=7.32; M1=Pre-AI)

*Sector: Incumbent · Country: US*
3M's Q1 placement, alongside NVIDIA, Tesla, and SpaceX, may surprise readers accustomed to treating AI-era firms as the Q1 candidates. 3M earns Q1 through Cardinality 3+ materials-science portfolio (adhesives + abrasives + specialty chemicals + medical materials + industrial safety + consumer products), Cross-cutting C-Dimension profile (no single C-dimension dominates), C3 Temporal secondary engagement via the firm's century-scale R&D horizon, Immune D4 through materials-science expertise, Strong Override through national-strategic-supplier status in multiple categories. The Pre-AI M1 disqualifies 3M from residence in the cell but not from Q1 residence. The coding illustrates that Stein's (1953) definition does not privilege recency: an industrial-materials firm operating at the right structural profile satisfies the definition as fully as a contemporary AI-era firm would need to.

## E.5 Six-Face Match Distribution Across the Thirty-Firm Corpus

A reviewer might reasonably worry that the cell (Q1 × Post-AI × firm-architecture × Cardinality 3+ × C-integrative × Deep Human-Centric) is unoccupied at the firm level for tautological reasons: defined narrowly enough that no firm could ever satisfy it. This appendix section addresses that concern by tabulating, for each of the thirty firms, how many of the six faces of the cell are positively engaged. If the cell were tautologically narrow, no firm would come within multiple faces of occupancy; if the cell were empirically meaningful, several firms should sit close while none reaches all six under the rules as fixed, and the external coding test should be able to fill it under unchanged rules at the catalog level. Both are what the data show (§C.6.1 for the catalog; this section for the firms).

**Six faces operationalized.** Per §C.6.1 and §C.6.3 (with notation conventions matching data/company_mapping_30_scored_v10.csv):

- **F1: D2 Euclidean-escape engagement.** Match = Manifold-Crossing or Topology-Shifting or Multi-Regime; partial = Convex-Hull Bound (the boundary regime); non-match = N/A.
- **F2: D5 Pushout cardinality 3+.** Match = 3+; non-match = 1 or 2.
- **F3: D8a integrative cognition.** Match = primary D8a coded C4 Integrative or Cross-cutting (Cross-cutting is the operational realization of C4 Integrative at the firm level, spanning multiple C-classes integratively rather than residing in a single C-class; no firm is coded C4); non-match = primary D8a coded as a single C-class (C1 Embodied / C2 Metacognitive / C3 Temporal) or N/A.
- **F4: M1 Post-AI temporal stratum.** Match = Post-AI; non-match = Pre-AI or Transitional.
- **F5: M2 firm-architecture-level Euclidean-escape investment.** Match = Euclidean-Escape; non-match = Mixed or Euclidean-Bound.
- **F6: M3 Deep-Human-Centric orientation.** Match = Deep Human-Centric; non-match = Partial, Instrumental, Trend-Driven, or N/A. (The lenient reading of §C.6.1 also counts Partial as a match.)

**Headline distribution across N = 30** (strict operationalization; each face is a binary match against the canonical positive level: partial regimes do not count toward the match tally).

| Match count | Firms | n |
|---|---|---|
| **6/6: occupant of the cell** | (none) | **0** |
| **5/6: one face short** | (none) | **0** |
| **4/6: two faces short** | NVIDIA · Tesla · SpaceX | 3 |
| **3/6** | (none) | **0** |
| **2/6** | Apple · 3M | 2 |
| **1/6** | Samsung Electronics · Alphabet/Google · Microsoft · Amazon · OpenAI · Anthropic · Hugging Face · Perplexity · Cursor · Character.AI · Mistral · xAI · Boeing | 13 |
| **0/6** | LG Electronics · Meta · Databricks · Scale AI · Stripe · Figma · Canva · ByteDance · POSCO · Hyundai Motor · | 12 |

| Match count | Firms | n |
| --- | --- | --- |
| | ExxonMobil · Saudi Aramco | |
| **Total** | | **30** |

**Interpretation.** The firm-level result is not a one-face miss: at the firm-architecture level, no firm in the corpus reaches 5/6 either. The closest firms, NVIDIA, Tesla, and SpaceX, match four of six faces, with the same two faces missing in each case: **M1 (Post-AI) and M3 (Deep-Human-Centric).** All three firms occupy Q1 in the (Novelty, Usefulness) plane and engage the Euclidean-escape axes that would, in principle, support residence in the cell; what they lack is the temporal stratum (each is Pre-AI or Transitional in M1) and the explicit Deep-Human-Centric M3 framing. Conversely, the firms that do match M1 = Post-AI (OpenAI, Anthropic, Hugging Face, Mistral, Perplexity, Cursor, Character.AI, xAI: eight in total) all fail at least four other faces: typically the Cardinality (D5), Euclidean-escape (D2), and integrative-cognition (D8a) faces: because their architectures concentrate around a single Transformer-compute regime rather than a Cardinality 3+ Euclidean-escape portfolio. Each Post-AI firm scores at most 1/6 in the strict tally.

**The discontinuity at 4/6.** A noteworthy feature of the distribution is the 3/6 zero-row directly below the 4/6 cluster of three. The three top-ranked firms are not the head of a continuous near-miss distribution: the next firms drop to 2/6 (Apple, 3M) and then to 1/6 (thirteen firms). This is consistent with the structural-gap reading rather than a smooth-distribution coding-artifact reading: the cell is approached from a small distinct cluster, not from a long tail of incrementally-deficient candidates.

**Why this matters for the firm-level result.** The two-face gap between the closest firms and the cell is not a coding artifact. It reflects two structural moves that, on this corpus's evidence and under my codes, no firm had executed at once by the second quarter of 2026:

**(1) The Cardinality 3+ × Cross-cutting C-integrative × Euclidean-escape architecture exists in the corpus** at three firms (NVIDIA, Tesla, SpaceX, three of the four Q1 residents of §E.6.2; the fourth, 3M, has the Cardinality 3+ × Cross-cutting profile without the escape faces), but each operates at Pre-AI or Transitional M1 with non-Deep M3.

**(2) The Post-AI temporal stratum exists in the corpus** at eight firms (OpenAI, Anthropic, Hugging Face, Mistral, Perplexity, Cursor, Character.AI, xAI), but none operates at Cardinality 3+ × Cross-cutting × Deep-Human-Centric simultaneously.

The two clusters did not intersect at the coding date. The firm-level result therefore identifies a forward-looking architectural gap that is structurally specifiable and empirically open, not a tautologically narrow definition. The cell can be entered by either move, and the second move has since begun: SpaceX, one of the three 4/6 firms, announced the acquisition of xAI in February 2026, and Cursor announced in August 2026 that SpaceX had acquired it (§E.8); whether it now carries the Post-AI face is a question of the M1 rule, reported in §E.6.4, and the acquisition preceded the writing of this sentence's earlier version, so it is not reported as a confirmed prediction.

**Robustness to coding marginals.** Several of the 4/6 and 2/6 placements depend on judgment calls at the F1 and F4 boundaries (e.g., the Manifold-Crossing readings of NVIDIA, Tesla, and SpaceX, each grounded in a public document above; Tesla's M1 = Transitional rather than Post-AI; Apple's D2 = N/A despite vertical integration). No firm codes Multi-Regime, so a stricter F1 (Manifold-Crossing/Topology-Shifting only) leaves the 4/6 count at three and no firm reaches 5/6. A stricter F4 needs no recount. M1 codes the temporal position of a firm's dominant commercial architecture (§C.6.1), not its founding date, and the two do not coincide: OpenAI is coded Post-AI on its foundation-model architecture and dates from 2015. Whatever a stricter reading of the timing face is, it can only remove firms from the set that already matches that face, never add one, so every firm's six-face count either holds or falls. A condition that only removes matches cannot fill a cell that is already empty, and the 4/6 count holds at 3 as well, since none of those three carries Post-AI as a positive face under the original tally either. Under a looser F1 that counts Convex-Hull Bound as a half match (it engages the Euclidean-escape boundary regime even without crossing it), nine firms gain half a face (Alphabet, OpenAI, Anthropic, Mistral, Meta, Perplexity, Cursor, Character.AI, and xAI), none rises above 2/6, and no firm reaches 5/6. The empty 5/6 and 6/6 cells are therefore robust to plausible alternative operationalizations of the six-face criteria, and the M3 = Deep Human-Centric face is unmatched by every firm in the corpus under my codes; the external coding test found author–coder agreement on M3 below the .60 criterion on the theory sample and the coders coding Deep more often than I did (§C.6.2; Appendix C §C.4), so this firm-level pattern is reported as conditional on my reading of M3 (Appendix L §L.6.0). (Sensitivity protocol and replication scripts are provided as supplementary materials alongside the dimensional-coding CSV; see Appendix G for parallel sensitivity treatment of the 122-theory catalog.)

**Cross-link.** The catalog result differs from the firm result in one respect and agrees in another. Under the adjudicated external codes one catalog entry, AI Ethics Framework (T155), carries all six faces, and under my revised codebook three do (T143, T155, T158; a fourth, T157, under the lenient M3 reading); all are AI ethics and governance documents (§C.6.1). The near misses fall into the same two groups as the firms: Post-AI frameworks that reach integration only in the governance category, and integrating frameworks that are not Post-AI (the nearest, Social Innovation, T011, and Open Innovation 2.0, T066, carry three faces in both layers, missing D2, D8a, and M1). What the two corpora show together is not convergent emptiness but a single pattern: the six-face conjunction can be coded, it is coded only in documents that govern how AI is built and used, and it is not found in a framework of innovation or in a firm in the corpus (§C.6.3). Figure E.2 charts the per-face structure at both levels.

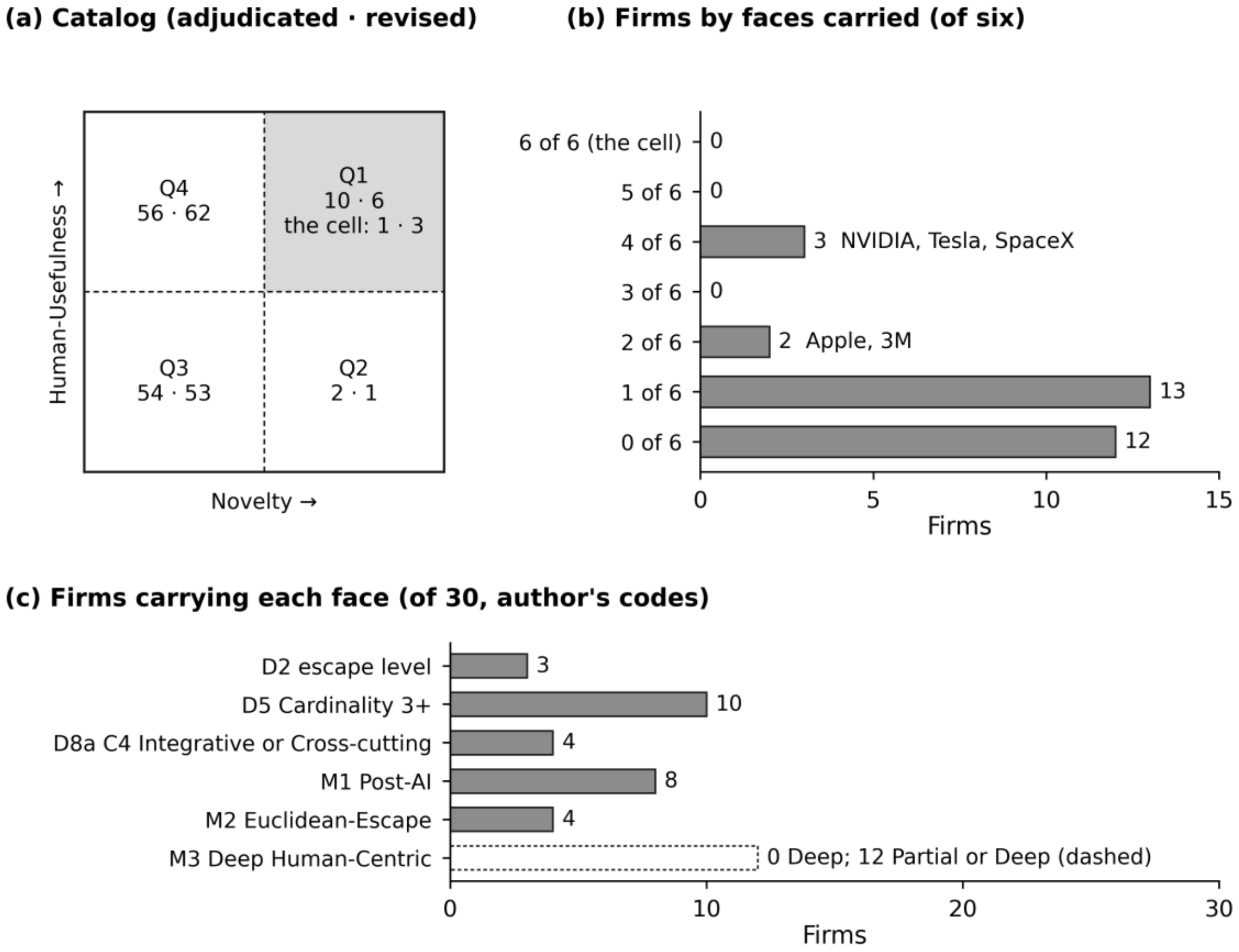

*Figure E.2. The Cell at the Catalog and Firm Levels. (a) Catalog: 122 entries by quadrant under the adjudicated codes and the revised codebook (Q1 = 10 and 6, Q2 = 2 and 1, Q3 = 54 and 53, Q4 = 56 and 62); the cell holds 1 and 3 entries, all AI ethics and governance frameworks. (b) Firms by the number of the six faces they carry under my codes: 4 of 6 = 3 firms (NVIDIA, Tesla, SpaceX, each missing M1 Post-AI and M3 Deep Human-Centric), 3 of 6 = 0, 2 of 6 = 2 (Apple, 3M), 1 of 6 = 13, 0 of 6 = 12; no firm carries five or six. (c) Firms carrying each face (of 30): D2 = 3, D5 = 10, D8a = 4, M1 = 8, M2 = 4, and M3 = 0 under the strict reading (12 under the lenient Partial-or-Deep reading, dashed bar). Every face except strict M3 is carried by some firm, and no firm carries the Post-AI and Cardinality 3+ faces together. (Figure 3 of earlier versions of the main text.)*

## E.6 Applied Cartography: Full Account of the Thirty-Firm Findings

§C.6.1 to §C.6.3 summarize the thirty-firm corpus, its quadrant distribution, and the firm-level result; the full account, with the OpenAI boundary case, follows.

### E.6.1 The Thirty-Firm Corpus

Thirty firms across four sectors (11 Big Tech, 8 AI Unicorns, 5 Non-AI Unicorns, 6 Traditional Incumbents) were coded on the same thirteen dimensions. The corpus was fixed in late 2025 and coded from public documents in the second quarter of 2026; the units are the firms as sampled, and changes of ownership and status since then are listed in §E.8. Firm M1 coding rule: firms are classified by establishment timing of their current core architectural stack, not founding date, Pre-AI (<2018), Transitional (2018–2022), or Post-AI (2022+, decisively dependent on post-2022 foundation-model architecture). Under this rule, the corpus partitions into 8 Post-AI firms (OpenAI, Anthropic, and six of the eight AI Unicorns, whose core architectural stack is decisively post-2022), 5 Transitional firms (NVIDIA, Tesla, Databricks, Scale AI, ByteDance, whose 2018 to 2022 stacks straddle the inflection), and 17 Pre-AI firms (seven Big Tech firms, the six Traditional Incumbents, and four Non-AI Unicorns, whose dominant stacks predate 2018). One sample-composition note: a subset of the corpus comprises firms headquartered in a single non-US economy, which does not affect the firm-level result (none of these firms carries all six faces) but does mean that some Q3/Q4 boundary calls are anchored in that regional context (Section 8). Per-firm coding rationales, sector-by-sector analysis, M1 stack-establishment evidence, and sensitivity checks for all thirty firms are documented in Appendices E and I (Figure E.0 visualizes the applied distribution).

Sampling protocol. The thirty-firm corpus is a purposive cartographic-projection sample, not a representative population sample, following Seawright and Gerring's (2008) case-selection logic for configurational inference. Selection criteria applied in order were: (a) AI-era prominence as of late 2025; (b) sector heterogeneity across the four strata; (c) dimensional discriminability under citation-traceable public disclosure; (d) sector leaders plus boundary cases for adversarial Q-quadrant testing. What the sample can and cannot show: the corpus provides a most-plausible-candidate stress test: the firms most plausibly able to occupy the cell are all coded, and none crosses the six-face threshold (Appendix E §E.5); it does not claim that no firm worldwide occupies the cell. The catalog-level result (one entry in the cell under the adjudicated codes and three under the revised codebook, all AI ethics and governance documents, §C.6.1) supplies independent theory-side evidence. The reasons for selecting these firms are given in Appendix I §I.4.1, and the per-firm rationales in §E.1–§E.4.

### E.6.2 Quadrant Distribution (illustrative focus: Q1 four firms)

The thirty firms distribute as follows. Four occupy Q1 True Innovation: NVIDIA (GPU-to-AI-acceleration architecture, Cardinality 3+), Tesla (electric vehicle, autonomous driving, and energy storage as triadic synthesis), SpaceX (rocket reuse combined with satellite constellation and launch-cost redefinition), and 3M (century-sustained integrative architecture across materials, process, and application domains). No firm occupies Q2. Ten firms occupy Q3: six of the eight AI Unicorns, Meta and Alphabet/Google (the latter just below both thresholds, $N = 4.32$, $U = 4.83$), and two Non-AI Unicorns (ByteDance, Stripe); none of the ten codes LLM-Immune on D4 or a Partial or Deep human-centric M3. Sixteen firms occupy Q4: the Traditional Incumbents other than 3M, seven Big Tech firms, Hugging Face and Mistral, and two Non-AI Unicorns (Figma, Canva). The four Post-AI firms in Q4 (OpenAI, Anthropic, Hugging Face, Mistral) all code a Partial Human-Centric M3, the stewardship orientation that carries their Human-Usefulness above the threshold. OpenAI is treated separately in §E.6.2 and §E.6.3: it illustrates the founder-trajectory pattern, a paradigm-creating research laboratory in its Transitional period that now operates as a steward of the architecture it helped legitimate, and its commercial-vehicle coding (Cardinality 1, Convex-Hull Bound, Vulnerable D4, Partial Human-Centric M3) places it in Q4 with low Novelty ($N = 1.32$, $U = 6.19$). It is parallel to but analytically distinct from Anthropic, the Post-AI firm closest to Q1 ($N = 4.32$, $U = 6.19$). Per-firm identification, thirteen-dimensional coding, sector-wise rationale, and sensitivity checks for all thirty firms are in Appendices E and I.

### E.6.3 OpenAI as a Boundary Case

OpenAI is treated as a boundary case rather than as the basis for a separate trajectory claim. Under the coding rule used here, the organization's current commercial architecture is classified by its dominant post-2022 product and revenue configuration rather than by its earlier research-laboratory trajectory. This distinction matters because paradigm creation and residence in the cell are not identical: a firm may have played a paradigm-creating role at one time and later operate as a sustaining steward of the architecture it helped legitimate (the founder-trajectory pattern is developed in separate companion work). The point is not to evaluate OpenAI as more or less innovative in general, but to show why temporal position, unit of analysis, and firm-architecture control must be coded separately. Under the present coding, the dominant commercial configuration places OpenAI in Q4 ($N = 1.32$, $U = 6.19$; Cardinality 1, Convex-Hull-Bound, Vulnerable D4, Moderate D9, Partial M3; Appendix E). A re-coding check shows that the verdict is not an artifact of these particular calls. Even when OpenAI is generously re-coded on every contestable face (D5 forced to Cardinality 3+, D4 to Immune, D8a to Cross-cutting, D2 to an escape level), it still does not enter the cell, because the M2 face remains Euclidean-Bound and the M3 face Partial rather than Deep-Human-Centric, so the verdict also holds under the lenient M3 reading. The OpenAI verdict is therefore driven by the investment and orientation faces (M2, M3), not by the Cardinality or immunity calls a reader is most likely to contest.

### E.6.4 The Cell at the Firm Level

At the canonical specification none of the eight Post-AI firms crosses the Q1 boundary; Anthropic does so in nine of the 51 configurations of Appendix G, eight of them at the lower novelty threshold of 4, never with more than one of the six faces under the strict M3 reading (two under the lenient reading). The four Q1 residents (NVIDIA, Tesla, SpaceX, 3M) are Transitional or Pre-AI. NVIDIA, Tesla, and SpaceX match four of six faces, each missing M1 Post-AI and M3 Deep Human-Centric; no firm reaches five of six, and the distribution drops from 4/6 to 2/6 (§E.5). Under the lenient Partial-or-Deep reading of M3, NVIDIA, Tesla, and SpaceX reach five of six faces, missing only M1, and no firm carries all six because the Post-AI and Cardinality 3+ faces do not co-occur under my codes.

One boundary case has arisen since the corpus was fixed. SpaceX announced the acquisition of the model developer xAI on 2 February 2026, before the second-quarter coding, and Cursor announced on 14 August 2026 that it had been acquired by SpaceX (§E.8). Under the M1 rule as fixed, SpaceX remains Pre-AI, because its dominant commercial architecture is launch and satellite communication. If it were coded Post-AI after these acquisitions, it would match five of the six faces under the strict reading of M3 and all six under the lenient reading, and the firm-level count would be 0 of 30 under the strict reading and 1 of 30 under the lenient reading. The firm-level result therefore holds under the strict reading, and under the lenient reading it rests on this one coding rule. The case is reported as a boundary, not as a confirmation: the path to the cell it illustrates is not a venture built on supplied models growing into it, but a firm with architecture-level capability bringing a model developer and an application venture inside, and the acquisition preceded the writing of the sentence in §E.5 that describes such a path. Figure E.2 (§E.5) renders the per-face structure.

*See data/company_mapping_30_scored_v10.csv for the full dimensional codings and scores; supplementary materials provide the executed FC-4 protocol and records (Appendix C §C.4) and the §E.5 replication script. Model sourcing by the firms' own documents: §E.7; changes after sampling: §E.8; the Composer 2 episode in full: §E.9.*

## E.7 Model Sourcing by the Firms' Own Documents (read 19 November 2026)

Main text Section 4 and Table 1 summarize this section. The coding instrument does not read a firm's documents for where its models come from: D4 codes the degree to which a language model could perform the firm's core task (Appendix F §F.4), not the source of the firm's models. On 19 November 2026 I read, for the eight Post-AI firms, the company pages, model documentation, and announcements listed below and recorded how the firm describes itself, which innovation words appear on the pages read, and what the documents say about the models behind its products. Hugging Face's own model was added from its SmolLM3 post (posted 8 July 2025), read on 20 November 2026. Quoted phrases are kept short; addresses are given so that each reading can be repeated, and no archived copies were made. Not read: investor presentations, funding press releases, and the CNBC list's description of its selection method.

Table E.7. Eight Post-AI firms: self-description and model sourcing by their own documents

| Firm | Self-description (own pages) | Innovation words on the pages read | Models behind the product, by own documents | Pages read |
| --- | --- | --- | --- | --- |
| **OpenAI** | "an AI research and deployment company" | agent (developer documentation) | Develops its own; model documentation calls the GPT series "our flagship model"; no statement that it serves other companies' models | openai.com/about; developers.openai.com/api/docs/models |
| **Anthropic** | "a public benefit corporation"; "safety at the frontier" | frontier, revolution, agentic | Develops its own ("developed by Anthropic"); also offered through other firms' clouds (Amazon Bedrock, Google Cloud, Microsoft Foundry) | anthropic.com/company; platform.claude.com (models overview) |

| Firm | Self-description (own pages) | Innovation words on the pages read | Models behind the product, by own documents | Pages read |
| --- | --- | --- | --- | --- |
| **Mistral** | "make frontier AI open to all" | frontier, first, AI-native, agent | Develops its own (Mistral Large, Small, Codestral, and others); also makes other firms' open-weight models (from Z.ai and DeepSeek) available on its platform ("develops, or makes available") | mistral.ai/about; docs.mistral.ai (models overview) |
| **Perplexity** | "models built by Perplexity and by leading third-party providers" | agent, platform, frontier | Serves third-party models (the notice dated 25 November 2025 names OpenAI, Anthropic, Google, Microsoft, Amazon, Meta, and xAI; the models page also lists Moonshot, Z.ai, NVIDIA, and DeepSeek models); its own Sonar is fine-tuned from Llama 3.1 70B | perplexity.ai/hub/legal/third-party-models; docs.perplexity.ai |
| **Cursor** | "your coding agent for building ambitious | agent, frontier | Serves frontier models from OpenAI, Anthropic, | cursor.com; cursor.com/docs/models; cursor.com/resources/Composer2.pdf (Composer 2 |

| Firm | Self-description (own pages) | Innovation words on the pages read | Models behind the product, by own documents | Pages read |
| --- | --- | --- | --- | --- |
| | software" | | Google, and others; its own Composer was trained further from an open base (Composer 2 technical report, p. 21: Kimi K2.5 selected among open candidates); the models page also lists a Grok model "Jointly trained by Cursor and SpaceXAI" (three, Grok 4.5, 4.6, and 4.7, when read again on 22 November 2026) | technical report, read 19 November 2026) |
| **Character.AI** | connects people through "interactive entertainment" | none of the listed words on the pages read | Post-trains open models: its image models are post-trained versions of the open Qwen-Image (post of 16 September 2026, which says the same approach is used for chat); the base of its chat models is | character.ai/about; blog.character.ai/cai-image-models |

| Firm | Self-description (own pages) | Innovation words on the pages read | Models behind the product, by own documents | Pages read |
| --- | --- | --- | --- | --- |
| | | | not named | |
| **xAI** | "We build AI to understand the universe" | frontier | Develops its own (Grok series) on its own compute (Colossus); no statement that it serves other companies' models | x.ai/company; docs.x.ai/docs/models |
| **Hugging Face** | "the reference AI platform for open ML" | platform, agent | Serves models shared by its community; routes inference to other providers (Cerebras, Groq, Together AI, Replicate, and others); also pre-trains small models of its own (SmolLM3, 3 billion parameters, July 2025) | huggingface.co/docs/hub; huggingface.co/docs/inference-providers; huggingface.co/blog/smollm3 (20 November 2026) |

Note. "Disruptive" did not appear on the pages read. Model sourcing is recorded as developed, trained further from an open base, or served from other companies, and a firm may do more than one; counts in the main text are floors. The firms' self-descriptions were a column of Table 2 in earlier versions of the main text.

Table E.7b. The CNBC Disruptor 50 list, 2023 to 2026, for the eight Post-AI firms

| Firm | 2023 | 2024 | 2025 | 2026 |
| --- | --- | --- | --- | --- |
| **OpenAI** | 1st | 1st | 2nd | 2nd |
| **Anthropic** | — | 7th | 4th | 1st |
| **Mistral** | — | — | — | 7th |
| **Perplexity** | — | — | 27th | 31st |
| **Cursor (Anysphere)** | — | — | — | 37th |
| **Hugging Face, Character.AI, xAI** | — | — | — | — |

Note. Read from the list articles on cnbc.com dated 9 May 2023, 14 May 2024, 10 June 2025, and 19 May 2026. The 2024 article introduces the list as "upending the classic definition of disruption"; the 2026 article describes the firms as "the most promising venture-backed companies innovating across industries". The list's selection method was not read.

## E.8 Changes After the Corpus Was Fixed

The units of the corpus are the firms as sampled in late 2025 and coded in the second quarter of 2026. Changes of ownership and status since then are listed here and are not used to re-sample or re-code.

Table E.8. Changes in ownership and status after the corpus was fixed

| Date | Event (as stated by the firm) | Kind of event | Source read |
| --- | --- | --- | --- |
| **late 2025** | Corpus of thirty firms fixed (§E.6) | sampling | this paper |
| **2 Feb 2026** | SpaceX announces the acquisition of xAI | acquisition within the corpus | xAI company page and announcement (browser, 19 Nov 2026) |
| **2026 Q2** | Thirty firms coded from public documents | coding | this paper |
| **Apr 2026** | Cursor announces a model-training partnership with SpaceX's AI unit (as described in Cursor's own post) | partnership | Cursor post of 14 Aug 2026 |
| **19 May 2026** | CNBC Disruptor 50, 2026 edition | third-party list | cnbc.com |
| **16 Jun 2026** | Agreement for SpaceX to acquire Anysphere (Cursor) reported | reported agreement (press summary only; the primary announcement was not read) | search summary |
| **14 Aug 2026** | Cursor: "officially been acquired by SpaceX" | acquisition within the corpus | cursor.com post |
| **12 Oct 2026** | Character.AI files for Chapter 11 and begins a court-supervised sale; the firm cites legal, regulatory, and operational difficulties | insolvency proceeding | blog.character.ai |
| **4 Nov 2026** | Bankruptcy court approves bidding procedures | insolvency proceeding | blog.character.ai |
| **19 Nov 2026** | Firms' documents read for Table E.7 | reading | this paper |

Note. The events are of different kinds and are not linked to one another or to model dependence; Character.AI's own stated reasons are legal, regulatory, and operational.

## E.9 The Composer 2 Episode: The Accounts in Full

Main text §1.1 tells the episode and §6.1 reads it. Table E.9 sets the five documents side by side, with the benchmark scores behind the leads that §1.1 and §6.1 report. The episode was read on 21 November 2026, after the corpus was fixed and coded (§E.8); it illustrates the question and is not evidence for the findings (main text §1.4).

Table E.9. One launch and four accounts of what was underneath (Composer 2, March 2026)

| Date | Who | What it says about the base | What it says about the firm's work |
| --- | --- | --- | --- |
| **19 March** | Cursor, launch post (Cursor 2026c) | does not name it | "our first continued pretraining run," then reinforcement learning |
| **19 March** | a user of the product (fynn 2026) | "kimi-k2p5-rl" at the start of the model identifier found in the product's requests, read as Kimi K2.5 | "just Kimi K2.5 with RL" |
| **20 March** | the base model's makers (Kimi.ai 2026) | Kimi K2.5 as "the foundation"; access through a third company's platform under an authorized commercial partnership | integrated through Cursor's continued pretraining and high-compute reinforcement learning |
| **20 March** | a Cursor founder (Sanger 2026) | Kimi K2.5, the strongest base in the firm's perplexity-based evaluations; "a miss" not to have named it in the launch post | continued pretraining and high-compute reinforcement learning, with a third company's inference and sampling tools |
| **26 March (version 2)** | Cursor, technical report (Cursor 2026a) | Kimi K2.5, selected among three candidate base models | two training phases; by its scores the finished model leads the base by 25.3 points on the firm's internal benchmark and by 0.7 to 14.4 points on two public ones |

Note. Posts on X are dated by their time of posting in UTC; the blog post and the report by the dates they carry (the report's first version is dated 25 March). The launch post was read as it stood on 21 November 2026; that it did not name the base at launch rests on the founder's statement. The leads in the last row are my subtractions from Table 1 of the report: CursorBench 61.3 against 36.0; Terminal-Bench 61.7 against 47.3 (Cursor's harness) or 50.8 (reported by the base's makers); SWE-bench Multilingual 73.7 against 65.1 (Cursor's harness) or 73.0 (reported by the base's makers). I read the episode on 21 November 2026, after the labels, readings, and coding reported in Sections 3 to 5 of the main text.

# Appendix F: Detailed Dimensional Specifications (§F.0–§F.13)

This appendix provides the full definition, levels, operational rules, theoretical grounding, illustrative cases, and catalog distributions for each of the nine substantive dimensions (D1–D9) and three meta-dimensions (M1–M3). Appendix C §C.6.1 summarizes the coding positions; the table of positions is Table F.0 below, and the frame of the Updated Satell Matrix is Figure K.0 in Appendix K (Table 1 and Figure 2 of an earlier version of the main text); the pillar crosswalk is Table H.6 in Appendix H. Readers who require the full coder-grade specification for each dimension will find it here; each dimensional entry mirrors the structure of the calibration-phase summary table (Appendix K Table K.3) but with operational detail sufficient for independent re-coding of the 122-theory catalog. Where a level is defined but not used in the catalog, the entry says so.

Table F.0. The coding positions of the map (Table 1 of an earlier version of the main text)

| Position | What it records (levels named in the text) | Role |
| --- | --- | --- |
| **D1 Satell quadrant** | The problem and domain conditions addressed (Sustaining, Disruptive, Multi-Quadrant, and others) | the typology label |
| **D2 Euclidean-escape locus** | Whether the central mechanism requires novelty beyond what a trained model covers (Convex-Hull Bound; escape levels Manifold-Crossing, Topology-Shifting, Multi-Regime) | cell face; Novelty |
| **D3 Cognitive ontological constraint** | The human cognitive capacity the framework engages | |
| **D4 Immunity status** | Whether a language model could perform the core task, not whose model is used (Immune, Vulnerable, Susceptible) | Human-Usefulness |
| **D5 Pushout cardinality** | How many heterogeneous domains are integrated (1, 2, 3+) | cell face; Novelty |
| **D6 Failure definition mode** | Whether success is framed forward or as avoiding failure | |
| **D7 Entity type** | The organizational form presupposed (Hierarchical, Networked, Constellation, Hyperbolic) | |
| **D8a, D8b C-dimension** | The convergence capacity developed, primary and secondary (C4 Integrative, Cross-cutting, and others) | D8a: cell face; Novelty. D8b: description |
| **D9 Override capacity** | Support for overriding dominant AI infrastructures (Strong, Moderate, Weak) | Human-Usefulness |
| **M1 Narrative position** | Relation to the AI transition; for firms, the date of the core stack (Pre-AI, Transitional, Post-AI) | cell face |
| **M2 Investment type** | Whether the implied investment builds capability within trained distributions or beyond them (Euclidean-Bound, Euclidean-Escape); the map reads Euclidean-Escape as capability-building at | cell face (firm architecture) |

| Position | What it records (levels named in the text) | Role |
| --- | --- | --- |
| | the level of firm architecture | |
| **M3 Human-centered orientation** | How far innovation is oriented to human problems, utility, and long-horizon harmony (Deep, Partial, Instrumental, Trend-Driven) | cell face; Human-Usefulness |

Note. The middle column describes what each position records. Definitions, all levels, and operational rules: Appendix F. M2 is derived from other codes for frameworks and coded directly for firms. Novelty and Human-Usefulness are the two composites of §C.6.1. The word locus in D2's name refers to the form of escape, not to capability locus. No position records whose model a framework or firm relies on.

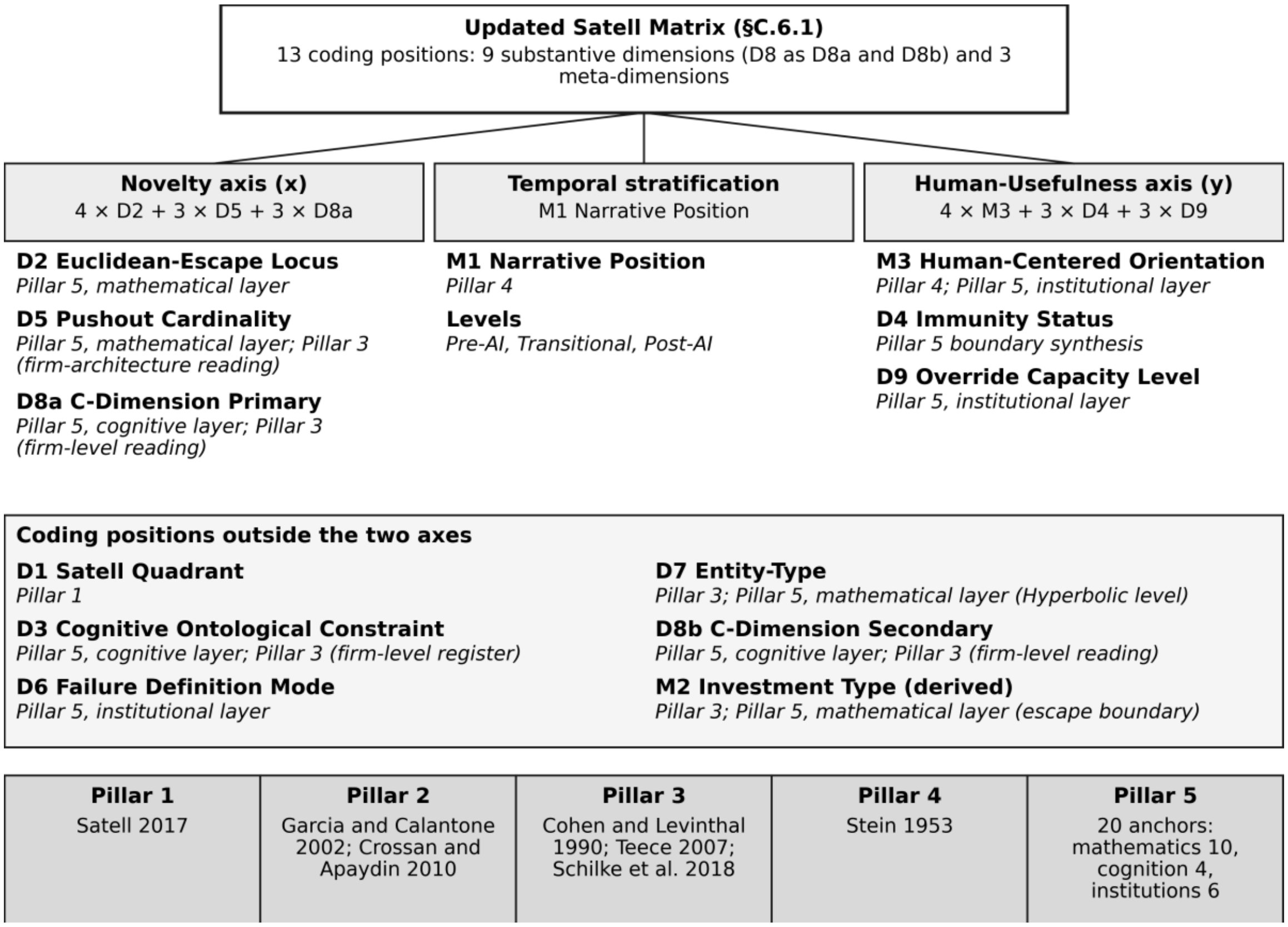

*Figure F.1. The 13-Dimensional Cartographic Framework: Hierarchical Tree. The Updated Satell Matrix (§C.6.1) takes its 13 coding positions from nine substantive dimensions (with D8 split into D8a Primary and D8b Secondary, as Table F.0 specifies) and three meta-dimensions. Novelty axis (left, 4 × D2 + 3 × D5 + 3 × D8a): D2 Euclidean-Escape Locus, D5 Pushout Cardinality, D8a C-Dimension Primary. Temporal stratification (center): M1 Narrative Position (Pre-AI, Transitional, Post-AI). Human-Usefulness axis (right, 4 × M3 + 3 × D4 + 3 × D9): M3 Human-Centered Orientation, D4 Immunity Status, D9 Override Capacity Level. The remaining positions (D1 Satell Quadrant, D3 Cognitive Ontological Constraint, D6 Failure Definition Mode, D7 Entity-Type, D8b C-Dimension Secondary, M2 Investment Type) sit outside the two axes. Each position carries its grounding as stated in the Theoretical grounding line of its section in this appendix: principal sources first, then further contributions with their reading in*

*parentheses. Bottom: the five theoretical pillars (external peer-reviewed sources; Appendix H Table H.6): Pillar 1 Satell 2017; Pillar 2 Garcia and Calantone 2002 and Crossan and Apaydin 2010; Pillar 3 Cohen and Levinthal 1990, Teece 2007, and Schilke et al. 2018; Pillar 4 Stein 1953; Pillar 5 twenty cross-disciplinary anchors (mathematics 10, cognition 4, institutions 6). The removal tests of §F.13 report, position by position, which distinctions depend on each. 1,586 cell codings (122 × 13) result from this structure applied to the catalog.*

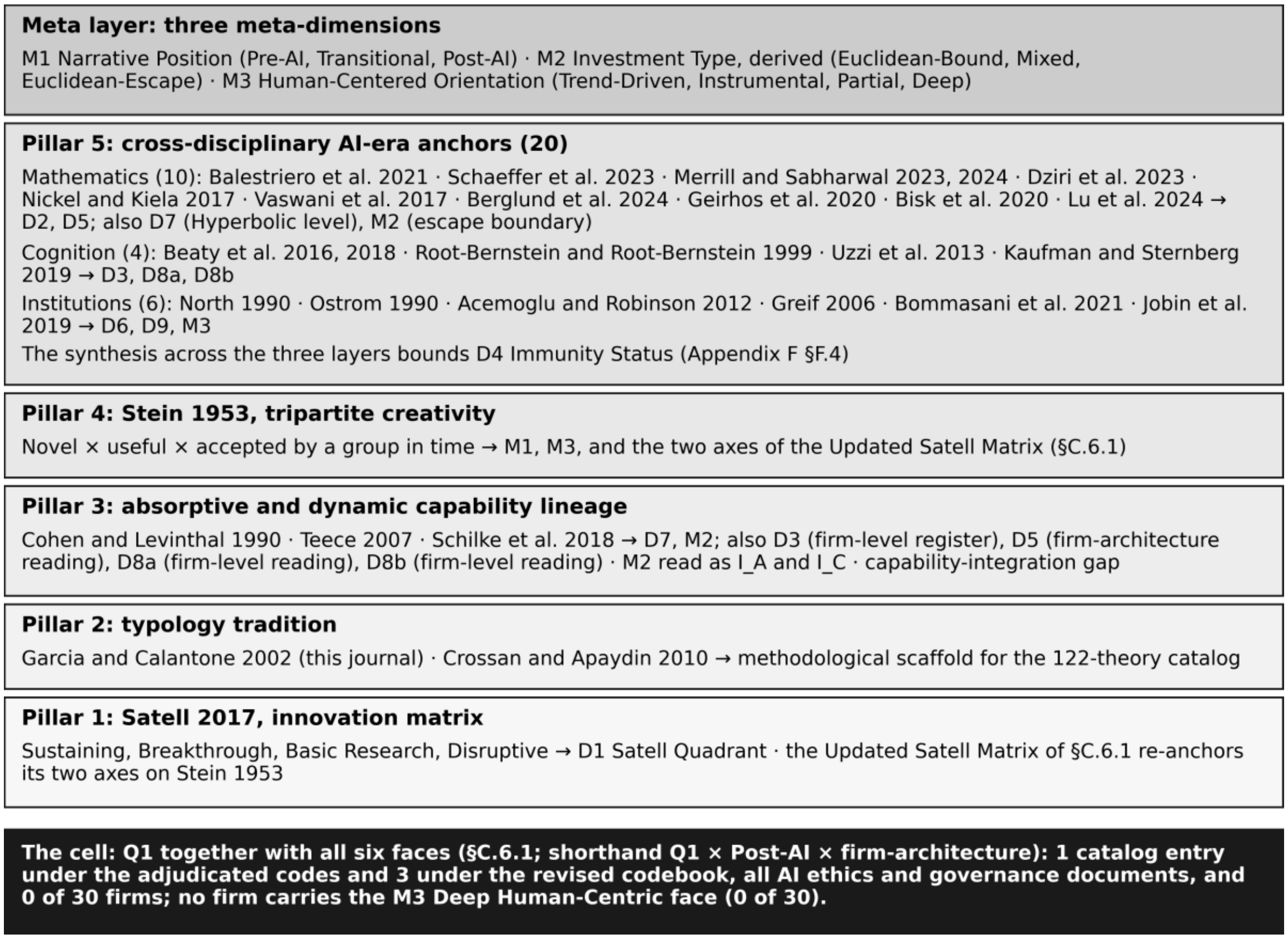

*Figure F.2. The Cartographic Framework: Six-Layer Stack. Top to bottom: the meta layer and the five external pillars, over the result for the cell. Meta layer: M1 Narrative Position (Pre-AI, Transitional, Post-AI) · M2 Investment Type, derived (Euclidean-Bound, Mixed, Euclidean-Escape) · M3 Human-Centered Orientation (Trend-Driven, Instrumental, Partial, Deep). Pillar 5, twenty cross-disciplinary AI-era anchors: mathematics (10) → D2, D5, and also D7's Hyperbolic level and M2's escape boundary; cognition (4) → D3, D8a, D8b; institutions (6) → D6, D9, M3; the synthesis across the three layers bounds D4 (full enumeration in Appendix H §H.5). Pillar 4 Stein (1953): novel × useful × accepted by a group in time → M1, M3, and the two axes of the Updated Satell Matrix (§C.6.1). Pillar 3 absorptive and dynamic capability lineage: Cohen and Levinthal (1990), Teece (2007), and Schilke et al. (2018) → D7 and M2 (read as I_A and I_C), the firm-level readings of D3, D5, and D8, and the capability-integration gap. Pillar 2 typology tradition: Garcia and Calantone (2002, this journal) and Crossan and Apaydin (2010) → methodological scaffold for the 122-theory catalog. Pillar 1 Satell (2017) →*

*D1 Satell Quadrant and the §C.6.1 matrix. Bottom strip: the cell, Q1 True Innovation together with all six faces (§C.6.1; shorthand Q1 × Post-AI × firm-architecture): 1 catalog entry under the adjudicated codes and 3 under the revised codebook, all AI ethics and governance documents, and 0 of 30 firms; no firm carries the M3 Deep Human-Centric face.*

## F.0 The 30-Theory Pilot Mapping

Before the full mapping, the author coded 30 theories (18 from the innovation-type, diffusion, capability, and strategy categories, 8 leadership theories, and 4 AI-era theories) to test the dimension definitions against canonical cases. The pilot was a calibration step, not a reliability test: the author coded it alone, and its codings are deposited (taxonomy_mapping_pilot30.csv) so that the calibration can be inspected. It led to refinements that the final codebook carries:

**(1)** D1: an open "various" code became the restricted Multi-Quadrant level (§F.1).

**(2)** D2: the pilot raised whether theories that could be extended to an AI boundary should be coded; the final rule codes only a theory's central operational claim (§F.2).

**(3)** D5: Cardinality counts the domains a theory explicitly integrates, not the domains it could be extended to (§F.5).

**(4)** D7: the dimension codes architectural compatibility rather than implication (§F.7).

**(5)** D8: the single C-dimension code split into a primary (D8a) and a secondary (D8b) code (§F.8).

The distributions in the rest of this appendix are those of the full 122-entry catalog on both layers of codes (§C.6.2; adjudicated codes · revised codebook where they differ); the pilot's own distributions appear, as a calibration record, in Appendix K Table K.3.

## F.1 Dimension 1: Satell Quadrant

**Definition**. Satell's (2017) two-axis typology positions innovation activities according to problem definition (well-defined versus poorly-defined) and domain definition (well-defined versus poorly-defined), yielding four primary quadrants plus an explicit Multi-Quadrant category for meta-frameworks.

**Levels**: (1) Sustaining [well-defined problem × well-defined domain]; (2) Breakthrough [well-defined problem × poorly-defined domain]; (3) Basic Research [poorly-defined problem × poorly-defined domain]; (4) Disruptive [poorly-defined problem × well-defined domain]; (5) Multi-Quadrant [meta-frameworks not reducible to a single quadrant]. Basic Research is defined for completeness; no catalog theory codes it.

**Operational rule**: A theory is assigned to a quadrant based on the problem-domain conditions its canonical formulation addresses. Theories that explicitly span multiple quadrants (for example, Osterwalder's Business Model Canvas, which is used across all four) receive the Multi-Quadrant code.

**Theoretical grounding**: Pillar 1 (§H.1). Satell's framework extends Christensen's (1997) Disruptive Innovation by clarifying that disruption is primarily a problem-space phenomenon, not a technological discontinuity phenomenon. This clarification proves essential in the AI era, when technological discontinuity is continuously supplied by foundation model progress but problem-space discovery remains human-generated.

**Illustrative case**: Theory 001 (Christensen, 1997) codes as Disruptive. Theory 165 (AI Agents, 2024) codes as Sustaining: the domain (LLM capability deployment) is well-defined and the problem (workflow automation in vertical markets) is likewise well-defined, regardless of the venture's self-presentation as "AI disruption." This coding mismatch: Disruptive self-label, Sustaining structural position: is diagnostic of the terminological crisis §1 identified.

**Catalog distribution**: Sustaining 73, Multi-Quadrant 32, Disruptive 9, Breakthrough 8, and Basic Research 0, the same in both layers (Appendix I §I.1).

Multi-Quadrant restriction. To prevent Multi-Quadrant from functioning as an escape classification, a theory receives this code only when (a) its canonical formulation explicitly spans two or more Satell quadrants by design, and (b) no single quadrant can be identified as primary without distortion. In the catalog, 32 theories (26%) meet these conditions.

The 2026-09-21 source correction assigns Digital Leadership (T121; Kane et al. 2019) to Multi-Quadrant: its progressive and hidden affordances span efficiency in defined activities and discovery of new uses of existing technology. Human-AI Teaming (T132; McNeese et al. 2018) is Sustaining at the specified UAS task and role level. The previous Transitional labels belonged to M1, not D1. The deposited correction record preserves the original codes, source passages, and the alternative-coding calculation: all 25 combinations of valid D1 levels for these two theories leave the ten priority gaps empty.

## F.2 Dimension 2: Euclidean-Escape Locus

**Definition.** The form of Euclidean-escape (if any) that a theory's operational logic requires, drawing on the boundary results of the Pillar 5 mathematical layer (Appendix H §H.5.1) read through the Euclidean-escape meta-principle (Appendix H §H.7).

**Levels and operational rules.**

- **Convex-Hull Bound.** The theory's central mechanism is defined by its relation to the convex hull of existing patterns in the training distribution, in one of two ways. In the first case the mechanism requires outputs outside that hull: genuine novelty generation, out-of-distribution configurations, or non-interpolative composition. In the second case the mechanism takes the hull itself as its operative constraint: it is built to work inside the region a trained model covers and makes the location of that boundary, or behaviour at it, a design question, as AI-era theories that explicitly discuss LLM extrapolation limits, emergent abilities beyond training data, or novelty generation as a design question do. Both cases engage the same bound, the first as something the mechanism must exceed and the second as something the mechanism is organized around; a theory whose mechanism does neither is not coded here.
- **Manifold-Crossing.** The theory's proposed mechanism requires integration across heterogeneous conceptual domains whose product structure cannot be realized as a Euclidean colimit: i.e., genuine cross-domain synthesis in the Koestler (1964) bisociation sense or the categorical pushout sense. Theories that make cross-domain integration their central operational claim (rather than a by-product of team structure) are coded here.
- **Topology-Shifting.** The theory's proposed innovation requires a representational geometry that is non-Euclidean: whether hyperbolic (exponentially expansive hierarchy), Riemannian (variable curvature), spherical (bounded positive curvature), fractal (non-integer dimension), or subject to explicit topological transformation (manifold re-wiring, phase transition in representational regime). Hyperbolic representational advantage (Nickel and Kiela 2017;

§H.5.1) is the best-documented case; the present level codes the more general class because innovation theory's engagement with representational geometry is not confined to hyperbolic cases.

- **Multi-Regime.** The theory engages two or more of the above escape forms as co-equal mechanisms.
- **N/A.** The theory makes no claim whose adequate realization would require escape from the Euclidean assumption. Most pre-2020 innovation theories sit here by default; they operate as if Euclidean representation were adequate, which is neither right nor wrong: simply unmarked.

**Operational rule: coding discipline.** A theory is coded into a Euclidean-escape level only when its central operational claim: not an incidental reference: requires the relevant escape, or, at the Convex-Hull Bound level, makes the trained representation boundary its operative constraint (the second case above). An innovation theory that mentions "combining knowledge from multiple fields" as a virtuous practice is not Manifold-Crossing unless its central mechanism requires the non-Euclidean product. An innovation theory that exhorts "thinking outside the box" is not Convex-Hull Bound unless its operational definition of "the box" corresponds to a trained representation boundary.

**Theoretical grounding.** The levels correspond to the boundary results of the Pillar 5 mathematical layer (§H.5.1; per-result translation in Appendix H §H.5) read as Euclidean-escape modes. The meta-principle (Appendix H §H.7) is the unifying theoretical claim; the escape forms are its named instances; the N/A level is the (large) complement. The catalog records Convex-Hull Bound as Convolutional, Manifold-Crossing as Pushout_limited, and Multi-Regime as Multiple, with Convolutional+Pushout read as the same level; the legacy labels carry the same coefficients (Appendix K).

**Illustrative cases.** Human-AI Teaming (T132, 2018) operates at Manifold-Crossing, the only catalog theory coded there: its mechanism joins human and machine competence rather than recombining within either. LLM Foundation Models (Bommasani et al., 2021) operate at Convex-Hull Bound by design: the architecture is identified with the bound rather than with escape from it. The cartography reveals that the Hyperbolic Constellation Firm: a candidate construct at Dimension 7 (Entity-Type) discussed in Section 7 and Appendix L §L.5.4: would be the first catalog theory to explicitly require Topology-Shifting as its operational mechanism; no theory in the catalog codes into this level, which the cartography reads as the structural absence that motivates the Constellation-firm research direction (Section 7).

**Level evidence.** Each entry links a passage of the source to the operational rule above and then to the code. The source's own mechanism is reported first; the reading of that mechanism as a Euclidean-escape form is the present paper's analysis, and the sources do not use this vocabulary.

*Manifold-Crossing (T132).* Human-AI Teaming (McNeese et al. 2018) is read from the published abstract of "Teaming With a Synthetic Teammate: Insights into Human-Autonomy Teaming" (*Human Factors* 60, no. 2, p. 262); the full article is not openly available, and nothing below rests on its body. The article separates its object from the adjacent literature in its first lines: "Although an extensive literature on human-automation interaction exists, much less is known about HAT in which humans and autonomous agents interact as coordinated units." Human-automation interaction is a person using a machine, which the rule above does not count; the unit studied here is the team. The design makes that unit the object: three-member teams in which "the pilot role is assigned to a synthetic teammate", compared with all-human teams and measured on "team performance, target processing efficiency, team situation awareness, and team verbal behaviors". The finding is stated at the same level: synthetic teams "performed as well at the mission level as control (all human) teams but processed targets less efficiently", and the conclusion places what remains to be done in the join rather than in either party: "further advances in autonomy are needed to improve team-level dynamics in HAT teams." Team-level dynamics are defined on human members and a synthetic member together and belong to neither domain alone, which is the product structure the rule above requires, and the coordinated unit is the article's central operational object rather than an incidental endorsement of collaboration. The same two domains give Cardinality 2 under §F.5. The abstract does not address a training distribution or behaviour outside one, so it supports the Manifold-Crossing form only, and the entry codes Manifold-Crossing alone (catalog label Pushout_limited).

*Multi-Regime (T143).* AI Ethics & Governance is a family rather than a single work, and the catalog records it as Various, 2020s. Jobin, Ienca and Vayena (2019) map its landscape and report "a global convergence emerging around five ethical principles" together with "substantive divergence in relation to how these principles are interpreted" and "how they should be implemented" (p. 389). The coding reads the family at its two ends: the AI4People synthesis of principles (Floridi et al. 2018), and the binding form the family took in Regulation (EU) 2024/1689, the Artificial Intelligence Act of 13 June 2024 (European Parliament and Council 2024), at its Chapter V on general-purpose AI models. T158 was read from the Commission's 2021 proposal and its regime for high-risk systems; nothing in the coding of T143 below rests on those provisions.

*T143, the Manifold-Crossing form.* AI4People adopts the four principles of bioethics and argues that "one more, new principle is needed in addition: explicability, understood as incorporating both intelligibility and accountability" (p. 696). The principle is defined as one object across two domains, "both in the epistemological sense of 'intelligibility' (as an answer to the question 'how does it work?') and in the ethical sense of 'accountability' (as an answer to the question: 'who is responsible for the way it works?')", and the article calls it "the crucial missing piece of the jigsaw when we seek to apply the framework of bioethics to the ethics of AI" (p. 700). Neither half is enough alone. Knowing how a system works fixes no one's responsibility, and responsibility without intelligibility leaves nothing to answer for; the article makes the second point itself when it asks that those developing and deploying AI be "held accountable in the event of a negative outcome, which would require in turn some understanding of why this outcome arose" (p. 700). The Regulation carries the joint object into law: providers of general-purpose models must give the providers who build on them information that enables them "to have a good understanding of the capabilities and limitations of the general-purpose AI model and to comply with their obligations pursuant to this Regulation" (Article 53(1)(b)(i), p. 84), a single duty that names both halves. Explicability is what separates this framework from the bioethics it adapts, which places it at the centre of the operational claim. The article's call to incentivize "cross-disciplinary and cross-sectoral cooperation" (Recommendation 14, p. 704) is the kind of endorsement the rule above does not count, and it is not the basis here.

*T143, the Convex-Hull Bound form.* The Regulation defines a general-purpose AI model as one that "displays significant generality and is capable of competently performing a wide range of distinct tasks" (Article 3(63), p. 50), and it classifies such a model as carrying systemic risk when it "has high impact capabilities evaluated on the basis of appropriate technical tools and methodologies, including indicators and benchmarks" (Article 51(1)(a), p. 83). Among the criteria the Commission must weigh in designating such a model, Annex XIII lists "the number of tasks without additional training, adaptability to learn new, distinct tasks" (point (e), p. 144).

The operational object of this regime is therefore competence beyond what a model was trained to do, the case the rule above names as "emergent abilities beyond training data", and the Regulation makes measuring it the condition on which the obligations turn. The obligation it then attaches is a search for where that competence fails: providers must perform model evaluation "including conducting and documenting adversarial testing of the model with a view to identifying and mitigating systemic risks" (Article 55(1)(a), p. 86). The Regulation neither demands nor forbids such capability. It makes capability beyond training the quantity to be measured, and the failures that capability may carry the quantity to be searched for.

*T143, co-equality.* The Regulation states the relation between the two duties in its own words. The systemic-risk obligations open with the words "In addition to the obligations listed in Articles 53 and 54" (Article 55(1), p. 86), so the testing duty is added to the information duty and does not replace it; and the exemption from documentation that Article 53 grants to models released under a free and open-source licence with their weights, architecture and usage information made public "shall not apply to general-purpose AI models with systemic risks" (Article 53(2), p. 85). Substitution shows both directions. A model disclosed as fully as the Regulation contemplates still owes adversarial testing if its capabilities place it in the systemic-risk class, so intelligibility does not discharge the boundary duty. A model tested adversarially still owes the providers who build on it an account of its capabilities and limitations, so testing does not discharge the explicability duty. AI4People says the same of its own principles: explicability "complements the other four principles" (p. 700) and replaces none of them. Neither is prior and each blocks what the other admits. This is the coding basis for D2 = Multi-Regime, recorded in the catalog as Multiple.

*Multi-Regime (T155).* AI Ethics Framework (High-Level Expert Group on AI 2019; the catalog records NIST 2019 alongside it) defines Trustworthy AI as three components "which should be met throughout the system's entire life cycle", lawful, ethical and robust, and states that "each of these three components is necessary but not sufficient in itself to achieve Trustworthy AI" (p. 5). The framework the document then builds is narrower than that definition, and the narrower framework is what the coding reads: the guidelines "do not explicitly deal with the first component of Trustworthy AI (lawful AI), but instead aim to offer guidance on fostering and securing the second and third components (ethical and robust AI)" (p. 6).

*T155, the Manifold-Crossing form.* The ethical component is carried by four principles rooted in fundamental rights, respect for human autonomy, prevention of harm, fairness and explicability (p. 2), which Chapter II "translates into seven key requirements that AI systems should implement and meet throughout their entire life cycle" (p. 7); the document states the purpose of that translation, to go "beyond a list of ethical principles, by providing guidance on how such principles can be operationalised in socio-technical systems" (p. 2). What the translation produces is the evidence the rule above asks for. Human oversight is specified as a choice among human-in-the-loop, human-on-the-loop and human-in-command, where human-in-command is "the capability to oversee the overall activity of the AI system (including its broader economic, societal, legal and ethical impact) and the ability to decide when and how to use the system in any particular situation", which "can include the decision not to use an AI system in a particular situation" or "to ensure the ability to override a decision made by a system" (p. 16). Each of these three is a single object defined jointly by a normative role and a position in the system's control path: not an ethical category with an engineering illustration attached, and not an architectural position with an ethical label attached. Neither domain contains it, which is the product structure the rule above requires, and the translation of principles into system-level requirements is the document's central operational claim rather than an incidental endorsement of interdisciplinary work.

*T155, the Convex-Hull Bound form.* The robust component is operationalized in Chapter III as an assessment that asks, of every system, "Did you verify how your system behaves in unexpected situations and environments?" and whether the system has "a sufficient fallback plan if it encounters adversarial attacks or other unexpected situations" (p. 27). The second item constrains the first rather than replacing it: a fallback can be specified only for situations that have been declared unexpected, so the framework requires the developer to locate the boundary of the region the system was built and trained for and to commit to it. That boundary is the trained representation boundary named in the rule above, and the framework makes locating it a design obligation. Two limits belong in the record. The guidelines do not require the system itself to behave adequately beyond that boundary: the same item accepts "technical switching procedures or asking for a human operator before proceeding" (p. 27), and human-in-command includes declining to use the system at all (p. 16). This is therefore not a case where the mechanism demands generation outside the hull; it is the second case the rule admits, a framework that takes the boundary itself as its design question. NIST (2019) occupies the measurement side of that question: it lists "accuracy, reliability, resiliency, objectivity, security, explainability, safety, and accountability" among the characteristics of trustworthy AI, to be "considered early in the design process and tested during the development and use of AI technologies", and states that "the ability to understand and analyze the decisions of AI systems and measure their trustworthiness is limited" (p. 8).

*T155, co-equality.* The two forms are tested by substitution, not by the absence of a ranking. A system that behaved well beyond its trained region would still fail the oversight requirement, because human-in-command is a requirement about who may decide, not about how well the system performs (p. 16). A system whose purposes and control structure satisfied the ethical requirements in full would still owe the robustness assessment, because legitimacy of purpose says nothing about behaviour in unexpected environments (p. 27). Each requirement blocks what the other admits, and the guidelines place both inside the same set of seven, so neither is prior. This is the coding basis for D2 = Multi-Regime, recorded in the catalog as Multiple.

*Multi-Regime (T157).* Responsible AI (Microsoft 2018, Google 2018) names principles that are to govern development itself rather than to judge products afterwards. Microsoft's six are "fairness, reliability and safety, privacy and security, inclusivity, transparency, and accountability", offered "to guide the cross-disciplinary development and use of artificial intelligence"; Google's seven are presented as "concrete standards that will actively govern our research and product development". The coding reads Google's 2018 statement: the principles were revised in 2025 and the exclusions quoted below are not on the current page.

*T157, the Manifold-Crossing form.* A recommendation that disciplines learn from one another does not meet the rule above, and Microsoft's remark that "every engineer will need to learn more about the liberal arts and every liberal arts major will need to learn more about engineering" is that kind of recommendation, so it is reported here as context and not as the coding basis. The basis is the structure of Google's four exclusions, each of which names an object that neither domain fixes on its own: "Weapons or other technologies whose principal purpose or implementation is to cause or directly facilitate injury to people" joins a purpose to an implementation; "Technologies that gather or use information for surveillance violating internationally accepted norms" joins a data practice to an external normative regime; "Technologies whose purpose contravenes widely accepted principles of international law and human rights" joins a purpose to a legal regime. Whether a system gathers or uses information for surveillance is a fact about its implementation, and which norms it violates is not, so the category exists only in the product of the two domains. Deciding what may be built is the governing act these documents claim, which places the joint category at the centre of the operational claim rather than at its margin.

*T157, the Convex-Hull Bound form.* Google's first objective states that "we will take into account a broad range of social and economic factors, and will proceed where we believe that the overall likely benefits substantially exceed the foreseeable risks and downsides", and its third that "we will continue to develop and apply strong safety and security practices to avoid unintended results that create risks of harm". The pair makes the anticipated set the operative object: what is foreseeable is weighed, and what is not foreseeable is assigned to safety practice. As with T155, this engages the boundary of the anticipated region as a design question, which is the second case the rule above admits; it does not require the system to generate beyond that boundary.

*T157, co-equality.* An earlier version of this paragraph rested co-equality on the principles being an unranked set with no trade-off rule. That was wrong on its own evidence: the first objective quoted above is a trade-off rule, and the first exclusion carries a proportionality qualifier of the same kind. What the weighing governs is permission to proceed with an application; it does not rank the two mechanisms, and the exclusions sit outside it altogether, since a technology whose principal purpose is to facilitate injury is not admitted by any benefit. Co-equality is therefore tested by substitution. A weapon that performed flawlessly would still be excluded, so the purpose gates cannot be discharged by engineering performance. A socially beneficial application still owes the safety practice of the third objective, so the boundary obligation cannot be discharged by legitimacy of purpose. Neither gate is prior and each blocks what the other admits. This is the coding basis for D2 = Multi-Regime, recorded in the catalog as Multiple.

*Multi-Regime (T158).* AI Governance (European Commission 2021; OECD 2019) is read from the Commission's proposal COM(2021) 206 final of 21 April 2021 and from the OECD Recommendation OECD/LEGAL/0449, adopted on 22 May 2019 and described there as "the first intergovernmental standard on AI"; the catalog records the pair under 2021. The OECD instrument supplies the side of this object that no single jurisdiction holds, since its five recommendations are addressed to adhering states for implementation "in their national policies and international co-operation", among them "shaping an enabling interoperable governance and policy environment for AI". The consolidated OECD text was read, and the instrument was amended in 2024; nothing quoted here turns on the amendment. One caution about names: the level called Multi-Regime in this dimension refers to two escape forms, not to the several legal regimes this theory spans, and the coding below is not derived from that coincidence of words.

*T158, the Manifold-Crossing form.* The proposal "follows a risk-based approach, differentiating between uses of AI", and the object it regulates is accordingly a use and not a system. Article 6(1) makes a system high-risk where it "is intended to be used as a safety component of a product, or is itself a product, covered by the Union harmonisation legislation listed in Annex II" and that product "is required to undergo a third-party conformity assessment"; Article 6(2) adds the systems "referred to in Annex III"; and Article 7(2) weighs, among other criteria, "the intended purpose of the AI system" and "the extent to which an AI system has been used or is likely to be used". The class of a given model is therefore a function of its technical role in a product, the legal regime already governing that product, the purpose it is put to, and how widely it is deployed. No one of those domains computes the value: the engineering description does not fix the sectoral regime, and the legal description does not fix the technical role. That joint object is the product structure the rule above requires, and it is not incidental to this theory but the hinge on which every obligation in the instrument hangs, which is what the coding discipline asks.

*T158, the Convex-Hull Bound form.* Here the instrument meets the rule in its own words rather than through a reading. Article 10(4) requires that training, validation and testing data sets "take into account, to the extent required by the intended purpose, the characteristics or elements that are particular to the specific geographical, behavioural or functional setting within which the high-risk AI system is intended to be used", and Article 10(3) requires them to be "relevant, representative, free of errors and complete" with "the appropriate statistical properties". Article 15(4) then requires technical solutions that "include, where appropriate, measures to prevent and control for attacks trying to manipulate the training dataset ('data poisoning'), inputs designed to cause the model to make a mistake ('adversarial examples'), or model flaws", and Article 15(3) requires resilience to "errors, faults or inconsistencies that may occur within the system or the environment in which the system operates" and to "feedback loops" in which a system's outputs become its later inputs. The operational object named in these articles is the training distribution itself and its relation to the setting of use, and an adversarial example is by construction an input chosen to fall where the learned function fails. This is the correspondence the coding discipline demands between the box a theory operationalizes and a trained representation boundary, stated by the source rather than supplied by the reading. The same limit noted for T155 applies and is stated here as well: the instrument does not require the system to perform beyond that boundary, since Article 15(3) accepts "technical redundancy solutions, which may include backup or fail-safe plans" and Article 14(4) lets the overseer "decide, in any particular situation, not to use the high-risk AI system" or "interrupt the system through a 'stop' button". What it requires is that the boundary be located, declared and defended, which is the second case the rule admits.

*T158, co-equality.* The instrument states the point itself. Article 14(2) directs human oversight at risks that may emerge in use "in particular when such risks persist notwithstanding the application of other requirements set out in this Chapter", which is the source saying that one requirement does not absorb another. Substitution shows it in both directions. A system with impeccable data governance and adversarial robustness is still prohibited if its use falls under the prohibited practices, and still high-risk if its use is listed in Annex III, so classification is not discharged by engineering performance. A system whose use is lawfully classified and fully documented still owes Articles 10 and 15, so classification does not discharge the data and robustness duties. Neither is prior and each blocks what the other admits. This is the coding basis for D2 = Multi-Regime, recorded in the catalog as Multiple.

*Multi-Regime (T159).* AI Safety (Amodei et al. 2016; Hadfield-Menell et al. 2016) is read from "Concrete Problems in AI Safety" (arXiv:1606.06565v2, 25 July 2016) and, for the side the catalog attributes to Russell, from the formal statement of value alignment by Hadfield-Menell, Dragan, Abbeel and Russell in the NIPS 2016 proceedings, whose published version carries no page range and is cited here by its own pages 1 to 9; the catalog records the pair as Amodei/Russell 2016. Amodei et al. define accidents as "unintended and harmful behavior that may emerge from machine learning systems when we specify the wrong objective function, are not careful about the learning process, or commit other machine learning-related implementation errors" (pp. 1-2), and they sort their five problems "according to where in the process things went wrong" (p. 2). That sorting is what the coding reads: two problems lie in the objective itself (negative side effects, reward hacking), a third in the cost of evaluating it (scalable oversight), and the remaining two in "insufficient or poorly curated training data or an insufficiently expressive model" (safe exploration, distributional shift) (p. 3).

*T159, the Manifold-Crossing form.* The object on the first side is the relation between what a designer intends and what a formal objective states. An accident is "a situation where a human designer had in mind a certain (perhaps informally specified) objective or task, but the system that was designed and deployed for that task produced harmful and unexpected results" (Amodei et al., p. 2); "formal rewards or objective functions are an attempt to capture the designer's informal intent", and "sometimes these objective functions, or their implementation, can be 'gamed' by solutions that are valid in some literal sense but don't meet the designer's intent" (p. 7). Neither domain holds the correct objective on its own. The formal side cannot list it: "It may not be feasible to identify and penalize every possible disruption" (p. 4). The human side cannot supply it at the rate training requires: the objective a designer may want is "if the user spent a few hours looking at the result in detail, how happy would they be with the agent's performance?", and "we don't have enough time to provide such oversight for every training example" (p. 11). What the paper proposes to learn is therefore a joint object, a proxy for the human evaluation together with "the conditions under which those proxies are valid" (p. 12), fixed by sparse human judgement and carried by the learning system. Hadfield-Menell et al. make the joint object explicit. In their game "only the human knows the reward function" (p. 4), while "the robot's payoff is exactly the human's actual reward" (p. 2); behaviour "is defined by a pair of policies" (p. 4); and the human is treated not as "part of the environment" but "as an actor in a decision problem that both actors collectively solve" (p. 3). The value being maximized is defined on the pair and on neither party alone, and the paper places the difficulty in the join itself: "In AI, misalignment arises entirely from the information asymmetry between the principal and the agent" (p. 4). That is the product structure the rule above requires, and it organizes three of the five problems in Amodei et al., which places it at the centre of the operational claim rather than at its margin. Hadfield-Menell et al. do not address behaviour outside a training distribution, so they support this form only.

*T159, the Convex-Hull Bound form.* Here the source asks for more than T155, T157 and T158 do. The fifth problem in Amodei et al. is the training distribution itself: "when the testing distribution differs from the training distribution, machine learning systems may not only exhibit poor performance, but also wrongly assume that their performance is good" (p. 16). The paper calls "the extremely brittle implicit contract in most machine learning systems, namely that they only necessarily perform well if the training and test distributions are identical" its simplest and most important failure (p. 19), and it sets the goal that a model trained on one distribution and deployed on another "performs reasonably" there, "in the sense that (1) it often performs well on $p*$, and (2) it knows when it is performing badly" (p. 16). The first clause asks for behaviour beyond the trained region, which is the first case the rule above names; the second makes locating that region an obligation of the system. The paper admits the fallback the earlier sources admit, "taking conservative actions or soliciting human input" (p. 16), but it attaches the fallback to the second clause and does not offer it in place of the first. Safe exploration carries the same boundary into action: hard-coded avoidance "works well when there are only a few things that could go wrong, and the designers know all of them ahead of time" (p. 14).

*T159, co-equality.* Amodei et al. state both directions of the substitution test in their own taxonomy. A wrong objective "leads to harmful results, even in the limit of perfect learning and infinite data" (p. 2), so no robustness to distributional shift discharges the specification problem. A designer "may have specified the correct formal objective, such that we would get the correct behavior were the system to have perfect beliefs, but something bad occurs due to making decisions from insufficient or poorly curated training data or an insufficiently expressive model"

(p. 3), so a correct objective does not discharge the distribution problem. The conclusion calls for "a unified approach" across the five problems (p. 21) and ranks none of them. Neither is prior and each blocks what the other admits. This is the coding basis for D2 = Multi-Regime, recorded in the catalog as Multiple.

*Convex-Hull Bound (T161).* LLM Foundation Models (Bommasani et al. 2021) is read from "On the Opportunities and Risks of Foundation Models" (arXiv:2108.07258). A foundation model "is any model that is trained on broad data (generally using self-supervision at scale) that can be adapted (e.g., fine-tuned) to a wide range of downstream tasks" (p. 3). The mechanism is one trained model and many adaptations of it, and the report places what the adapted systems can and cannot do in that one model: homogenization "provides strong leverage towards many tasks but also creates single points of failure" (p. 3), and "any flaws in the model are blindly inherited by all adapted models" (p. 6). Where the report turns to behaviour beyond the training data, it treats that region as the open limit. Standard machine learning "produces models that are not robust to distribution shifts, where the training distribution does not match the test distribution"; adapting a foundation model "improves the robustness of adapted models across a wide variety of shifts"; and yet "challenges such as extrapolation across time and spurious correlations are not likely to be fully addressed" (p. 18). The theory therefore takes the trained model's coverage as its operative constraint and makes behaviour at its edge a design question, the second case of the level definition above: the architecture is identified with the bound rather than with escape from it. It does not require outputs outside that coverage, and it composes within one trained model (Cardinality 1, §F.5), so neither the first case nor Manifold-Crossing applies (catalog label Convolutional).

*Convex-Hull Bound (T164).* Retrieval-Augmented Generation (Lewis et al. 2020) is read from the NeurIPS 2020 proceedings paper; page numbers are those printed on it. Its starting point is the boundary of what a trained model holds. Pre-trained language models learn knowledge "as a parameterized implicit knowledge base", but "They cannot easily expand or revise their memory, can't straightforwardly provide insight into their predictions, and may produce 'hallucinations'" (p. 1). The mechanism answers by adding memory outside the parameters rather than by asking the generator to produce beyond them: RAG models "combine pre-trained parametric and non-parametric memory for language generation", where "the non-parametric memory is a dense vector index of Wikipedia, accessed with a pre-trained neural retriever" (p. 1). The design places change at the index: with non-parametric memory "knowledge can be easily updated at test time", whereas "Parametric-only models like T5 or BART need further training to update their behavior as the world changes" (p. 7), and the conclusion states that "the retrieval index can be hot-swapped to update the model without requiring any retraining" (p. 9). The trained model's coverage is thus the constraint the architecture is organized around, the second case of the level definition above, and the paper's answer to what lies beyond that coverage is to retrieve it rather than to generate it. The two memories are two sources the theory joins (Cardinality 2, §F.5), but the join takes place inside the trained generator, which "conditions on these latent documents together with the input to generate the output" (p. 2); reading this as a composition within one model rather than a product outside both memories is the present paper's analysis, and on that reading the Manifold-Crossing rule is not met. The first case does not apply either, since nothing in the mechanism requires outputs outside the trained region, and the entry codes Convex-Hull Bound (catalog label Convolutional).

*Convex-Hull Bound (T165).* AI Agents (Anthropic 2024; the catalog records the entry as Anthropic/LangChain 2024) is read from "Building Effective Agents" by Schluntz and Zhang, published on 19 December 2024, in the version archived the next day, since the live page has since been revised; that version names "LangGraph from LangChain" among the frameworks it discusses. The source sets out a design, not a claim about training distributions, and the coding rests on how that design is built around its trained model. Three devices carry it. First, its building block is "an LLM enhanced with augmentations such as retrieval, tools, and memory": what the model does not hold is supplied from outside it rather than asked of it. Second, its agents are "typically just LLMs using tools based on environmental feedback in a loop", which check their progress by gaining "'ground truth' from the environment at each step". Third, at the interface between the model and its tools, the source observes that formats which "can be converted losslessly from one to the other" still differ, because "some formats are much more difficult for an LLM to write than others", and it advises: "Keep the format close to what the model has seen naturally occurring in text on the internet." The third device is the only place where the source ties a design choice to what the model was trained on, and it does so at the level of tool formats. Reading the three devices as one mechanism is the present paper's analysis: each routes work either to the region the trained model already covers or to components and feedback outside the model, and none asks the model to produce outside that region. The mechanism therefore takes the trained model's coverage as its operative constraint, the second case of the level definition above, which is where Appendix H §H.5.1a places a theory "whose operative substrate is a trained AI system": the architecture is identified with the bound rather than with escape from it, as for LLM Foundation Models above. The orchestrator-workers pattern, in which "a central LLM dynamically breaks down tasks, delegates them to worker LLMs, and synthesizes their results", composes model and tool calls inside one software domain, which is why §F.5 records Cardinality 1 for this theory. The deposited correction record shows that an earlier coding added a Manifold-Crossing half on the strength of that chaining; because the chaining does not cross heterogeneous domains, the rule above does not admit it, and the entry codes Convex-Hull Bound (catalog label Convolutional).

**Catalog distribution**: N/A 99 · 109 (81% · 89%), Convex-Hull Bound 17 · 7, Multi-Regime 5, Manifold-Crossing 1, Topology-Shifting 0 (adjudicated codes · revised codebook; Appendix I §I.1 and Table I.4). Every escape-level code sits in the Post-AI stratum in both layers.

## F.3 Dimension 3: Cognitive Ontological Constraint

**Definition**. The cognitive ontological constraint(s) that the theory addresses: the four constraints on AI substitution of human cognitive capacity named by the levels below, each taken from its source literature.

**Levels**: (1) Symbol Grounding [Harnad, 1990]; (2) Embodied Cognition [Varela et al., 1991]; (3) Metacognition [Flavell, 1979]; (4) Temporal Integration [Tulving, 2002]; (5) Multiple [theory engages two or more constraints; the catalog records it either as Multiple or by naming the combination, for example Symbol+Metacog]; (6) N/A [theory does not engage any ontological constraint].

**Operational rule**: A theory codes positive when its operational logic presupposes or develops a human cognitive capacity that one or more of the four ontological constraints names. Theories that describe organizational or strategic processes without explicit cognitive-substrate claims code N/A; theories whose logic requires a specific cognitive capacity (for instance, JTBD's reliance on embodied job-context grounding) code according to the capacity they engage.

**Theoretical grounding**: Pillar 5, cognitive layer (§H.5.2; Table H.6), with the firm-level register supplied by Pillar 3 (Appendix H §H.3). The four constraints are read as ontological (not merely contingent) preventers of AI substitution, drawing on the creative-cognition neuroscience anchored in §H.5.2 (Beaty et al. 2016/2018; Root-Bernstein$^2$ 1999): providing the theoretical basis for distinguishing LLM-vulnerable from LLM-immune innovation logics.

**Illustrative case**: Theory 042 (JTBD, 2003) codes as Embodied: the framework's operational logic presupposes that identifying a "job" requires embodied context grounding that no symbol system can supply. Theory 093 (Visionary Leadership, 1992) codes as Temporal: the framework centrally engages mental time travel and future-scenario imagination. Theory 161 (LLM Foundation Models, 2021) codes as Symbol Grounding: the framework operates entirely on symbolic substrate without grounding.

**Catalog distribution**: N/A 65 (53%), Metacognition 18, Embodied 16, Temporal 7, Symbol Grounding 3, and two or more constraints 13 (7 recorded as Multiple, 6 by naming the combination); Creative Leadership (T120) codes Metacognition on the executive monitoring step in Puccio, Mance, and Murdock (2011, 49).

Why D2 and D3 are not redundant. D2 and D3 both describe AI-era limits but partition them along orthogonal axes: D2 asks about structural boundaries of the computational substrate (attention-based Tier-1 architecture), while D3 asks about ontological constraints on the human cognitive capacities the substrate would have to satisfy to substitute human contribution. A theory can engage one without the other. In the catalog the two co-occur in one direction: 24 of the 26 theories that engage D2 also engage D3, all of them Post-AI (21) or Transitional (3). The other direction carries the information: 33 theories engage an ontological constraint without any substrate-boundary claim, most of them leadership, innovation-type, capability, and strategy theories, so collapsing D2 and D3 would erase that group.

## F.4 Dimension 4: Immunity Status

**Definition**. The theoretical relationship between the innovation logic the theory describes and the capabilities of current and near-future LLMs. The three immunity levels capture whether an LLM can, in principle, substitute for or occupy the territory the theory describes.

**Levels**: (1) Immune [the theory describes a capability region that LLMs cannot substitute regardless of scale, drawing on one or more of the cognitive ontological constraints of D3]; (2) Vulnerable [LLMs partially penetrate but can be pushed back by human-SLM hybrid architectures]; (3) Susceptible [LLMs currently occupy or are on trajectory to occupy the territory]; (4) N/A [the immunity concept does not apply because the theory predates the AI-era condition].

**Operational rule**: A theory codes Immune if its operational logic centrally engages an ontological constraint (C1 Embodied, C4 Integrative, or similar) that produces an LLM-inaccessible region. It codes Vulnerable if the theory operates in a region LLMs currently access but where hybrid architectures can preserve human competitive position. It codes Susceptible if the theory's logic is substantially (>50%) replicable by current LLM deployment. It codes N/A if pre-AI temporal position makes immunity analysis inapplicable.

**Theoretical grounding**: The immunity metaphor refines the operational distinction between LLM-limited and LLM-unlimited innovation regions that the Pillar 5 boundary synthesis introduces (§H.5; Table H.6).

**Illustrative case**: All 30 leadership theories from T087 to T120 code Immune because human leadership capacities engage ontological constraints LLMs cannot substitute. All eleven AI-technology theories (T160–T170) code Susceptible because their operational logic is near-entirely LLM-replicable. Pre-AI strategy theories (T041 Blue Ocean, T042 JTBD) code as Vulnerable because LLMs can partially replicate post-discovery analysis but cannot discover uncontested markets or unarticulated jobs.

**Catalog distribution**: Immune 47, N/A 34, Vulnerable 23, Susceptible 18. The coded levels cluster by category: every leadership theory in categories 6 and 7 codes Immune, every AI-technology theory codes Susceptible, and 10 of the 13 strategy theories code Vulnerable (Appendix I §I.1).

## F.5 Dimension 5: Pushout Cardinality

**Definition**. The number of heterogeneous domains that the theory's operational logic explicitly integrates. "Heterogeneous" is operationally defined as belonging to different knowledge systems (for instance, economics + psychology is heterogeneous; micro-economics + macro-economics is not).

**Levels**: (1) Cardinality 1 [mono-domain theory]; (2) Cardinality 2 [binary integration, such as two-sided platforms or dual leadership traits]; (3) Cardinality 3+ [genuine multi-domain integration]; (4) N/A [the Cardinality concept does not meaningfully apply, as in descriptive taxonomies].

**Operational rule**: A theory's Cardinality is assigned based on the number of heterogeneous domains the theory explicitly integrates, not the number it could potentially be extended to. Two-sided platforms (Parker & Van Alstyne, 2016) code as Cardinality 2 (two markets). An innovation ecosystem theory that explicitly integrates industry, government, academia, and civil society (Quadruple Helix) would code as Cardinality 4, recorded as 3+. Learning Organization (Senge, 1990), which integrates five disciplines, codes 3+.

**Theoretical grounding**: the mathematical layer of Pillar 5 (§H.5.1): compositional decay (Dziri et al. 2023) and expressivity bounds (Merrill and Sabharwal 2023, 2024) mark multi-domain composition as the region where model-supplied recombination is least reliable, and this dimension records how many catalog theories make such integration their central mechanism, subject to the scope conditions stated in §H.5.1. Its firm-architecture reading comes from Pillar 3 (Appendix H §H.3).

**Illustrative case**: Theory 013 (Business Model Innovation) codes 3+ because the Business Model Canvas explicitly integrates nine heterogeneous components. Theory 109 (Entrepreneurial Leadership) codes 3+. Theory 044 (Platform Strategy) codes 2. Theory 001 (Disruptive Innovation) codes 1 (single low-end attack trajectory). Theory 165 (AI Agents) codes 1: the orchestrator pattern integrates tools but not across heterogeneous knowledge domains. Theory 159 (AI Safety) codes 2: it integrates the designer's informal intent with the formal objective a learning system optimizes (§F.2).

**Catalog distribution**: Cardinality 1 68 · 75, Cardinality 2 42 · 36, Cardinality 3+ 11 · 10 (9% · 8%), N/A 1 (Laissez-Faire Leadership, T105) (adjudicated codes · revised codebook). Appendix I Table I.2 lists the Cardinality 3+ entries by layer and by where each places the integration; in neither layer does one place it in a firm's architecture, the territory the Integrative Capacity candidate names (Appendix H §H.3.1).

## F.6 Dimension 6: Failure Definition Mode

**Definition**. Whether the theory's core logic defines innovation success in forward terms ("how to achieve positive outcomes") or in reverse terms ("how to avoid negative outcomes"), or whether it explicitly combines both framings.

**Levels**: (1) Success [forward-directed success theory]; (2) Non-failure [reverse-directed non-failure theory]; (3) Both [theory explicitly addresses both framings].

**Operational rule**: A theory codes Success if its central claims are phrased in positive-outcome terms (how to innovate, how to lead, how to build competitive advantage). It codes Non-failure if its central claims are phrased in negative-avoidance terms (how to avoid disruption, how to prevent organizational decline, how to avoid pitfalls). It codes Both if the theory explicitly develops both framings.

**Theoretical grounding**: the institutional layer of Pillar 5 (§H.5.3; Table H.6): institutions read as humanly devised constraints (North 1990) and non-maleficence, one of the five principles on which AI-ethics guidelines converge (Jobin et al. 2019), are reverse framings of exactly the kind the Non-failure level codes. The full-catalog mapping codes Non-failure as the primary mode for 14 theories (11%): all six AI ethics, governance, and safety frameworks, five leadership theories (Ethical, Humble, Laissez-Faire, Implicit, and Toxic/Destructive Leadership), Structural Inertia (T035), LLM Evaluation (T168), and Five Dysfunctions of a Team (T174). None is an innovation-type, diffusion, or strategy theory. The asymmetry is therefore a displacement rather than an empty category: reverse framing is carried by governance and leadership theories and is absent from innovation theory proper, one of the gaps identified in Appendix J (§J.1, the Disruptive × Non-failure cell).

**Illustrative case**: Theory 128 (Toxic/Destructive Leadership, Lipman-Blumen, 2005) codes Non-failure: the theory's logic is centrally about avoiding toxic leadership patterns rather than producing healthy leadership. Theory 159 (AI Safety, Amodei/Russell, 2016) codes Non-failure: the theory's logic is about preventing AI system misbehavior rather than producing AI capability. Theory 001 (Disruptive Innovation) codes Success. Theory 055 (Lean Startup) codes Both: validated learning is both success-directed and failure-avoidant.

**Catalog distribution**: Success 71, Both 37, Non-failure 14 (Appendix I §I.1). The central finding is where Non-failure framing sits: in governance and leadership theories, not in innovation theory proper.

## F.7 Dimension 7: Entity-Type Compatible

**Definition**. The organizational entity type(s) with which the theory's operational logic is architecturally compatible, understood as compatibility rather than implication.

**Levels**: (1) Hierarchical [traditional pyramid organization]; (2) Networked [distributed or networked organization]; (3) Constellation [the distributed-SLM plus human-curator architecture proposed for AI-era venture]; (4) Hyperbolic [the hyperbolic-geometric organizational form, organizations whose internal complexity grows exponentially with depth]; (5) Multiple [the theory is architecture-neutral or explicitly multi-compatible]. The catalog uses two of these levels: every theory codes Hierarchical (50) or Networked (72). The firm corpus also uses Multiple (four firms). No theory or firm codes Constellation or Hyperbolic.

**Operational rule**: A theory codes compatible with an entity type if the theory's operational logic can be implemented within that type without conceptual distortion; each catalog theory carries one code, the type its operational logic presupposes most directly. Leadership theories focused on single leaders code Hierarchical-compatible; ecosystem theories code Networked-compatible. A theory codes Constellation-compatible if its logic accommodates distributed-expertise plus curator-synthesis architecture; it codes Hyperbolic-compatible if its logic accommodates exponentially-expanding organizational depth (for example, paradoxical leadership's logic accommodates the recursive branching that hyperbolic geometry enables).

**Theoretical grounding**: two external registers. The Hierarchical-versus-Networked distinction that the catalog uses reads the capability architecture of Pillar 3 (§H.3; Table H.6): decentralization, near decomposability, and loosely coupled structures are among the microfoundations of reconfiguration (Teece 2007). The Hyperbolic level takes its mathematical form from the Pillar 5 mathematical layer (hyperbolic embeddings of hierarchies; Nickel and Kiela 2017; Appendix L §L.5.4). The Constellation and Hyperbolic entity types, empty in the catalog (Appendix I §I.1), are candidate constructs that the cartography points toward as research directions for the broader strategy and innovation community (see Section 7 and Appendix L §L.5.4); this dimension tracks their theoretical precursors in the catalog.

**Illustrative case**: Theory 044 (Platform Strategy) codes Networked, although platform-owner governance is also hierarchical. Theory 076 (Ecosystem Innovation) codes Networked; its multi-actor logic is the catalog's closest precursor of the Constellation type. Theory 118 (Paradoxical Leadership) codes Networked; its paradoxical logic accommodates the recursive branching the Hyperbolic type would require. Theory 001 (Disruptive Innovation) codes Hierarchical (challenger firm model).

**Catalog distribution**: Networked 72, Hierarchical 50. Constellation and Hyperbolic are empty across the full catalog: the entity-type gap that Section 7 identifies as an open research direction.

## F.8 Dimension 8: C-Dimension Targeted

**Definition**. Which convergence-capacity dimension (C1 to C4) the theory primarily develops (Primary) and which it secondarily supports (Secondary). The Primary/Secondary split reflects the observation that many theories centrally engage one C-dimension while supplementing with another.

**Sub-dimension 8a (Primary C)**: Levels: C1 Embodied Understanding / C2 Metacognitive Calibration / C3 Temporal Integration / C4 Integrative Thinking / Cross-cutting / N/A.

**Sub-dimension 8b (Secondary C)**: Same levels; codes N/A if the theory does not secondarily engage any additional C-dimension.

**Operational rule**: A theory's Primary C is the convergence capacity its central operational logic most directly develops or presupposes. Its Secondary C is a capacity it supplementarily engages. Theories that centrally engage multiple C-dimensions without a primary emphasis code Cross-cutting on 8a.

**Theoretical grounding**: Pillar 5, cognitive layer (§H.5.2), with the firm-level reading of Pillar 3 (§H.3; Table H.6). The four-dimensional convergence-capacity construct (C1 to C4) provides the conceptual basis; the Primary-Secondary split reflects granularity observed in the pilot mapping.

**Illustrative case**: Theory 030 (Absorptive Capacity) codes 8a=C2 (metacognitive recognition of valuable external knowledge) with 8b=N/A (the theory does not engage additional C-dimensions centrally). Theory 034 (Learning Organization) codes 8a=C4 (integrative thinking across disciplines), 8b=Cross-cutting (the theory engages multiple C-dimensions in secondary position). Theory 109 (Entrepreneurial Leadership) codes 8a=C3, 8b=Cross-cutting under the adjudicated codes that both layers share (my original code was 8a=C4).

**Catalog distribution**: D8a N/A 57 · 79, C2 22 · 16, Cross-cutting 15 · 7, C1 11 · 6, C3 9 · 7, C4 8 · 7 (adjudicated codes · revised codebook); D8b N/A 96, the same in both layers (Appendix I Table I.4).

**Critical finding**: The entries whose primary C-dimension is C4 (Integrative Thinking) number eight under the adjudicated codes and seven under the revised codebook: systems-leadership theories (Complexity Leadership, T113; Collective Leadership, T117, under the adjudicated codes only; Paradoxical Leadership, T118; Creative Leadership, T120), organizational-capability and culture theories (Ambidextrous Organization, T027; Learning Organization, T034; Innovation DNA, T037), and Principled Negotiation (T171). Ecosystem Innovation (T076) carries C4 only as its secondary dimension. None is a venture-level or firm-architecture-level theory, and none is Post-AI. This distribution locates the gap that the Integrative Capacity candidate names (Appendix H §H.3.1), with full construct development open to the broader strategy and innovation community. (Under my original codes the list also included Entrepreneurial Leadership, T109, and Social Innovation, T011, and not T027.)

## F.9 Dimension 9: Override Capacity Level

**Definition**. The theoretical strength with which the theory supports public or organizational override of dominant AI infrastructures, drawing on the institutional-economics layer of Pillar 5 (§H.5.3): North 1990 on transaction-cost shifts, Ostrom 1990 on collective-action governance, Acemoglu-Robinson 2012 on inclusive vs extractive arrangements, Greif 2006 on institutional equilibria, Bommasani 2021 on foundation-model governance, and Jobin et al. 2019 on AI ethics guidelines.

**Levels**: (1) Strong [theory explicitly develops several override registers (diagnostic, alternative-generation, institutional-justification, coordination, implementation) or directly engages override as central logic]; (2) Moderate [theory develops one or two override registers or addresses override as secondary logic]; (3) Weak [theory is compatible with override but does not engage it centrally]; (4) N/A [theory predates the AI-infrastructure condition or does not apply]. No catalog theory codes N/A.

**Operational rule**: A theory codes Strong if its operational logic centrally develops diagnostic, alternative-generation, institutional-justification, coordination, or implementation capacity for overriding dominant AI infrastructures: either directly (as in governance theories) or indirectly (as in leadership theories that develop the individual cognitive capacities from which institutional override capacity is aggregated). It codes Moderate for theories that engage override as a secondary concern. It codes Weak for adoption-focused theories that are compatible with but do not support override.

**Theoretical grounding**: Pillar 5, institutional layer (§H.5.3; Table H.6). The six institutional anchors supply the override construct; this dimension operationalizes its extension to the innovation-theory catalog.

**Illustrative case**: Theory 044 (Platform Strategy) codes Strong: platforms structurally develop the capacity to refuse participants. Theory 112 (Adaptive Leadership) codes Strong: adaptive leadership centrally engages metacognitive override of habitual response. Theory 165 (AI Agents) codes Weak: the orchestrator pattern presupposes continued LLM dependence rather than developing override capacity. Theory 158 (AI Governance, OECD/EU AI Act) codes Strong: regulatory governance is override-development by institutional design.

**Catalog distribution**: Moderate 55, Weak 46, Strong 21. Strong Override concentrates in leadership theories (nine), strategy theories (five), and the AI ethics and governance frameworks (three); among the innovation-type theories only Social Innovation (T011) codes Strong. That concentration is one of the gaps Appendix J addresses.

## F.10 Meta-Dimension M1: Narrative Position

**Definition**. The narrative position of the theory relative to the AI transition: whether its logic predates the transition, belongs to the digital and dynamic-environment era that preceded it, or takes AI systems as its object. The two field-perceived inflection points that separate the eras are the 2018 public release of BERT and the late-2022 public generative-AI inflection (Appendix H); they mark field-perceived inflection points rather than first technical publications.

**Levels**: (1) Pre-AI [the theory's logic predates and does not engage the digital or AI transition]; (2) Transitional [the theory's logic rests on the digital, platform, data-analytic, or dynamic-environment conditions that preceded the AI transition, or the theory is a non-AI theory first formulated between the two inflection points]; (3) Post-AI [the theory takes AI systems as its object].

**Operational rule**: M1 is coded from the theory's narrative, not mechanically from its publication year; the year of the canonical formulation decides only for non-AI theories formulated between the two inflection points. Every theory in the AI-era, AI-ethics, and AI-technology categories codes Post-AI whatever its first-formulation year (AI Safety, T159, 2016; Multi-Agent Systems, T166, 1995), as do the two AI-named frameworks of the communication category (T176, T178). Twenty-five entries under the adjudicated codes and twenty-eight under the revised codebook that were formulated before 2018 code Transitional because their logic rests on digital, platform, or dynamic-environment conditions (for example Business Model Innovation, Platform Strategy, Lean Startup, Agile Methodology, Dynamic Capabilities, and the complexity-leadership family). Extensions and revisions shift the position only if they substantively reformulate the core logic. Appendix G §G.7 reports how the verdicts depend on the two boundaries.

**Theoretical grounding**: Pillar 4 (§H.4): M1 operationalizes Stein's (1953) requirement of acceptance by a group at a point in time. This meta-dimension stratifies the mapping across temporal generations, enabling the identification of sparse cells defined by temporal-compositional combinations (for instance, "Post-AI × Disruptive," which the mapping reveals to be empty).

**Illustrative case**: Theory 001 (Disruptive Innovation, 1997) Pre-AI; Theory 055 (Lean Startup, 2011) Transitional; Theory 132 (Human-AI Teaming, 2018) Post-AI; Theory 165 (AI Agents, 2024) Post-AI.

**Catalog distribution**: Pre-AI 72 · 69 (59% · 57%), Transitional 27 · 30 (22% · 25%), Post-AI 23 (19%), the same 23 entries in both layers (adjudicated codes · revised codebook).

## F.11 Meta-Dimension M2: Investment Type (Euclidean-Bound vs Euclidean-Escape)

**Definition.** The ontological orientation of the investment logic the theory implies: whether the innovation premise stays within the Euclidean-bound regime of existing representational space (interpolation, recombination, scaling of trained distributions) or requires escape from that regime (novelty outside the convex hull, genuine cross-domain pushout, or non-Euclidean representational geometry). M2 is the macro-economic analog of D3 (Cognitive Ontological Constraint) projected onto investment composition; it asks where in the representational space the theory's recommended capital is expected to do its work.

**Levels.** (1) **Euclidean-Bound Investment**: adoption, diffusion, deployment, and optimization within existing trained distributions, hierarchical architectures, and established problem-frames; (2) **Euclidean-Escape Investment**: capacity-building whose productive value is realized outside

Euclidean bounds (novelty generation, multi-domain pushout capacity, hyperbolic-hierarchical infrastructure, institutional override capacity); (3) **Mixed**: theory develops both orientations as co-equal prescriptions; (4) **N/A**: theory does not engage the investment distinction.

**Operational rule.** Code Euclidean-Bound when the theory's core capital recommendations can be fully satisfied by deployment-within-distribution mechanisms. Code Euclidean-Escape when the theory's core recommendation requires investment in capacities that are only productive outside the Euclidean-bound regime. Code Mixed only when the theory explicitly names both logics as co-equal. Firms are coded directly by this criterion (Appendix E). For catalog theories M2 is derived, so that the face of the cell it supplies is reproducible. The author first codes the investment logic the theory recommends: adoption within existing capabilities (I_A), capacity-building (I_C), both as co-equal prescriptions (Mixed), or no investment claim (N/A). The derivation reads that code with the escape dimensions in this order: N/A stays N/A and Mixed stays Mixed; an I_A or I_C theory codes Euclidean-Escape when any one of three conditions holds (D2 at an escape level, that is Manifold-Crossing, Topology-Shifting, or Multi-Regime; D5 at Cardinality 3+; D8a at C4 Integrative) and Euclidean-Bound when none does; the anchor judgments below are applied last. Legacy catalog labels are read as the codebook levels they name (Appendix K). The author's anchor judgments, recorded with reasons for ten worked cases, set Architectural Innovation (T005) to Euclidean-Bound and Absorptive Capacity (T030) to Mixed; the retained Euclidean-Bound anchor for AI Agents (T165) agrees with its derived value. The deposited script applies the rule and the anchors. This reformulation sharpens the prior I_A/I_C distinction, which was underspecified as "adoption vs capacity."

**Theoretical grounding.** Pillar 3 (§H.3) I_A/I_C distinction, operationalized through the Pillar 5 Euclidean-escape boundary (§H.5.1, §H.7). M2 now directly couples the investment construct to the ontological axis (D3) and the escape locus (D2), providing an analytical diagnostic for the cartography's reading that AI-era venture moats require Euclidean-escape capital composition (a research direction surfaced for the broader community in Section 7; Appendix L §L.5.7).

**Illustrative case.** Theory 015 (Diffusion of Innovations) codes Euclidean-Bound (adoption of existing capabilities within established channels). Theory 029 (Core Competence) codes Euclidean-Bound: its capability-building code (I_C) meets none of the escape conditions. Theory 120 (Creative Leadership) codes Euclidean-Escape (Cardinality 3+ with C4 Integrative). Theory 160 (AI Business Model Innovation) codes Euclidean-Bound (an adoption code and no escape condition). Theory 165 (AI Agents, 2024) codes Euclidean-Bound under the current rule: D2 is Convex-Hull Bound, D5 is 1, and D8a is C2 Metacognitive, so no escape condition is met. The retained author anchor gives the same classification.

**Catalog distribution** (derived variable): Euclidean-Bound 80 · 81, Euclidean-Escape 18 · 17, Mixed 12, N/A 12 (adjudicated codes · revised codebook).

## F.12 Meta-Dimension M3: Human-Centered Innovation Orientation

**Definition.** The extent to which the theory orients innovation toward (a) identifying and solving substantive human and social problems rather than tracking market trends; (b) advancing human utility, satisfaction, and the enrichment of human life; and (c) contributing to long-term AI–human harmony and global social peace rather than narrow efficiency or growth. M3 operationalizes the oft-implicit normative premise that separates innovation from rebranding: what the theory is for, in the register of human flourishing rather than firm performance.

**Levels.** (1) **Deep Human-Centric**: all three elements (substantive problem-solving, human utility, long-horizon harmony) appear as central claims, not incidental mentions; (2) **Partial**

**Human-Centric**: one or two of the three elements are central, the remaining elements absent or peripheral; (3) **Instrumental**: humans figure principally as means (user, worker, consumer) in service of efficiency, profit, or growth; human satisfaction is an outcome variable, not a design goal; (4) **Trend-Driven**: innovation logic tracks buzzwords or fashion cycles (AI-this, blockchain-that) with weak grounding in substantive problem identification; (5) **N/A**: theory is structurally silent on the human-orientation axis (e.g., purely architectural or mathematical frameworks). Four catalog entries code N/A in both layers (Laissez-Faire Leadership, T105; Implicit Leadership Theory, T126; Multi-Agent Systems, T166; Predictive Analytics Innovation, T177).

**Operational rule.** Read the theory's canonical formulation for its purpose clause: what problem does it claim to address, and for whom? Code *Deep Human-Centric* only when the purpose clause sustains all three elements under close reading. Code Instrumental when the purpose clause treats humans as the operative unit of production or consumption without a distinct human-flourishing claim. Code Trend-Driven when the theory's identity derives more from its technological or terminological novelty than from a substantive problem claim. Code Partial for the intermediate case where 1–2 elements are clearly central but not all three. This is the criterion for firms (Appendix E) and for an independent re-coder. For catalog theories, M3 is a deposited rule-based first coding adjusted by the author's anchor judgments. The rule reads each theory's name, category, M1, and D4 in a fixed order: a name that identifies an explicitly ethical, social, or humanistic program (social innovation; responsible, spiritual, ethical, servant, or authentic leadership; AI ethics, AI governance, AI safety; principled negotiation; humanistic) codes Deep Human-Centric; a Post-AI theory (or one formulated from 2022 onward) named for an AI artefact (AI agents, AI-augmented, LLM, multi-agent, foundation model, AI business model, AI platform, prompt) codes Trend-Driven; a leadership theory (categories 6 to 8) coded Immune on D4, or a theory named for an individual-leadership program (entrepreneurial, creative, transformational, adaptive, visionary, inclusive, or stewardship leadership), codes Partial Human-Centric; a purely architectural or mathematical framework (hyperbolic, transformer, attention, embedding) codes N/A; every other theory codes Instrumental. The author's anchor judgments, recorded with reasons for ten worked cases, override the rule where they differ: Disruptive Innovation (T001) and Diffusion of Innovations (T015) are Partial Human-Centric, and AI Business Model Innovation (T160) is Instrumental. The deposited script applies the rule and the anchors.

**Theoretical grounding.** Pillar 4 (§H.4) and the institutional layer of Pillar 5 (§H.5.3; Table H.6). This meta-dimension operationalizes the normative premise implicit in Garcia and Calantone's (2002) distinction between innovation and mere restatement, extended by the present paper's question about the labels audiences repeat (Section 1; §2.4). M3 provides an analytical handle on the charge that "AI disruption" claims often substitute novelty for solution.

**Illustrative case.** Theory 127 (Responsible Leadership; Maak & Pless, 2006) codes *Partial Human-Centric* under the adjudicated codes that both layers share (my original code was *Deep Human-Centric*, for its explicit ethical-stakeholder orientation, human flourishing, and long-horizon legitimacy). Theory 143 (AI Ethics & Governance, emerging literature), Theory 101 (Spiritual Leadership; Fry, 2003), and Theory 011 (Social Innovation; Phills et al., 2008) code *Deep Human-Centric* in both layers. Theory 165 (AI Agents, 2024) codes Instrumental under the adjudicated codes (my original code was Trend-Driven, for its dominant industry framing). Theory 160 (AI Business Model Innovation, including its "API-wrapper" variants) codes Instrumental (anchor judgment). Theory 041 (Blue Ocean Strategy) codes Instrumental: value innovation is framed as firm performance rather than substantive human-problem resolution. Theory 001 (Disruptive Innovation; Christensen, 1997) codes Instrumental under the adjudicated codes (my original anchor judgment was Partial: it solves the substantive problem of non-consumption access but does not frame long-horizon harmony).

**Catalog distribution**: Instrumental 74 · 82 (61% · 67%), Partial Human-Centric 29 · 24 (24% · 20%; 26 · 14 of them leadership theories), Deep Human-Centric 11 (9%) in both layers, Trend-Driven 4 · 1 (3% · 1%), N/A 4 (adjudicated codes · revised codebook).

## F.13 Minimum Sufficiency: Removal Tests

This section tests, on both layers of codes and with two removal tests, whether each coding position records a distinction the map needs, and reports where positions carry load outside the tests. Table F.1 reports both tests; the counts were produced for this version by the deposited script minimum_sufficiency.py on the two layer files (option --layer, which reads one label for each coded level, so that two spellings of a level are not counted as a difference); without that option the script reproduces the earlier version of the table on my original codes.

**Profile test (all thirteen positions).** Every catalog theory has a thirteen-code profile, and the 122 entries carry 105 distinct profiles under the adjudicated codes and 111 under the revised codebook. For each position the test counts the pairs of theories whose profiles differ in that position and in no other. Dropping the position would merge each such pair into one profile, so a positive count names distinctions that this position alone draws.

**Quadrant test (the six scored positions).** For each position that enters a score, the test drops the position from its axis, gives its weight to the other two positions of the same axis in proportion to their weights, so that the axis keeps its 0–10 range, and rescores the 122 entries and the 30 firms under each layer's specification. A positive count names placements on the Updated Satell Matrix that depend on the position.

**Table F.1.** *Removal tests for the thirteen coding positions (adjudicated codes · revised codebook; firm codes are the same in both).*

| Position | Pairs that differ only here | Distinct profiles without it | In a score | Theories that change quadrant when it is dropped | Firms that change quadrant |
| --- | --- | --- | --- | --- | --- |
| **D1** | 6 · 4 | 101 · 108 | no | n/a | n/a |
| **D2** | 0 · 0 | 105 · 111 | Novelty | 36 · 28 | 11 |
| **D3** | 18 · 11 | 101 · 106 | no | n/a | n/a |
| **D4** | 8 · 14 | 103 · 106 | Human-Usefulness | 21 · 33 | 2 |
| **D5** | 0 · 1 | 105 · 110 | Novelty | 6 · 1 | 1 |
| **D6** | 2 · 3 | 104 · 109 | no | n/a | n/a |
| **D7** | 14 · 12 | 104 · 108 | no | n/a | n/a |
| **D8a** | 0 · 1 | 105 · 110 | Novelty | 6 · 1 | 2 |
| **D8b** | 0 · 0 | 105 · 111 | no | n/a | n/a |
| **D9** | 12 · 8 | 100 · 107 | Human-Usefulness | 15 · 14 | 0 |
| **M1** | 1 · 2 | 104 · 109 | through the Pre- | 11 · 11 (rule | n/a (theories |

| Position | Pairs that differ only here | Distinct profiles without it | In a score | Theories that change quadrant when it is dropped | Firms that change quadrant |
| --- | --- | --- | --- | --- | --- |
| | | | AI rule | off) | only) |
| **M2** | 2 · 3 | 104 · 109 | no | n/a | n/a |
| **M3** | 5 · 5 | 102 · 107 | Human-Usefulness | 12 · 12 | 4 |

Note. M1 enters no weighted score; it enters Human-Usefulness through the Pre-AI rule of Appendix K §K.2, and its row reports the theories that change quadrant when that rule is switched off (Appendix G §G.2). The earlier version of this table, on my original codes, read 104 distinct profiles and gave every position a positive count in at least one test.

**Reading.** In both layers twelve of the thirteen positions pass at least one test. The secondary C-dimension (D8b) passes neither: it separates no pair of entries on its own in either layer (two pairs under my original codes) and enters no score and no face of the cell. It is kept as a descriptive code whose distribution §F.8 reports, and dropping it would change no result reported in this paper. M1 separates one pair on its own under the adjudicated codes and two under the revised codebook, and carries load in two places: it is the Post-AI face of the cell, and through the Pre-AI rule it moves eleven entries between Q4 and Q3 in each layer when the rule is switched off. M2, which separates two and three pairs, is also a face of the cell. The other positions outside the scores each separate at least one pair of entries that no other position separates in both layers, from two pairs (D6 under the adjudicated codes) to eighteen (D3 under the adjudicated codes). The six scored positions each move between 1 and 36 theory placements when dropped. D2, D5, and D8a separate few or no pairs on their own because M2 is recomputed from these three positions (§F.11 and the deposited scoring code), so a difference that crosses an escape level of D2, Cardinality 3+ on D5, or C4 Integrative on D8a changes M2 as well. Their load is carried on the Novelty axis, where dropping D2 moves 36 and 28 of the 122 theory placements and 11 of the 30 firm placements, the largest effect of any position.

# Appendix G: Sensitivity Analysis for the 2×2 Scoring System

This appendix reports how the Updated Satell Matrix (§C.6.1) responds to its scoring choices: the component weights (4:3:3 on each axis), the level coefficients (including the negative values for Trend-Driven and Susceptible and the Pre-AI rule of Appendix K §K.2), the quadrant threshold (5, 5), the creativity definition behind the usefulness axis, and the two M1 boundaries. Every configuration is run on both layers of catalog codes (§C.6.2): the adjudicated codes (H) and the revised codebook (V); the thirty firms carry my codes, which are the same in both. Two outcomes are counted separately throughout. Q1 entry requires Novelty and Human-Usefulness at or above the threshold; entry into the cell additionally requires all six faces of §C.6.1, read strictly (M3 = Deep Human-Centric) and leniently (M3 = Partial or Deep, in parentheses in the tables). Across the 51 configurations of this appendix the cell holds the same entries in every configuration: AI Ethics Framework (T155) under the adjudicated codes, and AI Ethics & Governance (T143), T155, and AI Governance (T158) under the revised codebook, joined by Responsible AI (T157) under the lenient reading in 49 of the 51; no firm enters the cell in any configuration under either reading. The quadrant counts move with the scoring choices, and the tables report how far. Every table is produced by one deterministic script (sensitivity_sweep.py) from the two layer files and the Appendix K coefficients, and its canonical row reproduces the quadrant counts of §C.6.2 (10/2/54/56 and 6/1/53/62) and the firm distribution of Appendix C §C.6.2 (4/0/10/16). Earlier versions of this appendix reported fifteen configurations on my original codes, under which no entry carried all six faces.

Appendix C §C.6.3 counts 51 configurations. They are the rows of the seven tables of this appendix; some settings recur in more than one table, so 34 of the 51 are distinct settings. Anthropic's nine Q1 rows (§G.3) are seven distinct settings, and the eight of them at the novelty threshold of 4 are six.

| Weights<br>novelty D2 : D5 : D8a<br>usefulness M3 : D4 : D9 | Q1 entries human codes | Q1 entries revised codes | Q1 firms | Cell entries human codes | Cell entries revised codes | Cell entries revised, lenient | Cell firms |
| --- | --- | --- | --- | --- | --- | --- | --- |
| **Canonical: novelty 4:3:3, usefulness 4:3:3** | **10** | **6** | **4** | **1** | **3** | **4** | **0** |
| Novelty 5:3:2, usefulness 4:3:3 | 7 | 6 | 3 | 1 | 3 | 4 | 0 |
| Novelty 3:5:2, usefulness 4:3:3 | 12 | 9 | 9 | 1 | 3 | 4 | 0 |
| Novelty 2:3:5, usefulness 4:3:3 | 18 | 11 | 8 | 1 | 3 | 4 | 0 |
| Novelty 3:3:4, usefulness 4:3:3 | 12 | 7 | 8 | 1 | 3 | 4 | 0 |
| Novelty 4:3:3, usefulness 3:3:4 | 12 | 7 | 4 | 1 | 3 | 4 | 0 |
| Novelty 4:3:3, usefulness 3:4:3 | 12 | 7 | 4 | 1 | 3 | 4 | 0 |
| Novelty 4:3:3, usefulness 5:3:2 | 10 | 6 | 4 | 1 | 3 | 4 | 0 |

*Figure G.1. Q1 Entry and Cell Entry Across Eight Weight Configurations, Both Layers. Rows: the canonical configuration (novelty 4:3:3, usefulness 4:3:3) and seven alternatives (novelty 5:3:2, 3:5:2, 2:3:5, and 3:3:4 with usefulness 4:3:3; usefulness 3:3:4, 3:4:3, and 5:3:2 with novelty 4:3:3), all at the canonical threshold of 5. Columns: Q1 entries under the adjudicated codes and under the revised codebook, Q1 firms, cell entries under the adjudicated codes, under the revised codebook, and under the revised codebook read leniently, and cell firms. Shading runs within each column from the lowest value (white) to the highest (dark). Q1 counts move with the weights (entries 7 to 18 under the adjudicated codes and 6 to 11 under the revised*

*codebook; firms 3 to 9); the cell holds the same entries in every row (1 under the adjudicated codes; 3 under the revised codebook, 4 when read leniently) and no firm. The values are listed in the table below; the fifteen-configuration threshold-by-weight grid is in §G.6.*

| Weight configuration | Q1 entries: H · V | Q1 firms | Post-AI entries in Q1 | Cell: H · V (V lenient) · firms |
| --- | --- | --- | --- | --- |
| **Novelty 4:3:3 · usefulness 4:3:3 (canonical)** | 10 · 6 | 4 | T143 · T155 · T158 · T159 (V: + T157) | 1 · 3 (4) · 0 |
| **Novelty 5:3:2** | 7 · 6 | 3 | T143 · T155 · T158 · T159 (V: + T157) | 1 · 3 (4) · 0 |
| **Novelty 3:5:2** | 12 · 9 | 9 | T143 · T155 · T158 · T159 (V: + T157) | 1 · 3 (4) · 0 |
| **Novelty 2:3:5** | 18 · 11 | 8 | T143 · T155 · T158 (V: + T157) | 1 · 3 (4) · 0 |
| **Novelty 3:3:4** | 12 · 7 | 8 | T143 · T155 · T158 (V: + T157) | 1 · 3 (4) · 0 |
| **Usefulness 3:3:4** | 12 · 7 | 4 | T132 · T143 · T155 · T157 · T158 · T159 | 1 · 3 (4) · 0 |
| **Usefulness 3:4:3** | 12 · 7 | 4 | T132 · T143 · T155 · T157 · T158 · T159 | 1 · 3 (4) · 0 |
| **Usefulness 5:3:2** | 10 · 6 | 4 | T143 · T155 · T158 · T159 (V: + T157) | 1 · 3 (4) · 0 |

## G.1 Novelty Weights

The Novelty Score weights D2, D5, and D8a at 4:3:3 (Appendix K §K.1). The table varies these weights while the usefulness weights and the threshold stay at their canonical values.

| Novelty weights (D2 : D5 : D8a) | Entries Q1/Q2/Q3/Q4 : H | Entries Q1/Q2/Q3/Q4 : V | Firms Q1/Q2/Q3/Q4 | Post-AI entries in Q1 | Cell: H · V (V lenient) · firms |
| --- | --- | --- | --- | --- | --- |
| **4:3:3 (canonical)** | 10/2/54/56 | 6/1/53/62 | 4/0/10/16 | T143 · T155 · T158 · T159 (V: + T157) | 1 · 3 (4) · 0 |
| **3:3:4** | 12/2/54/54 | 7/1/53/61 | 8/0/10/12 | T143 · T155 · T158 (V: + T157) | 1 · 3 (4) · 0 |
| **5:3:2** | 7/2/54/59 | 6/1/53/62 | 3/0/10/17 | T143 · T155 · T158 · T159 (V: + | 1 · 3 (4) · 0 |

| Novelty weights (D2 : D5 : D8a) | Entries Q1/Q2/Q3/Q4 : H | Entries Q1/Q2/Q3/Q4 : V | Firms Q1/Q2/Q3/Q4 | Post-AI entries in Q1 | Cell: H · V (V lenient) · firms |
|---|---|---|---|---|---|
| | | | | T157) | |
| **3:4:3** | 13/2/54/53 | 8/1/53/60 | 8/0/10/12 | T143 · T155 · T158 · T159 (V: + T157) | 1 · 3 (4) · 0 |
| **Equal (3.33 each)** | 13/2/54/53 | 8/1/53/60 | 8/0/10/12 | T143 · T155 · T158 · T159 (V: + T157) | 1 · 3 (4) · 0 |

Q1 ranges from 7 entries (5:3:2) to 13 (3:4:3 and equal weights) under the adjudicated codes and from 6 to 8 under the revised codebook, and from three to eight firms. The Post-AI entries in Q1 are AI ethics, governance, and safety frameworks in every row; AI Safety (T159) drops out when D8a is weighted most (3:3:4). Weights that lower D2 relative to D5 and D8a bring Samsung Electronics, Apple, Microsoft, and Boeing into Q1, firms whose Cardinality 3+ integration counts for more once escape on D2 counts for less; none of them is Post-AI. The cell holds the same entries in every row.

## G.2 Level Coefficients and the Pre-AI Rule

The canonical coefficients (Appendix K Tables K.1 and K.2) give Trend-Driven M3 and Susceptible D4 negative values, credit Instrumental M3 at 0.33, and score an uncoded D4 or D9 of a Pre-AI entry at 0.60 (the Pre-AI rule, Appendix K §K.2).

| Level coefficients | Entries Q1/Q2/Q3/Q4 : H | Entries Q1/Q2/Q3/Q4 : V | Firms Q1/Q2/Q3/Q4 | Post-AI entries in Q1 | Cell: H · V (V lenient) · firms |
|---|---|---|---|---|---|
| **Canonical coefficients** | 10/2/54/56 | 6/1/53/62 | 4/0/10/16 | T143 · T155 · T158 · T159 (V: + T157) | 1 · 3 (4) · 0 |
| **Zero floor (Trend-Driven 0, Susceptible 0)** | 10/2/54/56 | 6/1/53/62 | 4/0/10/16 | T143 · T155 · T158 · T159 (V: + T157) | 1 · 3 (4) · 0 |
| **Stronger negatives (Trend-Driven −0.5,** | 10/2/54/56 | 6/1/53/62 | 4/0/10/16 | T143 · T155 · T158 · T159 (V: + | 1 · 3 (4) · 0 |

| Level coefficients | Entries Q1/Q2/Q3/Q4: H | Entries Q1/Q2/Q3/Q4: V | Firms Q1/Q2/Q3/Q4 | Post-AI entries in Q1 | Cell: H · V (V lenient) · firms |
| --- | --- | --- | --- | --- | --- |
| **Susceptible −0.5)** | | | | T157) | |
| **Instrumental M3 = 0.00** | 7/5/66/44 | 6/1/69/46 | 4/0/10/16 | T143 · T155 · T158 · T159 (V: + T157) | 1 · 3 (4) · 0 |
| **Instrumental M3 = 0.50** | 12/0/47/63 | 7/0/46/69 | 4/0/7/19 | T132 · T143 · T155 · T157 · T158 · T159 | 1 · 3 (4) · 0 |
| **Pre-AI rule off (uncoded D4 or D9 = 0)** | 10/2/65/45 | 6/1/64/51 | 4/0/10/16 | T143 · T155 · T158 · T159 (V: + T157) | 1 · 3 (4) · 0 |
| **Pre-AI rule at 0.50** | 10/2/64/46 | 6/1/62/53 | 4/0/10/16 | T143 · T155 · T158 · T159 (V: + T157) | 1 · 3 (4) · 0 |
| **Pre-AI rule at 0.67** | 10/2/54/56 | 6/1/53/62 | 4/0/10/16 | T143 · T155 · T158 · T159 (V: + T157) | 1 · 3 (4) · 0 |

The negative values change no quadrant: removing them or doubling them leaves every count unchanged in both layers, because the entries and firms they touch stay on the same side of the usefulness threshold either way. The Instrumental credit matters most. At 0.00, Q1 falls from 10 to 7 and Q2 rises from 2 to 5 under the adjudicated codes, while the revised codebook keeps Q1 at 6 and Q2 at 1; in both layers Q4 shrinks (to 44 and 46) as entries lose the usefulness an instrumental orientation earns. At 0.50, Q1 rises to 12 and 7, and Human-AI Teaming (T132) and Responsible AI (T157) join the Post-AI entries in Q1. The Pre-AI rule moves Pre-AI entries between Q4 and Q3 and nothing else. Turned off, it sends eleven canonical Pre-AI entries from Q4 to Q3 in each layer, among them Disruptive Innovation (T001), Diffusion of Innovations (T015), and Absorptive Capacity (T030), because an AI-era dimension the entry never engaged is then read as low usefulness; at 0.50 ten move under the adjudicated codes and nine under the revised codebook, and at 0.67 none do. Q1, the Post-AI entries in Q1, the firm distribution, and the cell are the same under every value of the rule.

### G.3 Quadrant Thresholds

The canonical boundary is (5, 5), the midpoint of each 0–10 axis. The table moves the novelty threshold and the usefulness threshold together and separately.

| Thresholds (novelty, usefulness) | Entries Q1/Q2/Q3/Q4: H | Entries Q1/Q2/Q3/Q4: V | Firms Q1/Q2/Q3/Q4 | Post-AI entries in Q1 | Post-AI firms in Q1 | Cell: H · V (V lenient) · firms |
| --- | --- | --- | --- | --- | --- | --- |
| **(5, 5) canonical** | 10/2/54/56 | 6/1/53/62 | 4/0/10/16 | T143 · T155 · T158 · T159 (V: + T157) | none | 1 · 3 (4) · 0 |
| **(6, 6)** | 6/2/70/44 | 5/1/71/45 | 3/0/11/16 | T143 · T155 · T158 (V: + T157) | none | 1 · 3 (4) · 0 |
| **(4, 4)** | 16/1/31/74 | 9/0/33/80 | 10/0/7/13 | T132 · T143 · T155 · T157 · T158 · T159 | Anthropic | 1 · 3 (4) · 0 |
| **(5, 4)** | 12/0/32/78 | 7/0/33/82 | 4/0/7/19 | T132 · T143 · T155 · T157 · T158 · T159 | none | 1 · 3 (4) · 0 |
| **(4, 5)** | 13/4/52/53 | 8/1/53/60 | 9/1/9/11 | T143 · T155 · T158 · T159 (V: + T157) | Anthropic | 1 · 3 (4) · 0 |

Q1 ranges from 6 entries at (6, 6) to 16 at (4, 4) under the adjudicated codes and from 5 to 9 under the revised codebook, and from three to ten firms. Permissive thresholds admit Human-AI Teaming (T132) and Responsible AI (T157) to the Post-AI entries in Q1 and Anthropic to the Q1 firms; Anthropic is the only Post-AI firm that reaches Q1 anywhere in this appendix (9 of the 51 configurations), and it carries one of the six faces (M1) under the strict reading. Which quadrant is largest depends on the threshold (Q3 at (6, 6); Q4 at (4, 4) and at the canonical boundary), in both layers, so the body makes no claim about the relative size of Q3 and Q4 beyond the canonical distribution. The cell holds the same entries in every row.

## G.4 Thirty-Firm Sensitivity (Applied Mapping)

The firm codes are the same in both layers; the firm distribution under the configurations that move it most:

| Configuration | Firms Q1/Q2/Q3/Q4 | Q1 firms | Cell firms (lenient) |
|---|---|---|---|
| **Canonical coefficients** | 4/0/10/16 | NVIDIA · Tesla · SpaceX · 3M | 0 (0) |
| **Novelty 3:3:4** | 8/0/10/12 | Samsung Electronics · NVIDIA · Apple · Tesla · Microsoft · SpaceX · Boeing · 3M | 0 (0) |
| **Usefulness 3:3:4** | 4/0/8/18 | NVIDIA · Tesla · SpaceX · 3M | 0 (0) |
| **(4, 4)** | 10/0/7/13 | Samsung Electronics · NVIDIA · Apple · Tesla · Alphabet/Google · Microsoft · Anthropic · SpaceX · Boeing · 3M | 0 (0) |
| **(6, 6)** | 3/0/11/16 | NVIDIA · Tesla · SpaceX | 0 (0) |
| **Instrumental M3 = 0.00** | 4/0/10/16 | NVIDIA · Tesla · SpaceX · 3M | 0 (0) |

NVIDIA, Tesla, and SpaceX are Q1 in all 51 configurations of this appendix; they carry four of the six faces and miss M1 Post-AI and the M3 face. 3M is Q1 in 42: it leaves Q1 when D2 is weighted more heavily (novelty 5:3:2), when the thresholds are raised to 6, and under the unscaled Amabile axis (§G.5). Samsung Electronics, Apple, Microsoft, and Boeing join under a lower D2 weight or permissive thresholds, and Alphabet/Google and Anthropic join at (4, 4). Q2 is empty at the canonical specification and holds at most one firm in any configuration. No firm enters the cell in any configuration.

## G.5 Creativity-Definition Sensitivity (Stein 1953 versus Amabile 1996)

A reviewer might contest the choice of Stein (1953) as the normative anchor for Pillar 4 and ask whether the distribution survives a widely used contemporary alternative, Amabile's (1996) novelty-plus-appropriateness definition. The Novelty axis is unchanged. The usefulness axis becomes an appropriateness axis, $4 \cdot M3 + 3 \cdot D4$, without D9 Override Capacity, which operationalizes the institutional side of acceptance in time; Amabile's definition does not foreground acceptance by a group in time. Three variants are reported: with the Pre-AI rule kept for D4, with the M1 stratification dropped (so that the rule does not apply), and with the appropriateness axis rescaled from its 0–7 range to 0–10 so that the threshold of 5 sits at the same relative height.

| Usefulness definition | Entries Q1/Q2/Q3/Q4: H | Entries Q1/Q2/Q3/Q4: V | Firms Q1/Q2/Q3/Q4 | Post-AI entries in Q1 | Cell: H · V (V lenient) · firms |
|---|---|---|---|---|---|
| **Stein (canonical)** | 10/2/54/56 | 6/1/53/62 | 4/0/10/16 | T143 · T155 · T158 · T159 (V: | 1 · 3 (4) · 0 |

| Usefulness definition | Entries Q1/Q2/Q3/Q4: H | Entries Q1/Q2/Q3/Q4: V | Firms Q1/Q2/Q3/Q4 | Post-AI entries in Q1 | Cell: H · V (V lenient) · firms |
| --- | --- | --- | --- | --- | --- |
| | | | | + T157) | |
| **Amabile, Pre-AI rule kept** | 6/6/78/32 | 4/3/93/22 | 3/1/20/6 | T143 · T155 · T158 · T159 | 1 · 3 (3) · 0 |
| **Amabile, M1 stratification dropped** | 6/6/78/32 | 4/3/93/22 | 3/1/20/6 | T143 · T155 · T158 · T159 | 1 · 3 (3) · 0 |
| **Amabile, rescaled to 0–10** | 7/5/66/44 | 6/1/67/48 | 4/0/10/16 | T143 · T155 · T158 · T159 (V: + T157) | 1 · 3 (4) · 0 |

Unscaled, the appropriateness axis tops out at 7, so fewer entries clear a threshold of 5: Q1 falls to 6 and 4 and Q3 holds 78 and 93 entries (adjudicated codes and revised codebook), whether the M1 stratification is kept or dropped, and Responsible AI (T157) leaves Q1, so the lenient reading of the revised codebook holds three entries instead of four. Rescaled, the distribution under the adjudicated codes (7/5/66/44) is the one the Stein axis gives with the Instrumental credit at zero (§G.2), the revised codebook gives 6/1/67/48, and the firm distribution is exactly the canonical one (4/0/10/16). Under every variant the cell holds the same entries under the strict reading, and the Post-AI entries in Q1 are ethics, governance, and safety frameworks. The choice of Stein is theoretical rather than empirical (Appendix H §H.4): his third requirement, acceptance by a group in time, is what D9 and the M1 stratification operationalize, and it changes the quadrant counts, not the cell's occupants.

## G.6 Threshold-by-Weight Grid

To test whether the cell's occupancy is an artifact of the chosen threshold (5) or the chosen novelty weighting (4:3:3), both were varied jointly: three thresholds (4, 5, and 6, applied to both axes) crossed with five novelty weight vectors, the default 4:3:3 and four adversarial alternatives chosen to disturb the result as much as possible, including a D2-zeroed vector (0:5:5) that removes the escape dimension entirely and a D2-suppressed, integration-amplified vector (2:4:4).

| Threshold · novelty weights | Entries Q1/Q2/Q3/Q4: H | Entries Q1/Q2/Q3/Q4: V | Firms Q1/Q2/Q3/Q4 | Post-AI entries in Q1 | Post-AI firms in Q1 | Cell: H · V (V lenient) · firms |
| --- | --- | --- | --- | --- | --- | --- |
| **4 · 4:3:3** | 16/1/31/74 | 9/0/33/80 | 10/0/7/13 | T132 · T143 · T155 · T157 · T158 · | Anthropic | 1 · 3 (4) · 0 |

| Threshold · novelty weights | Entries Q1/Q2/Q3/Q4: H | Entries Q1/Q2/Q3/Q4: V | Firms Q1/Q2/Q3/Q4 | Post-AI entries in Q1 | Post-AI firms in Q1 | Cell: H · V (V lenient) · firms |
| --- | --- | --- | --- | --- | --- | --- |
| | | | | T159 | | |
| **4 · 2:4:4** | 41/6/26/49 | 32/2/31/57 | 15/0/7/8 | T132 · T143 · T155 · T157 · T158 · T159 (V: + T134) | Anthropic | 1 · 3 (4) · 0 |
| **4 · 5:3:2** | 13/1/31/77 | 7/0/33/82 | 10/0/7/13 | T132 · T143 · T155 · T157 · T158 · T159 | Anthropic | 1 · 3 (4) · 0 |
| **4 · 3:3:4** | 23/2/30/67 | 14/0/33/75 | 9/0/7/14 | T132 · T143 · T155 · T157 · T158 · T159 | Anthropic | 1 · 3 (4) · 0 |
| **4 · 0:5:5** | 40/6/26/50 | 31/2/31/58 | 15/0/7/8 | T132 · T143 · T155 · T157 · T158 (V: + T134) | Anthropic | 1 · 3 (4) · 0 |
| **5 · 4:3:3** | 10/2/54/56 | 6/1/53/62 | 4/0/10/16 | T143 · T155 · T158 · T159 (V: + T157) | none | 1 · 3 (4) · 0 |
| **5 · 2:4:4** | 17/3/53/49 | 8/1/53/60 | 8/0/10/12 | T143 · T155 · T158 (V: + T157) | none | 1 · 3 (4) · 0 |
| **5 · 5:3:2** | 7/2/54/59 | 6/1/53/62 | 3/0/10/17 | T143 · T155 · T158 · | none | 1 · 3 (4) · 0 |

| Threshold · novelty weights | Entries Q1/Q2/Q3/Q4: H | Entries Q1/Q2/Q3/Q4: V | Firms Q1/Q2/Q3/Q4 | Post-AI entries in Q1 | Post-AI firms in Q1 | Cell: H · V (V lenient) · firms |
| --- | --- | --- | --- | --- | --- | --- |
| | | | | T159 (V: + T157) | | |
| **5 · 3:3:4** | 12/2/54/54 | 7/1/53/61 | 8/0/10/12 | T143 · T155 · T158 (V: + T157) | none | 1 · 3 (4) · 0 |
| **5 · 0:5:5** | 34/12/44/32 | 25/8/46/43 | 14/1/9/6 | T143 · T155 · T158 (V: + T134, T157) | Anthropic | 1 · 3 (4) · 0 |
| **6 · 4:3:3** | 6/2/70/44 | 5/1/71/45 | 3/0/11/16 | T143 · T155 · T158 (V: + T157) | none | 1 · 3 (4) · 0 |
| **6 · 2:4:4** | 9/5/67/41 | 7/1/71/43 | 8/0/11/11 | T143 · T155 · T158 (V: + T157) | none | 1 · 3 (4) · 0 |
| **6 · 5:3:2** | 4/2/70/46 | 5/1/71/45 | 3/0/11/16 | T143 · T155 · T158 · T159 (V: + T157) | none | 1 · 3 (4) · 0 |
| **6 · 3:3:4** | 6/5/67/44 | 5/1/71/45 | 4/0/11/15 | T143 · T155 · T158 (V: + T157) | none | 1 · 3 (4) · 0 |
| **6 · 0:5:5** | 13/6/66/37 | 8/1/71/42 | 8/0/11/11 | T143 · T155 · T158 (V: + T157) | none | 1 · 3 (4) · 0 |

Across the fifteen configurations the Q1 count ranges from 4 entries (threshold 6, novelty 5:3:2) to 41 (threshold 4, novelty 2:4:4) under the adjudicated codes and from 5 to 32 under the revised codebook, and the cell holds the same entries in every one: T155 under the adjudicated codes; T143, T155, and T158 under the revised codebook, with T157 under its lenient reading; no firm under either reading. AI Ethics & Governance (T143), AI Ethics Framework (T155), and AI Governance (T158) are Post-AI entries in Q1 in all fifteen configurations in both layers, AI Safety (T159) in seven, and Human-AI Teaming (T132) in the five threshold-4 configurations; Responsible AI (T157) is in Q1 in those five under the adjudicated codes and in all fifteen under the revised codebook, and AI Literacy for Leaders (T134) joins in three under the revised codebook when D2 is weighted low or not at all. NVIDIA, Tesla, and SpaceX are Q1 firms in all fifteen configurations and 3M in twelve. Anthropic is Q1 in six (every threshold-4 configuration and the D2-zeroed vector at threshold 5) and never in the cell. The occupancy of the cell is therefore a property of the codes, not of a scoring choice; it holds even in the configuration that gives D2 zero weight.

## G.7 M1 Boundaries

M1 is coded as narrative position (§C.6.1, Appendix F §F.10), not mechanically from an entry's publication year: of the entries whose canonical sources predate 2018, 25 are coded Transitional under the adjudicated codes (28 under the revised codebook) and 2 Post-AI in both layers (AI Safety, T159, 2016; Multi-Agent Systems, T166, 1995), and 5 entries from 2018 and 2019 are coded Post-AI. The two boundaries, 2018 and late 2022, therefore matter only through the entries and firms near them, and the results depend on them as follows.

- Catalog quadrants. M1 enters the scores only through the Pre-AI rule (Appendix K §K.2), which applies to Pre-AI entries whose D4 or D9 is not coded. All 16 entries whose canonical source lies within one year of either boundary (2017 to 2019, 2021 to 2023) have coded D4 and D9 values in both layers, so moving any of them across a boundary changes no score and no quadrant.
- Catalog cell. Its occupants carry the Post-AI face by narrative position. The single occupant under the adjudicated codes, AI Ethics Framework (T155), rests on texts from 2019, within one year of the 2018 boundary; the further occupants under the revised codebook, AI Ethics & Governance (T143) and AI Governance (T158), rest on texts from 2018 onward. The entries coded Cardinality 3+ outside the Post-AI stratum all have canonical sources from 2013 or earlier, so FC-3 counts only Post-AI entries whose texts date from 2018 onward (T155 under the adjudicated codes; T143, T155, T156, T157, and T158 under the revised codebook).
- Firm cell. Under the strict M3 reading the three firms with the most faces (NVIDIA, Tesla, SpaceX) miss both the M1 and the M3 face, so the result does not depend on their M1 codes. Under the lenient reading they carry five faces and miss only M1 Post-AI: the result then rests on the Transitional coding of NVIDIA and Tesla, whose current architectural stacks were established in the 2018 to 2022 window (§C.6.1), and SpaceX is coded Pre-AI.

## G.8 Summary

**(1)** The cell holds the same entries in every configuration of every table: AI Ethics Framework (T155) under the adjudicated codes; T143, T155, and T158 under the revised codebook, with Responsible AI (T157) under its lenient reading in 49 of the 51 configurations; no firm, under either reading. All of them are AI ethics and governance frameworks.

**(2)** The Post-AI entries that reach Q1 are ethics, governance, and safety frameworks, joined under permissive settings by Human-AI Teaming (T132) and, under the revised codebook with D2 weighted low, AI Literacy for Leaders (T134). Post-AI entries at Cardinality 3+ number 1 of 23 under the adjudicated codes and 5 of 23 under the revised codebook (FC-3).

**(3)** At the firm level NVIDIA, Tesla, and SpaceX are Q1 in every configuration and carry four of the six faces, missing M1 Post-AI and M3. Anthropic is the only Post-AI firm that ever reaches Q1, and it carries one face (M1) under the strict reading.

**(4)** The quadrant counts are sensitive to the scoring choices, most of all to the threshold, the D2 weight, and the Instrumental credit; the Pre-AI rule moves Pre-AI entries between Q4 and Q3 and nothing else.

The occupancy of the cell therefore does not depend on a scoring choice, and the quadrant counts move within the bounds reported here. Readers who wish to re-score under other parameters can do so with the scoring formulas of §C.6.1, the coefficients of Appendix K, and the codings in Appendix A (both layers); the script sensitivity_sweep.py in the reproducibility deposit reproduces every table in this appendix from the two layer files.

# Appendix H: Full Five-Pillar Derivation (§C.6.1 Detail)

Appendix C §C.6.1 names the five bodies of work. This appendix gives the full derivation of each pillar (historical context, alternative-pillar justifications, and construct grounding) for readers who require coder-grade reference, together with the candidate construct Integrative Capacity (§H.3.1), Stein's requirements as AI-era registers (Table H.2), the pillar-to-position crosswalk (Table H.6), and the per-pillar statements that earlier versions carried in the main text (§H.7).

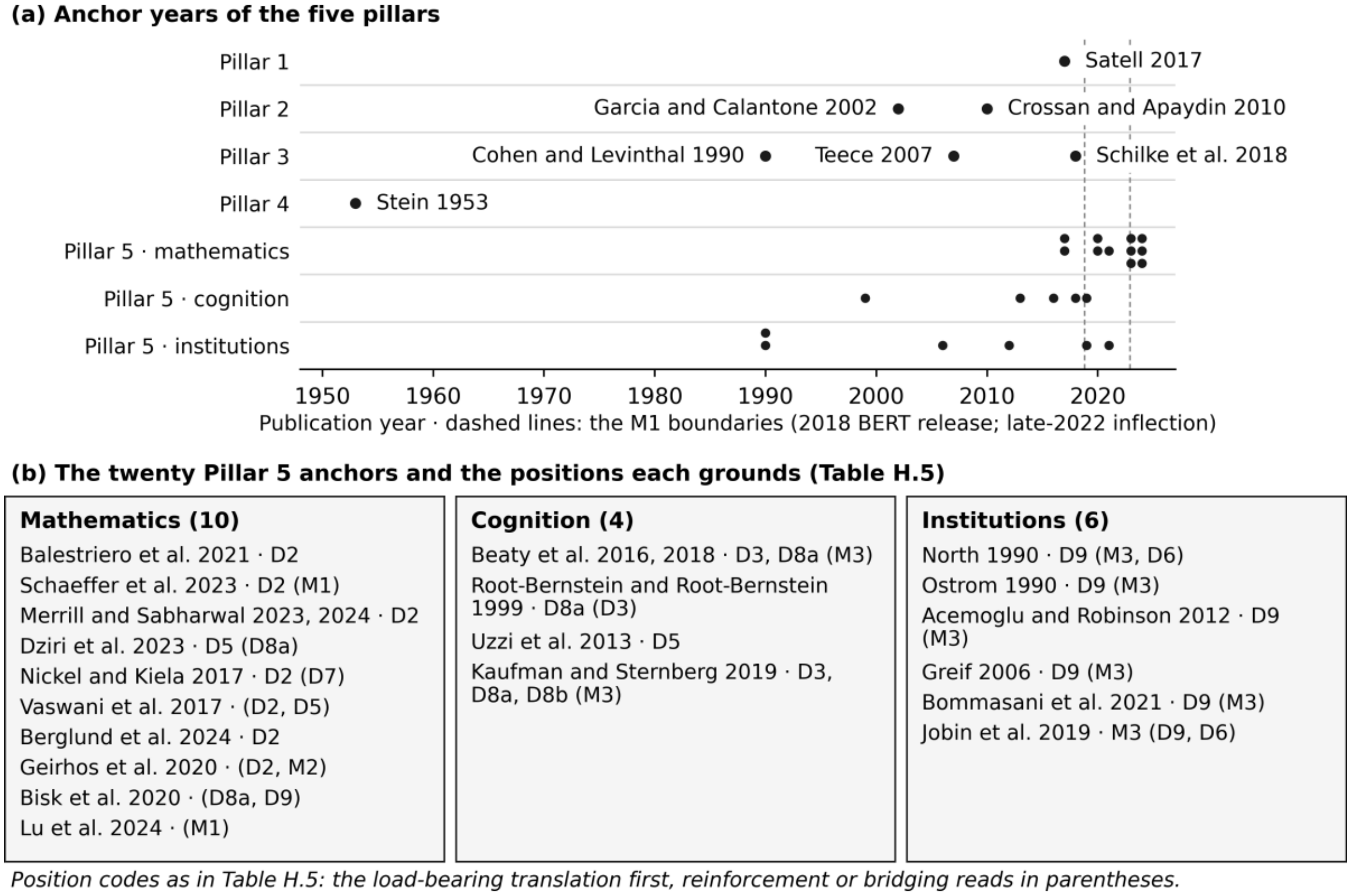

*Figure H.1. The Five Pillars: Anchor Years and the Twenty Pillar 5 Anchors. Panel (a): the publication year of every anchor work, one row per pillar and one per Pillar 5 layer; the dashed lines mark the two M1 boundaries (the 2018 BERT release and the late-2022 generative-AI inflection; Appendix F §F.10). Pillars 1 to 4 date from 1953 (Stein) to 2018 (Schilke et al.); the twenty Pillar 5 anchors date from 1990 to 2024, with all ten mathematics anchors from 2017 onward (the mathematical layer specifies what current AI systems cannot do; §H.5.4). Panel (b): the twenty anchors by layer (mathematics 10, cognition 4, institutions 6) with the coding positions Table H.5 gives each, the load-bearing translation first and reinforcement or bridging reads in parentheses.*

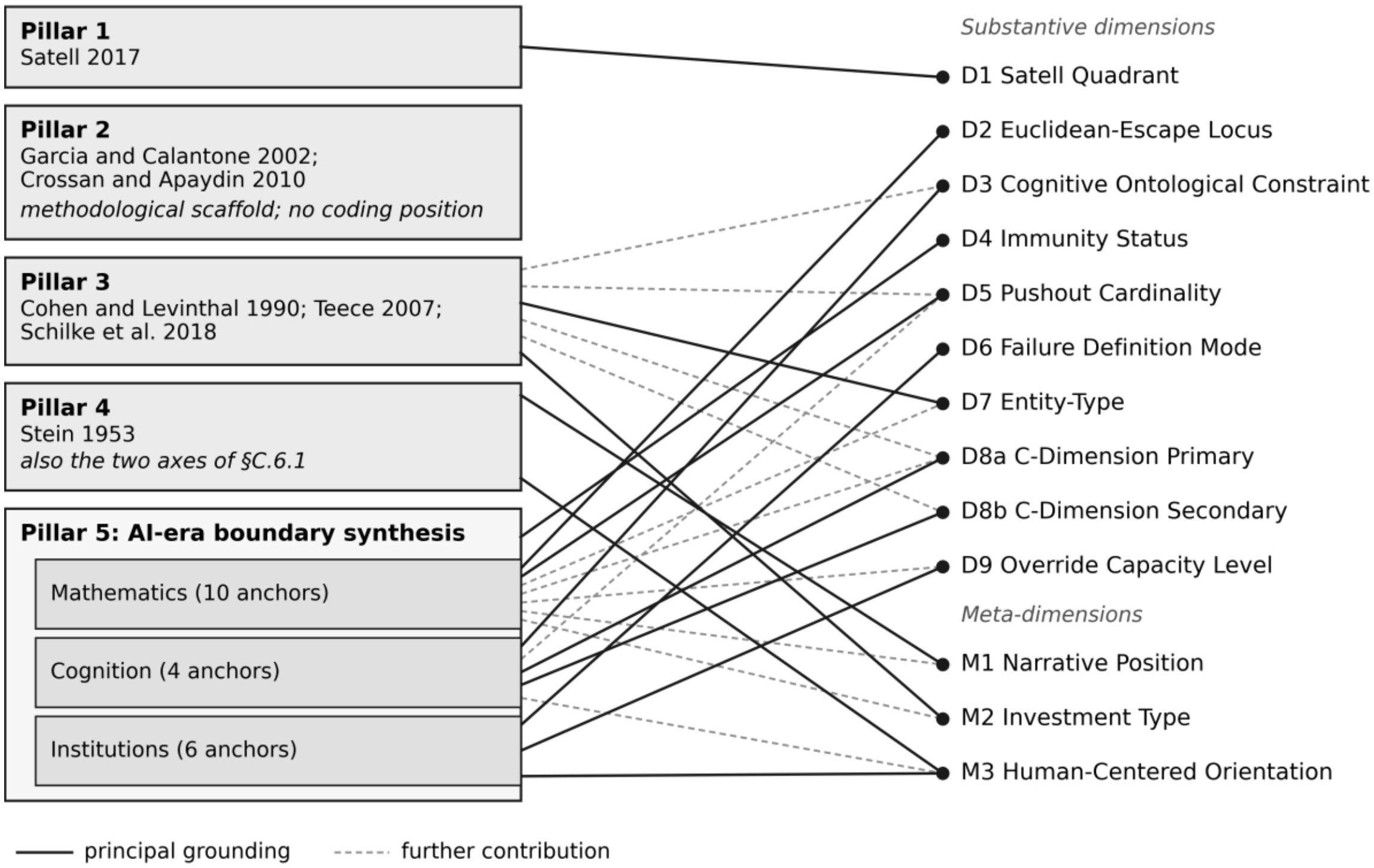

*Figure H.2. Five-Pillar Integration into the Thirteen Coding Positions: Bipartite Crosswalk. Left: the five pillars, with Pillar 5 drawn as its three layers. Right: the thirteen coding positions. Solid edges mark a position's principal grounding as its Appendix F grounding line and Table H.6 state it; dashed edges mark a further contribution, including the firm-level readings Pillar 3 supplies (§H.3) and the Table H.5 anchor translations that are not a position's principal grounding (for example, Uzzi et al. 2013 to D5). No single research lineage is the principal grounding of more than two substantive dimensions: Pillar 1 grounds D1 and Pillar 3 grounds D7, and Pillar 5 grounds the other seven through its three layers (mathematics: D2 and D5; cognition: D3 and D8; institutions: D6 and D9), with D4 bounded by the synthesis across them. Pillar 2 supplies the methodological scaffold and grounds no coding position.*

## H.1 Pillar 1: Satell's Innovation Matrix (Strategy)

The first pillar is Greg Satell's (2017) *Mapping Innovation*, which proposes a two-axis innovation typology based on problem definition (well-defined versus poorly-defined) and domain definition (well-defined versus poorly-defined). The resulting four-quadrant matrix yields four innovation types: Sustaining (well-defined problem, well-defined domain), Breakthrough (well-defined problem, poorly-defined domain), Basic Research (poorly-defined problem, poorly-defined domain), and Disruptive (poorly-defined problem, well-defined domain).

Satell's framework is significant for present purposes for three reasons. First, it is a contemporary practitioner-facing typology that re-grounds Christensen's (1997) Disruptive Innovation in a more general taxonomy of innovation types. Second, its assignment of Disruptive innovation to the poorly-defined problem, well-defined domain quadrant clarifies an ambiguity in Christensen's original formulation: disruption is not primarily about technical capability discontinuity but about problem-space ambiguity. Third, its quadrant-based structure provides a clean operational mechanism for Dimension 1 of the framework.

The present paper adopts Satell's quadrant assignments without modification, with one extension: where a theory plausibly addresses multiple quadrants without primary residence in any one, I assign it to a fifth category (Multi-Quadrant) rather than forcing a single-quadrant classification. The Multi-Quadrant category captures meta-frameworks (Business Model Canvas, Innovation Ambition Matrix, Three Horizons) and analytic methodologies (SWOT, JTBD) that are quadrant-agnostic by design.

Satell's framework is, however, insufficient for AI-era analysis on its own. The framework was developed before the 2020 LLM inflection and does not engage the question of what makes a domain well-defined when foundation models can extend their training distributions across arbitrary text and image content. I therefore position Satell's framework as the first axis of the multi-dimensional framework, not as the framework itself. Appendix C §C.6.1 sets out an updated Satell matrix for the AI era in which the two axes are reconceived as Novelty and Human-Usefulness, preserving Satell's four-quadrant structure while replacing its axis definitions with the normative register that Stein (1953; §H.4) makes explicit.

*Why Satell rather than Christensen, Henderson-Clark, or Abernathy-Clark as Pillar 1?* The choice requires justification because each of those alternatives is more heavily cited than Satell (2017). Three considerations motivated the choice. First, all four frameworks distinguish innovation types along two axes; only Satell's axes are problem-definition clarity and domain-definition clarity: precisely the two axes that foundation-model ecosystems most directly perturb (both problems and domains become partly LLM-mediated). Christensen's axes (performance trajectory, market segment) and Henderson-Clark's (component knowledge, architectural knowledge) describe phenomena that are largely orthogonal to LLM intervention and therefore offer weaker integration surfaces with Pillars 2–5. Second, Satell's explicit treatment of the Sustaining quadrant as a distinct and dominant innovation mode (rather than as a residual of Disruptive) supplies the diagnostic infrastructure this paper requires for the capability-locus question of §1. Third, Satell's framework is substantially less intertwined with a specific substantive theory of incumbent failure than Christensen's, making it easier to compose with the typology tradition (Pillar 2), the capability lineage (Pillar 3), the creativity definition (Pillar 4), and the integrated AI-boundary pillar (Pillar 5) without committing to contested causal claims. I treat this choice as a methodological commitment rather than as a claim that Satell dominates the alternatives on all dimensions; D1 is not a face of the cell and does not enter the Novelty or Usefulness score (§C.6.1), so the cell result does not depend on the choice, and the deposited codings allow readers to recode D1 under Christensen- or Henderson-Clark-based alternatives.

## H.2 Pillar 2: The Typology Tradition: From Garcia-Calantone to Crossan-Apaydin

The second pillar is the innovation-typology tradition that supplies this paper's direct methodological ancestry. Two texts anchor the tradition: Garcia and Calantone (2002) in the *Journal of Product Innovation Management*, and Crossan and Apaydin (2010) in the *Journal of Management Studies*. Together they supply the two methodological moves this paper extends: content-analytic mapping of the innovation terminology corpus (Garcia-Calantone) and integrative framework synthesis across heterogeneous determinants (Crossan-Apaydin): and together they set the standard against which the 122-theory cartography must be evaluated.

Garcia and Calantone's (2002) review of the literature from marketing, engineering, and new product development established that the innovation management field had developed a proliferation of overlapping terminologies that resisted theoretical reconciliation. Their proposed resolution, a cleaner typology that distinguished radical from incremental on the basis of marketing and technological discontinuity, has substantially shaped how the field operationalizes innovation type. Their contribution was methodological as much as substantive: they demonstrated that systematic, reproducible, corpus-level analysis of innovation terminology was both possible and generative. I inherit this methodological posture directly. Where Garcia and Calantone reviewed that literature for terminological consistency, I examine 122 theories for dimensional under-specification. Where their resolution was a cleaner two-axis typology, ours is a thirteen-position cartographic framework that preserves their analytic rigor at a structurally more complex scale.

Crossan and Apaydin (2010) extended the Garcia-Calantone methodological posture in a different direction. Their systematic review of 27 years of research, synthesized into one multi-dimensional framework that links leadership, innovation as a process, and innovation as an outcome, demonstrated that heterogeneous frameworks could be composed into a single explanatory architecture without loss of their individual analytic content. This is precisely the move the present paper performs: extending the object from a body of research to 122 named theories, and the structure from determinants and outcomes to the thirteen coding positions of §C.6.1. The Crossan-Apaydin template also supplies an important discipline: framework integration is not framework elimination. The 122 theories in the catalog retain their individual identities in Appendix A; the cartographic structure merely enables their relationships, gaps, and overlaps to become theoretically visible.

The two texts together ground three commitments of the present work. First, analytical engagement with a defined corpus rather than pure theoretical speculation: this paper's 122 theories are a corpus-level object, not a conceptual sketch. Second, a dimensional architecture that is engineered rather than inherited: the thirteen coding positions (§C.6.1) are products of conceptual design (Whetten, 1989; Jaakkola, 2020), made for the AI-era phenomenon, not legacy categories applied to a new domain. Third, contestability: both Garcia-Calantone's typology and Crossan-Apaydin's integration have been productively contested since their publication, and I expect the same for this paper's framework. Appendix A makes all dimensional codings explicit and public to support this contestation.

One final note about the Pillar-2 choice. I did not choose Henderson and Clark (1990) as Pillar 2 despite its foundational status because its architectural-modular distinction, while methodologically rigorous, addresses a phenomenon (component vs. architectural knowledge) that is largely orthogonal to the AI-era structural variables (Euclidean-escape, convergence capacity, override capacity) that this paper must engage. Henderson-Clark remains in the catalog (Theory 005) and is discussed as Pair 1 of the discriminant evidence in Appendix I §I.5; it is not load-bearing for the framework's foundation.

## H.3 Pillar 3: The Absorptive-Dynamic Capability Lineage (AC-DC)

The third pillar is the strategic-capability lineage that runs from Cohen and Levinthal's (1990) Absorptive Capacity construct through Teece's (2007) Dynamic Capabilities framework to Schilke, Hu, and Helfat's (2018) content-analytic consolidation. I treat this lineage as a single pillar: rather than, say, picking Dynamic Capabilities alone as the Pillar 3 anchor: because the paper's gap analysis (Appendix J) and the Integrative Capacity candidate (§H.3.1), which the cartography points toward as a possible third member of the strategic capability lineage, both require the pairing. AC without DC cannot explain the strategic-management generation that followed Cohen-Levinthal; DC without AC loses the organizational-learning foundation on which the tradition's claim to integrative capability rests. The pairing, with Schilke-Hu-Helfat's consolidation layer, supplies exactly the grammar into which AI-era strategic capability must be translated.

Cohen and Levinthal's (1990) Absorptive Capacity construct established that organizational capability is both cognitive and organizational. The tradition's subsequent elaborations: Zahra and George (2002) reconceptualizing AC as a four-dimensional dynamic capability; Lane, Koka, and Pathak (2006) issuing a reification critique; Todorova and Durisin (2007) restoring the recognition stage; Volberda, Foss, and Lyles (2010) consolidating a multi-level agenda: collectively demonstrated that learning and capability are two registers of the same phenomenon. This is the organizational-learning foundation the present paper inherits.

Teece, Pisano, and Shuen (1997) and Teece's (2007) Sense-Seize-Transform framework extended the tradition from learning to action. Where Absorptive Capacity asked how do firms learn?, Dynamic Capabilities asked how do firms reconfigure to act on what they have learned? Eisenhardt and Martin (2000), Helfat et al. (2007), and the subsequent Dynamic Capabilities literature have refined the framework into a strategic-management canon now routinely applied to questions of firm adaptation, innovation, and competitive advantage. The tradition's signature insight: that capability is not a static stock of resources but a dynamic process of sensing opportunities, seizing them, and transforming the organization to exploit them: has become strategic management's dominant answer to the question of how firms generate and preserve competitive advantage under conditions of environmental change.

Schilke, Hu, and Helfat's (2018) content-analytic review of 240+ empirical Dynamic Capability studies in *Academy of Management Annals* supplies the third layer of the AC-DC lineage and the immediate precedent for this paper's gap analysis. Schilke and colleagues identified that, across the accumulated empirical literature, integration was the specific under-theorized micro-foundation relative to Sensing. Their review made a methodological move that this paper extends: they rendered a theoretical gap quantitatively visible through systematic corpus-level analysis. Where they identified the integration gap within Dynamic Capability theory, this paper identifies it within the broader innovation-theory catalog and names, as a candidate only, Integrative Capacity (IC; §H.3.1) for the capability that would sit at that location, awaiting full construct development by the broader strategy and innovation community.

The AC-DC lineage, read as a single pillar, grounds three elements of the present framework. First, it supplies the capability grammar into which the AI era must be translated; the phenomenon of LLM-era innovation is not best understood as a new technology to be deployed but as a new class of strategic variable to be absorbed, sensed, seized, transformed, and: critically: integrated. Second, it supplies the methodological precedent for corpus-level gap analysis at the strategic-management level; Schilke-Hu-Helfat's 240+ study review is the methodological ancestor of the gap analysis in Appendix J. Third, it supplies the cartographic location of the third member: if AC and DC are accepted as the first two members of the strategic capability triad, the cartography locates where a third member would sit (IC, the candidate stated in §H.3.1): the territory that the AC-DC lineage's own unresolved integration gap leaves open, open to the broader strategy and innovation community for full construct development.

### H.3.1 Integrative Capacity: Definition, Axioms, and Propositions

The pattern of §C.6.1, a cell that AI ethics and governance documents can fill and that no innovation framework and no firm fills, suggests, but does not by itself prove, the need for a firm-level capability construct that existing typologies do not specify. I refer to this candidate construct as Integrative Capacity (IC): the capability to synthesize heterogeneous structural domains into a coherent firm-architecture-level output under foundation-model conditions. IC differs from Absorptive Capacity, which concerns the recognition and assimilation of external knowledge, and from Dynamic Capability, which concerns sensing, seizing, and reconfiguring within an established competitive landscape; its distinguishing feature is cross-domain synthesis at the level of firm architecture. Schilke et al. (2018) identify this integration micro-foundation as the most directly under-theorized at the Dynamic Capability level, and Chin et al. (2025) find that AI, treated as a dynamic capability, works through a firm-level mediator (green innovation). IC is a candidate mechanism implied by the cartography, not yet a tested construct, and the cell result does not depend on it: the six-face coding rules return the same occupants (1 of 122 under the adjudicated codes, 3 under the revised codebook, 0 of 30 firms) whether or not IC is admitted as a construct (§C.6.3, Appendix E §E.5), so the result would stand unchanged if a reader rejected the IC label entirely.

Although a full theory of IC is reserved for separate companion work, the cartography fixes its minimal form precisely enough to keep the argument self-contained. IC is a firm-level capability (a process), whereas the cell is an outcome (a position in the matrix); the two are not definitionally identical, so the necessary-condition statement below is not circular. Three axioms specify the candidate construct. IC-A1 (cross-domain synthesis): IC integrates three or more heterogeneous structural domains into a single deployable firm-architecture-level output, which distinguishes it from Absorptive Capacity's single-domain assimilation and Dynamic Capability's within-landscape reconfiguration. IC-A2 (architectural embedding): the synthesizing operation is embedded at the level of firm architecture rather than individual cognition or institutional rule, so that it persists across personnel and product cycles. IC-A3 (substrate-substitution survival): the resulting capability remains value-creating when the foundation-model substrate it draws on improves, diffuses, or is substituted. IC-A2 corresponds to the locus test and IC-A3 to the persistence test of Section 6. The coding instrument measures neither (§C.6.4): M2 and D4 (Appendix F §§F.11 and F.4) are the coded positions nearest to them. M2 is derived from other codes for frameworks and coded directly for firms. From these axioms two falsifiable propositions follow. Proposition 1 (cell necessity): a firm occupies the Q1 by Post-AI by firm-architecture cell only if it holds IC in the sense of IC-A1 through IC-A3. It is falsified by a firm in the cell that lacks one of the three axioms. Proposition 2 (operational sufficiency): read through the coding instrument, IC-A1 corresponds to D5 = Cardinality 3+ with an integrative D8a code (C4 Integrative or Cross-cutting), IC-A2 to M2 = Euclidean-Escape, and IC-A3 to D4 = Immune; a firm that holds IC in this operational sense, sits in the Post-AI stratum, codes M3 = Deep Human-Centric, and codes D2 at an escape level occupies the cell. The conjunction fixes all six faces, and under the Appendix K coefficients it also guarantees Q1 (Novelty of at least 7.93 and Human-Usefulness of at least 7.00, against the threshold of 5). Because the correspondence is operational, Proposition 2 is falsified when IC measured independently of the thirteen codes is present in a Post-AI firm with a Deep orientation and an escape-level D2 coding whose codes nevertheless miss a face. Its contrapositive gives the firm-level result its meaning: no firm in the reviewed corpus combines IC with the Post-AI stratum, a Deep human-centric orientation, and Euclidean escape under my codes. The corpus bears this reading out: the three firms that hold the operational IC profile (NVIDIA, Tesla, and SpaceX; Appendix I §I.5, Pair 4) sit outside the Post-AI stratum and code M3 = Partial. SpaceX, which announced its acquisition of the model developer xAI in February 2026, is the boundary case: under the M1 rule as fixed it remains Pre-AI, and §C.6.3 and Appendix E §E.6.4 report the faces it would carry if that rule were read otherwise. (§5.2 of earlier versions of the main text.)

One scope condition applies. The AC-DC lineage is overwhelmingly a firm-level tradition. Its application to venture-level and individual-cognitive phenomena is available (Volberda, Foss, and Lyles 2010 review the multi-level extensions) but not its primary subject matter. The present paper respects this scope condition by treating AC-DC as supplying the firm-level register of Dimensions 3 (Cognitive Ontological Constraint), 8 (C-Dimension Targeted), and the firm-architecture reading of Dimension 5 (Pushout Cardinality). Individual-cognitive grounding for these dimensions is supplied by the cognitive layer of Pillar 5, including the cognitive-neuroscience precedent (Beaty et al., 2016, 2018; §H.5.2).

## H.4 Pillar 4: Stein's Tripartite Definition of Creativity (1953)

The fourth pillar is Morris I. Stein's (1953) tripartite definition of creativity, published in the *Journal of Psychology* under the title *Creativity and Culture*. Stein's definition, now seventy-two years old, anchors the creativity-research tradition that runs through Amabile (1983, 1996), Csikszentmihalyi (1996), Sawyer (2012), Runco and Jaeger (2012), and the *Handbook of Creativity* tradition to the present. The present paper adopts Stein's definition as Pillar 4 because its three constitutive requirements: novel, tenable-or-useful-or-satisfying, and accepted by a group in some point in time: map directly onto the paper's structural (D2 + D5 + D8a), normative (M3 + D4 + D9), and temporal (M1) dimensions, supplying a seventy-two-year creativity-research scaffold that the AI era can inherit without reinvention.

Stein's definition reads: "The creative work is a novel work that is accepted as tenable or useful or satisfying by a group in some point in time" (Stein, 1953, p. 311). The definition has three constitutive requirements, each of which does load-bearing conceptual work.

Novel: the work must be new in a substantive sense, not merely a recombination of already-familiar elements in a familiar configuration. Stein left the operationalization of novelty open to the investigator; the subsequent literature has refined it variously as statistical infrequency (Simonton), surprise-adjusted generation (Boden), or the production of outputs that deviate from expected distributions (contemporary computational creativity). For present purposes, Stein's Novel requirement is directly operationalized by the combination of Dimension 2 (Euclidean-Escape Locus), Dimension 5 (Pushout Cardinality), and Dimension 8a (C-Dimension Primary, specifically C4 Integrative). A creative work is Novel in Stein's sense if, and to the extent that, it escapes the Euclidean-bound regime of the current representational substrate: whether by convex-hull exit, manifold-crossing, topology-shifting, or multi-domain pushout. The Novel requirement is thus translated, in the AI era, from a generic requirement of substantive newness into a specific requirement of structural departure from the mathematical boundary conditions that define current AI systems.

Tenable or useful or satisfying: the work must be accepted as valuable in at least one of three related registers. Tenable points toward epistemic defensibility (the work holds up under scrutiny), useful toward instrumental value (the work does something), and satisfying toward experiential-affective value (the work pleases, moves, or fulfills). The triadic structure of this requirement is the key to Stein's definition's enduring influence: it refuses to collapse creativity into any single value register. For present purposes, Stein's Useful requirement is directly operationalized by Meta-Dimension M3 (Human-Centered Innovation Orientation), Dimension 4 (Immunity Status), and Dimension 9 (Override Capacity Level). A creative work is Useful in Stein's sense if, and to the extent that, it (a) addresses substantive human and social problems, (b) advances human utility, satisfaction, and the enrichment of human life, and (c) contributes to long-term AI-human harmony and institutional durability. The triadic structure of Stein's Useful requirement is preserved in M3's three-element specification of Deep Human-Centric orientation.

Accepted by a group in some point in time: the work must achieve acceptance by a relevant community at a specific historical moment. This third requirement performs two functions. First, it is social: creativity is not solely an individual achievement but a relation between work and community. Second, it is temporal: the community is situated in a specific historical moment, and what that community accepts reflects the moment's epistemic, technological, and normative conditions. Stein's temporal requirement is directly operationalized by Meta-Dimension M1 (Narrative Position): Pre-AI (before 2018), Transitional (2018–2022), or Post-AI (2022+). The AI era, as M1 records, is a moment when the relevant community's acceptance conditions have undergone structural revision: a fact Stein's definition requires acknowledging rather than obscuring.

The correspondence between Stein's three requirements and the paper's operational dimensions is sufficiently tight that I take Stein's definition to supply not merely an additional pillar but the organizing normative principle across the framework. The correspondence is summarized in Table H.1.

**Table H.1.** *Stein (1953) Tripartite Definition: Direct Correspondence to Paper Dimensions.*

| Stein (1953) Requirement | Operational Dimension(s) | Register |
| --- | --- | --- |
| **Novel** | D2 Euclidean-Escape Locus + D5 Pushout Cardinality + D8a C4 Integrative | Structural / mathematical |
| **Tenable or useful or satisfying** | M3 Human-Centered Orientation + D4 Immunity Status + D9 Override Capacity | Normative / human-flourishing |
| **Accepted by group in some point in time** | M1 Narrative Position (Pre-AI / Transitional / Post-AI) | Temporal / communal |

This correspondence grounds the paper's central analytic move in §C.6.1: the two-by-two cartography of Novelty × Human-Usefulness, with a temporal stratification by M1, is not an arbitrary dimensional reduction of the thirteen coding positions. It is the direct operationalization of Stein's (1953) tripartite creativity definition for the AI era.

Read for the AI era, Stein's three requirements become three diagnostic registers, each operationalized through one layer of Pillar 5 (Table H.2).

**Table H.2.** *Stein's Three Creativity Requirements as AI-Era Diagnostic Registers.*

| Stein requirement | AI-era diagnostic interpretation | Framework role |
| --- | --- | --- |
| **Novel** | Structural novelty beyond interface-level recombination or model-dependent repackaging | Grounds the Novelty axis (D2, D5, D8a); mathematical layer §H.5.1 |
| **Tenable, useful, or satisfying** | Human-useful value that is not exhausted by externally supplied model capability | Grounds the Human-Usefulness axis (M3, D4, D9); cognitive layer §H.5.2 |
| **Accepted by a** | Recognition by relevant field, | Grounds M1 Narrative Position |

| Stein requirement | AI-era diagnostic interpretation | Framework role |
| --- | --- | --- |
| **group at some point in time** | market, institutional, or practitioner communities within a temporal stratum | and the Pre-AI / Transitional / Post-AI stratification; institutional layer §H.5.3 |

Note. Table 4 and §4.6 of earlier versions of the main text.

Three final considerations support the Stein (1953) choice. First, the definition is external to the author's corpus: adopting it shifts the framework's normative foundation from an authorial stipulation to an engagement with a seventy-two-year creativity-research tradition. Second, Stein's definition has aged well: its core tripartite structure has survived multiple waves of creativity-research refinement (Amabile's componential model, Csikszentmihalyi's systems perspective, Sawyer's collaborative emergence, Runco's standard definition) and remains the tradition's stable methodological center of gravity. Third, Stein's definition is particularly well-adapted to the AI era because its Novel, Useful, and Accepted requirements track, respectively, the structural, normative, and temporal dimensions that AI-era innovation most acutely engages. I accordingly position Stein's (1953) tripartite definition as Pillar 4 of the framework, the explicit normative foundation from which the paper's cartographic architecture derives.

## H.5 Pillar 5: AI-Era Structural Boundaries: A Cross-Disciplinary External Synthesis

The fifth pillar synthesizes three external research lineages whose joint structure specifies the AI-era boundary conditions this paper maps. Unlike a single-tradition anchor, Pillar 5 draws its authority from the cross-disciplinary triangulation among twenty external works spanning foundation-model mathematics, creative-cognition neuroscience, and institutional economics. No component originates from the author. The three layers below are developed independently by external scholars; their integration into a single pillar is the paper's contribution at this layer.

### H.5.1 Mathematical Layer: Foundation-Model Capability Limits (D2 + D5)

Ten substantive anchor positions (across eleven referenced works, the Merrill-Sabharwal lineage spanning two publications) establish the structural bounds within which foundation models operate. The first five anchor positions (anchors [1]–[6], with [3] and [4] both belonging to the Merrill-Sabharwal lineage) supply the load-bearing translation chains in §H.5.1a; five additional anchors ([7a]–[7e]) extend the layer to capability-architectural, capability-failure-mode, embodiment-boundary, and capability-frontier registers (Table H.5).

**[1]** *Balestriero, Pesenti, and LeCun (2021)*, "Learning in High Dimension Always Amounts to Extrapolation" (arXiv:2110.09485, Meta AI). The paper proves that test points in high-dimensional spaces almost surely lie outside the convex hull of the training data, which has two immediate consequences for innovation theory: (a) every inference at deployment time is, strictly speaking, extrapolation; (b) the classical distinction between "memorization" and "generalization" becomes structural rather than behavioral. For this framework, this anchors the *Convex-Hull Bound* level of Dimension 2.

**[2]** *Schaeffer, Miranda, and Koyejo (2023)*, "Are Emergent Abilities of Large Language Models a Mirage?" (arXiv:2304.15004), awarded an *Outstanding Paper* at NeurIPS 2023. The paper demonstrates that apparent emergent abilities of LLMs dissolve under linear metrics and that non-linear or discontinuous metrics produce the appearance of threshold phenomena where the

underlying capability is smooth. For this framework, this anchors the reading of Post-AI capability as a continuous function of scale rather than a threshold the field must wait for.

**[3]** *Merrill and Sabharwal (2023)*, "The Parallelism Tradeoff: Limitations of Log-Precision Transformers" (TACL Vol 11, pp. 531–545; arXiv:2207.00729). The paper proves that log-precision Transformers are simulable by constant-depth logspace-uniform threshold circuits ($TC^0$) and therefore cannot solve P-complete problems such as linear equalities or context-free grammar membership. For this framework, this anchors the Manifold-Crossing level of Dimension 2: problems whose solution requires capabilities outside $TC^0$ are structurally outside the Transformer substrate's reach.

**[4]** *Merrill and Sabharwal (2024)*, "The Expressive Power of Transformers with Chain of Thought" (ICLR 2024; arXiv:2310.07923). The paper extends the 2023 TACL result by showing that intermediate generation (chain-of-thought) conditionally escapes the $TC^0$ bound depending on decoding length. The empirical chain-of-thought-as-reasoning-elicitation procedure that motivates this theoretical result is established by Wei et al. (2022) at NeurIPS, "Chain-of-Thought Prompting Elicits Reasoning in Large Language Models," whose multi-task performance gains supply the behavioral signature the Merrill-Sabharwal expressivity result formalizes. For this framework, this establishes that Topology-Shifting (Dimension 2's strongest escape mode) is not categorically unavailable but requires structural architectural additions that distinguish true escape from simulated escape.

**[5]** Dziri et al. (2023), "Faith and Fate: Limits of Transformers on Compositionality" (NeurIPS 2023; arXiv:2305.18654). The paper demonstrates that Transformer accuracy on compositional tasks (multi-digit multiplication, logic puzzles, dynamic programming) decays exponentially with compositional depth, indicating that multi-step compositional reasoning is reduced to linearized subgraph matching. For this framework, this anchors *Pushout Cardinality 3+* as the structural escape mode at Dimension 5: cross-domain integration at three or more heterogeneous layers exceeds the substrate's compositional capacity. Footnote 3 on the term "Pushout Cardinality." The construct is named after the categorical pushout (a colimit of a span in category theory), but the present paper does not undertake a formal categorical formalization. The term is used as an operational metaphor for counting heterogeneous-domain integration: a theory codes Pushout Cardinality 1 if it integrates one domain, 2 if two, and 3+ if three or more heterogeneous knowledge / capability / institutional domains are integrated into a single output. The diagnostic value of the metric rests on its empirical correlation with Dziri et al.'s compositional-decay evidence (multi-step compositional reasoning fails for Transformers above a threshold depth) rather than on categorical rigor (objects, morphisms, universal property are not specified). A subsequent paper that formalizes Pushout Cardinality categorically: defining the relevant category, span, and universal property: is a research direction this paper opens but does not undertake.

**[6]** *Nickel and Kiela (2017)*, "Poincaré Embeddings for Learning Hierarchical Representations" (NeurIPS 2017; arXiv:1705.08039). The paper establishes hyperbolic geometry's representational advantage for hierarchical data, demonstrating that embeddings in the Poincaré disk capture tree-structured relationships that Euclidean embeddings cannot. The hyperbolic-embedding research program has since extended to full language-model architectures, with Liu et al. (2025) "Hyperbolic Language Models" (EMNLP 2025 Proceedings) demonstrating that the representational-geometry escape can be carried into autoregressive language generation. For this framework, this motivates Topology-Shifting as a representational escape mode distinct

from Manifold-Crossing: the escape can be achieved not by transcending computational complexity but by changing the representational geometry.

Together these six works anchor Dimension 2 (Euclidean-Escape Locus with four levels: Convex-Hull Bound / Manifold-Crossing / Topology-Shifting / Multi-Regime) and Dimension 5 (Pushout Cardinality).

**[7a]** Vaswani et al. (2017), "Attention Is All You Need" (NeurIPS 2017; arXiv:1706.03762). The paper introduces the Transformer architecture whose capacity and limitation patterns ([1]–[6]) presuppose. For this framework, this anchor supplies the architectural reference against which the D2 escape modes are read: the Transformer is the substrate whose convex-hull, $TC^0$, compositional-depth, and representational-geometry properties the rest of the layer translates into innovation-discriminative variables.

**[7b]** Berglund et al. (2024), "The Reversal Curse: LLMs Trained on 'A is B' Fail to Learn 'B is A'" (ICLR 2024; arXiv:2309.12288). The paper demonstrates that LLMs trained on directional statements fail to systematically recover the inverse, exposing a representational asymmetry that the substrate cannot self-correct. For this framework, this anchor sharpens D2's distinction between forward-direction inference within the trained substrate and symmetric structural understanding required outside it, reinforcing the Convex-Hull Bound to Manifold-Crossing boundary.

**[7c]** Geirhos et al. (2020), "Shortcut Learning in Deep Neural Networks" (*Nature Machine Intelligence* 2(11), 665–673). The paper characterizes the systemic failure mode whereby deep networks acquire decision rules that work on training distributions but fail on shifted inputs, attributing this to the substrate's structural inability to distinguish principled features from incidental ones. The empirical foundation for distribution-shift fragility is established by Recht et al. (2019) "Do ImageNet Classifiers Generalize to ImageNet?" (ICML 2019), whose reproducibility-on-resampled-test-set degradation demonstrates that benchmark performance overstates the substrate's structural generalization. For this framework, this anchor grounds the M2 architectural reading of capability-substrate brittleness: a venture relying on substrate-internal capability inherits substrate-internal shortcut behaviour, which is invisible at the venture's marketing-position level but visible at D2 + M2.

**[7d]** Bisk et al. (2020), "Experience Grounds Language" (EMNLP 2020). The paper argues that language models trained without embodied or physical-world grounding cannot acquire the meaning relations such grounding supplies, even at scale. The cognitive-science foundation for this position is Barsalou's (2008) *Grounded Cognition* (Annual Review of Psychology, 59, 617–645) which establishes that human conceptual processing is rooted in modal sensorimotor simulation rather than amodal symbolic abstraction. For this framework, this anchor establishes the cognitive-embodiment boundary the substrate cannot cross, reinforcing the C1 Embodied gap in D8a and the D9 institutional override of physical-world commitments.

**[7e]** Lu et al. (2024), "The AI Scientist: Towards Fully Automated Open-Ended Scientific Discovery" (arXiv:2408.06292, Sakana AI preprint). The paper documents a deployed end-to-end automated AI research pipeline (idea → experiment → write-up → peer review) and characterises both its present capability and its remaining gaps, supplying the AI-era capability-frontier marker used in Pillar 5 (§H.5). For this framework, this anchor calibrates the end-to-end automation benchmark that defines the post-LLM threshold M1 will operationalize.

Anchors [7a]–[7e] extend the layer to ten substantive anchor positions (eleven referenced papers; [3] and [4] are co-authored by Merrill and Sabharwal within a single research lineage), matching the enumeration of "Math 10" in Table H.6. The §H.5.1a translation chains operate on the six load-bearing anchors [1]–[6]; the five additional anchors [7a]–[7e] are anchors of paradigm-context (architectural reference, failure-mode, embodiment-boundary, capability-frontier) rather than of direct dimensional translation. They strengthen the discriminative grounding without altering the load-bearing translation structure.

### H.5.1a Translation Chain: From Mathematical Results to Management-Theory Discriminative Dimensions

*From Balestriero-Pesenti-LeCun [1] to D2 Convex-Hull Bound level.* The mathematical claim is that in high dimensions, test points almost surely lie outside the training convex hull. The managerial translation: for an innovation theory whose operative substrate is a trained AI system, the theory's effective output space is bounded by what the training distribution spans; an innovation that requires operating outside that span is structurally *Convex-Hull Bound* in its innovation potential. This maps directly to D2's lowest level (Convex-Hull Bound): a theory-level discriminative claim that AI-anchored "innovation" within the training-distribution convex hull is categorically distinct from innovation that escapes it.

*From Merrill-Sabharwal [3]+[4] to D2 Manifold-Crossing vs Topology-Shifting levels.* The mathematical claim is that log-precision Transformers are simulable by $TC^0$ (cannot solve P-complete problems), and chain-of-thought conditionally escapes $TC^0$ depending on decoding length. The managerial translation: innovations whose problem solutions require capabilities beyond $TC^0$ are Manifold-Crossing (categorically unreachable by the substrate), while innovations whose solutions require architectural substrate changes are Topology-Shifting (conditionally unreachable). This maps to D2's intermediate (Manifold-Crossing) and upper (Topology-Shifting) levels, providing a principled discriminative scale for "AI-substrate-reachable" vs "AI-substrate-requires-new-architecture" innovation classes.

*From Dziri [5] to D5 Pushout Cardinality 3+ threshold.* The mathematical claim is that Transformer compositional-task accuracy decays exponentially with compositional depth. The managerial translation: innovations requiring cross-domain integration at three or more heterogeneous layers exceed the substrate's compositional capacity: providing the structural upper bound on the kind of integration current AI substrates can perform without human curation. This anchors D5's Cardinality 3+ level as the discriminative threshold beyond which innovation theories structurally require human integrative capacity rather than substrate-internal composition.

*From Nickel-Kiela [6] to D2 Topology-Shifting representational distinction.* The mathematical claim is that hyperbolic (Poincaré) geometry represents hierarchical data with a structural advantage Euclidean embeddings lack. The managerial translation: representational escape from the Euclidean convex-hull constraint is a non-computational escape mode (change the geometry, not the complexity class). This extends D2 beyond computational-complexity discrimination to include representational-geometry discrimination: a distinction that no pre-AI innovation typology had means to make.

From Schaeffer-Miranda-Koyejo [2] to D2 threshold reading. The mathematical claim is that apparent "emergent abilities" of LLMs are artifacts of non-linear metrics; capability is a smooth function of scale. The managerial translation: innovation theories that assume a threshold for AI-era capability (e.g., "AGI arrival" innovation strategies) misread the underlying substrate dynamics. This grounds D2's treatment of AI-era capability as continuous rather than thresholded, with direct consequence for how innovation theories at the Pre-AI / Transitional / Post-AI boundaries are classified on M1.

Together these chains render the D2 Euclidean-Escape Locus and the D5 Pushout Cardinality not as author-posited categories but as direct translations of peer-reviewed mathematical results into innovation-discriminative variables. The translation is explicit and contestable: a reader who rejects the Balestriero or Merrill-Sabharwal results can, at the same time, contest D2's levels: the dimension and its external anchor stand or fall together.

### H.5.2 Cognitive Layer: Human Convergence Capacity (D3 + D8)

Four works establish the cognitive architecture within which innovation requires capacities AI substrates cannot supply.

**[7]** *Beaty, Benedek, Silvia, and Schacter (2016)*, "Creative Cognition and Brain Network Dynamics" (*Trends in Cognitive Sciences* 20[2]: 87–95; DOI 10.1016/j.tics.2015.10.004). The review identifies the Default Mode Network × Executive Control Network × Salience Network (DMN × ECN × SN) coupling as the neural substrate of creative cognition, demonstrating that creativity is not localized to a single brain region but emerges from a dynamic coupling across networks that normally exhibit an antagonistic relationship. For this framework, this grounds Dimension 3's C1 Embodied, C2 Metacognitive, C3 Temporal, and C4 Integrative as neurologically distinct capacities whose joint operation is architecturally demanding.

**[8]** Beaty et al. (2018), "Robust prediction of individual creative ability from brain functional connectivity" (*PNAS* 115[5]: 1087–1092; DOI 10.1073/pnas.1713532115). The paper validates the DMN × ECN × SN coupling through connectome-based predictive modeling on 163 fMRI participants, demonstrating that high-creative ability is predicted by the strength of inter-network coupling rather than by intra-network activation. For this framework, this specifically validates C4 Integrative as the capacity whose neurological realization requires cross-network coordination: precisely the capacity AI substrates (single-architecture, single-network) cannot supply.

**[9]** *Root-Bernstein and Root-Bernstein (1999)*, *Sparks of Genius: The Thirteen Thinking Tools of the World's Most Creative People* (Houghton Mifflin). The book catalogs thirteen integrative cognitive tools (observing, imaging, abstracting, pattern-recognition, pattern-formation, analogizing, body-thinking, empathizing, dimensional-thinking, modeling, playing, transforming, synthesizing) that historically underlie world-class creative achievement across science, art, technology, and philosophy. For this framework, these thirteen tools inform the operational specification of Dimension 3.

**[10]** Kaufman and Sternberg (Eds.) (2019), *The Cambridge Handbook of Creativity* (2nd ed., Cambridge University Press). The handbook synthesizes alternative definitions: Amabile's novelty-plus-appropriateness, Csikszentmihalyi's domain-field-person systems, Boden's psychological-vs-historical novelty distinction: into a contemporary reference. For this framework, this work grounds the selection of Stein (1953) as Pillar 4's normative anchor by making the alternative definitions explicitly available for comparison (see §G.5 for the Stein-vs-Amabile sensitivity analysis).

Together these four works anchor Dimension 3 (four-dimensional C construct) and Dimension 8 (C-Dimension Primary / Secondary).

### H.5.2a Translation Chain: From Cognitive Neuroscience to Management-Theory Discriminative Dimensions

*From Beaty-Benedek-Silvia-Schacter [7] + Beaty [8] to D3's C-construct (C1/C2/C3/C4).* The neuroscience claim is that creative cognition emerges from DMN × ECN × SN network coupling: that creativity is architecturally a multi-network phenomenon, not a single-region or single-system phenomenon. The managerial translation: an innovation theory presupposes specific cognitive capacities in its operative agent (founder, manager, team), and those capacities are architecturally heterogeneous. D3's four-dimensional C construct (C1 Embodied, C2 Metacognitive, C3 Temporal, C4 Integrative) operationalizes this architectural heterogeneity as a discriminative variable: which C-dimension does an innovation theory's agent rely upon? An innovation theory that relies on C4 Integrative (cross-network coordination) is structurally different from one that relies only on C1 Embodied (sensorimotor grounding). This anchoring produces the distinctive prediction that innovation theories requiring C4: precisely the capacity Beaty's fMRI work shows is inter-network: are those least substitutable by AI substrates.

*From Root-Bernstein$^2$ [9] to D3's C-construct operational specification.* The cognitive-history claim catalogs thirteen integrative thinking tools that world-class creative achievement historically required. The managerial translation: innovations whose theoretical architecture does not engage these tools are likely to be categorically distinct from innovations that do. The thirteen tools operationally inform the specification of D3's four C-sub-dimensions: a direct pathway from a historical-psychology catalog to a contemporary management-theory discriminative variable.

From Sternberg-Kaufman [10] to Pillar 4 anchor selection + D3 alternative-definition discrimination. The meta-reference work makes explicit the alternatives to Stein (Amabile's novelty+appropriateness; Csikszentmihalyi's domain-field-person; Boden's psychological/historical). The managerial translation: selecting Stein (1953) over alternatives is not a stylistic choice but a principled one: only Stein foregrounds temporal acceptance, which is exactly what M1 operationalizes. This provides the translation chain for why Pillar 4's normative anchor selection matters for the D3 × M1 coupling in the 2×2 projection.

Together these four works translate into D3 (Cognitive Ontological Constraint) and D8 (C-Dimension Primary/Secondary) as direct operationalizations of peer-reviewed cognitive neuroscience: not as author-posited categories. A reader who rejects Beaty's DMN×ECN×SN coupling can, at the same time, contest D3's C4 Integrative level.

### H.5.3 Institutional Layer: Override Capacity (D9 + M3)

Six works establish the institutional conditions under which innovation can override dominant infrastructures.

**[11]** North (1990), *Institutions, Institutional Change and Economic Performance* (Cambridge University Press). North: awarded the 1993 Nobel Memorial Prize in Economic Sciences: establishes institutions as rules of the game (formal and informal) that shape transaction costs and thereby determine economic performance. For this framework, this anchors the conceptual primitive of Dimension 9: override capacity is not a behavioral property of individual firms but a structural property of the institutional arrangement they inhabit.

**[12]** Ostrom (1990), *Governing the Commons: The Evolution of Institutions for Collective Action* (Cambridge University Press). Ostrom: awarded the 2009 Nobel Memorial Prize in Economic Sciences: develops the framework of collective-action governance of shared resources, identifying the design principles under which common-pool resources are successfully governed. For this framework, this directly applies to foundation-model ecosystems: LLM capability is a

shared infrastructural resource whose governance requires institutional design, not market transactions alone.

**[13]** *Acemoglu and Robinson (2012)*, *Why Nations Fail: The Origins of Power, Prosperity, and Poverty* (Crown Business). Acemoglu: awarded the 2024 Nobel Memorial Prize in Economic Sciences: with Robinson distinguishes inclusive institutional arrangements (which distribute access and opportunity) from extractive arrangements (which concentrate them). For this framework, this informs Dimension 9's Override Capacity levels: an innovation's institutional override capacity depends on whether the surrounding institutional arrangement supports or suppresses new entrants.

**[14]** Greif (2006), *Institutions and the Path to the Modern Economy: Lessons from Medieval Trade* (Cambridge University Press). Greif formalizes institutions as equilibria of beliefs and behavioral rules, providing the game-theoretic foundation for institutional analysis. For this framework, this supplies the analytic apparatus by which override capacity is operationalized: the capacity to shift the equilibrium, not merely the capacity to disagree with it.

**[15]** Bommasani et al. (2021), "On the Opportunities and Risks of Foundation Models" (Stanford CRFM; arXiv:2108.07258). The report frames foundation models as infrastructural institutions that require governance at scale, developing the argument that foundation models are not products but infrastructures whose governance resembles the governance of public utilities more than the governance of proprietary technology. For this framework, this anchors the institutional reading of the AI capability boundary: the boundary is not only a mathematical fact (§H.5.1) but an institutional one.

**[16]** *Jobin, Ienca, and Vayena (2019)*, "The Global Landscape of AI Ethics Guidelines" (*Nature Machine Intelligence* 1: 389–399; DOI 10.1038/s42256-019-0088-2). The paper maps the global institutional response to AI through a content analysis of AI ethics guidelines. A normative-architecture complement is supplied by Floridi et al. (2018) "AI4People: An Ethical Framework for a Good AI Society" (*Minds and Machines*, 28(4), 689–707), whose five-principle architecture (beneficence, non-maleficence, autonomy, justice, explicability) provides the conceptual scaffolding the Jobin-Ienca-Vayena content analysis later maps empirically. For this framework, this grounds the empirical existence of institutional override work: ethics frameworks, regulatory principles, governance charters: that operationalizes Dimension 9 at the cross-national scale.

Together these six works anchor Dimension 9 (Override Capacity) and Meta-Dimension M3 (Human-Centered Orientation).

### H.5.3a Translation Chain: From Institutional Economics to Management-Theory Discriminative Dimensions

*From North [11] to D9's primitive.* The institutional-economics claim is that institutions are rules of the game that shape transaction costs and thereby determine economic performance. The managerial translation: an innovation's override capacity is not a behavioral property of the firm but a structural property of the institutional arrangement the firm inhabits. This primitive anchors D9 not as a firm-level variable but as an institutional-structural discriminative variable: a distinction that is impossible to make without North's foundational reframing.

From Ostrom [12] to D9 levels for foundation-model ecosystems. The 2009 Nobel result on collective-action governance identifies the design principles under which common-pool resources are successfully governed. The managerial translation: LLM capability is a shared infrastructural resource whose override capacity emerges from governance design, not from market transactions alone. This anchors D9's levels (Weak / Moderate / Strong Override) as design-principle-grounded gradations rather than as arbitrary ordinal categories.

From Acemoglu-Robinson [13] to D9's inclusive/extractive discriminator. The 2024 Nobel distinction between inclusive and extractive institutional arrangements translates directly into innovation context: an innovation's institutional override capacity depends on whether the surrounding arrangement supports or suppresses new entrants. This produces the discriminative reading of D9 levels that is absent from purely firm-level capability theories: a theory that presupposes inclusive institutional support codes differently on D9 than one that must operate under extractive arrangements.

From Greif [14] to D9's equilibrium-shifting operationalization. Greif's formalization of institutions as equilibria of beliefs and behavioral rules provides the game-theoretic foundation: override is the capacity to shift the equilibrium, not merely to disagree with it. This translates into a non-trivial D9 discrimination: an innovation that generates normative dissent without shifting behavioral equilibria codes at a lower D9 level than one that actually moves the equilibrium.

From Bommasani [15] to D9's infrastructural-institution reading. The Stanford CRFM report frames foundation models as infrastructural institutions requiring governance at scale. The managerial translation: D9's Strong Override level, applied to AI-era innovation, demands infrastructural-governance capacity: a capacity that pre-AI innovation theories did not need to specify because the underlying substrate was not infrastructural. This produces the AI-era-specific elevation of D9 as a load-bearing discriminative dimension.

From Jobin-Ienca-Vayena [16] to M3's empirical grounding. The content-analysis of global AI ethics guidelines grounds M3 (Human-Centered Orientation) not as an author-posited normative screen but as an empirically-observed global institutional response. The managerial translation: M3 levels (Deep Human-Centric / Partial / Instrumental / Trend-Driven / N/A) correspond to classificatory responses to AI-era innovation that are already institutionally articulated across 84 countries: not aspirations but observed institutional commitments that discriminate innovation orientations.

Together these six works translate into D9 (Override Capacity) and M3 (Human-Centered Orientation) as direct operationalizations of peer-reviewed institutional economics and global AI-ethics empirics: with three Nobel laureates' conceptual primitives anchoring the discriminative variable structure.

### H.5.4 Why the Three-Layer Synthesis Is the Pillar

The three layers integrate into a single pillar because they specify, at different analytic scales, the same structural object: the AI-era boundary condition within which innovation must operate. Layer 1 (Mathematical) specifies what current AI systems cannot do. Layer 2 (Cognitive) specifies what human cognitive capacities that inability makes durable. Layer 3 (Institutional) specifies what institutional capacities that durability makes governable. Each layer is independently grounded in external literature; their joint integration into Pillar 5 is the paper's contribution at the synthesis layer rather than at any individual layer.

This integration follows the Crossan-Apaydin (2010) methodological template applied to the AI-era phenomenon: where Crossan and Apaydin synthesized 27 years of innovation research into one multi-dimensional framework, I integrate twenty anchor positions across three disciplines (mathematics 10, creative-cognition neuroscience 4, institutional economics 6) into a three-layer boundary specification. The integration is defensible because the underlying works, all but one preprint (Lu et al. 2024), appear at top-tier venues (NeurIPS, TACL, ICLR, *Trends in Cognitive Sciences*, *PNAS*, *Nature Machine Intelligence*, Cambridge University Press) or are by Nobel laureates; the paper's role is to bring them into a single load-bearing structure for innovation theory.

### H.5.5 Table H.5: Twenty-Anchor Discriminative-Dimension Matrix

Table H.5 summarizes the twenty Pillar 5 anchors against the discriminative dimensions each anchor grounds. Each row identifies the anchor's bibliographic reference, the layer to which it contributes, and the dimensional positions for which the anchor supplies the external translation chain documented in §H.5.1a–§H.5.4.

**Table H.5.** *Pillar 5 Twenty-Anchor Discriminative-Dimension Matrix.* Primary Dim. names the coding position for which the anchor supplies its load-bearing translation; Secondary Dim. names reinforcement or bridging reads; a parenthesized Primary Dim. marks a paradigm-context position without a primary translation. Positions: D2 (Euclidean-Escape Locus), D3 (Cognitive Ontological Constraint), D5 (Pushout Cardinality), D6 (Failure Definition Mode), D7 (Entity-Type), D8a/b (C-Dimension Primary / Secondary), D9 (Override Capacity), M1 (Narrative Position), M2 (Investment Type), M3 (Human-Centered).

| # | Anchor (Position) | Layer | Primary Dim. | Secondary Dim. |
| --- | --- | --- | --- | --- |
| **1** | Balestriero-Pesenti-LeCun (2021) | Math | D2 Convex-Hull Bound | none |
| **2** | Schaeffer-Miranda-Koyejo (2023) | Math | D2 threshold-reading | M1 |
| **3** | Merrill-Sabharwal lineage (TACL 2023 + ICLR 2024, 2 works / 1 position) | Math | D2 Manifold-Crossing + Topology-Shifting | none |
| **4** | Dziri et al. (2023 NeurIPS) | Math | D5 Cardinality 3+ | D8a |
| **5** | Nickel-Kiela (2017 NeurIPS) | Math | D2 representational-geometry | D7 (Hyperbolic level) |
| **6** | Vaswani et al. (2017 NeurIPS) | Math | (architectural reference) | D2, D5 |
| **7** | Berglund et al. (2024 ICLR) | Math | D2 Convex-Hull ↔ Manifold-Crossing boundary | none |
| **8** | Geirhos et al. (2020 NMI) | Math | (substrate-failure-mode) | D2, M2 |
| **9** | Bisk et al. (2020 EMNLP) | Math | (embodiment boundary) | D8a C1, D9 |
| **10** | Lu et al. (2024) | Math | (capability-frontier) | M1 |
| **11** | Beaty-Benedek-Silvia-Schacter | Cognition | D3 + D8a C2 | M3 |

| # | Anchor (Position) | Layer | Primary Dim. | Secondary Dim. |
|---|---|---|---|---|
| | (2016, 2018) | | | |
| **12** | Root-Bernstein² (1999) | Cognition | D8a C4 Integrative | D3 |
| **13** | Uzzi et al. (2013 *Science*) | Cognition | D5 atypical-combination | none |
| **14** | Kaufman-Sternberg (2019) | Cognition | D3 + D8a/b | M3 |
| **15** | North (1990) | Institutions | D9 institutions-as-rules | M3, D6 |
| **16** | Ostrom (1990) | Institutions | D9 commons-governance | M3 |
| **17** | Acemoglu-Robinson (2012) | Institutions | D9 inclusive/extractive | M3 |
| **18** | Greif (2006) | Institutions | D9 belief-rule equilibria | M3 |
| **19** | Bommasani et al. (2021) | Institutions | D9 foundation-model governance | M3 |
| **20** | Jobin-Ienca-Vayena (2019 NMI) | Institutions | M3 AI-ethics global | D9, D6 |

Read across each row: the anchor's Layer identifies which of the three Pillar 5 layers it belongs to (Math 10 anchor positions / Cognition 4 / Institutions 6, totalling 20); the *Primary Dimension* names the discriminative dimension for which §H.5.1a–§H.5.3 provides the external translation chain; the *Secondary Dimension* (where listed) marks paradigm-context or reinforcement reads documented in the §H.5 narrative. Anchor position 3 covers the Merrill-Sabharwal lineage's two referenced works (TACL 2023 + ICLR 2024) jointly. Anchor positions 6 through 10 are five paradigm-context positions (architectural reference, substrate-failure-mode, embodiment boundary, capability-frontier) rather than primary discriminative translations; they strengthen the load-bearing translations supplied by positions 1–5 without altering their structure. Total anchor positions: 10 Math + 4 Cognition + 6 Institutions = 20.

## H.6 Dimension Derivation, Pillar Grounding, and Minimum Sufficiency

Appendix C §C.6.1 states in brief how the coding positions draw on the five pillars; the full statement follows, with the crosswalk table that earlier versions carried in the main text (Table H.6).

**Table H.6.** *Five-Pillar Crosswalk to the Nine Substantive Dimensions and Three Meta-Dimensions.*

| Pillar | Source | Primary dimensions | Framework role |
|---|---|---|---|
| **1: Satell Strategy (2017)** | Mapping Innovation | D1 Satell Quadrant | Problem-domain matrix |
| **2: Typology Tradition** | Garcia and Calantone 2002 JPIM + Crossan and Apaydin 2010 JMS | Methodological scaffold for the coding positions (§C.6.1) | Terminological rigor; dimensional coherence |

| Pillar | Source | Primary dimensions | Framework role |
| --- | --- | --- | --- |
| **3: AC-DC Lineage** | Cohen and Levinthal 1990 + Teece 2007 + Schilke et al. 2018 | M2 Investment Type; D7 Entity-Type; firm-level D8 | Capability grammar; integration gap |
| **4: Stein Creativity (1953)** | J. Psychology 36(2) | M3 Human-Centered; M1 Narrative Position; §C.6.1 two-by-two axes | Novel × Useful × Time-accepted |
| **5: AI-Era Structural Boundaries Synthesis** | Math (10) + Cognition (4) + Institutions (6); full enumeration in Table H.5 | D2 Euclidean-Escape; D3 Ontological (C1–C4); D5 Pushout Cardinality; D8a/b C-Dim; D9 Override; D6 Failure Definition (Non-failure framing); D4 Immunity; M3 Human-Centered | Cross-disciplinary AI-era boundary synthesis (twenty external anchors) |

Note. Table 3 of earlier versions of the main text.

Reading notes. Appendix F reports the full-catalog distribution of every dimension on both layers of codes (summarized in Appendix I Table I.4); the 30-theory pilot that preceded the full mapping is described in Appendix F §F.0. The cell (Q1 × Post-AI × firm-architecture) is marked on Figure K.0 in Appendix K and described in Appendix C §C.6.1. Operational rules, theoretical grounding narratives, illustrative cases, and the seven-layer pillar-dimension crosswalk visualization (Appendix F Figure F.2) are in Appendix F.

Minimum Sufficiency. Each dimension is included because its removal would render a specific analytical distinction impossible: Each dimension cluster carries a non-redundant analytical load. D1 anchors dialogue with the extant typology tradition (Section 2). D2 and D5 jointly capture the mathematical boundary conditions that distinguish AI-era innovation, operationalizing Stein's Novel requirement (§H.5.1). D3 and D8 discriminate the human cognitive capacity each innovation theory presupposes. D4 and D9 ground the AI-era substitutability analysis, separating LLM-vulnerable from LLM-immune configurations and grounding institutional governance capacity. D6 and D7 generate two further research directions, reverse-engineering theories against forward bias and the Constellation firm as an entity type (Appendix L §L.5). M1, M2, and M3 supply the three meta-axes Stein's (1953) tripartite definition requires: temporal group-acceptance, capital-compositional position, and normative human-flourishing. An eight- or seven-dimensional reduction would collapse at least one critical discrimination; the structure is minimum-sufficient by design, not ornamental. (Per-position removal tests: Appendix F §F.13, where twelve of the thirteen coding positions pass at least one test in both layers of codes; D8b, the secondary code within D8, passes neither and is kept for description.)

Each dimension derives from one or more of the five theoretical pillars. Each dimension anchors to one or more pillars: D1 derives from Pillar 1 (Satell), D3/D8 from Pillar 5 cognitive layer (Beaty/Root-Bernstein/Kaufman-Sternberg), D2/D5 from Pillar 5 mathematical layer (Balestriero/Schaeffer/Merrill-Sabharwal/Dziri/Nickel-Kiela), D9 from Pillar 5 institutional layer (North/Ostrom/Acemoglu-Robinson/Greif). D4, D5, D6, and D7 are anchored in the external pillars (D4 in the Pillar 5 boundary synthesis, D5 in its mathematical layer, D6 in its institutional layer, and D7 in the capability lineage of Pillar 3, with its Hyperbolic level in the mathematical layer) and specified through public coding rules (Appendix F). The meta layer (M1/M2/M3) stratifies the thirteen-coding vector along three analytically independent axes: temporal group-acceptance (M1), capital-compositional position (M2), and normative human-flourishing (M3). The principal visualization of the resulting framework, the Updated Satell Matrix with the cell marked at the Q1 × Post-AI × firm-architecture corner, appears as Figure K.0 in Appendix K, with the X-axis Novelty composite (D2 + D5 + D8a) and Y-axis Usefulness composite (M3 + D4 + D9) inline-defined alongside the matrix.

The pillar-dimension derivation relationships (Appendix H Figure H.2) follow a load-bearing constraint: no single research lineage is the primary grounding of more than two substantive dimensions. Pillar 1 grounds D1 and Pillar 3 grounds D7 (and supplies the firm-level readings of D3, D5, and D8); Pillar 5 grounds the other seven, but through three layers that are each the primary grounding of two (mathematics: D2 and D5; cognition: D3 and D8; institutions: D6 and D9), with D4 bounded by the synthesis across them. The distribution across lineages is deliberate and reflects the conceptual-engineering commitment that no one theoretical source dominates the framework. (Per-dimension derivation table appears in Appendix F; the per-face evidence for the cell at the catalog and firm levels is Figure E.2 in Appendix E §E.5.)

## H.7 The Five Pillars: Statements Moved from the Main Text

Appendix C §C.6.1 names each pillar; the full statements follow, including the per-pillar statements of earlier versions of Section 4.

The framework rests on five external bodies of work. Pillars 1–3 supply the strategic-management and capability registers (Satell's two-axis innovation map; the Garcia-Calantone and Crossan-Apaydin typology tradition; the Cohen-Levinthal Absorptive Capacity and Teece Dynamic Capability lineage). Pillar 4 supplies the normative register (Stein's tripartite definition of creativity). Pillar 5 supplies the post-2020 boundary conditions through a three-layer synthesis of foundation-model mathematics, creative-cognition neuroscience, and institutional economics. Table H.6 summarizes the crosswalk; Stein's requirements as AI-era registers (Table H.2) and the three meta-dimensions (Appendix F §F.10 to §F.12) close the statement. Full derivation, including historical context and Appendix H Figure H.1 (the anchor years of the five pillars, 1953 to 2024, and the twenty Pillar 5 anchors), is in Appendix H.

Pillar 1. Satell's (2017) problem-definition × domain-definition two-axis typology, yielding Sustaining, Breakthrough, Basic Research, and Disruptive. Satell is used as the projection scaffold because its problem-definition and domain-definition axes are the two that foundation-model ecosystems most directly perturb; the choice and its alternatives are discussed in §H.1.

Pillar 2. Garcia and Calantone (2002, JPIM) and Crossan and Apaydin (2010, JMS): the methodological ancestor, supplying both the content-analytic corpus method (Garcia and Calantone) and the framework-integration template (Crossan and Apaydin). The 122-entry catalog builds on their two reviews (§H.2).

Pillar 3. Cohen and Levinthal (1990) Absorptive Capacity + Teece (2007) Dynamic Capabilities + Schilke et al. (2018) integration-gap review. The AC-DC pairing supplies the firm-level capability grammar for the cartography. Cohen and Levinthal's (1990) Absorptive Capacity and Teece's (2007) Dynamic Capabilities supply two members of the firm-level capability grammar; the cartography points to an under-theorized synthesizing operation that translates absorbed knowledge into deployable cross-domain capability at the firm-architecture level. This gap motivates, but does not yet fully theorize, the Integrative Capacity construct, a candidate extension to the AC-DC grammar (axioms and propositions in §H.3.1).

Pillar 4. "The creative work is a novel work that is accepted as tenable or useful or satisfying by a group in some point in time." Stein's three requirements (Novel / Tenable-Useful-Satisfying /

Accepted-by-group-in-time) map directly onto the structural (D2 + D5 + D8a), normative (M3 + D4 + D9), and temporal (M1) registers of the framework. Among creativity definitions (Wertheimer 1945; Amabile 1996; Csikszentmihalyi 1996; Boden 2004; Kaufman and Sternberg 2019), Stein is adopted because it foregrounds the temporal-acceptance requirement as a separable operational variable mapping to M1; the alternatives remain compatible and are discussed in Appendix H §H.4. "The group" is translated from the individual creator's social environment to the field-level acceptance community (journal-citation, practitioner adoption, capital allocation). Full Stein-vs-alternatives analysis and the Table H.1 correspondence: Appendix H §H.4.

Pillar 5 synthesizes three external research lineages whose joint structure specifies the AI-era boundary conditions this paper maps. The source literatures are external; the synthesis is the original contribution. The synthesis claim is not merely that three literatures are cited together but that the three layers are jointly load-bearing: the mathematical layer alone grounds D2 and D5, the cognitive layer alone grounds D3 and D8, and the institutional layer alone grounds D9 and M3, so that removing any single layer would leave a specific face of the cell ungrounded and collapse the diagnostic. This joint-necessity is the falsifiable content of the synthesis, distinguishing it from a decorative co-citation of prestigious sources.

The mathematical layer does not claim to settle the ultimate limits of artificial intelligence. It is used more modestly: to supply a boundary-condition vocabulary for distinguishing model-dependent recombination from more durable forms of firm-level capability. Recent peer-reviewed work identifies recurrent limits and failure modes of foundation-model architectures, including reversal failures (Berglund et al. 2024), convex-hull extrapolation limits (Balestriero et al. 2021), emergence-as-measurement sensitivity (Schaeffer et al. 2023), $TC^0$ expressivity bounds with chain-of-thought escape conditions (Merrill and Sabharwal 2023, 2024), compositional decay (Dziri et al. 2023), and hyperbolic representational advantage (Nickel and Kiela 2017), with the full twenty-anchor set enumerated in Appendix H §H.5. For innovation theory, the relevance is not that every current limitation is permanent. It is that foundation-model capability is not an undifferentiated input: it has structural contours, and those contours affect whether an apparent innovation is controlled by the firm or supplied by an external substrate. The layer therefore anchors D2 and D5 as diagnostic variables rather than as formal mathematical claims, and Pushout Cardinality is used as an operational metaphor whose formal apparatus belongs to the cited literatures, not to this paper.

Four works anchor the Cognitive Layer. Beaty et al. (2016, 2018) ground integrative cognition in default-mode, executive-control, and salience network coupling (DMN × ECN × SN). Root-Bernstein and Root-Bernstein (1999) identify thirteen integrative tools shared across creative disciplines. Uzzi et al. (2013) document, across 17.9 million Web-of-Science papers, that atypical combination is the empirical signature of high-impact work. Kaufman and Sternberg (2019) supply the contemporary definitional synthesis.

Pillar composition is entirely external. All five pillars are drawn from external scholarly and canonical literatures, and the twenty external anchors enumerated in Appendix H §H.5 supply the complete anchoring of Pillar 5 (Math 10 + Cognition 4 + Institutions 6). This external composition mitigates the circularity concern that attaches to author-anchored theoretical treatises. The residual interpretive contribution, assembling twenty anchors into three layers and mapping each layer to specific dimensions, is mine and is stated as a boundary condition in Section 8 (Appendix C §C.3). The framework therefore does not reduce durability to mathematical escape from foundation-model limits: mathematical boundaries supply one register, and durable AI-era innovation requires joint configuration across mathematical, cognitive, institutional, normative, and firm-architectural registers.

The substrate-substitution boundary, interpreted across mathematical, cognitive, and institutional registers, is the connecting thread (Euclidean-escape is the formal label used in the dimensional codings). The meta-principle motivates §C.6.1's two-by-two cartography: its two axes are Stein's Novel and Useful operationalized through Pillar 5, and its temporal stratification is Stein's Accepted operationalized through M1. Stein's definition is not treated as a direct mathematical theory of AI-era innovation; it is used as a disciplined bridge between classical creativity theory and the paper's two-axis diagnostic (Novelty by Human-Usefulness, stratified by temporal acceptance).

Six works anchor institutions as rules, commons governance, inclusive vs extractive institutions, belief-rule equilibria, foundation-model infrastructural governance, and global AI-ethics guidelines: North (1990), Ostrom (1990), Acemoglu and Robinson (2012), Greif (2006), Bommasani et al. (2021), and Jobin et al. (2019).

# Appendix I: Full Mapping Results Detail (§C.6 Extended)

Appendix C §C.6.2 and §C.6.3 report the mapping results in compressed form (the eight firms built around foundation models are in Section 4 of the main text, and the thirty firms in Appendix E). This appendix gives them in full on both layers of codes: the quadrant distribution with the entries of each quadrant and the patterns per dimension (§I.1), notable profiles (§I.2), the aggregate results by dimension and the cross-dimensional correlations (§I.3), the thirty-firm commentary (§I.4), and construct-discriminant evidence (§I.5). The two layers are those of §C.6.2: the adjudicated codes (the codes adjudicated from two external coders for the 40 sampled entries, with my codes for the other 82) and the revised codebook (codebook v1.2 applied to the 82). Where the layers differ, values are given as adjudicated · revised.

## I.1 Quadrant Distribution and Patterns per Dimension

Table I.1 lists the entries of each quadrant on both layers.

Table I.1. Quadrant distribution of the 122 catalog entries under the adjudicated codes (H) and the revised codebook (V)

| Quadrant | H | V | Entries and profile |
| --- | --- | --- | --- |
| **Q1 True Innovation** | 10 (8.2%) | 6 (4.9%) | H: four AI ethics, governance, and safety frameworks (T143, T155, T158, T159); three ecosystem and open-innovation frameworks (T045, T065, T076); two systems-leadership theories (T113, T117); Learning Organization (T034). V: the same four AI frameworks, Responsible AI (T157), and Learning Organization (T034) |
| **Q2 High-Novelty/Low-Human-Value** | 2 (1.6%) | 1 (0.8%) | Human-AI Teaming (T132) in both layers, and Responsible AI (T157) under H. No firm of the thirty-firm corpus sits in Q2 (§C.6.2) |
| **Q3 Low-Novelty/Low-Human-Value** | 54 (44.3%) | 53 (43.4%) | Entries below both thresholds: 22 Pre-AI, 15 Transitional, and 17 of the 23 Post-AI entries under H; 20, 17, and 16 under V. For the pre-AI canon, historical influence is preserved; AI-era load-bearing capacity is not |
| **Q4 Sustaining Excellence** | 56 (45.9%) | 62 (50.8%) | The largest group: 46 Pre-AI and 10 Transitional entries under H; 48 Pre-AI, 13 Transitional, and one Post-AI entry (AI Literacy for Leaders, T134) under V. Strategy, capability, organizational-learning, and leadership frameworks whose Human-Usefulness score is retained by historical acceptance (Stein's third requirement; the Pre-AI rule of Appendix K §K.2) even as their Novelty score is modest in the AI-era sense |

Note. Each entry is counted once, in its quadrant under the canonical specification (Appendix K). H keeps the adjudicated external codes for the 40 sampled entries and my codes for the other 82; V applies the revised codebook to the 82 (§C.6.2). How the counts move under alternative

weights, thresholds, and level coefficients is reported in Appendix G. (Table 5 of earlier versions of the main text.)

## D1 Satell Quadrant

The 122 entries distribute across Satell's (2017) four quadrants in the same way in both layers (D1 is the same entry by entry), in a pattern consistent with Garcia and Calantone's (2002) diagnosis of taxonomic imbalance (Table I.4): Sustaining 73 (60%), Multi-Quadrant 32 (26%), Disruptive 9 (7%), Breakthrough 8 (7%), and Basic Research 0.

The Disruptive quadrant is not only sparse but temporally concentrated: 6 of the 9 entries were articulated between 1997 and 2011, and none postdates 2014, well before the large language model inflection point (2020). Only three Disruptive entries postdate 2011: Reverse Innovation (Govindarajan and Trimble 2012), Open Innovation 2.0 (Curley and Salmelin 2013), and Frugal Innovation (Radjou and Prabhu 2014). None codes a position on D2: all nine code N/A in both layers. This temporal gap is the first of the distributional results reported in this appendix: the dominant framework for identifying disruption was developed when AI was not yet a structural variable, and no later framework in the catalog has updated it.

## D2 Euclidean-Escape Locus

Dimension 2 shows a larger gap. Of the 122 entries, 99 under the adjudicated codes and 109 under the revised codebook (81% and 89%) code N/A: they do not engage any of the four structural-limit loci (Convex-Hull Bound, Manifold-Crossing, Topology-Shifting, Multi-Regime) whose mathematical anchors are summarized in Appendix H (Balestriero 2021; Schaeffer 2023; Merrill-Sabharwal 2023; Dziri 2023; Nickel-Kiela 2017). The others code Convex-Hull Bound (17 and 7), Multi-Regime (5 in both layers), and Manifold-Crossing (1 in both: Human-AI Teaming, T132); none codes Topology-Shifting. Every escape-level code sits in the Post-AI stratum, and so does every Convex-Hull Bound code except two Transitional leadership entries under the adjudicated codes (Digital Leadership, T121; Data-Driven Leadership, T130).

If the boundary results summarized in Appendix H correctly characterize where current AI systems are least reliable, the catalog contains few frameworks that address where those boundaries open entrepreneurial opportunity, and those few are Post-AI entries. This is not a deficiency of the prior literature but a matter of timing: most of the catalog predates the boundary results. One sparse-cell subset, C4 Integrative × firm-architecture (the Integrative Capacity candidate, whose axioms and propositions are in Appendix H §H.3), is taken up in separate companion work; the remaining gaps identified in Appendix J are open.

## D4 Immunity Status

Dimension 4 is the same entry by entry in both layers and separates the catalog into four clusters (Immune 47, N/A 34, Vulnerable 23, Susceptible 18). Entries coded Immune are overwhelmingly the leadership theories of Categories 6–8 (37 of 47), which describe human relational, developmental, and decision-making capacities that the coding reads as not performable by a language model (Appendix F §F.4). Entries coded Vulnerable are most often strategy and business-model theories (10 of 23) whose output a language model can partly reproduce once the framework is known (Blue Ocean Strategy, Platform Strategy, Business Model Canvas). Entries coded Susceptible are AI-era or data-era frameworks: 15 of the 18 sit in the AI-era categories (10–12), and the other three are Data-Driven Leadership (T130), AI-Augmented Decision Making (T131), and AI Change Management (T133). In the Post-AI stratum 16 of the 23 entries code Susceptible and none codes Immune. Entries coded N/A predate the AI-era concept of immunity and do not engage it.

Every entry coded Immune predates 2020 (the latest dates from 2018), and 37 of the 47 are leadership theories concerned with human capacities, while the Susceptible entries are AI-era or data-era frameworks. Two readings follow, and they are readings rather than codes: the Susceptible cluster corresponds to deploying AI without developing the integrative capacity discussed in Appendix H, and the Immune cluster to the institutional capacity to refuse, bound, or substitute dominant AI infrastructures (North 1990; Ostrom 1990; Acemoglu-Robinson 2012; Greif 2006; Bommasani 2021; Jobin et al. 2019).

### D5 Pushout Cardinality

Dimension 5 shows what may be the most consequential gap. Cardinality 1 (mono-domain) dominates the catalog (68 entries under the adjudicated codes and 75 under the revised codebook), Cardinality 2 is second (42 and 36), and only 11 and 10 entries (9% and 8%) code Cardinality 3+, genuine multi-domain integration; one entry is uncoded. Table I.2 lists them by layer and by where each places the integration.

**Table I.2.** *Entries Coded Cardinality 3+, by Layer and by Where the Integration Is Located.*

| Where the integration is located | Adjudicated codes (11 entries) | Revised codebook (10 entries) |
| --- | --- | --- |
| **Across firms, partners, and stakeholders (business-model, ecosystem, and open-innovation frameworks)** | Business Model Innovation (T013), Business Model Canvas (T043), Ecosystem Strategy (T045), Open Innovation (T065), Open Innovation 2.0 (T066), Ecosystem Innovation (T076) | Open Innovation 2.0 (T066) |
| **In an organization's learning or change, in a society, or along a technology's path** | Social Innovation (T011), Learning Organization (T034) | Social Innovation (T011), Technology Trajectory (T024), Learning Organization (T034), Change Management (T039) |
| **In a leader or a leadership collective** | Complexity Leadership (T113), Collective Leadership (T117) | none |
| **As a duty, or a sourcing or supply relation, for whoever builds or integrates a model (AI ethics and governance documents, all Post-AI)** | AI Ethics Framework (T155) | AI Ethics & Governance (T143), AI Ethics Framework (T155), Algorithmic Fairness (T156), Responsible AI (T157), AI Governance (T158) |
| **In the firm's architecture, as a** | none | none |

| Where the integration is located | Adjudicated codes (11 entries) | Revised codebook (10 entries) |
| --- | --- | --- |
| **designed competitive capability** | | |

Note. The Cardinality codes are those of each layer (§C.6.2); the grouping by locus is my reading of each entry's own statement. Under my codes before the external coding test, thirteen entries coded Cardinality 3+, among them Entrepreneurial Leadership (T109), Creative Leadership (T120), Responsible Leadership (T127), and Innovation DNA (T037); the adjudicated codes place T109 at Cardinality 1 and T120 at 2 (§I.2). (Table I.0 of earlier versions of this appendix.)

In neither layer does an entry coded Cardinality 3+ place the integration in a firm's architecture. Under the revised codebook half of these entries, and under the adjudicated codes one, are AI ethics and governance documents, which state the integration as a duty or as a sourcing or supply relation for whoever builds or integrates a model (§3.2); the others place it across firms and partners, in an organization's learning or change, or in leaders. The firm-architecture locus is the territory the Integrative Capacity candidate names (Appendix H §H.3), with full construct development open to the broader strategy and innovation community.

## I.2 Notable Theory Profiles

Seven canonical entries spanning 1990 to 2024 illustrate how the coding reads a framework. Table I.3 gives each profile on both layers; where the layers differ, the adjudicated code comes first.

**Table I.3.** *Seven Notable Theory Profiles Across the Thirteen Coding Positions (adjudicated codes · revised codebook).*

| Entry | Codes: D1; D2; D4; D5; D8a; D9; M1; M3 | N · U (quadrant) | Diagnostic point |
| --- | --- | --- | --- |
| **T001 Disruptive Innovation (Christensen 1997)** | Disruptive; N/A; N/A; 1; N/A; Mod.; Pre-AI; Instr. | 0.00 · 5.13 (Q4) | "Disruption" self-label without any AI-era boundary engagement; Human-Usefulness rests on the Pre-AI rule for an uncoded D4 (Appendix K §K.2), without which the entry would sit in Q3; in neither case does it reach the novelty threshold |
| **T030 Absorptive Capacity (Cohen and Levinthal 1990)** | Multi-Quadrant; N/A; N/A; 2; C2; Mod.; Pre-AI; Instr. | 3.00 · 5.13 (Q4) | Lineage anchor of the capability literatures (§2.2) |
| **T041 Blue Ocean (Kim and Mauborgne 2005)** | Disruptive; N/A; Vuln.; 2 · 1; N/A; Mod.; Pre-AI; Instr. | 1.50 · 4.83; 0.00 · 4.83 (Q3) | Vulnerable: the analysis can be reproduced once the framework is known; the value lies in the creative act before it |

| Entry | Codes: D1; D2; D4; D5; D8a; D9; M1; M3 | N · U (quadrant) | Diagnostic point |
| --- | --- | --- | --- |
| **T109 Entrepreneurial Leadership (Gupta, MacMillan, and Surie 2004)** | Disruptive; N/A; Immune; 1; C3; Strong; Trans.; Instr. | 1.50 · 7.32 (Q4) | Leader-level framework; my codes before the external coding test gave Cardinality 3+ with C4 (Q1) |
| **T120 Creative Leadership (Puccio, Mance, and Murdock 2011)** | Breakthrough; N/A; Immune; 2; C4; Mod.; Trans.; Partial | 4.50 · 7.69 (Q4) | C4 Integrative in the leader register at Cardinality 2; my earlier codes gave Cardinality 3+ (Q1) |
| **T160 AI Business Model Innovation (2023)** | Sustaining; Convex-Hull · N/A; Susc.; 1; N/A; Weak; Post-AI; Instr. | 1.32 · 1.32; 0.00 · 1.32 (Q3) | Self-labelled innovation framework; Susceptible and Weak in both layers |
| **T165 AI Agents (Anthropic/LangChain 2024)** | Sustaining; Convex-Hull; Susc.; 1; N/A; Weak; Post-AI; Instr. | 1.32 · 1.32 (Q3) | Orchestrator pattern inside one software domain: below the novelty threshold, Susceptible and Weak |

Note. T001, T109, T120, and T165 are in the 40-entry sample, so both layers carry the adjudicated codes; T030, T041, and T160 carry my codes under H and the revised codebook under V. (Table I.1 of earlier versions of this appendix.)

The profiles show three patterns. (i) Self-label mismatch: T001, T041, T160, and T165 present themselves as disruptive or innovative, yet in both layers none codes LLM-Immune on D4 and none reaches Q1; T165, coded Convex-Hull Bound on D2 and Susceptible on D4, sits in Q3 with a Human-Usefulness score of 1.32 of 10. This is the labelling gap §1.3 describes. (ii) C4 Integrative at Cardinality 3+ outside the firm: under the adjudicated codes two systems-leadership theories, Complexity Leadership (T113) and Collective Leadership (T117), carry it together with Learning Organization (T034), all three in Q1; under the revised codebook only T034 does. They describe integration by a leader or by an organization's learning, not by the firm's architecture (§C.6.4). Entrepreneurial Leadership (T109) and Creative Leadership (T120), which carried it under my codes before the external coding test, code below Cardinality 3+ in both layers and sit in Q4. (iii) Absorptive Capacity as the lineage anchor: T030 grounds the AC-DC-IC lineage in the catalog.

## I.3 Aggregate Results by Dimension and Cross-Dimensional Correlations

Table I.4 summarizes, on both layers of codes, the dominant level and a key finding for each of the thirteen dimensions across the 122-entry catalog; the per-dimension patterns are discussed in §I.1, and five distributional results feed the gap analysis of Appendix J.

Table I.4. Mapping aggregate results (122 entries × 13 dimensions)

| Dimension | Dominant level (% of 122) | Key finding |
| --- | --- | --- |
| **D1 Satell Quadrant** | Sustaining 60% | Disruptive 7%; no post-2020 framework coded Disruptive (21 of the 23 Post-AI entries Sustaining, 2 Multi-Quadrant) |
| **D2 Euclidean-Escape Locus** | N/A 81% · 89% | 99 · 109 of 122 code N/A; the escape levels (Multi-Regime 5, Manifold-Crossing 1) occur only in the Post-AI stratum |
| **D3 Cognitive Ontological Constraint** | N/A 53% | Cognitive constraints rarely engaged as a framework anchor |
| **D4 Immunity Status** | Immune 39% | AI-era entries dominate the Susceptible cluster |
| **D5 Pushout Cardinality** | Cardinality 1 56% · 61% | 3+ integration in 11 · 10 entries; in the Post-AI stratum 1 · 5, all of them AI ethics and governance entries |
| **D6 Failure Definition** | Success framing 58% | Non-failure framing 11% (14): all six AI-ethics frameworks and five leadership theories; none among innovation-type, diffusion, or strategy theories |
| **D7 Entity-Type** | Networked 59% | Constellation and Hyperbolic unpopulated under present coding |
| **D8a C-Dimension Primary** | N/A 47% · 65% | C4 Integrative 7% · 6% (8 · 7 entries), most of them systems-leadership or organizational-capability frameworks |
| **D8b C-Dimension Secondary** | N/A 79% | Only 26 of 122 carry a secondary code; C4 9% (11) and Cross-cutting 8% (10) lead; C3 Temporal does not appear as a secondary code, although 9 · 7 entries carry it as primary |
| **D9 Override Capacity** | Moderate 45% | Override skewed away from Strong (17%) |
| **M1 Narrative Position** | Pre-AI 59% · 57% | Transitional 22% · 25%; Post-AI 19% (23) in both layers |
| **M2 Investment Type** | Raw investment code I_C 54% | I_A 26%; Mixed or N/A 20%. Derived variable (Appendix F): Euclidean-Bound 66%, Euclidean-Escape 15% · 14% |
| **M3 Human-Centric** | Instrumental 61% · 67% | Partial Human-Centric 24% · 20% (29 · 24 entries, of them 26 · 14 leadership theories); Deep Human-Centric 9% (11) in both layers; Trend-Driven 3% · 1% |

Note. Where the two layers differ, values are given as adjudicated codes · revised codebook (§C.6.2); a single value holds for both. D1, D3, D4, D6, D7, D8b, D9, and the raw M2 code are the same entry by entry in both layers and in my original codes. (Table 6 of earlier versions of the main text.)

Table I.5 reports, for the leadership theories and the AI-era categories (the two groups of the deposited script) and for the Post-AI stratum that earlier versions of the main text set against the leadership theories, each group's share of entries with a coded feature and the phi coefficient (the Pearson correlation of two 0/1 indicators) between membership and the feature over all 122 entries. Only the D2 row differs between the layers. The deposited script category_correlations.py prints the three columns for each layer file (option --layer); the Post-AI column was added for this version.

Table I.5. Group shares and phi coefficients (adjudicated codes; the D2 row also under the revised codebook)

| Feature (catalog count) | Leadership, Categories 6–8: share · φ | AI-era, Categories 10–12: share · φ | Post-AI stratum (M1): share · φ |
| --- | --- | --- | --- |
| **D4 = Immune (47)** | 37/40 · +0.77 | 4/25 · −0.23 | 0/23 · −0.38 |
| **D4 = Susceptible (18)** | 1/40 · −0.24 | 15/25 · +0.65 | 16/23 · +0.74 |
| **D2 = Convex-Hull Bound (17 · 7)** | 2/40 · −0.18; 0/40 · −0.17 | 13/25 · +0.56; 7/25 · +0.49 | 15/23 · +0.71; 7/23 · +0.51 |
| **D1 = Sustaining (73)** | 22/40 · −0.07 | 22/25 · +0.29 | 21/23 · +0.31 |
| **D9 = Moderate or Strong (76)** | 33/40 · +0.29 | 11/25 · −0.19 | 7/23 · −0.32 |
| **D9 = Strong (21)** | 9/40 · +0.10 | 4/25 · −0.02 | 3/23 · −0.05 |
| **M2 raw code = I_C (66)** | 31/40 · +0.33 | 10/25 · −0.14 | 6/23 · −0.27 |
| **M2 raw code = I_A (32)** | 3/40 · −0.30 | 14/25 · +0.34 | 15/23 · +0.43 |

Note. The 23 Post-AI entries are the same entries in both layers. (Unnumbered table of earlier versions of this appendix, which reported the original codes; its D2 row read 20 in the catalog, 2/40 and 15/25.)

Leadership theories (Categories 6–8) are almost uniformly LLM-Immune (37 of 40; $φ = 0.77$), whereas AI-era entries (Categories 10–12) concentrate at Susceptible immunity (15 of 25; $φ = 0.65$), and so does the Post-AI stratum (16 of 23; $φ = 0.74$); these values are the same in the two layers. At Convex-Hull-Bound D2 the AI-era entries hold 13 of 25 under the adjudicated codes ($φ = 0.56$) and 7 under the revised codebook ($φ = 0.49$), which codes more of them N/A. Override capacity and investment type, which are the same in both layers, separate the leadership and AI-era groups only weakly ($|φ| ≤ 0.34$), and Sustaining D1 characterizes most AI-era entries (22 of 25) but also most of the catalog, so its association is modest ($φ = 0.29$). The sparse cells at the intersection of high Cardinality, Post-AI timing, and Strong Override hold no entry under the adjudicated codes and, under the revised codebook, two AI governance documents (T143, T158) and no framework of innovation. No entry is compatible with a Constellation or Hyperbolic entity type, and non-failure framing is carried by AI ethics frameworks and leadership theories rather than by innovation theory proper. The coding also separates adjacent constructs that the typology axis collapses or only labels: Absorptive Capacity from Dynamic Capabilities on D5, D8a, and D7, Disruptive from Architectural Innovation on D7 and D9, and the Integrative Capacity profile from both capability constructs on D5, D8a, M2, and D4, a profile NVIDIA, Tesla, and SpaceX hold without reaching the cell (§I.5, Pairs 1, 2, and 4).

The distributional results, in full (adjudicated codes · revised codebook where they differ):

**(1)** 81% · 89% N/A on D2 → the Euclidean-escape axis is not in the field's typological vocabulary

**(2)** 9% · 8% Cardinality 3+ (11 · 10 of 122) → multi-domain integration is rare; in the Post-AI stratum 1 · 5 entries carry it, all of them AI ethics and governance documents

**(3)** No post-2020 framework coded Disruptive; the latest Disruptive entry dates from 2014

**(4)** No Constellation or Hyperbolic entity type → AI-era entity types are under-theorized

**(5)** Non-failure framing in 14 entries (11%): all six AI ethics frameworks, five leadership theories, and three others; none an innovation-type, diffusion, or strategy theory → reverse framing is carried by AI ethics frameworks and leadership theories, not by innovation theory proper

## I.4 Applied Cartography: Extended Venture Commentary (Extends Body Section 4)

The 122-entry cartography of §C.6.2 and this appendix, compressed into the two-by-two of §C.6.1, is a theoretical instrument. It is applied here to a curated corpus of thirty prominent firms spanning four sectors: Big Tech (n = 11), AI Unicorns (n = 8), Non-AI Unicorns (n = 5), and Traditional Incumbents (n = 6). Each firm is coded on the same thirteen dimensions used for catalog entries, and the resulting position on the Updated Satell Matrix is displayed in Figure I.1. Coding rationales for each firm, grounded in publicly available strategic, operational, and product evidence, are in Appendix E. The firm codes are mine and were not part of the external coding test (§C.6.2).

The applied mapping carries the theory-level results to firms and shows three phenomena that a mapping restricted to published frameworks could not show alone (§I.4.4).

### I.4.1 Corpus Composition and Scoring Procedure (§C.6.1)

Thirty firms were selected to span the range of strategic conditions the framework is designed to discriminate. The eleven Big Tech firms (Samsung, LG, NVIDIA, Apple, Tesla, Alphabet/Google, Microsoft, Meta, Amazon, OpenAI, Anthropic) represent the incumbent scale producers of the AI era, of whom two (OpenAI, Anthropic) are also frontier-model developers. The eight AI Unicorns (Databricks, Hugging Face, Perplexity, Cursor, Character.AI, Scale AI, Mistral, xAI) represent the AI-venture class. Six of them, with OpenAI and Anthropic, are the eight Post-AI firms built around foundation models that the question of §1 most directly concerns; Databricks and Scale AI code Transitional. The five Non-AI Unicorns (SpaceX, Stripe, Figma, Canva, ByteDance) provide a contemporaneous control group of high-valuation ventures operating outside the AI-era venture cluster of Q3. The six Traditional Incumbents (POSCO, Hyundai Motor, ExxonMobil, Saudi Aramco, Boeing, 3M) represent the "smokestack" industrial base whose continued economic weight the AI-era discourse routinely underestimates.

Each firm was coded on D1 (Satell Quadrant) through D9 (Override Capacity) and on M1–M3 by the same author who coded the 122-theory catalog, applying the operational rules specified in Appendix F. The coding is contestable: Appendix E provides the specific evidence supporting each cell, and the author invites independent recoding. The Novelty Score and Human-Usefulness Score follow the §C.6.1 formulas without modification, and the quadrant boundary is at (5, 5), as for the catalog. The corpus was fixed in late 2025 and coded from public documents in the second quarter of 2026 (Appendix E §E.6.1).

Three coding conventions deserve note. First, coding is performed on the firm's dominant current strategic position rather than on its most ambitious announced program; Anthropic, for instance, is coded on its shipped Constitutional-AI and Claude products rather than on its AGI-horizon aspirations. Second, diversified firms (Samsung, Alphabet, 3M) are coded on their aggregate strategic profile weighted by revenue, not on a single business unit. Third, firms operating primarily through network effects (ByteDance, Meta) are coded on the core substitutability of the underlying capability, not on the size of the installed base.

### I.4.2 The Distribution (Appendix E §E.6.2)

Figure I.1 shows the distribution. Of the thirty firms, 4 (13.3%) occupy Q1 True Innovation, none occupies Q2 High-Novelty / Low-Human-Value, 10 (33.3%) occupy Q3 Low-Novelty / Low-Human-Value, and 16 (53.3%) occupy Q4 Sustaining Excellence.

**Q1 True Innovation (n = 4).** The four firms are **NVIDIA** (Novelty 7.93, Usefulness 8.68), **Tesla** (Novelty 7.93, Usefulness 8.68), **SpaceX** (Novelty 7.93, Usefulness 8.68), and **3M** (Novelty 5.25, Usefulness 7.32). The composition of this set is revealing. NVIDIA's position derives from its Manifold-Crossing Euclidean-escape (chips, networking, systems, and software co-designed as one computer; Appendix E), its Cardinality 3+ integration (hardware + software + developer ecosystem + cloud partners), and its Strong Override Capacity (the Intel/AMD-substitution moat that no single AI-lab buyer can dissolve). Tesla's position derives from its Manifold-Crossing integration (battery chemistry + autonomous-driving AI + vertical manufacturing + energy-storage grid products), its C3 Temporal engagement (long-horizon planetary-energy transition framing), and its Immune capability region (vertical-integration moat against LLM substitution). SpaceX's position derives from its Manifold-Crossing physics/materials/software integration, its demonstrated Cardinality 3+ execution, and its Strong Override Capacity relative to state launch providers. 3M, which like SpaceX is Pre-AI, earns its position through its long-standing Cardinality 3+ materials-science portfolio, its Cross-cutting C-Dimension profile, and its century-scale Strong Override Capacity: a reminder that Stein's (1953) definition does not require AI-era origin.

The four-firm Q1 population is sparse: of thirty firms, four satisfy the joint Novel and Useful requirements of Stein's (1953) definition under these codes. The cell, which adds the Post-AI and firm-architecture faces, holds none of them: NVIDIA and Tesla code Transitional (M1 = 2018–2022) and SpaceX and 3M Pre-AI (§I.4.5; for SpaceX after its acquisitions, Appendix E §E.6.4).

**Q2 High-Novelty / Low-Human-Value (n = 0).** No firm occupies Q2 at the canonical specification, and at most one does in any configuration of Appendix G. Alphabet/Google, which sits just below both thresholds in Q3 (Novelty 4.32, Usefulness 4.83), comes closest: its Cardinality 3+ portfolio (Search + Android + YouTube + Cloud + Gemini) and Convex-Hull-Bound engagement lift Novelty toward the threshold, while Instrumental M3, Vulnerable D4, and Moderate D9 keep Usefulness below it. The empty Q2 at the firm level is a substantive finding: published innovation theory rarely commits to the Novel-without-Useful framing (two Post-AI entries under the adjudicated codes and one under the revised codebook do; Table I.1), and the same asymmetry appears at the firm level. What does not appear is a population of firms that are genuinely Novel in the AI-era structural sense and low on human-usefulness. The firms whose framing comes closest to a trend-driven Q2 have low Novelty scores and fall into Q3, not Q2 (Appendix E §E.6.2).

**Q3 Low-Novelty / Low-Human-Value (n = 10).** The ten Q3 firms are: **Alphabet/Google, Meta, Databricks, Perplexity, Cursor, Character.AI, Scale AI, xAI, Stripe, ByteDance.** Six of the ten are AI Unicorns: four Post-AI ventures coded identically (Perplexity, Cursor, Character.AI, xAI: Convex-Hull Bound, Cardinality 1, Susceptible), whose model sourcing by their own documents differs (Appendix E §E.7), and two data-infrastructure ventures (Databricks, Scale AI) at Cardinality 2 on Vulnerable regions. The other four are Alphabet/Google and Meta among the Big Tech firms and ByteDance and Stripe among the Non-AI Unicorns, whose scores fall below both thresholds because their underlying capabilities are attention-economy-saturating (Meta, ByteDance), locked into infrastructure layers without Euclidean-escape content (Stripe), or aggregated under an Instrumental, advertising-weighted orientation (Alphabet, just below both thresholds). None of the ten codes LLM-Immune on D4 or a Partial or Deep human-centric M3. The common thread is an asymmetry between public valuations and structural position under Stein's (1953) definition, and the cartography names specific firms, not merely a venture class, whose structural position under that definition differs from their public valuations.

### I.4.3 OpenAI as a Boundary Case (Appendix E §E.6.2; Appendix E §E.6.3)

One firm deserves separate comment. **OpenAI** (Novelty 1.32, Usefulness 6.19) codes into Q4 Sustaining Excellence at the Post-AI temporal stratum: above the usefulness threshold on the strength of its Partial Human-Centric M3, and far below the novelty threshold. Its shipped-product profile as of 2024–2025 is Cardinality 1 LLM deployment at Convex-Hull Bound on a Vulnerable capability region (every foundation-model competitor has replicated the core capability within 12–18 months), with Moderate Override Capacity at the firm level (Microsoft-infrastructure dependence, third-party compute suppliers) and Partial Human-Centric M3 framing (substantial safety-research stewardship combined with rapid commercial deployment).

Two readings. Under a Pre-AI or Transitional reading, which evaluates the firm's 2015–2022 research-laboratory contribution, OpenAI played a paradigm-defining role through the Transformer-at-scale program, the RLHF methodology, the safety-research pipeline, and the capability-elicitation work that preceded ChatGPT's November 2022 launch. Under the Post-AI reading, which is the reading the §C.6.1 matrix performs, the LLM paradigm the firm helped create becomes the baseline against which Post-AI novelty is measured. The Q4 position is not a verdict on OpenAI's historical creativity; it is the consequence of the Post-AI measurement layer. The founder-trajectory pattern this suggests, in which paradigm-creator firms converge toward stewardship as their paradigm becomes the baseline, is developed in separate companion work.

Why the measurement layer is Post-AI. The matrix is Post-AI-stratified for a substantive reason: the paper's purpose is to diagnose the next generation of AI-era innovation, not to re-assess the generation that produced the current AI substrate. An innovation that redefines a baseline cannot, on that same baseline, also be read as the exception to it. The cartography accordingly positions OpenAI where the Post-AI measurement places it, in Q4 on the shipped-product axis, with the firm's earlier contribution acknowledged separately and the M3 stewardship register weighted into the Q4 assignment.

OpenAI and Anthropic. Both place in Q4 with the same Usefulness (6.19), and the cartography distinguishes them. Anthropic is the Post-AI firm closest to Q1 (Novelty 4.32): a Cardinality 3+ extension that integrated constitutional principles with domain-specific decision frameworks at firm-architecture level would move it into Q1 (Novelty 5.82), though not into the cell, which would further require an escape-level D2, an integrative D8a code, Euclidean-Escape investment, and a Deep Human-Centric orientation. OpenAI's Cardinality 1 commercial-vehicle profile would require deeper structural change (cross-domain integration at firm-architecture level, Euclidean-Escape investment, an Immune capability region) to cross into Q1. The comparison shows that, for either firm, entering the cell would take changes on several faces at once rather than one contested coding call (Appendix E §E.6.3). The author invites recoding on any of D4,

D8a, M3, or the comparative reading, supported by publicly verifiable evidence; Appendix E documents the dimensional evidence for both firms.

Falsification route. The proposition is contestable. If OpenAI were to ship a Cardinality 3+ product that operated outside the Convex-Hull Bound of its own training distribution, by integrating heterogeneous knowledge domains that no single LLM training run can reach, and if that product's capability region coded Immune rather than Vulnerable, the firm would cross from Q4 into Q1 under the §C.6.1 scoring without any parameter change; entering the cell would further require an integrative D8a code, Euclidean-Escape investment, and a Deep Human-Centric orientation. The agentic reasoning programs under development at OpenAI, Anthropic, and peers are the plausible route by which such a transition would occur, so the framework offers, beyond a current-state measurement, a structural prediction about which product architectures would move the leading AI laboratories toward the cell. Appendix E's OpenAI entry documents the coding evidence in detail.

**Q4 Sustaining Excellence (n = 16).** The sixteen Q4 firms constitute the largest quadrant and span all four sectors: Big Tech (Samsung, LG, Apple, Microsoft, Amazon, OpenAI, Anthropic: seven), AI Unicorns (Hugging Face, Mistral: two), Non-AI Unicorns (Figma, Canva: two), and Traditional Incumbents (POSCO, Hyundai, ExxonMobil, Saudi Aramco, Boeing: five; 3M codes Q1). The composition fits the label: these firms deliver Stein's Useful register without satisfying his Novel requirement in the AI-era structural sense (OpenAI and Anthropic are analytically distinct, per §I.4.3). Apple's Cardinality 3+ vertical integration, Samsung's semiconductor-to-device stack, Boeing's aerospace-engineering moat, POSCO's metallurgical R&D program: all are durable, human-useful, and valuable. None meets the Novelty threshold under these codes, and none codes an escape level on D2 (thirteen code N/A and three Convex-Hull Bound). On this mapping two-thirds of the corpus's summed Human-Usefulness (67%) is supplied by the seventeen Pre-AI firms, a measured counterpoint to framings that place innovation leadership in the AI-era frontier economy.

Two unexpected Q4 residents deserve attention. **Anthropic** (Novelty 4.32, Usefulness 6.19) falls below the Novelty threshold despite its strong safety-research public profile, because its shipped product profile codes at Cardinality 2 (LLM + Constitutional-AI alignment) rather than 3+ and its D2 codes Convex-Hull Bound. Anthropic is thus the Post-AI firm closest to Q1: a Cardinality 3+ agentic extension that integrated constitutional principles with domain-specific decision frameworks at firm-architecture level would move it into Q1, though the cell would require more (§I.4.3). **Mistral** (Novelty 1.32, Usefulness 8.68) earns its Q4 position through an unusual Immune, Strong-Override, Partial-Human-Centric profile: its European AI-sovereignty framing drives the three Y-axis components to high values despite a modest Novelty profile. Both positions show that the two axes are independent and that firms can reach Q4 through very different paths.

### I.4.4 Three Phenomena the Theory-Level Mapping Could Not Reveal

First, the empty Q2 at the venture level. Published innovation theory shows two Q2 entries under the adjudicated codes and one under the revised codebook, all Post-AI (Table I.1); the venture mapping shows none. Of the six Post-AI ventures coded at Cardinality 1, four fall not into Q2 but into Q3, because their Novelty scores do not cross the threshold of 5, and the other two (OpenAI, Mistral) sit in Q4. Q2, applied to firms, is therefore more a theoretical category than a populated one: the Post-AI ventures coded at Cardinality 1 that score lowest sit in the low-Novelty, low-Usefulness corner of Q3, a refinement visible only once firms are mapped.

*Second, the Q3 placement of most AI Unicorns.* Six of the eight AI Unicorns code into Q3, two (Hugging Face and Mistral) cross into Q4, and none reaches Q1. Any Q3-coded AI Unicorn whose D2, D5, D8a, D4, D9, or M3 codes can be defensibly raised on public evidence can be recoded. The four identically coded Post-AI ventures among them differ, by their own documents, in whose models they run (Appendix E §E.7), and the codes do not register it: the instrument records where a venture sits on the matrix, not whose capability it sells (§C.6.4). Third, the Q4 concentration of firms outside the AI era. Sixteen firms populate Q4 Sustaining Excellence; seven of them are outside the AI sectors (the five Traditional Incumbents other than 3M, Figma, and Canva), and five more are Pre-AI Big Tech firms. On this mapping the long-standing industrial and design economy supplies most of the corpus's Human-Usefulness (67% from the seventeen Pre-AI firms, §I.4.2).

### I.4.5 The Cell at the Firm Level (§C.6.3)

The four Q1 residents are Pre-AI (3M, SpaceX) or Transitional (NVIDIA, Tesla). None of the eight Post-AI firms (OpenAI, Anthropic, and six AI Unicorns, per the firm-level M1 rule of §C.6.1) crosses the Q1 boundary at the canonical specification; Anthropic does so in nine of the 51 configurations of the sensitivity analysis (Appendix G; Appendix G), never with more than one of the six faces under the strict reading. Under my codes no firm carries all six faces of the cell (0 of 30); one boundary case, SpaceX after its acquisitions of xAI and Cursor, would carry all six under the lenient M3 reading if it were coded Post-AI (Appendix E §E.6.4). At the catalog level the cell is occupied, by AI ethics and governance documents only (§C.6.1). The firm-level territory the cell names, integration across three or more domains built into a firm's architecture in the AI era, is the territory the Integrative Capacity candidate names (Appendix H §H.3), open to the broader strategy and innovation community for full development.

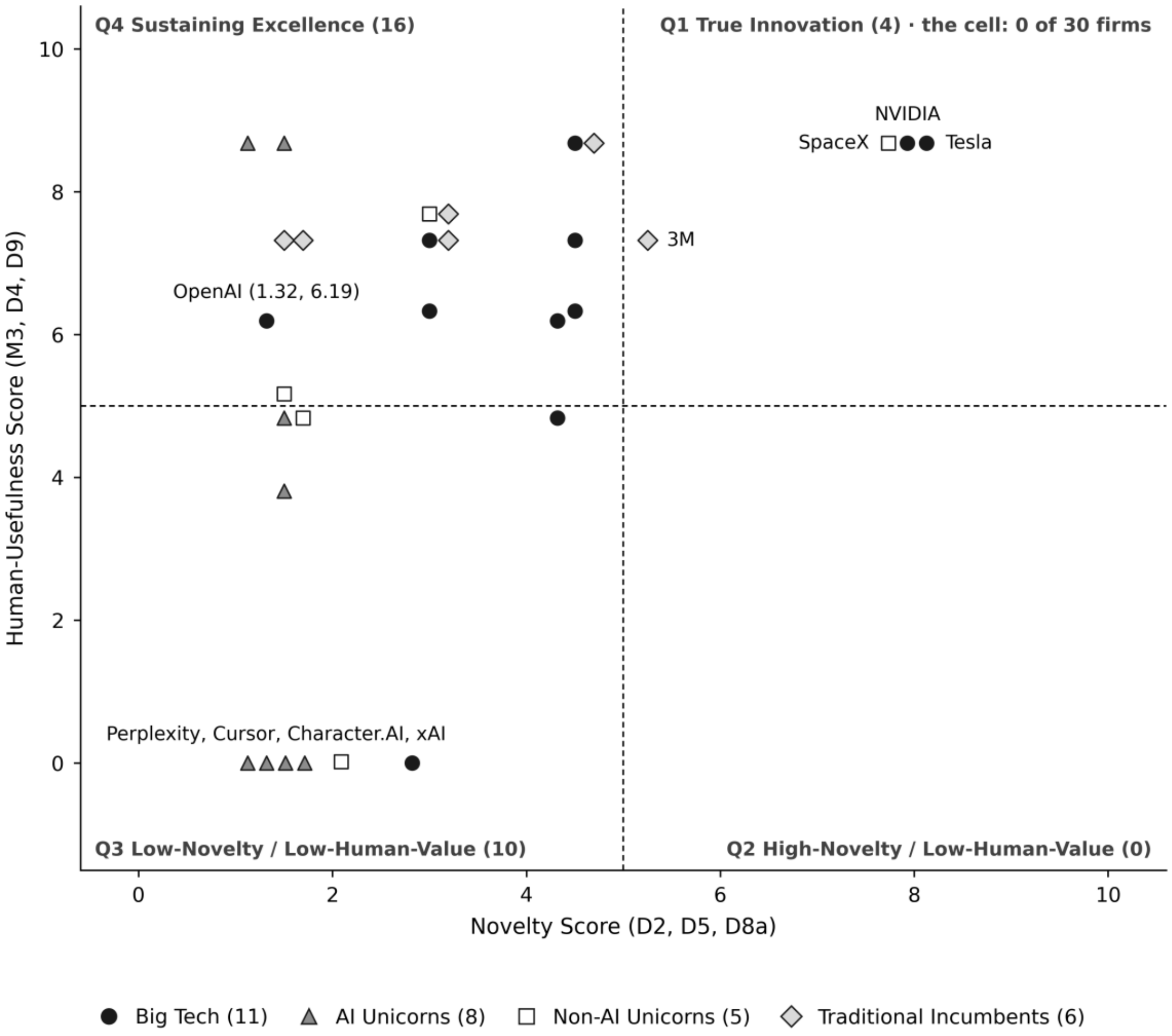

*Figure I.1. Thirty Prominent Ventures on the Updated Satell Matrix. Four quadrants as defined in §C.6.1. Big Tech (black circles), AI Unicorns (gray triangles), Non-AI Unicorns (white squares), Traditional Incumbents (light gray diamonds). The Q1 True Innovation residents are NVIDIA, Tesla, SpaceX, and 3M. Four Post-AI ventures (Perplexity, Cursor, Character.AI, xAI) share one score ($N = 1.32$, $U = 0$) in Q3 Low-Novelty / Low-Human-Value rather than in Q2; OpenAI plots in Q4 ($N = 1.32$, $U = 6.19$; §I.4.3), distinguished from the four identically coded Q3 ventures by its M3 stewardship register. Firms with identical scores are set side by side, by less than one scale unit and never across a quadrant boundary. No firm carries all six faces of the cell under my codes (Appendix E §E.5).*

## I.5 Construct-Discriminant Evidence: Adjacent Theories Separated

The thirteen-position coding is informative only if it separates adjacent or commonly conflated categories at their actual joints rather than smoothing them into apparent similarity. Four worked discriminant pairs show where the operational rules separate them; catalog codes are given on both layers and are the same in both unless stated. Pair 1 (Christensen vs. Henderson and Clark) gives structure to two non-incremental innovation theories that the typology separates only by label; Pair 2 (Cohen-Levinthal vs. Teece) separates two capability constructs that the typology collapses; Pair 3 (Cardinality-1 Post-AI ventures vs. model developers) separates two categories that venture discourse calls by one name; Pair 4 (Integrative Capacity vs. Absorptive Capacity and Dynamic Capabilities) locates the candidate construct against its two nearest capability constructs and in the thirty-firm corpus.

**Pair 1: Christensen (1997) vs. Henderson and Clark (1990), Disruptive versus Architectural Innovation.** Both are taught as the canonical non-incremental alternatives to sustaining innovation, and Satell's typology separates them only by label (D1 = Disruptive for T001, Breakthrough for T005). The framework adds structure beneath the labels. Both work within a single domain (D5 = Cardinality 1 in both layers; the adjudicated code for Architectural Innovation replaced my earlier Cardinality 2). Disruptive Innovation works through a Hierarchical entity (D7) with Moderate override capacity (D9); Architectural Innovation through a Networked entity with Weak override capacity. Neither engages the AI-era axes: both code N/A on D2, D4, and D8a. The discriminant: the two theories differ on two structural dimensions that the typology does not register, and they agree on the AI-era dimensions, where both are silent.

**Pair 2: Cohen-Levinthal Absorptive Capacity (1990) vs. Teece Dynamic Capabilities (1997) on D5, D8a, and D7.** Both are foundational capability constructs in the strategic management lineage, and the typology axis cannot separate them: both code Multi-Quadrant on D1 and frame success rather than non-failure (D6). Absorptive Capacity integrates two domains (D5 = Cardinality 2), codes C2 Metacognitive Calibration on D8a (absorptive capacity centrally engages the recognition of which external knowledge is valuable), and codes a Networked entity on D7. Dynamic Capabilities, under the adjudicated codes that both layers share, works within one domain (Cardinality 1), carries no primary C-code (N/A on D8a, with C2 as the secondary code), and codes a Hierarchical entity. Neither codes C4 Integrative Thinking. The discriminant: AC and DC are not collapsed into a single "capability" code; they occupy distinct positions on D5, D8a, and D7. Schilke, Hu, and Helfat's (2018) integration gap is the observation that the C4 Integrative position at the firm-architecture level, the synthesizing third member of this lineage, is under-theorized; the framework makes that gap visible, since no Post-AI entry in the catalog codes C4 Integrative in either layer.

**Pair 3: Cardinality-1 Post-AI ventures vs. model developers on M3, D4, and D9.** Venture discourse routinely labels both classes "AI startups" and treats them as a single category. The framework separates them. Four Post-AI ventures (Perplexity, Cursor, Character.AI, xAI, at $N = 1.32$, $U = 0.00$) code M3 = Trend-Driven, D5 = Cardinality 1, D4 = Susceptible, and D9 = Weak Override, placing them in Q3 Low-Novelty / Low-Human-Value. The model developers' commercial vehicles code differently: OpenAI ($N = 1.32$, $U = 6.19$) codes M3 = Partial Human-Centric (Stewardship-leaning), D5 = Cardinality 1, D4 = Vulnerable, D9 = Moderate, placing it in Q4 (Appendix E §E.1, OpenAI); Anthropic ($N = 4.32$, $U = 6.19$) codes M3 = Partial Human-Centric (Constitutional-AI safety framing), D5 = Cardinality 2, D4 = Vulnerable, D9 = Moderate, placing it in Q4 as the Post-AI firm closest to Q1 (Appendix E §E.1, Anthropic). The discriminant separates the Cardinality-1 Q3 cluster from the model-developer Q4 cluster on three dimensions: M3 (Trend-Driven vs. Partial Human-Centric), D4 (Susceptible vs. Vulnerable), and D9 (Weak vs. Moderate Override). xAI, a model developer coded with the Cardinality-1 cluster, is the exception that the alternative reading in Appendix E §E.2 addresses. The single "AI startup" label collapses what the framework reads as two quadrants; what neither the label nor the framework registers is whose models each venture runs, which the firms' own documents state (Appendix E §E.7).

**Pair 4: Integrative Capacity (Appendix H §H.3.1) vs. Absorptive Capacity (T030) and Dynamic Capabilities (T028) on D5, D8a, M2, and D4.** IC is the candidate construct the cartography implies (axioms and propositions in Appendix H §H.3) rather than a catalog theory, so this pair compares its operational profile (Proposition 2) with the catalog codings of its two nearest capability constructs. IC requires ⟨D5 = Cardinality 3+, D8a = C4 Integrative or Cross-cutting, M2 = Euclidean-Escape, D4 = Immune⟩. The catalog codes Absorptive Capacity ⟨D5 = 2, D8a = C2 Metacognitive, M2 = Mixed, D4 = N/A⟩ and Dynamic Capabilities ⟨D5 = 1, D8a = N/A, M2 = Euclidean-Bound, D4 = N/A⟩ in both layers. IC therefore departs from both on all four positions. Combinative Capabilities (Kogut and Zander 1992), which the catalog does not code as a separate theory, recombine knowledge the firm already holds and lack IC-A1's three-domain requirement. In the thirty-firm corpus (Appendix E) the profile is observable rather than empty: NVIDIA, Tesla, and SpaceX hold all four components. 3M holds three of them (Cardinality 3+, Cross-cutting D8a, Immune D4) and codes M2 = Mixed rather than Euclidean-Escape, so the M2 position does discriminating work at the firm level. Anthropic holds the AC profile ⟨D5 = 2, D8a = C2⟩; six Post-AI firms (OpenAI, Perplexity, Cursor, Character.AI, Mistral, xAI) share DC's D5, D8a, and M2 positions, and no firm codes D4 = N/A. None of the three IC holders reaches the cell: NVIDIA and Tesla code Transitional and SpaceX Pre-AI on M1, and all three code M3 = Partial Human-Centric, so none meets the Post-AI and Deep Human-Centric conditions that Proposition 2 adds. The discriminant is a property of the coding instrument; the firm-level result is computed from the six-face codings whether or not IC is admitted as a construct.

These four pairs illustrate discriminant validity: each shows the framework separating adjacent or commonly conflated categories at specific dimensional joints (D7 and D9 in Pair 1; D5, D8a, and D7 in Pair 2; M3, D4, and D9 in Pair 3; D5, D8a, M2, and D4 in Pair 4). The codes are determined by the operational rules in Appendix F and the per-firm codings in Appendix E, not by intuition about whether two theories or firms should differ. Whether other coders reproduce them was tested by the V7 inter-rater protocol (FC-4) on a stratified 40-entry sub-sample; author–coder agreement fell below $\kappa = .60$ on four of the five load-bearing dimensions (§C.6.2), and the pairs above are therefore reported with that result stated: the catalog pairs on the codes both layers share, and the firm pairs on my codes.

# Appendix J: Full Gap Analysis Detail (§C.6.3 and §C.6.4 Extended)

Appendix C §C.6.3 and §C.6.4 report who occupies the cell and how the result can be read. This appendix gives the priority ranking of the sparse cells (§J.1), the gap discussions by dimension (§J.2 to §J.6), where the escape axis and the deep human-centered orientation meet (§J.7), the post-2020 Disruptive zero (§J.8), and the statements that earlier versions carried in Section 7 (§J.9). Counts are given on both layers of codes (adjudicated · revised codebook) where they differ.

## J.0 Figure: Top-10 Research-Priority Sparse Cells

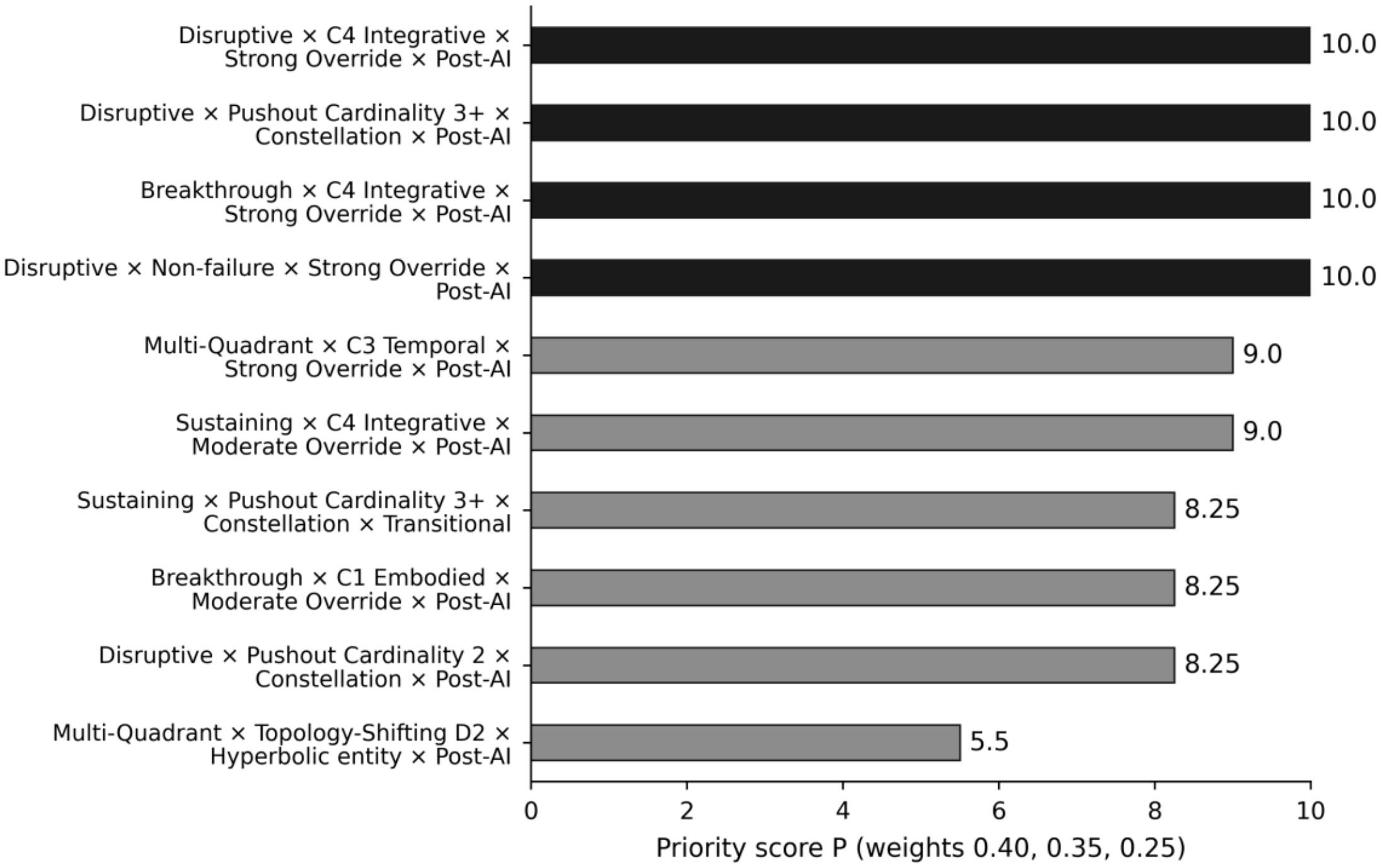

*Figure J.0. Top-10 Research-Priority Sparse Cells. Horizontal bar chart of the ten candidate sparse cells, ordered by priority score ($P = 10 \times (0.40E + 0.35T + 0.25V)$; §J.1). All ten are empty in the catalog on both layers of codes, so the score sorts them into four tiers (10.0, 9.0, 8.25, and 5.5); the black bars mark the top tier, which is the same under the three alternative weight vectors of §J.1. All ten cells are open research priorities for the broader strategy and innovation community; the cartography supplies the structural ranking, not a prescription for who should occupy each cell.*

## J.1 Quantitative Gap Identification and Priority Score Formula (Extended)

Dimensionality of the sparse-cell space. The cells analyzed for sparsity are not the full joint space (which contains tens of thousands of cells and is dominated by the standard curse-of-dimensionality sparsity). They are a four-axis projection onto the dimensions whose theoretical content is most active for AI-era disruption: Satell Quadrant (4 populated levels) × C-Dimension (6) × Override Capacity (3) × Narrative Position (3) = 216 combinations. Sparsity in this projection is diagnostic precisely because all four axes are theoretically active: each has multiple populated levels across the catalog, and the remaining sparsity cannot be attributed to dimensionality alone.

Mapping the 122 catalog entries onto this projection shows that, under the adjudicated codes, 167 combinations (77%) contain no entry, 23 contain a single entry, and 26 contain two or more; under the revised codebook the counts are 170 (79%), 21, and 25. The distribution is therefore extremely uneven: more than three-quarters of the combinations are not addressed by any entry in the catalog in either layer (counted for this version from the two layer files by the deposited script catalog_marginals.py, option --layer).

Not all empty combinations represent meaningful gaps. Some are empty because their levels are theoretically incompatible; others are conceptually coherent but untheorized. I therefore distinguish structural sparsity (theoretically vacuous combinations) from substantive sparsity (coherent but catalog-untheorized combinations) and rank only the latter; the ten candidate cells below are all substantive, and several of them extend the projection with the Cardinality (D5), Failure (D6), and Entity-Type (D7) dimensions where the gap concerns those axes.

Priority-score formula. The priority score reported in Table J.1 and Figure J.0 is $P = 10 \times S$ with $S = 0.40 \cdot E + 0.35 \cdot T + 0.25 \cdot V$, where $E$ (catalog-emptiness weight) = 1 − catalog count / maximum catalog count across the occupied cells of the same axes; $T$ (integration-relevance weight) = 1 if the cell includes D5 Cardinality 3+, D8a C4 Integrative, or D9 Strong Override, 0.5 if it includes the adjacent level on one of those axes (D5 = 2, D8a Cross-cutting, D9 Moderate), 0 otherwise; and $V$ (venture-applicability weight) = 1 if the cell's Narrative Position is Post-AI and its Satell Quadrant is Disruptive or Breakthrough, 0.6 if one condition holds, 0.3 otherwise. The weights were fixed before the scoring pass. Because all ten candidate cells are empty, $E = 1$ for each, and the ranking turns on $T$ and $V$: four cells score 10.0 ($T = 1$, $V = 1$), two score 9.0, three score 8.25, and the representational cell scores 5.5. The top tier is the same under the alternative weight vectors 0.5/0.3/0.2, 0.3/0.3/0.4, and 0.3/0.5/0.2, while the order within the lower tiers changes; the deposited script gap_priority.py prints every vector.

Within the substantively sparse cells, ten constitute particularly high-priority research gaps because they sit at the intersection of dimensions that current entrepreneurial practice is actively engaging without theoretical guidance. Figure J.0 orders these ten cells by the priority score, which combines theoretical absence ($E$), structural integration position ($T$), and venture applicability ($V$).

The top tier holds four cells: (1) Disruptive × C4 Integrative × Strong Override × Post-AI; (2) Disruptive × Pushout Cardinality 3+ × Constellation Entity-Type × Post-AI; (3) Breakthrough × C4 Integrative × Strong Override × Post-AI; and (4) Disruptive × Non-failure × Strong Override × Post-AI. None contains an entry in either layer of the 122-entry catalog. All four describe territories that ventures are described as entering under such labels as "AI agent companies," "multi-domain platforms," and "frontier integrators," and the catalog offers no framework that separates such entry from relabelled incumbent activity. The sub-sections that follow analyze the gaps by dimension.

Table J.1. Top-tier research-priority sparse cells (all ten candidate cells in Figure J.0)

| Tier | Sparse cell (dimensional address) | Priority | Why it matters |
| --- | --- | --- | --- |
| **1** | D1 Disruptive × D8a C4 Integrative × D9 Strong Override × M1 Post-AI | 10.0 | AI-era disruption theory, the core gap (Integrative Capacity candidate, Appendix H §H.3.1) |

| Tier | Sparse cell (dimensional address) | Priority | Why it matters |
| --- | --- | --- | --- |
| **1** | D1 Disruptive × D5 Cardinality 3+ × D7 Constellation × M1 Post-AI | 10.0 | Firm and entity architecture gap (Constellation entity research) |
| **1** | D1 Breakthrough × D8a C4 × D9 Strong Override × M1 Post-AI | 10.0 | Q1-adjacent theory development |
| **1** | D1 Disruptive × D6 Non-failure × D9 Strong Override × M1 Post-AI | 10.0 | Reverse-framed disruption: the non-failure framing that AI-ethics frameworks carry, not yet theorized for disruptive entry |

Note. The other six candidate cells fall in lower tiers (§J.9). (Table 7 of earlier versions of the main text.)

## J.2 The Disruptive Quadrant Underrepresentation

The Disruptive quadrant in Satell's (2017) matrix, a well-defined domain combined with an ill-defined problem, should, by Christensen's (1997) original argument, be the most theoretically generative cell for entrepreneurship research. In the catalog, however, only 9 of 122 entries (7%) code Disruptive, the same in both layers, and 6 of those 9 were articulated between 1997 and 2011. The three post-2011 entries, Reverse Innovation (Govindarajan and Trimble 2012), Open Innovation 2.0 (Curley and Salmelin 2013), and Frugal Innovation (Radjou and Prabhu 2014), extend earlier frameworks rather than introducing new disruptive logics. No Disruptive entry in the catalog postdates the 2020 large language model inflection point.

This temporal concentration is consequential. The dominant theoretical apparatus for identifying and analyzing disruption was developed in an era when the central capability question was whether organizations could deploy new technologies before incumbents (Henderson & Clark, 1990; Christensen, 1997; Tushman & O'Reilly, 1996). The capability question of the AI era is structurally different: not whether organizations can deploy LLMs (a question with a near-trivial answer: they can, through APIs), but whether the deployment generates productive value beyond what the underlying model already produces. The cartography reads this question as having a different structural form: productive value depends on a multiplicative augmentation between adoption (A) and convergence capacity (C) such that the product approaches zero when convergence capacity is absent: yet the existing Disruptive theories in the catalog do not engage this structure (a research direction for the broader community; Section 7 and Appendix L §L.5.1). The consequence is visible at the firm level: seven of the eight Post-AI firms in the corpus code Sustaining on D1, and five of those seven appear on the 2026 CNBC Disruptor 50 list (Section 4; Appendix E §E.7), so a venture can be labelled disruptive while coding Sustaining on the typology and sustaining-type values on the other positions (D2, D4, D5, D7, M2). The 1997–2011 Disruptive cluster does not extend to the AI era because the boundary conditions have changed. The first research priority emerging from the mapping is an AI-era theory of disruption that says, across the thirteen coding positions, whose capability a disruption rests on.

## J.3 The Euclidean-Assumption Bias (D2 Finding)

One of the most structurally informative findings on Dimension 2 is not a specific sparse cell but a distributional bias. Under the adjudicated codes 99 of 122 entries (81%) code N/A on the substrate-boundary (Euclidean-Escape) locus, and under the revised codebook 109 (89%); the escape levels register at Multi-Regime (5 entries) and Manifold-Crossing (1) in both layers, and at Topology-Shifting in none. The Post-AI stratum is where the axis is engaged, mostly at Convex-Hull Bound, the one level that does not escape (15 of the 23 Post-AI entries under the adjudicated codes and 7 under the revised codebook, with N/A for 2 and 10). The six entries at an escape level are Human-AI Teaming (T132) and five AI ethics, governance, and safety documents (T143, T155, T157, T158, T159). Where the AI-era phenomenon is the explicit subject, the frameworks that name the substrate boundary mostly place what they describe inside it. This is not a measurement artifact; it is a substantive finding about the field. (§7.1 of earlier versions of the main text.)

Innovation theory, as the 122-entry catalog records it, has operated almost entirely within an implicit assumption that representational space is Euclidean (116 of the 122 entries, 95%, code no escape level on D2 in either layer): that innovation can be modeled by movement within a trained distribution (Incremental, Sustaining), by reconfiguration of components within a fixed architectural space (Architectural Innovation), or by extension along existing performance axes (Radical, Breakthrough). The four alternative escape modes: Convex-Hull Bound engagement, Manifold-Crossing, Topology-Shifting, Multi-Regime: are each engaged by a small minority of the 122 entries (Convex-Hull Bound 17 and 7 entries in the two layers, Manifold-Crossing 1, Topology-Shifting 0, Multi-Regime 5; Appendix I §I.1).

This distribution has two readings. The conservative reading is that the field's theoretical apparatus is adequate to its historical subject matter: firm-level innovation within existing market-technology regimes: and no Euclidean-escape is needed to explain most observed innovation patterns. The concern-raising reading is that the field's apparatus has lacked conceptual vocabulary for a class of innovation (AI-era innovation that requires genuine departure from Euclidean-bound architectures) whose importance is now growing. The cartography does not settle which reading is correct; it makes the distribution visible so that the reading can be chosen on grounds of future corpus-level evidence rather than inherited assumption.

The Topology-Shifting count of zero, in both layers, is the most striking component of this distribution. The candidate construct of a Hyperbolic Constellation Firm, named in Section 7 (Appendix L §L.5.4) as an open research direction, would, if developed, be the first catalog entry specifically designed to require this escape. Whether this zero is (a) a genuine gap in the field or (b) evidence that Topology-Shifting is not, in fact, a productive dimensional axis for innovation theorizing remains open. I flag the Topology-Shifting cell as expected-empty and subject the other sparse cells (Convex-Hull Bound × Post-AI, Manifold-Crossing × firm-architecture level) to the standard sparse-cell priority analysis without this adjustment.

## J.4 The Pushout Cardinality 3+ Gap

The second major gap concerns Pushout Cardinality (Dimension 5). As reported in Appendix I, 11 entries under the adjudicated codes and 10 under the revised codebook engage multi-domain integration (Cardinality 3+). Appendix I Table I.2 groups them by where they place the integration: across firms, partners, and stakeholders (business-model, ecosystem, and open-innovation frameworks); in an organization's learning or change, a society, or a technology's path; in leaders (Complexity and Collective Leadership, under the adjudicated codes only); and, for the AI ethics and governance documents among them (one under the adjudicated codes, five under the revised codebook), as a duty or a sourcing or supply relation for whoever builds or integrates a model. Not a single venture-level or product-innovation theory in the catalog describes how a firm architecture, distinct from its leader and from its ecosystem, can operationalize multi-domain integration as its core competitive capability.

This gap is consequential because it lies where the mathematical layer of Pillar 5 (Appendix H §H.5.1; Balestriero 2021; Schaeffer 2023; Merrill-Sabharwal 2023; Dziri 2023; Nickel-Kiela 2017) places a recurrent difficulty of current foundation-model architectures: performance on compositional tasks degrades as the number of heterogeneous elements to be combined grows (Dziri et al. 2023), so three-domain integration is harder for a model to supply than binary recombination. The layer is used as a boundary-condition vocabulary for distinguishing model-dependent recombination from firm-level capability, not as a claim about the ultimate limits of artificial intelligence (Appendix H §H.7).

If, as the compositional-decay and expressivity results of the Pillar 5 mathematical layer suggest (Appendix H §H.5.1), Cardinality 3+ integration is the operational region most resistant to substitution by a supplied model, then it is entrepreneurial territory where firms could construct durable competitive moats, a reading the persistence test of Section 6 is designed to check rather than to assume. Yet the catalog provides no framework for designing firms that operationalize Cardinality 3+ integration as their architectural principle. The closest precedents, Iansiti and Levien's (2004) Ecosystem Innovation (Cardinality 3+ under the adjudicated codes), Senge's (1990) Learning Organization (in both layers), and the systems-leadership theories of Complexity and Collective Leadership (under the adjudicated codes), describe ecosystem-level coordination, organizational learning, or leadership capacity, not firm-level architectural design.

This is the second major research priority. The catalog's silence on firm-architecture-level multi-domain integration creates a corresponding silence in entrepreneurship pedagogy and venture diagnostic frameworks. One reading of this gap is that investors have no theoretical framework to which they can refer when they weigh Cardinality 3+ architectures against Cardinality 1 deployments; I do not measure capital allocation here.

## J.5 The C-Dimension Imbalance

The third gap is internal to the four-dimensional convergence-capacity construct (C1 to C4) that D8 codes. The counts below are by primary C-Dimension coding (each entry's single primary C assignment), under the adjudicated codes and the revised codebook. C2 (Metacognitive Calibration) is the most represented primary C-Dimension (22 and 16 entries, including Lean Startup and Adaptive Leadership in both layers, and UTAUT and AI-Augmented Decision Making under the adjudicated codes). C1 (Embodied Understanding) follows (11 and 6, including Frugal Innovation, Reverse Innovation, and Service Innovation under the adjudicated codes, and Design Thinking and Jobs to Be Done in both layers). C3 (Temporal Integration) is sparser (9 and 7, including Visionary Leadership, Knowledge Management, and Three Horizons in both layers).

Entries coding C4 (Integrative Thinking) as their primary C-Dimension number 8 under the adjudicated codes and 7 under the revised codebook (with a further 15 and 7 coded Cross-cutting), and none of them operates at the venture or firm-architecture level (Appendix F §F.8).

This C-Dimension imbalance is the third substantive gap. The convergence capacity that the cognitive layer of Pillar 5 identifies with high-impact integrative work (C4 Integrative Thinking, Appendix H §H.5.2) is the one for which the catalog provides the least firm-level theoretical apparatus.

The asymmetry is sharp. C1, C2, and C3 capacities all have established firm-level theoretical traditions: C1 in customer-discovery and design-thinking literatures, C2 in dynamic-capability and metacognitive-organization literatures, C3 in scenario-planning and knowledge-management literatures. C4 has no firm-level theoretical tradition. It exists as a leadership trait (Gupta, MacMillan, and Surie; Puccio, Mance, and Murdock), as an ecosystem property (Iansiti, Senge), and as an individual cognitive disposition (Root-Bernstein & Root-Bernstein, 1999), but not as a firm capability that can be designed, measured, developed, and deployed competitively.

This third gap motivates the Integrative Capacity candidate (axioms and propositions in Appendix H §H.3.1), the construct the cartography names for a possible third member of the strategic capability lineage alongside Absorptive Capacity (Cohen and Levinthal 1990) and Dynamic Capability (Teece 2007). The cartography makes the case for such a construct; full construct development is open to the broader strategy and innovation community.

## J.6 The Human-Centric Orientation Bias (M3 Finding)

The M3 mapping yields the mirror image of the D2 finding in a normative register. Under the adjudicated codes and the revised codebook the distribution is **Instrumental 74 and 82 (61% and 67%), Partial Human-Centric 29 and 24 (24% and 20%), Deep Human-Centric 11 in both (9%), Trend-Driven 4 and 1 (3% and 1%), and N/A 4**. The Partial level is mostly leadership theories (26 of 29 and 14 of 24). The Deep level holds the same eleven entries in both layers: four leadership theories (Servant, Authentic, Ethical, and Spiritual Leadership), Social Innovation (T011), Open Innovation 2.0 (T066), Principled Negotiation (T171), and the four AI ethics, governance, and safety frameworks (T143, T155, T158, T159). None of the eleven is a venture-architecture theory. The AI-technology category codes mostly Instrumental (six of eleven under the adjudicated codes, five under the revised codebook), with Trend-Driven (three and one) and Partial (one and four): efficiency, margin, and adoption on one side, and AI-agent branding and the relabelling of products built on supplied models on the other.

Deep Human-Centric orientation is therefore rare in both layers, and in the AI-era stratum it occurs only in ethics, governance, and safety frameworks. Under the adjudicated codes one of them (T155) joins a Deep orientation to three-domain integration, and under the revised codebook three do (T143, T155, T158); outside the AI-era stratum two earlier entries do so in both layers, Social Innovation (T011) and Open Innovation 2.0 (T066). AI-era vocabulary has assimilated terminological novelty faster than the human-flourishing concerns that historically grounded innovation's social legitimacy, and where the two meet in the AI-era stratum it is in documents that regulate AI rather than in frameworks that name innovation (§J.7). The Trend-Driven entries are all Post-AI (four under the adjudicated codes, one under the revised codebook), a vocabulary that is active terminologically but inert substantively. Only 9% of the catalog (11 entries) frames innovation in the Deep Human-Centric register that Stein's (1953) tripartite definition implicitly required. (§7.1 of earlier versions of the main text.)

The consequence for research-priority identification is that the sparse cells of Figure J.0 gain a stronger normative claim when intersected with M3 = Deep Human-Centric. The cell, Q1 × Post-AI × firm-architecture with a Deep orientation among its six faces, is the sharpest version of that intersection: in the catalog it is reached only by AI ethics and governance documents, and in the firm corpus by no firm (§J.7). Any full development of the Integrative Capacity candidate would, on this reading, operate meaningfully only within the Deep Human-Centric orientation.

A conservative reading of the M3 distribution is that "human-centric" is a framing choice rather than a structural property; an alternative reading is that the distribution exposes a field-level drift from substantive-problem identification toward terminological novelty. The cartography does not settle the interpretive question; it makes the distribution visible.

## J.7 Where the Escape Axis and the Deep Orientation Meet: The Cell

The M3 distribution of §J.6, the D2 distribution of §J.3, and the Cardinality 3+ gap of §J.4 meet at the cell: Q1 (True Innovation) × Post-AI (M1) × firm-architecture level, operationalized through the six faces of Appendix E §E.5 (D2 at an escape level, D5 Cardinality 3+, an integrative D8a code, M1 Post-AI, M2 Euclidean-Escape, M3 Deep Human-Centric). This sub-section extends §C.6.1, §C.6.3, and Appendix E §E.5 with three commentaries.

First: where the two gaps meet in the catalog. Every escape-level D2 code sits in the Post-AI stratum and, apart from Human-AI Teaming (T132), in AI ethics, governance, and safety documents (T143, T155, T157, T158, T159, in both layers). The same documents carry the Deep orientation among AI-era entries (T143, T155, T158, T159), and where they add three-domain integration they reach the cell: T155 under the adjudicated codes, and T143, T155, and T158 under the revised codebook, with T157 under its lenient M3 reading (§C.6.1). Read at the source, these documents state the distinction between a model made and a model obtained as a duty or as a sourcing or supply relation, not as a kind of innovation (§3.2). The escape axis and the deep orientation therefore meet, in this catalog, only in documents that regulate AI.

Second: the firm level. Across the thirty-firm corpus no firm reaches 6/6 or 5/6 of the faces, three firms (NVIDIA, Tesla, SpaceX) reach 4/6 with the same two faces missing (M1 and M3), none reaches 3/6, and two (Apple, 3M) reach 2/6 (Appendix E §E.5). The two-face gap is robust to the F1 and F4 sensitivity perturbations of Appendix E §E.5, and the cell is not tautologically narrow: the catalog shows that it can be filled under unchanged rules, and at the firm level the Cardinality 3+ × Cross-cutting × Euclidean-escape architecture exists at NVIDIA, Tesla, and SpaceX while the Post-AI stratum exists at eight other firms. The M3 face is unmatched by every firm under my codes; because the external coding test found author–coder agreement on M3 below the .60 criterion, with the coders coding Deep more often than I did (§C.6.2; Appendix C §C.4), this firm-level pattern is conditional on my reading of M3 (Appendix L §L.6.0).

Third: enterable territory and the Integrative Capacity candidate. Entry at the firm level would require coordinated change across the missing faces (M1 and M3 for the three 4/6 firms; D5 and M2 for the Q3 and Q4 firms). The Integrative Capacity candidate (Appendix H §H.3.1) names the firm-architecture capability that would, if developed, carry a firm into the cell; it is not stipulated into existence here. Falsification at the firm level: any firm whose coding can be defensibly raised to satisfy all six faces, on publicly verifiable evidence, would fill the cell at the firm level, as the AI ethics and governance documents fill it at the catalog level. One boundary case is reported in Appendix E §E.6.4: SpaceX after its acquisitions of xAI and Cursor. The author invites such recodings.

## J.8 Alternative Reading of Post-2020 Disruptive Zero

An alternative reading of the "zero post-2020 Disruptive" finding. An informed reader might object that the absence of Disruptive-quadrant theory after 2020 reflects not a field-level gap but Satell's (2017) own publication pause and Christensen, Raynor, and McDonald's (2015) re-definition exhausting recent activity in the lineage. This alternative was examined during catalog construction. First, the catalog includes Post-AI entries that could have been coded Disruptive regardless of author lineage, for example AI Agents (T165), LLM Foundation Models (T161), Generative AI Strategy (T170), and AI Business Model Innovation (T160); each was coded individually, none satisfies the Disruptive criterion in either layer, and all four code Sustaining. Second, a search of *Journal of Product Innovation Management*, *Research Policy*, and *Strategic Management Journal* covered 2020–2026 articles on "disruptive innovation," "AI disruption," and "platform disruption"; of 41 articles screened, none proposed a new Disruptive-quadrant framework distinct from Christensen, Raynor, and McDonald (2015). The cartographic regularity appears robust, though the author invites independent replication.

## J.9 Gap Analysis: Statements Moved from the Main Text

Earlier versions of the main text summarized the scoring, the lower-tier cells, and the transition to the research agenda in their gap analysis; the full statements follow.

The four-axis projection (Satell × C-Dimension × Override × Narrative) has 216 coded-level combinations ($4 \times 6 \times 3 \times 3$), of which the 122 entries occupy 49 under the adjudicated codes and 46 under the revised codebook; the other 167 and 170 (77% and 79%) are empty. Structural sparsity (theoretically incompatible level combinations) is distinguished from substantive sparsity (conceptually coherent but catalog-untheorized combinations), and only substantive gaps enter the ranking. Table J.1 and Figure J.0 score ten candidate gaps with a structured heuristic $P = 10 \times (0.40E + 0.35T + 0.25V)$, where $E$ is catalog-emptiness, $T$ is integration relevance (1 if the cell includes one of the framework's high-integration coordinates D5 Cardinality 3+, D8a C4 Integrative, or D9 Strong Override; 0.5 if it includes the adjacent level on one of those axes), and $V$ is venture-applicability, each normalized to [0,1] (full definitions in §J.1). $T$ indexes structural integration position in the framework, not a topical preference; the score is a deterministic ordering device, not a statistical estimate, and its purpose is to discipline the transition from descriptive mapping to research-agenda formation. All ten candidate cells are empty in the catalog on both layers, so $E = 1$ throughout and the score sorts them into four tiers; the top tier, reported in Table J.1, is the same under the alternative weight vectors 0.5/0.3/0.2, 0.3/0.3/0.4, and 0.3/0.5/0.2 (§J.1).

The other six candidate cells fall in lower tiers: two at 9.0 (Multi-Quadrant × C3 Temporal × Strong Override × Post-AI; Sustaining × C4 × Moderate Override × Post-AI, the AI-era production-function and implementation pathway), three at 8.25 (including the incumbent transition pathway, Sustaining × Cardinality 3+ × Constellation × Transitional), and the representational (hyperbolic) cell at 5.5; all are reported as open theoretical territory in Appendix J §J.1. Table J.1's ranking is a structured prioritization for the gap analysis of this appendix; Appendix J Figure J.0 (sparse-cell bar chart) and Appendix K Figure K.1 (the 122 entries on the Satell matrix, both layers) visualize its two complementary projections.

The cell result is a catalog finding that stands independently of what any subsequent paper argues; the three distributional results rest on the 122-entry catalog alone (by layer: 81% or 89% N/A on D2, 9% or 8% at Cardinality 3+, zero post-2020 Disruptive frameworks). A cartographic framework is generative when it identifies the gap and furnishes the means to enter it: each sparse cell carries an explicit dimensional address, each address generates a falsifiable forecast under FC-1 through FC-4, and the priority-cell ranking of §J.1 directs subsequent investigators to the cells with the highest theoretical density.

The full statements of the two forms of under-specification (D2 and M3) that §7.1 of earlier versions of the main text carried are in §J.3 and §J.6.

# Appendix K: Updated Satell Matrix: Extended Discussion

*Companion to Appendix C §C.6.1.*

## K.1 Novelty Score Construction: Compression Rationale and Normalization Coefficients

The nine substantive dimensions (with D8 sub-coded as D8a/D8b) plus three meta-dimensions developed in Appendix F (§F.1–§F.12 full content): yielding a thirteen-dimensional position vector (9 substantive + D8b sub-coding + 3 meta) per the nomenclature of Appendix F: constitute a theoretically rigorous architecture for mapping AI-era innovation theories. The architecture is, however, operationally demanding: the thirteen-dimensional position vector is precise but it is not, in ordinary practitioner usage, memorable. A venture capital partner, a corporate strategy director, or a graduate student encountering the framework for the first time will reasonably ask whether the thirteen dimensions can be compressed: without loss of the analytic leverage they supply: into a single synoptic visualization.

The present section answers affirmatively: it shows that two of the thirteen axes, constructed as weighted composites of six substantive and meta dimensions, recover the load-bearing analytic content of the full framework while restoring the two-axis readability that practitioners have come to expect from Satell's (2017) strategic typology. I call the resulting two-by-two the *Updated Satell Matrix for the AI Era*, because it preserves Satell's four-quadrant structure while replacing his problem-definition × domain-definition axes with two axes: Novelty and Human-Usefulness: that are direct operationalizations of Morris Stein's (1953) tripartite creativity definition (Appendix H §H.4). The two-by-two is not a replacement for the thirteen-dimensional framework; it is a projection of that framework onto the axes that are most load-bearing for the AI-era phenomenon, with the full thirteen-dimensional position vector remaining available for theorists and coders who require it.

The compression is principled in three senses. First, the axes are derived from Stein's definition rather than chosen ad hoc: Novelty operationalizes Stein's Novel requirement, Human-Usefulness operationalizes his tenable-or-useful-or-satisfying requirement, and the temporal stratification by M1 operationalizes his accepted-by-group-in-time requirement. Second, the weighting scheme is specified and its sensitivity is systematically explored in Appendix G. Third, the quadrant thresholds are likewise specified, and the population distribution across the resulting four quadrants, reported in Appendix I Table I.1, is reproducible from the public coding data in Appendix A with the coefficients below.

### K.1.1 Novelty Score Normalization (Table K.1)

The Novelty Score (§C.6.1) is defined as a weighted composite of three structural-novelty dimensions: $\text{Novelty Score} = 4 \times n(D2) + 3 \times n(D5) + 3 \times n(D8a)$. The maximum score is 10 (Topology-Shifting + Cardinality 3+ + C4 Integrative). Per-level normalization coefficients $n(\cdot)$ are specified in Table K.1 below.

**Table K.1.** *Per-Level Normalization Coefficients for the Novelty Composite (D2, D5, D8a).*

| Dimension | Level | $n(\cdot)$ coefficient | Notes |
| --- | --- | --- | --- |
| **D2 Euclidean-** | Convex-Hull Bound | 0.33 | Substrate operates inside training |

| Dimension | Level | n(·) coefficient | Notes |
| --- | --- | --- | --- |
| **Escape Locus (weight 4)** | | | convex hull |
| | Manifold-Crossing | 0.67 | Categorical escape; conditional on architecture |
| | Topology-Shifting | 1.00 | Requires representational-geometry change (Nickel-Kiela 2017) |
| | Multi-Regime | 1.00 | Spans Manifold-Crossing + Topology-Shifting |
| | N/A | 0.00 | Pre-AI substrate; no D2 engagement |
| **D5 Pushout Cardinality (weight 3)** | 1 (mono-domain) | 0.00 | Single-domain integration |
| | 2 (binary) | 0.50 | Two heterogeneous domains |
| | 3+ (integration) | 1.00 | Cross-Dziri-threshold compositional escape |
| | N/A | 0.00 | Not coded for compositional dimension |
| **D8a C-Dimension Primary (weight 3)** | C1 Embodied | 0.50 | Single non-integrative C-axis |
| | C2 Metacognitive | 0.50 | Single non-integrative C-axis |
| | C3 Temporal | 0.50 | Single non-integrative C-axis |
| | C4 Integrative | 1.00 | Root-Bernstein$^2$-grade integrative cognition |
| | Cross-cutting | 0.75 | Two or more C-axes without C4 anchor |
| | N/A | 0.00 | Pre-cognitive-substrate dimension |

D2 nested-level coding rule: when a theory engages Multi-Regime, both Manifold-Crossing and Topology-Shifting capacities are scored, and the higher coefficient (1.00) is used. The Novelty Score ranges from 0 (pure N/A profile) to 10 (Topology-Shifting + Cardinality 3+ + C4 Integrative).

Inter-dimensional dependence among the three components is measured by Spearman correlations of their Table K.1 coefficients across the 122 catalog entries, with percentile 95% intervals from a bootstrap stratified by M1 ($B = 10,000$; deposited script catalog_marginals.py), under the adjudicated codes and under the revised codebook: $\rho(D2, D5) = -0.06$ $[-0.24, 0.11]$ and $0.14$ $[-0.08, 0.34]$; $\rho(D2, D8a) = -0.00$ $[-0.18, 0.18]$ and $0.09$ $[-0.12, 0.30]$; $\rho(D5, D8a) = 0.44$ $[0.27, 0.59]$ and $0.28$ $[0.11, 0.45]$. D2 indexes substrate escape and is nearly independent of the other two in both layers, because the entries that engage it are AI-era frameworks integrating few domains. D5 (compositional depth) and D8a (cognitive-architectural register) are positively associated, as the Integrative Capacity candidate anticipates, since three-domain integration and integrative cognition tend to travel together; they are far from redundant, sharing a fifth of their variance under the adjudicated codes and less under the revised codebook ($\rho^2 \approx 0.19$ and 0.08), and they separate informative cases: C4 Integrative entries at Cardinality 2 (Paradoxical Leadership, Creative Leadership, and Principled Negotiation under the adjudicated codes; Complexity Leadership and Creative Leadership under the revised codebook) and Cardinality 3+ entries without a C4 code (the business-model, ecosystem, and open-innovation frameworks under the adjudicated codes; the AI ethics and governance documents, among others, under the revised codebook). (Earlier versions of this appendix reported these correlations on my original codes: 0.60 for D5 and D8a.)

Alternative novelty weightings (5:3:2, 3:4:3, 3:3:4, and equal weights) are reported in Appendix G §G.1: the Q1 count ranges from 7 to 13 entries under the adjudicated codes (10 at the canonical 4:3:3) and from 6 to 8 under the revised codebook (6 at the canonical weights), and from three to eight firms, while the cell's occupants are unchanged under every weighting tested (one entry under the adjudicated codes, three under the revised codebook, no firm).

## K.2 Human-Usefulness Score Construction and Relation to the Original Satell Matrix

The updated matrix preserves Satell's (2017) analytic form: a two-axis four-quadrant partition of innovation activity: while replacing his problem-definition × domain-definition axes, whose discriminative power the AI era has degraded (foundation models now supply domain; LLM tools mediate problem-framing), with *Novelty × Human-Usefulness* as direct operationalizations of Stein's (1953) Novel and Useful requirements (the Accepted-by-group-in-time requirement is stratified into the M1 layer). The matrix can thus equivalently be read as the Stein matrix for the AI era. It is offered in the spirit of Satell's original contribution: a practitioner-legible four-quadrant structure that compresses the full thirteen-dimensional framework (Appendix F, retained as the coder-grade reference) without losing its analytic leverage.

### K.2.1 Human-Usefulness Score Normalization (Table K.2)

The Human-Usefulness Score (§C.6.1) is defined as a weighted composite of three normative dimensions: Human-Usefulness Score = $4 \times u(M3) + 3 \times u(D4) + 3 \times u(D9)$. The score admits negative component values for Trend-Driven (M3 = −0.25) and Susceptible (D4 = −0.33) codings: the substantive claim that some innovations detract from human-usefulness by absorbing attention, capital, and institutional legitimacy without delivering Stein's payoff. The composite is floored at 0; underlying negative values can be recomputed from the Appendix A codings. The maximum score is 10 (Deep Human-Centric + Immune + Strong Override); the minimum (pre-flooring) is approximately −2.

**Table K.2.** *Per-Level Normalization Coefficients for the Human-Usefulness Composite (M3, D4, D9).*

| Dimension | Level | u(·) coefficient | Notes |
| --- | --- | --- | --- |
| **M3 Human-Centered Orientation (weight 4)** | Deep Human-Centric | 1.00 | All three Stein-Useful elements jointly central |
| | Partial | 0.67 | Two of three elements |
| | Instrumental | 0.33 | One of three elements |
| | Trend-Driven | −0.25 | Negative: detracts from Stein- |

| Dimension | Level | u(·) coefficient | Notes |
| --- | --- | --- | --- |
| | | | Useful (substantive penalty) |
| | N/A | 0.00 | Pre-AI register; M3 not coded |
| **D4 Immunity Status (weight 3)** | Immune | 1.00 | Centrally engages ontological constraint |
| | Vulnerable | 0.50 | LLMs partially penetrate |
| | Susceptible | −0.33 | Negative: ≥50% LLM-replicable (substrate-displaced) |
| | N/A | 0.00 (0.60 for a Pre-AI theory) | D4 not coded; Pre-AI rule below |
| **D9 Override Capacity Level (weight 3)** | Strong | 1.00 | Multiple institutional-override registers explicit |
| | Moderate | 0.67 | One to two registers |
| | Weak | 0.33 | Compatible but not central |
| | N/A | 0.00 (0.60 for a Pre-AI theory) | D9 not coded; Pre-AI rule below |

Pre-AI rule. For a Pre-AI theory (M1 = Pre-AI) whose D4 or D9 is not coded, that component takes 0.60 instead of 0.00. D4 and D9 read AI-era substitutability and institutional-override capacity; a pre-2018 theory that never engaged those constructs has not thereby shown low usefulness, and its long acceptance is the evidence that Stein's third requirement, acceptance by a group in time, treats as usefulness in its own era. The rule applies to theories only (every firm is coded on D4 and D9), and it moves theories between Q4 and Q3 and nothing else: turned off, it sends eleven canonical pre-AI entries from Q4 to Q3 in each layer, including Disruptive Innovation (T001), because an uncoded AI-era dimension is then read as low usefulness, while Q1, the Post-AI Q1 entries, and the cell's occupants are unchanged under every value tested (Appendix G §G.2).

The negative coefficients for M3 Trend-Driven and D4 Susceptible carry substantive interpretation: a Trend-Driven theory (M3 = −0.25, weighted 4) and Susceptible theory (D4 = −0.33, weighted 3) jointly contribute $4(-0.25) + 3(-0.33) \approx -2$ to the composite, the penalty that separates trend-driven, substitutable positions from genuine Stein-Useful contributions. The floor at 0 is a scoring convention; the pre-floor value can be recomputed from the Appendix A codings, and setting the negative values to zero or making them more negative (−0.5) changes no quadrant in either layer (Appendix G §G.2).

The 4:3:3 weighting parallels the Novelty composite (Table K.1): M3 receives the maximum weight because Stein's Useful requirement explicitly foregrounds the human acceptance register (M3's tripartite specification: substantive problem, human utility, long-horizon harmony: directly mirrors Stein's tenable / useful / satisfying triad), while D4 (Immunity) and D9 (Override) receive equal secondary weight as the substrate-resistance and institutional-resistance dimensions of human-usefulness durability. Alternative usefulness weightings (5:3:2, 3:4:3, 3:3:4) are reported in Appendix G (Figure G.1): the Q1 count moves between 10 and 12 entries under the adjudicated codes and between 6 and 7 under the revised codebook and stays at four firms, and the cell's occupants are unchanged under every weighting tested.

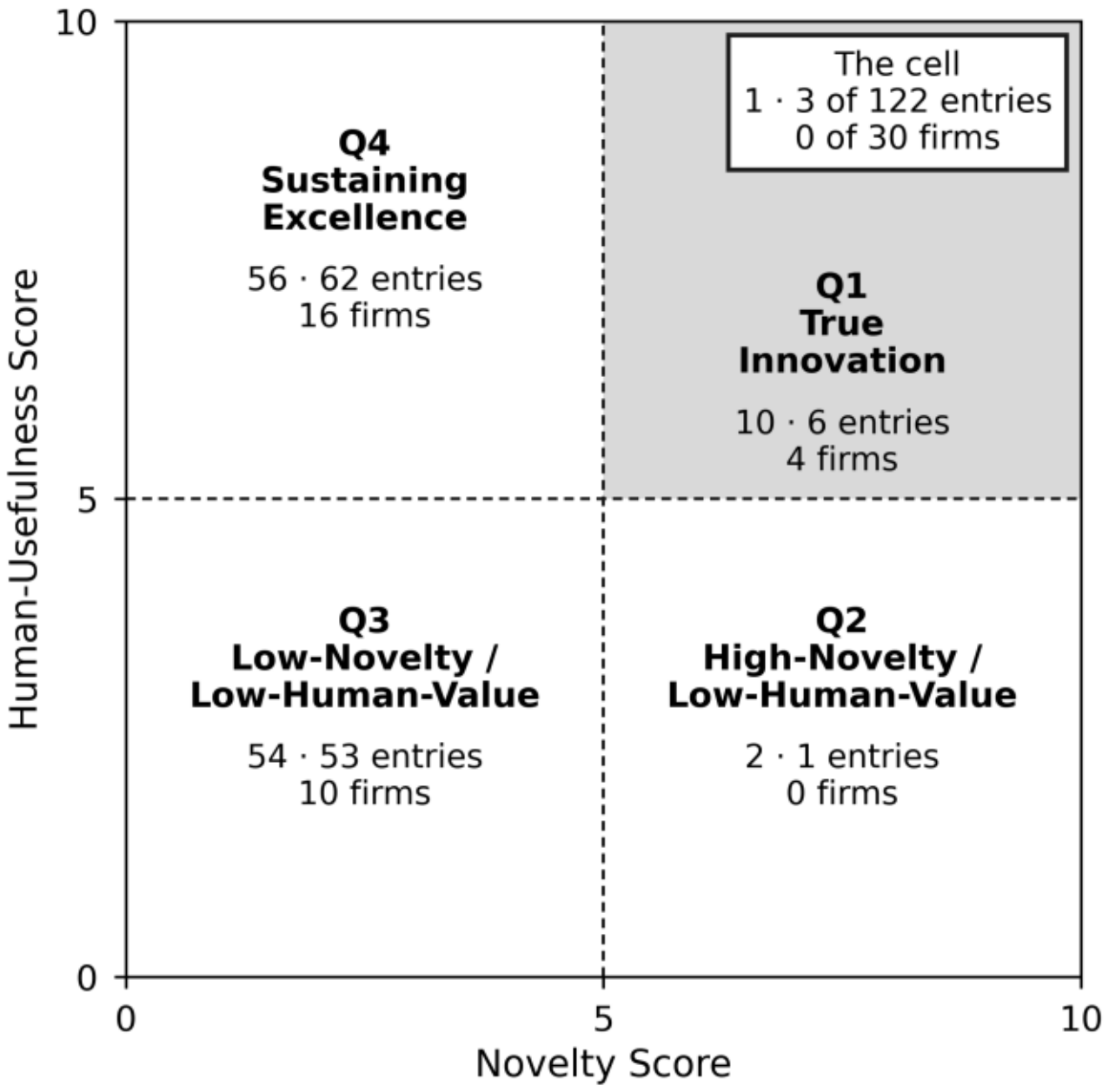

**Novelty Score (x-axis)**
= 4 × n(D2) + 3 × n(D5) + 3 × n(D8a)

| | |
|---|---|
| **D2 Euclidean-Escape Locus (× 4)** | |
| Convex-Hull Bound | 0.33 |
| Manifold-Crossing | 0.67 |
| Topology-Shifting | 1.00 |
| Multi-Regime | 1.00 |
| **D5 Pushout Cardinality (× 3)** | |
| 1 domain | 0.00 |
| 2 domains | 0.50 |
| 3+ domains | 1.00 |
| **D8a C-Dimension Primary (× 3)** | |
| C1, C2, or C3 | 0.50 |
| Cross-cutting | 0.75 |
| C4 Integrative | 1.00 |

**Human-Usefulness Score (y-axis)**
= 4 × u(M3) + 3 × u(D4) + 3 × u(D9)

| | |
|---|---|
| **M3 Human-Centered Orientation (× 4)** | |
| Trend-Driven | −0.25 |
| Instrumental | 0.33 |
| Partial | 0.67 |
| Deep Human-Centric | 1.00 |
| **D4 Immunity Status (× 3)** | |
| Susceptible | −0.33 |
| Vulnerable | 0.50 |
| Immune | 1.00 |
| **D9 Override Capacity Level (× 3)** | |
| Weak | 0.33 |
| Moderate | 0.67 |
| Strong | 1.00 |

N/A scores 0.00 on every dimension; for a Pre-AI entry an uncoded D4 or D9 scores 0.60 (Appendix K). Human-Usefulness is floored at 0. Entry counts are given as adjudicated codes · revised codebook (§C.6.2); firm counts are the author's codes.

*Figure K.0. The Updated Satell Matrix for the AI Era (Figure 2 of an earlier version of the main text). The X-axis, Novelty, is scored from D2, D5, and D8a; the Y-axis, Human-Usefulness, from M3, D4, and D9; the quadrant threshold is 5 on both axes (§C.6.1). Each quadrant shows its count of catalog entries under the adjudicated codes and under the revised codebook (§C.6.2) and its count of firms under my codes, and the key on the right gives the level coefficients of the six scoring dimensions (Appendix K, Tables K.1 and K.2). The cell, the part of Q1 that carries all six faces (§C.6.1), holds 1 entry under the adjudicated codes and 3 under the revised codebook, all AI ethics and governance frameworks, and no firm (per-face audit: Appendix E §E.5).*

The theoretical frame of the matrix is Figure K.0 above, which gives each quadrant's count of catalog entries on both layers and of firms, and the level coefficients of the six scoring dimensions. (The frame was Figure K.1 of earlier versions of this appendix, with the counts of my original codes.)

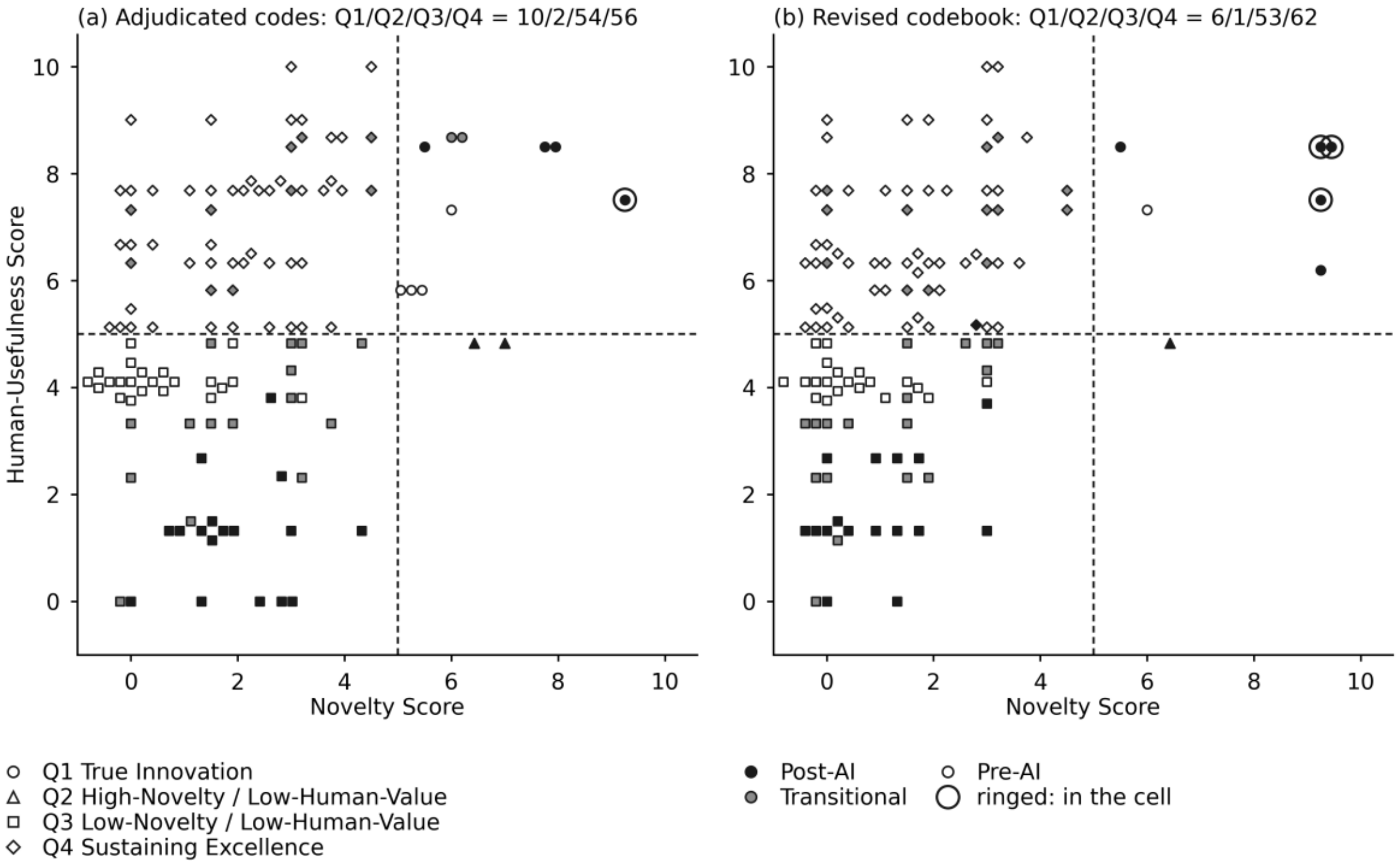

*Figure K.1. 122 Catalog Entries: Quadrant Density on Both Layers. Each point is one catalog entry plotted by its Novelty Score (x-axis) and Human-Usefulness Score (y-axis); panel (a) the adjudicated codes, panel (b) the revised codebook. Quadrant boundaries at (5, 5) are dashed. Marker shape gives the quadrant and fill gives the M1 era, so the 23 Post-AI entries are the black markers. Entries with identical scores are set side by side, by less than one scale unit and never across a quadrant boundary. Q1/Q2/Q3/Q4 hold 10/2/54/56 entries in panel (a) and 6/1/53/62 in panel (b); the cell, ringed, holds 1 entry in (a) and 3 in (b), all AI ethics and governance documents.*

## K.3 Dimension Definitions, Framework Schema, and Pillar-Dimension Crosswalk (Calibration-Phase Reference)

*The following Table K.3 (Dimension Definitions) records the dimensions as specified at the N=30 calibration phase; Figure K.2 (Framework Schema, §K.3.1) and Figure K.3 (Pillar-Dimension Crosswalk, §K.3.2) repeat Appendix F Figure F.2 and Appendix H Figure H.2 for reader convenience when consulting this appendix in isolation. The current coder-grade operational rules are in Appendix F, and the pillar-dimension crosswalk table is in Appendix H §H.6. The Pilot N=30 distributions in Table K.3's final column are computed from the deposited pilot codings (Appendix F §F.0) and reflect the early dimension-calibration phase; final 122-entry distributions on both layers are reported in Appendix I Table I.4 and Appendix F.*

**Table K.3: Dimension Definitions, Levels, Operationalization Rules, and Pilot Distributions** *(calibration-phase specification; pilot column shows N=30 calibration distribution, not 122-final)*

The table preserves the calibration-phase instrument and raw pilot distribution, including the former D1 Transitional and D3 Pushout labels. It is not the current coding instruction. Appendix

F and Codebook v1.1 govern the final catalog: T121/T132 are Multi-Quadrant/Sustaining on D1, T120 is Metacognition on D3, and M1 is narrative position. The historical chronological M1 rule remains in Codebook v1.0.

| Dim | Name | Pillar | Levels | Operational Rule | Pilot N=30 Distribution |
|---|---|---|---|---|---|
| **D1** | Satell Quadrant | 1 (Satell 2017) | Sustaining / Breakthrough / Basic Research / Disruptive / Multi-Quadrant | Assign based on problem-domain definition conditions theory addresses. Multi-Quadrant for meta-frameworks. | S:40% / D:20% / MQ (pilot 'various'):20% / B:17% / Trans:3% |
| **D2** | Euclidean-Escape Locus | 5 (Math Layer §H.5.1) | Convex-Hull Bound / Manifold-Crossing / Topology-Shifting / Multi-Regime / N/A | v0.2: Theory codes positive if it explicitly engages OR can be naturally extended to a mathematical limit. | N/A:83% / Conv-Hull:10% / Manifold:3% / Multi-Regime:3% |
| **D3** | Cognitive Ontological Constraint | 5 (Cognitive Layer §H.5.2) | Symbol Grounding / Embodied / Metacognition / Temporal / Multiple / N/A | Theory codes positive when its operational logic presupposes or develops a human cognitive capacity named by one or more ontological constraints. | N/A:70% / Multiple (incl. named combinations):13% / Embodied:7% / Temporal:3% / Symbol Grounding:3% / Pushout:3% |
| **D4** | Immunity Status | 5 (synthesis §H.5) | Immune / Vulnerable / Susceptible / N/A | Immune: centrally engages ontological constraint. Vulnerable: LLMs partially penetrate. | N/A:43% / Immune:23% / Vulnerable:20% / Susceptible:13% |

| Dim | Name | Pillar | Levels | Operational Rule | Pilot N=30 Distribution |
| --- | --- | --- | --- | --- | --- |
| | | | | Susceptible: >50% LLM-replicable. N/A: pre-AI. | |
| **D5** | Pushout Cardinality | 5 (Math Layer §H.5.1) | 1 (mono) / 2 (binary) / 3+ (integration) / N/A | v0.2: Number of heterogeneous domains the theory explicitly integrates (not potential extension). | 1:53% / 2:37% / 3+:10% |
| **D6** | Failure Definition Mode | 5 (Institutional Layer §H.5.3) | Success / Non-failure / Both | Success: forward framing. Non-failure: reverse framing (what to avoid). Both: explicitly combined. | Success:83% / Both:17% / Non-failure:0% |
| **D7** | Entity-Type Compatible | 3 (§H.3) + §C.6.1 | Hierarchical / Networked / Constellation / Hyperbolic / Multiple | v0.2: Compatibility (not implication). Multiple for architecture-neutral theories. | H:50% / N:50% / C:0% / Hy:0% |
| **D8a** | C-Dimension (Primary) | 5 (Cognitive Layer §H.5.2) | C1 Embodied / C2 Metacognitive / C3 Temporal / C4 Integrative / Cross-cutting / N/A | v0.2: The C-dimension the theory's central logic most directly develops. | N/A:53% / C2:17% / Cross:10% / C4:10% / C1:7% / C3:3% |
| **D8b** | C-Dimension (Secondary) | 5 (Cognitive Layer §H.5.2) | Same as 8a; N/A if no secondary engagement | v0.2: Additional C-dimension the theory supports. | not coded in the pilot (one C-dimension code) |
| **D9** | Override | 5 (Institutional | Strong / | Strong: | Moderate:47% / |

| Dim | Name | Pillar | Levels | Operational Rule | Pilot N=30 Distribution |
| --- | --- | --- | --- | --- | --- |
| | Capacity Level | Layer §H.5.3) | Moderate / Weak / N/A | explicitly develops multiple institutional-override registers. Moderate: 1-2 registers. Weak: compatible but not central. N/A: pre-AI. | Weak:40% / Strong:13% |
| **M1** | Narrative Position | 4 (§H.4) | Pre-AI (<2018) / Transitional (2018-2022) / Post-AI (2022+) | Based on canonical formulation year. | Pre-AI:57% / Transitional:30% / Post-AI:13% |
| **M2** | Investment Type (Euclidean-Bound vs Euclidean-Escape) | 3 (AC-DC Lineage §H.3) + 5 (Math Layer §H.5.1) | Euclidean-Bound (I_A-class) / Euclidean-Escape (I_C-class) / Mixed / N/A | Euclidean-Bound: deployment within trained distribution. Euclidean-Escape: capacity realized outside Euclidean regime. | I_C:47% / I_A:27% / N/A:17% / Mixed:10% (pre-derivation code) |
| **M3** | Human-Centered Innovation Orientation | 4 (Stein 1953) + 5 (Institutional Layer §H.5.3) | Deep Human-Centric / Partial / Instrumental / Trend-Driven / N/A | Deep: all three elements (substantive problem, human utility, long-horizon harmony) as central claims. | not coded in the pilot (M3 added 2026-04-20) |

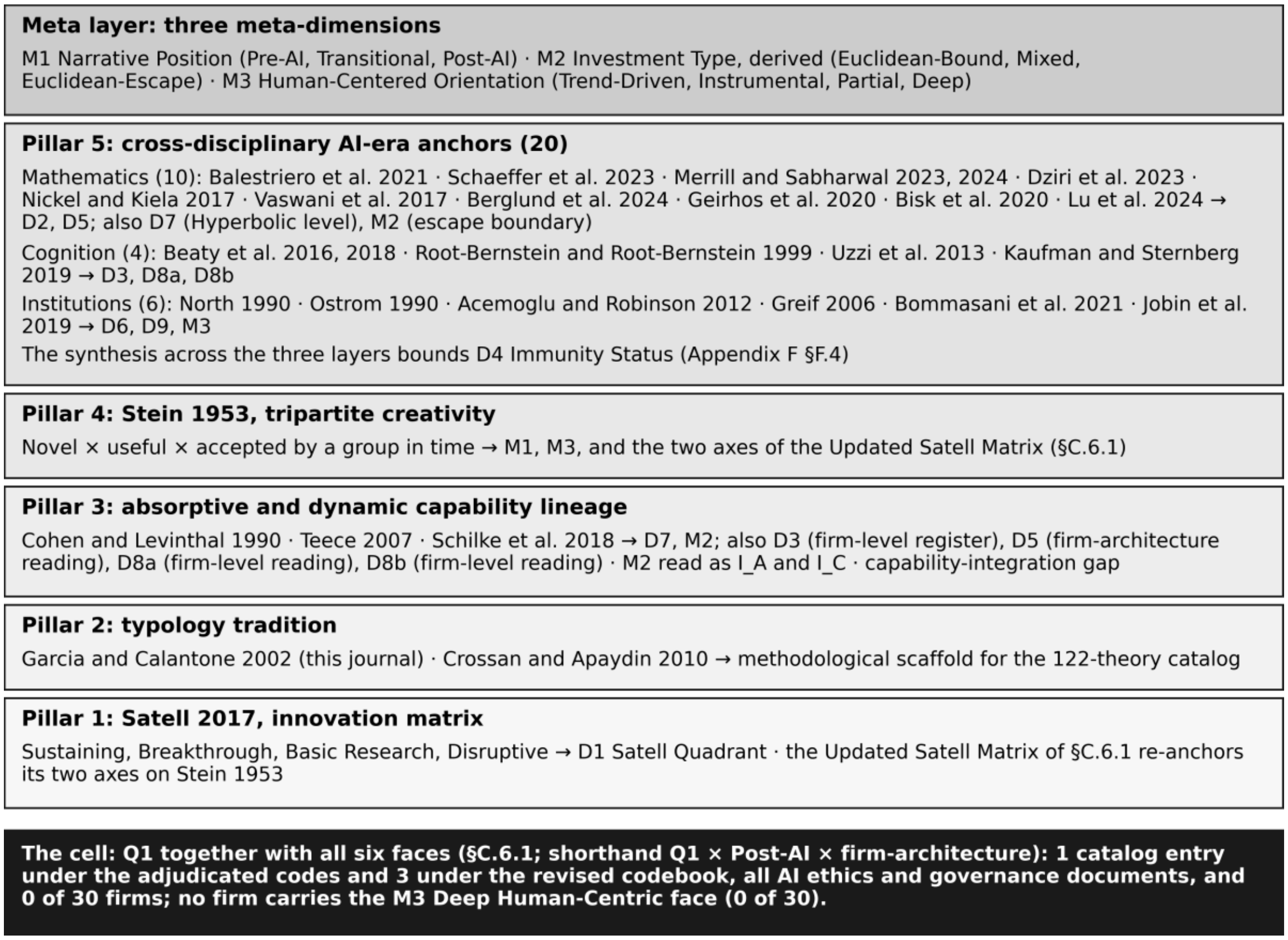

*Figure K.2. The Cartographic Framework: six-layer stack (the meta layer and the five theoretical pillars over the result for the cell; the same figure as Appendix F Figure F.2).*

### K.3.1 Framework Schema (Figure K.2)

Figure K.2 visualizes the dimensional architecture as a six-layer stack: five theoretical pillars (Pillars 1–5) and the meta layer (M1/M2/M3). Reading from the bottom up, the figure makes three features visible. First, **each dimension is anchored to one or more pillars**: D1 derives from Pillar 1 (Satell), D3/D8 from Pillar 5 cognitive layer (Beaty et al. 2016/2018; Root-Bernstein[2] 1999; Kaufman-Sternberg 2019), D2/D5 from Pillar 5 mathematical layer (Balestriero 2021; Schaeffer 2023; Merrill-Sabharwal 2023; Dziri 2023; Nickel-Kiela 2017), D9 from Pillar 5 institutional layer (North 1990; Ostrom 1990; Acemoglu-Robinson 2012; Greif 2006; Bommasani 2021; Jobin 2019), D4 from the Pillar 5 boundary synthesis, D6 from its institutional layer, and D7 from the capability lineage of Pillar 3. Second, the **meta layer sits above the substantive dimensions** rather than alongside them: M1/M2/M3 stratify the thirteen-coding vector along three orthogonal normative-temporal axes. Third, the annotation at the bottom of the figure gives the result for the cell (Q1 × Post-AI × firm-architecture): one catalog entry under the adjudicated codes and three under the revised codebook, all AI ethics and governance documents, and no firm (§C.6.1).

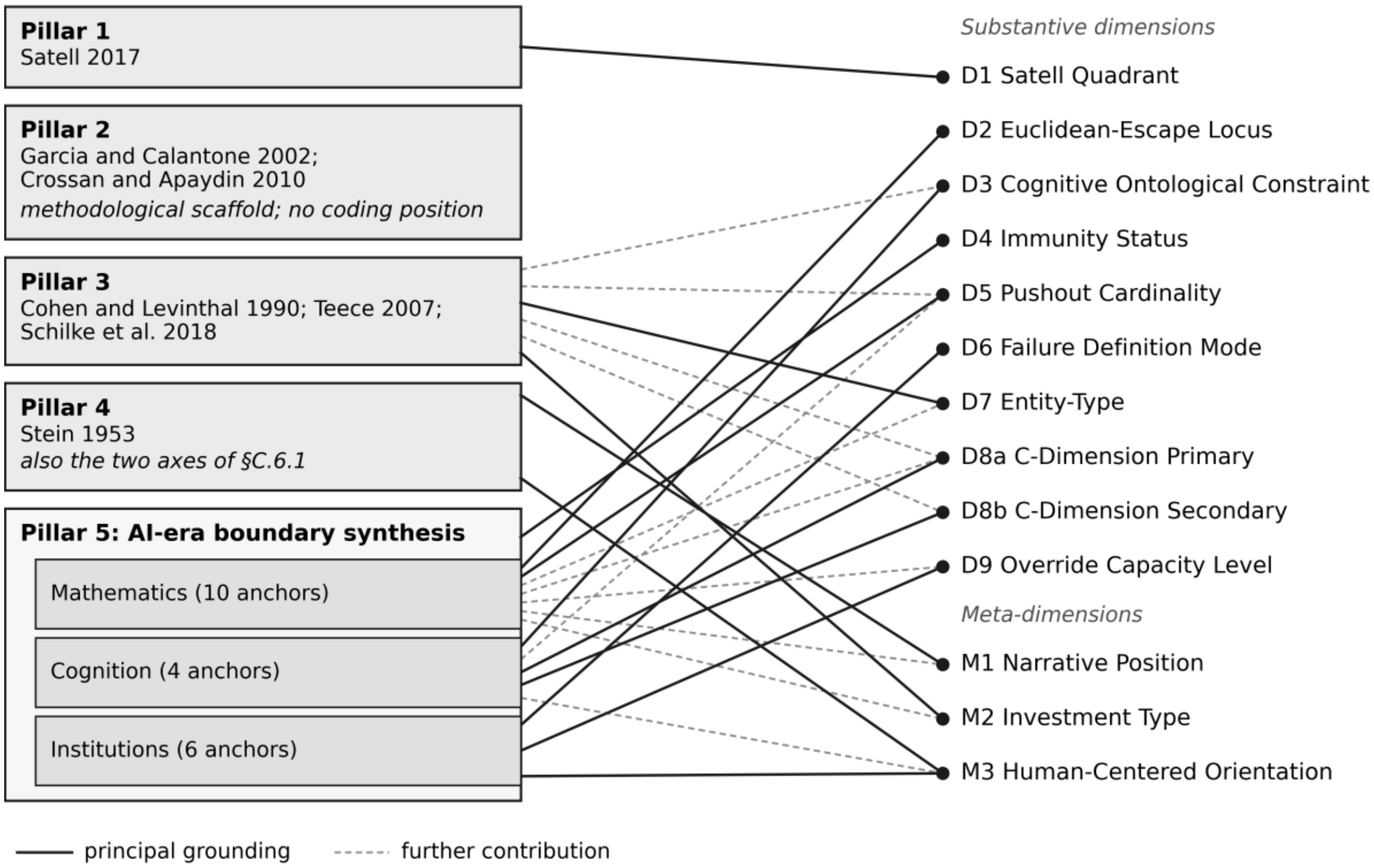

*Figure K.3. Five-Pillar Integration into the Coding Positions (the same crosswalk as Appendix H Figure H.2). Solid edges: principal grounding. Dashed edges: further contribution.*

### K.3.2 Pillar-Dimension Crosswalk (Figure K.3)

Figure K.3 makes the derivation relationships bipartite and explicit. Solid edges denote primary derivation (the dimension is grounded principally in the linked source); dashed edges denote secondary or bridging derivation (the source contributes but does not anchor). The crosswalk shows that **no single research lineage is the primary grounding of more than two substantive dimensions**. Pillar 5 grounds seven, but through three layers that are each the primary grounding of two (mathematics: D2 and D5; cognition: D3 and D8; institutions: D6 and D9), with D4 bounded by the synthesis across them; the distribution across lineages reflects the conceptual-engineering commitment that no one theoretical source dominates the framework.

## K.4 Construction of the Updated Satell Matrix: Full Statement

Appendix C §C.6.1 states the construction in compressed form; the full statement of each step follows, with the quadrant definitions and the correspondence with Stein moved here from the main text. Sensitivity to alternative weights, normalizations, and quadrant boundaries is reported in Appendix G.

### K.4.1 The Cell as a Six-Face Conjunction

The thirteen-coding vector is the coder-grade representation; the two-by-two is its principled projection onto two axes (Novelty, Human-Usefulness) that operationalize Stein's (1953) tripartite creativity definition. Axes and quadrant thresholds were stated at protocol initiation. The cell is formally Q1 occupancy together with a six-face conjunction (D2 at an escape level,

D5 Cardinality 3+, an integrative D8a code, M1 Post-AI, M2 Euclidean-Escape at the firm-architecture level, M3 Deep Human-Centric; §C.6.1); "Q1 × Post-AI × firm-architecture" is shorthand for the full conjunction rather than for the three named coordinates alone. The two-by-two supplies the Q1 condition, and the faces are audited per entry and per firm (Appendix E §E.5). Under the adjudicated codes the cell holds one catalog entry and under the revised codebook three, all AI ethics and governance documents, and it holds no firm (§C.6.1, §C.6.3).

### K.4.2 The Two Scores

Novelty Score = $4 \times n(D2) + 3 \times n(D5) + 3 \times n(D8a)$ operationalizes Stein's Novel requirement at the structural, compositional-depth, and cognitive-architectural layers. D1, D6, and D7 are excluded as positioning or narrative dimensions rather than structural novelty. The 4:3:3 weighting reflects D2's theoretical primacy: substrate dependence is the focal distinction the paper addresses, whether apparent novelty is supplied by an external foundation-model substrate or by a firm-controlled architecture; the high N/A rate on D2 (81% and 89% in the two layers) is a corroborating observation, not the rationale. Maximum score: 10. Per-level coefficients, correlations, and alternative weightings: §K.1.

Human-Usefulness Score = $4 \times u(M3) + 3 \times u(D4) + 3 \times u(D9)$ operationalizes Stein's tenable-or-useful-or-satisfying requirement. Component normalizations admit negative values for Trend-Driven ($M3 = -0.25$) and Susceptible ($D4 = -0.33$), encoding the claim that some innovations detract from human-usefulness by absorbing attention, capital, and institutional legitimacy without delivering Stein's payoff. The composite is floored at 0 for display. Per-level coefficients and the negative-value semantics: §K.2.

### K.4.3 Quadrant Definitions

The plane is partitioned at (5, 5), stated at protocol initiation:

- Q1 True Innovation ($N \geq 5$ and $U \geq 5$): novel and useful, Stein's first two requirements together; with the M1 stratification, all three.
- Q2 High-Novelty / Low-Human-Value ($N \geq 5$ and $U < 5$): novel without being tenable, useful, or satisfying, the trend-vortex region.
- Q3 Low-Novelty / Low-Human-Value ($N < 5$ and $U < 5$): neither Novel nor Useful under the AI-era diagnostic, the low-coverage region; it holds 54 and 53 catalog entries in the two layers and ten firms (Appendix E §E.6.2).
- Q4 Sustaining Excellence ($N < 5$ and $U \geq 5$): Useful without Novel; excellence in incumbent modes, not innovation in the strict Stein sense.

Sensitivity to alternative boundaries: Appendix G.

### K.4.4 Correspondence with Stein (1953)

The quadrant structure operationalizes Stein's (1953) tripartite definition, stratified by the temporal dimension M1 (Pre-AI, Transitional, Post-AI):

Table K.4. Stein's requirements and the matrix

| Stein (1953) requirement | Axis or stratification | Quadrant interpretation |
| --- | --- | --- |
| **Novel** | X-axis (Novelty Score) | Q1 and Q2 are "Novel"; Q3 and Q4 are not |

| Stein (1953) requirement | Axis or stratification | Quadrant interpretation |
| --- | --- | --- |
| **Tenable, useful, or satisfying** | Y-axis (Human-Usefulness) | Q1 and Q4 are "Useful"; Q2 and Q3 are not |
| **Accepted by a group at some point in time** | M1 stratification (Post-AI layer) | A Q1 position that codes Post-AI is "accepted in the AI era" |

M1 does not by itself establish acceptance; it stratifies the relevant acceptance community by temporal regime, where acceptance is proxied by canonical inclusion and scholarly or practitioner uptake for frameworks and by prominence and market or practitioner recognition for firms. Q1 at the Post-AI stratum is therefore the quadrant in which novelty and human-usefulness are recognized within the Post-AI regime. Q1 × Post-AI holds four catalog entries under the adjudicated codes (AI Ethics & Governance, T143; AI Ethics Framework, T155; AI Governance, T158; AI Safety, T159) and five under the revised codebook (the same four and Responsible AI, T157); all are AI ethics, governance, or safety frameworks. Of these, T155 carries all six faces of the cell under the adjudicated codes, and T143, T155, and T158 under the revised codebook, with T157 under its lenient M3 reading (§C.6.1).

### K.4.5 What the Quadrant Distribution Shows

The quadrant distribution shows a structural bias in the innovation-theory canon. Q4 (45.9% and 50.8% in the two layers) holds the accumulated pre-AI canon whose value is historically ratified: 46 of the 72 Pre-AI entries under the adjudicated codes and 48 of the 69 under the revised codebook. Q1 holds 10 and 6 entries (8% and 5% of the catalog), so few published frameworks satisfy Stein's first two requirements together under the AI-era coding. Under the adjudicated codes the ten are four AI ethics, governance, and safety frameworks, three ecosystem and open-innovation frameworks, two systems-leadership theories, and Learning Organization; under the revised codebook they are the four AI frameworks, Responsible AI, and Learning Organization (Appendix I Table I.1). The AI frameworks are the only Post-AI Q1 entries. Q2 holds two Post-AI entries under the adjudicated codes and one under the revised codebook, and no firm (Appendix E §E.6.2). Christensen's Disruptive Innovation (T001), despite its self-label, codes Q4 Sustaining Excellence ($N = 0.00$, $U = 5.13$ in both layers); the self-label mismatch, which also covers T041, T160, and T165, is analyzed in Appendix I §I.2, and weight perturbations are reported in Appendix G §G.1.

Read by unit of analysis, an interpretive reading rather than a coded variable, the Post-AI Q1 entries address regulators, principle sets, or the AI system under assurance rather than the architecture of the firm, which sets them apart from firm-architecture-level theories (Teece 2007; Crossan and Apaydin 2010) and from individual-leadership-level theories (Maak and Pless 2006). Those that carry all six faces state the integration as a duty or as a sourcing or supply relation for whoever builds or integrates a model, not as a kind of innovation (§C.6.1, §3.2). The firm-level territory the cell names is the one the Integrative Capacity candidate names (Appendix H §H.3).

### K.4.6 Sensitivity of the Cell

The quadrant counts respond to the three scoring choices (component weights, level normalizations, quadrant boundary); the cell's occupants do not. Across the 51 configurations of the sensitivity analysis (Appendix G: novelty and usefulness weights, level normalizations and the Pre-AI rule, quadrant thresholds, the thirty firms, Amabile's usefulness definition, and a fifteen-configuration threshold-by-weight grid), the cell holds T155 in every configuration under the adjudicated codes and three entries under the revised codebook (three or four under its lenient M3 reading), and no firm in any configuration. Q1 entry is the weaker condition: among the eight Post-AI firms only Anthropic reaches Q1, in nine of the 51 configurations, never with more than one of the six faces under the strict reading. NVIDIA, Tesla, and SpaceX are Q1 in all 51 configurations and 3M in 42. The cell's occupancy is therefore not an artifact of the chosen threshold or weighting; it holds even when the substrate-escape dimension D2 is given zero weight.

### K.4.7 Integrative Capacity

Integrative Capacity, the candidate mechanism toward which the cell's vacancy at the firm level points, is stated with its axioms IC-A1 to IC-A3 and Propositions 1 and 2 in Appendix H §H.3. The cell result does not depend on it: the six-face coding rules return the same occupants (1 of 122 under the adjudicated codes, 3 under the revised codebook, 0 of 30 firms) whether or not IC is admitted as a construct (§C.6.3, Appendix E §E.5). Operational measurement of IC at individual, team, and firm levels belongs to separate companion work.

# Appendix L: Supplementary Materials for Sections 2, 6, and 7, and the Reference List for the Appendices

*Companion to Sections 2, 6, and 7 of the main text. Provides eight supplementary materials: L.1 Master Reference Table (condensed; full 122-entry catalog in Appendix A), L.2 the literature review and introduction of the September 2026 version, L.3 Funnel Level × References Matrix of that version, L.4 Six Direct Precedents Deep Analysis, L.5 the research agenda (body Section 7), L.6 the managerial, NPD, and portfolio implications with four practitioner moves (body §6.3), L.8 education and policy implications (body §6.3), and L.9 the reference list for the appendix bundle as a whole.*

Note on numbering: L.7 is a reserved slot with no content in this version. The sections present are L.0, L.1, L.2, L.3, L.4, L.5, L.6, L.8, and L.9; the operational reading sequence for §2 is L.1 → L.3 → L.4.

## L.0 Figure: Five-Paradigm Map of Innovation Theory in the Age of AI

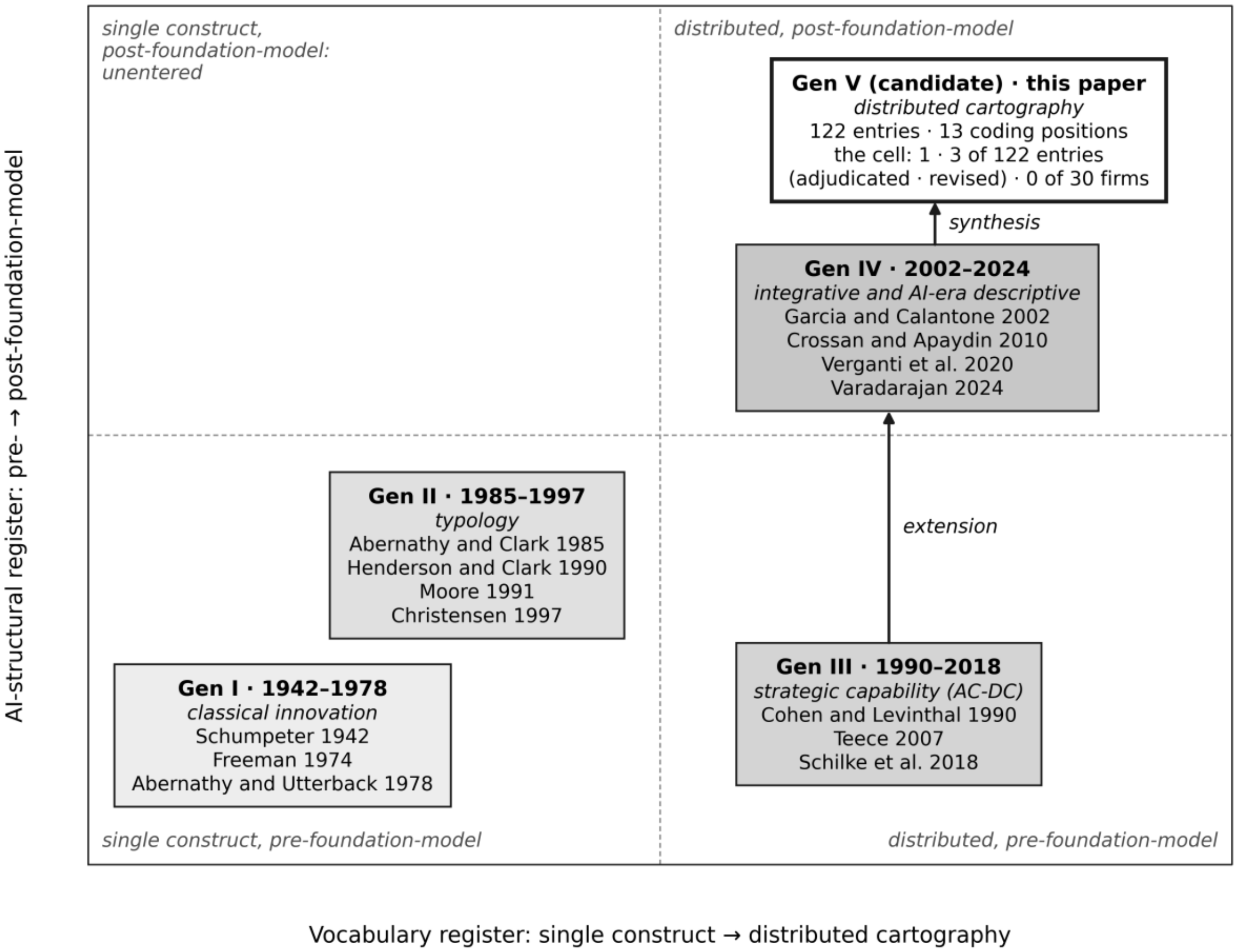

*Figure L.0. A Map of Innovation Theory in the Age of AI. The five-generation map of earlier versions of the main text (Figure 2 there), at appendix scale. Two heuristic registers: a vocabulary register, from single-construct to distributed cartographic frameworks (horizontal), and an AI-structural register, from pre- to post-foundation-model boundary awareness (vertical).*

*Gen I, classical innovation (Schumpeter 1942; Freeman 1974; Abernathy and Utterback 1978); Gen II, typology (Abernathy and Clark 1985; Henderson and Clark 1990; Moore 1991; Christensen 1997); Gen III, strategic capability (Cohen and Levinthal 1990; Teece 2007; Schilke et al. 2018); Gen IV, integrative and AI-era descriptive work (Garcia and Calantone 2002; Crossan and Apaydin 2010; Verganti et al. 2020; Varadarajan 2024). The year span on each box runs from its earliest to its latest listed work. This paper is positioned as a candidate Gen V cartographic synthesis: 122 theories across thirteen coding positions, with the cell occupied by AI ethics and governance documents only (1 of 122 entries under the adjudicated codes, 3 under the revised codebook) and by no firm (0 of 30).*

## L.1 Master Reference Table: Condensed View (cross-reference to Appendix A)

The full 122-theory catalog with thirteen-dimensional codings is in Appendix A. The present table condenses Appendix A by grouping theories under the twelve catalog categories and the four §C.6.1 quadrant placements, with each entry annotated for the Funnel Level (L1–L6) at which the theory was principally engaged in the literature review of the September 2026 version (§L.2, §L.3). Quadrant counts are given on both layers of codes (adjudicated · revised codebook where they differ; §C.6.2).

**Table L.1a: 122 Catalog Entries by Category × Quadrant** *(adjudicated codes · revised codebook where they differ)*

| Category | N | Q1 | Q2 | Q3 | Q4 | Funnel Level engaged |
|---|---|---|---|---|---|---|
| **1. Innovation Types** | 14 | 0 | 0 | 11 | 3 | L2 |
| **2. Diffusion and Adoption** | 12 | 0 | 0 | 9 | 3 | L2 |
| **3. Organizational Capability** | 10 | 1 | 0 | 4 | 5 | L3 |
| **4. Culture and Change** | 4 | 0 | 0 | 0 | 4 | L3 |
| **5. Strategy and Business Model** | 13 | 3 · 0 | 0 | 7 | 3 · 6 | L2 + L3 |
| **6. Traditional Leadership** | 20 | 0 | 0 | 1 | 19 | L3 |
| **7. Systems/Complexity Leadership** | 10 | 2 · 0 | 0 | 0 | 8 · 10 | L3 |
| **8. Digital/AI Leadership** | 10 | 0 | 0 | 3 | 7 | L3 + L6 |
| **9. AI-Era Innovation** | 4 | 0 | 1 | 3 · 2 | 0 · 1 | L4 |
| **10. AI Ethics and Governance** | 6 | 4 · 5 | 1 · 0 | 1 | 0 | L5 (institutional layer) |
| **11. AI Tech Applications** | 11 | 0 | 0 | 11 | 0 | L4 + L5 |
| **12. Communication/AI Hybrids** | 8 | 0 | 0 | 4 | 4 | L4 |
| **Total** | **122** | **10 · 6** | **2 · 1** | **54 · 53** | **56 · 62** | |

*Note: Total = 122 unique entries in twelve categories (14 + 12 + 10 + 4 + 13 + 20 + 10 + 10 + 4 + 6 + 11 + 8 = 122). Quadrant totals are those of Appendix I Table I.1 on each layer; per-category allocations are computed from the two layer files, and the per-entry codings are in*

*Appendix A. Each entry is counted once, in its canonical quadrant; Appendix G reports how the counts move under alternative specifications. Earlier versions of this table reported my original codes (15 / 3 / 50 / 54).*

**Table L.1b: Most-Cited Theories per Category (representative entries; full 122 in Appendix A)**

| Category | Representative Theory (T-ID, Author Year) | Quadrant (adjudicated · revised) | Funnel | §2 location in the September 2026 version |
| --- | --- | --- | --- | --- |
| **1** | T001 Disruptive Innovation (Christensen 1997) | Q4 | L2 | §2.2 ¶2 |
| **1** | T005 Architectural Innovation (Henderson-Clark 1990) | Q3 | L2 | §2.2 ¶3 |
| **2** | T015 Diffusion of Innovations (Rogers 1962/2003) | Q4 | L2 | §2.2 ¶5 |
| **2** | T017 Crossing the Chasm (Moore 1991) | Q4 | L2 | §2.2 ¶5 |
| **3** | T030 Absorptive Capacity (Cohen-Levinthal 1990) | Q4 | L3 | §2.3 ¶1 |
| **3** | T034 Learning Organization (Senge 1990) | Q1 | L3 | §2.3 ¶adjacent |
| **5** | T041 Blue Ocean Strategy (Kim-Mauborgne 2005) | Q3 | L2 | §2.2 ¶5 |
| **5** | T045 Ecosystem Strategy (Moore 1996; Adner 2006 elaboration) | Q1 · Q4 | L2 | §2.2 + §5.1 |
| **5** | T065 Open Innovation (Chesbrough 2003) | Q1 · Q4 | L2 | §2.2 + §5.1 |
| **5** | T066 Open Innovation 2.0 (Chesbrough 2006; Curley-Salmelin 2013) | Q4 | L2 | §2.2 + §5.1 |
| **5** | T076 Ecosystem Innovation (Iansiti-Levien 2004; Adner 2017) | Q1 · Q4 | L2 | §2.2 + §5.1 |
| **6** | (multiple Q4 leadership theories: see Appendix A §A.7) | Q4 | L3 | §2.3 |
| **6** | T109 Entrepreneurial Leadership (Gupta, | Q4 | L3 + L6 (P5) | §2.3 ¶5 + §2.6 |

| Category | Representative Theory (T-ID, Author Year) | Quadrant (adjudicated · revised) | Funnel | §2 location in the September 2026 version |
| --- | --- | --- | --- | --- |
| | MacMillan, and Surie 2004) | | | |
| **7** | T120 Creative Leadership (Puccio, Mance, and Murdock 2011) | Q4 | L3 + L6 (P5) | §2.3 + §2.6 |
| **8** | T127 Responsible Leadership (Maak-Pless 2006) | Q4 | L3 | §2.3 + §5.1 |
| **9** | T133 AI Change Management | Q3 | L4 | §2.4 |
| **10** | T143 AI Ethics & Governance | Q1 | L5 (institutional) | §2.5 institutional layer |
| **10** | T158 AI Governance (OECD/EU AI Act 2021) | Q1 | L5 (institutional) | §2.5 institutional layer |
| **11** | T160 AI Business Model Innovation | Q3 | L4 | §2.4 |
| **11** | T165 AI Agents (Anthropic-LangChain 2024) | Q3 | L4 + L5 | §2.4 + §2.5 |

*Note: T109, T120, T127, and T133 were Q1 or Q2 under my original codes; the adjudicated codes of the external coding test (§6.1) moved them, and T045, T065, T066, and T076 move between the layers (Appendix I Table I.1).*

A full row-by-row Appendix A entry for each of the 122 theories (T001–T178 with reserved numbers) supplies the primary scholarly attribution, the canonical operationalization, and the thirteen-dimensional coding for each. The 1,586 dimensional codings in Appendix A constitute the empirical basis for the §6 distributional findings.

## L.2 Literature Review and Introduction of the September 2026 Version

Sections 1 and 2 of the main text were rewritten for this version. The literature review and introduction of the September 2026 version follow for the record, with their section numbers; where their counts or claims differ from the present version, the present version holds (the cell is occupied in the catalog, §5.1.2; current counts, Appendix I).

The review proceeds in six steps: the AI productivity paradox as the broad framing condition, JPIM's typology-reset tradition, the strategic-capability lineage, this journal's own AI-era innovation trajectory, the AI capability-boundary literature, and the six direct precedents that locate the present paper's contribution. Figure L.0 locates the five theoretical generations these steps traverse along two heuristic registers. The funnel converges on a single gap: existing theories supply important pieces of the AI-era innovation problem, but none jointly maps model dependence, cross-domain integration, human-useful value creation, and firm-level architectural control (section-level detail in Appendix L).

Christensen's disruption theory (Christensen 1997; Christensen and Raynor 2003; Christensen et al. 2015) presupposes that an entrant's capability is bounded by the incumbent's substitution-cost analysis. In the AI era, however, that substitution cost is partly supplied by the foundation-model ecosystem, a structural change the original framework does not accommodate. Christensen et al. (2015) concede that "disruptive" has been applied too loosely. This paper specifies what genuine disruptive novelty requires at the AI-era structural level, and, as the later mapping will show, the reviewed catalog contains no Disruptive-quadrant theory that satisfies those conditions after the 2020 LLM inflection. Henderson and Clark (1990), Tushman and Anderson (1986), Abernathy and Utterback (1978), and Crossan and Apaydin (2010) supply the remaining anchors of the typology tradition; Moore (1991), Nagji and Tuff (2012), Kim and Mauborgne (2005), Rogers (2003), Dosi (1982), and Foster (1986) identified boundary conditions the two-axis typologies could not fully accommodate.

Management theory has largely not absorbed the mathematical literature on AI capability boundaries. Pillar 5 draws six results into the cartography (Balestriero et al. 2021 on convex-hull extrapolation; Schaeffer et al. 2023 NeurIPS Outstanding on emergence-as-mirage; Merrill and Sabharwal 2023 TACL on $TC^0$ bounding; Merrill and Sabharwal 2024 ICLR on chain-of-thought conditional escape; Dziri et al. 2023 NeurIPS on compositional decay; Nickel and Kiela 2017 NeurIPS on hyperbolic representational advantage), supplemented by Vaswani et al. (2017), Bommasani et al. (2021), and Kadavath et al. (2022). These studies identify boundary conditions and recurrent failure modes of current foundation-model architectures. For innovation theory, their importance is not that they settle the ultimate limits of AI, but that they make substitution vulnerability a structural variable rather than a purely managerial or market-level judgment. The cognitive-neuroscience and institutional-economics layers (enumerated in Appendix L §L.3) are engaged in §4.5; §2.5 restricts itself to the mathematical layer to demonstrate that each of the three Pillar 5 sub-layers has independent peer-reviewed grounding.

The funnel narrows to six direct precedents on which the present paper rests most specifically: five from the management literature, one from cognitive neuroscience. P1. Garcia and Calantone (2002), JPIM, methodological ancestor (review of innovation-type terminology → 122-entry cartography; two axes → thirteen coding positions). P2. Verganti et al. (2020), JPIM, AI-era meta-structural premise (problem-solving-loop architecture → loop-typology specification at dimensional level). P3. Crossan and Apaydin (2010), JMS, framework-integration template (27-year systematic review → 122 entries with cross-disciplinary pillars and the cell diagnostic of §5.1). P4. Schilke et al. (2018), Academy of Management Annals, integration-gap diagnosis (240+ DC studies → quantitatively visible across the 122-entry catalog; D5 Cardinality 3+ in 11 and 10 of 122 entries in the two layers, with one and five Post-AI entries, all AI ethics and governance documents; Appendix I Table I.2). P5. Beaty et al. (2016), Trends in Cognitive Sciences (extended 2018 PNAS), neural grounding (DMN × ECN × SN coupling as cognitive-neuroscience substrate of D8a C4 Integrative; no management-literature substitute). P6. Pescher and Tellis (2025), JPIM, AI-ideation-stage decomposition (three AI fields across the ideation funnel → orthogonal cartography of innovation-theory itself).

Division of labor with the two AI-era precedents (P2 and P6). Verganti et al. (2020) map how AI transforms the practice of design from problem solving into sense making within the design loop. Pescher and Tellis (2025) map how AI applies across three ideation-process stages (opportunity identification, idea generation, idea screening and selection). The present cartography is orthogonal to both: it does not map AI's effect on a process (design, or ideation) but the cartographic landscape of inherited innovation theory itself, and the absence within that landscape of structural vocabulary that distinguishes model-dependent novelty from durable firm-architecture innovation. The cell (Q1 × Post-AI × firm-architecture) cannot be reached from either the design-practice layer or the ideation-stage layer.

The 122-theory catalog mapped onto the framework yields 1,586 codings. The three distributional findings established in §2.0 (the D2 N/A rate, the Pushout Cardinality 3+ rate, and the post-2020 Disruptive absence) motivate the distinct tests in FC-1–FC-3 (§3.4). FC-2 tests the field-level interpretation of the Disruptive absence and tracks subsequent gap filling; the catalog count remains a dated measurement. When existing typologies cannot discriminate a venture's structural position, the capital that venture attracts may be misaligned with its underlying defensibility. Closing that diagnostic gap is the cartographic project this paper undertakes. Section 4 grounds the diagnostic; Section 5 specifies thirteen coding positions.

Introduction (main text §1).

The mapping developed here covers a broad 122-theory catalog spanning twelve categories from 1962 to 2024. It is grounded in five external pillars (Satell's problem-domain matrix, the Garcia-Calantone and Crossan-Apaydin typology tradition, the absorptive/dynamic-capability lineage, Stein's creativity criterion, and a twenty-anchor cross-disciplinary synthesis of AI-era structural boundaries). The result is not another single typology added to the field, but a cartographic framework for locating existing typologies, identifying their blind spots, and specifying the empty or sparse territories that require new theory.

The remainder of the paper proceeds as follows. Section 2 reviews the relevant typology, capability, and AI-era innovation literatures and locates the cartography among five paradigm generations. Section 3 describes the catalog-construction and coding methodology. Section 4 develops the five theoretical pillars. Section 5 introduces the thirteen-position dimensional framework and the Updated Satell Matrix. Section 6 reports the 122-theory and thirty-firm mapping results. Sections 7 and 8 develop the sparse-cell research agenda. Section 9 discusses implications for theorists, managers, educators, and policy makers. Section 10 states limitations, and Section 11 concludes.

Guide to the appendices (main text, closing list).

The appendices are supplied as separate files. Appendix A: the 122-theory catalog with definitional summaries and codings. Appendix B: the derivation of the coding positions. Appendix C: the full falsification criteria, the mapping procedure, the boundary conditions, and the external coding test. Appendix E: the thirty-firm coding rationales and the full firm-level account. Appendix F: detailed dimensional specifications and the removal tests. Appendix G: sensitivity analyses of the scoring system. Appendix H: the five-pillar derivation and the dimension derivation. Appendix I: extended mapping results and the discriminant pairs. Appendix J: the extended gap analysis. Appendix K: construction of the Updated Satell Matrix. Appendix L: literature materials, the research-agenda and implication detail, and the reference list for the appendices.

The framework's methodological robustness procedure (the Cross-Domain Reframing Protocol) is detailed in Section 3 and the appendices, and the diagnostic is bounded by completed V7 external validation and the FC-1 through FC-6 falsification criteria (Section 3.4).

Main-text §1.1, sentence moved in the special-issue alignment. The dominant vocabularies used to classify innovation were developed before foundation-model capability boundaries became a strategic variable.

## L.3 Funnel Level × References Matrix (September 2026 Version)

The literature review of the September 2026 version (§L.2) engaged literature at six funnel levels; the section numbers below are that version's. The following matrix maps each level to the inline-cited references in §2.1–§2.6, providing a quick navigation aid for readers tracing the funnel structure. The matrix is not a copy of the §2 citation list: the Cognitive-layer and Institutional-layer rows carry Pillar 5 sources that §2 touches once and §4.5.2 and §4.5.3 develop, so the table doubles as the extended lineage behind the funnel. §2.0 has no row of its own because it previews references that belong to the levels below it (the classical and typology lineage at L2, the capability lineage at L3, and the integrative and AI-era work at L2 and L4); §2.7 states the convergence and cites no additional source.

**Table L.3: Funnel Level × References cross-reference**

| Level | § | Topic | Inline-cited references | Count |
| --- | --- | --- | --- | --- |
| **L1** | 2.1 | AI Productivity Paradox | Solow 1956/1957; Abramovitz 1956; Brynjolfsson-Rock-Syverson 2021; Acemoglu 2025; Brynjolfsson-Li-Raymond 2023; Acemoglu-Restrepo 2018/2019/2022; Agrawal-Gans-Goldfarb 2019; Frey-Osborne 2017; Autor 2024; Korinek-Suh 2024; Trammell-Korinek 2023; Doshi-Hauser 2024; Noy-Zhang 2023 | 16 |
| **L2** | 2.2 | Innovation Typology Tradition | Garcia-Calantone 2002; Christensen 1997; Christensen-Raynor 2003; Christensen-Raynor-McDonald 2015; Henderson-Clark 1990; Tushman-Anderson 1986; Abernathy-Utterback 1978; Crossan-Apaydin 2010; Moore 1991; Satell 2017; Nagji-Tuff 2012; Kim-Mauborgne 2005; Rogers 2003; Dosi 1982; Foster 1986 | 15 |
| **L3** | 2.3 | AC-DC Capability + Discriminant | Cohen-Levinthal 1990; Zahra-George 2002; Lane-Koka-Pathak 2006; Todorova-Durisin 2007; Volberda-Foss-Lyles 2010; Teece-Pisano-Shuen 1997; Eisenhardt-Martin 2000; Teece 2007; Helfat 2007; Winter 2003; Barreto 2010; | 18 |

| Level | § | Topic | Inline-cited references | Count |
| --- | --- | --- | --- | --- |
| | | | Schilke-Hu-Helfat 2018; Barney 1991; Prahalad-Hamel 1990; Grant 1996; Kogut-Zander 1992; Felin et al. 2012; Chin et al. 2025 | |
| **L4** | 2.4 | JPIM/TFSC Own AI-Era Trajectory | Verganti-Vendraminelli-Iansiti 2020; Haefner-Wincent-Parida-Gassmann 2021; Mariani-Machado-Magrelli-Dwivedi 2023; Bahoo-Cucculelli-Qamar 2023; Dwivedi et al. 2023; Raisch-Krakowski 2021; Bailey-Faraj-Hinds-Leonardi-von Krogh 2022; Chin et al. 2025; Jo-Park 2025; Obschonka-Audretsch 2022; Fossen-McLemore-Sorgner 2024; Varadarajan 2024; Evanschitzky-Eisend-Calantone-Jiang 2012; Cooper 2008 | 14 |
| **L5** | 2.5 | AI Capability Boundaries (Mathematical) | Balestriero-Pesenti-LeCun 2021; Schaeffer-Miranda-Koyejo 2023; Merrill-Sabharwal 2023/2024; Dziri et al. 2023; Nickel-Kiela 2017; Vaswani et al. 2017; Bommasani et al. 2021; Kadavath et al. 2022 | 9 |
| **L6** | 2.6 | Six Direct Precedents | P1 Garcia-Calantone 2002; P2 Verganti-Vendraminelli-Iansiti 2020; P3 Crossan-Apaydin 2010; P4 Schilke-Hu-Helfat 2018; P5 Beaty et al. 2016/2018; P6 Pescher-Tellis 2025 | 7 (deep) |
| **Cognitive layer** | 2.6 P5 + §4.5.2 | Pillar 5 cognitive (engaged in §2.6 + §4.5.2) | Beaty et al. 2016/2018; Root-Bernstein and Root-Bernstein 1999; Kaufman-Sternberg 2019; Csikszentmihalyi 1996; Amabile 1996; Boden 2004 | 7 |
| **Institutional layer** | 2.5 + §4.5.3 | Pillar 5 institutional (engaged at §2.5 ¶3 reference + | North 1990; Ostrom 1990; Acemoglu-Robinson 2012; Greif 2006; Bommasani et al. 2021; Jobin-Ienca-Vayena 2019 | 6 |

| Level | § | Topic | Inline-cited references | Count |
| --- | --- | --- | --- | --- |
| | | §4.5.3) | | |
| **Total** | | | | **92 author-year citations · 84 distinct** |

Note on counting: each row counts **author-year citations after expanding compound years** (Acemoglu-Restrepo 2018/2019/2022 counts as three); the Total gives the expanded count and the number of distinct author-year pairs. References enumerated above are the ones inline-cited in §2.1-§2.6, together with the Pillar 5 lineage developed in §4.5.2 and §4.5.3. The Funnel structure operates at the level of literatures engaged *rather than the level of individual citations; many additional references in Appendix A enter through the §3 (methodology), §4 (pillars), §5 (dimensions), and §6 (mapping results) sections without re-citation in §2.*

## L.4 Six Direct Precedents: Deep Analysis

The following paragraphs analyze the six direct precedents (P1 to P6) in depth: each precedent's strength, boundary, and extension. Table L.4 first compares the prior innovation typologies.

Table L.4. Comparison with Prior Innovation Typologies (Table 2 of earlier versions of the main text, in full)

| Prior Typology | Scope | Dimensions | AI-Era Specificity | Integration with Math/Cognitive/Institutional Pillars |
| --- | --- | --- | --- | --- |
| **Garcia and Calantone (2002) JPIM** | Literature review (marketing, engineering, NPD) | 2 (radical-incremental × market-technology) | None (pre-LLM) | None |
| **Henderson and Clark (1990) ASQ** | N/A (conceptual) | 2 (architectural × modular) | None (pre-digital) | Partial (implicit cognitive) |
| **Christensen (1997); Christensen et al. (2015)** | Case-based | 2 (sustaining × disruptive) | Vocabulary under stress (2015 rearticulation) | None |
| **Crossan and Apaydin (2010) JMS** | Systematic review of 27 years of research | Determinants-Dimensions-Outcomes | None (pre-LLM) | Partial (leadership integrated, not AI boundaries) |
| **Moore (1991)** | Case-based | Chasm-crossing dynamics | None | None |
| **Satell (2017)** | Practitioner-facing | 2 (problem × domain | Partial (AI as illustration) | None |

| Prior Typology | Scope | Dimensions | AI-Era Specificity | Integration with Math/Cognitive/Institutional Pillars |
| --- | --- | --- | --- | --- |
| | | definition) | | |
| **Nagji and Tuff (2012) HBR** | Portfolio analysis | Ambition Matrix (core-adjacent-transformational) | Minimal | None |
| **The present paper (2026)** | 122 entries cataloged | 9 + 3 dimensions (13 coding positions) | Central (D2, D3, D4, D8, M1) | Five pillars (Strategy, Typology Tradition, AC-DC, Stein Creativity, Cross-Disciplinary Synthesis) |

Discriminant: Prior typologies operate on one or two axes and draw primarily on one discipline (management or strategy). The present cartography's novelty is the cross-disciplinary five-pillar grounding, which permits dimensions (D2, D3, D9) that no prior typology in the reviewed set explicitly integrates.

### L.4.1 P1: Garcia & Calantone (2002), Journal of Product Innovation Management

Strength. Garcia and Calantone's review of innovation-type terminology across the marketing, engineering, and new product development literatures is the methodological precedent for a terminological map of innovation theory. Their distinction between radical and incremental innovation along marketing- and technology-discontinuity axes was operationalized cleanly enough that subsequent meta-analytic work could converge on shared measurement. Boundary. The typology presupposed that innovation's structural variables were stable; the radical-incremental axis was developed before AI capability boundaries existed as field-relevant constructs. The discontinuity Garcia-Calantone codified is technological and market discontinuity from the firm's perspective; it does not contemplate the case where the discontinuity is supplied by an external substrate (the foundation-model ecosystem) rather than by the innovating firm or its competitors. Extension. The present paper extends Garcia-Calantone in three respects. First, the reviewed terminology is extended to a 122-theory cross-disciplinary cartography, with five external pillars supplying axes the original two-axis framework lacks. Second, the radical-incremental discontinuity axis is decomposed into four AI-era structural axes: D2 Euclidean-Escape Locus, D5 Pushout Cardinality, D8a C-Dimension Primary, M3 Human-Centered Orientation: that capture the discontinuity's mathematical, cognitive, and normative components. Third, the methodological principle of terminological precision through corpus-level analysis is preserved and applied: the present paper does not stipulate definitions but rather measures distributions across an explicit catalog with operational rules and specified falsification criteria.

### L.4.2 P2: Verganti, Vendraminelli, & Iansiti (2020), Journal of Product Innovation Management

Strength. Verganti, Vendraminelli, and Iansiti's contribution is a meta-structural claim: AI shifts human design from solving problems to designing problem-solving loops. The claim is conceptually compact, theoretically generative, and empirically informative, and it appeared in this journal. The reframing makes visible that the unit of design in the AI era is not the product, the service, or even the process, but the loop: the recursive feedback structure within which AI components and human components co-execute. Boundary. The Verganti et al. claim is meta-structural rather than operational: it does not specify which loop-architectures are structurally durable and which are vulnerable to substitution by frontier-model improvements. Their argument identifies the new design unit but does not provide the typological apparatus that would discriminate among loop-types. Extension. The present cartography is orthogonal to the Verganti et al. contribution: it does not map AI's effect on design practice but the cartographic landscape of inherited innovation theory itself (§L.2). What the cartography adds is a reading of loop-architectures from outside that landscape: the structural durability of a loop-architecture depends on whether its design embeds an Euclidean-escape capability (D2), a Cardinality 3+ multi-domain integration (D5), a C4 Integrative cognitive register (D8a), and a Stewardship-oriented M3 framing: properties the present paper specifies across thirteen coding positions and measures across the catalog. The loop-typology this makes available is a consequence of the theory-level cartography, not the contribution claimed for it.

### L.4.3 P3: Crossan & Apaydin (2010), Journal of Management Studies

Strength. Crossan and Apaydin's systematic review of 27 years of innovation research, synthesized into one multi-dimensional framework that links leadership, innovation as a process, and innovation as an outcome, is a methodological precedent for the present paper: it shows that a scattered innovation literature can be brought into a single framework without discarding its parts. The present paper is a conceptual article that combines two of the templates Jaakkola (2020) describes, theory synthesis and typology. Boundary. Their integration was conducted within the management-theoretic register only. The cross-disciplinary axes (mathematical, cognitive-neuroscientific, institutional-economic) that the AI era requires were not available in 2010 as field-relevant constructs the integration could absorb. The result is a multi-dimensional framework whose dimensions are well-grounded but whose axis space is bounded by the management literature of its era. Extension. The present paper extends Crossan-Apaydin's framework-integration template in two respects. First, the object is extended from a body of research to 122 named theories, including the 23 Post-AI entries, all but one published after 2010. Second, the axis space is extended from determinants-dimensions-outcomes within management theory to a cross-disciplinary five-pillar grounding that includes the foundation-model mathematics, creative-cognition neuroscience, and institutional economics that mediate the AI-era phenomenon. The cell diagnostic of §C.6.1 is the analytical product the cross-disciplinary extension makes possible.

### L.4.4 P4: Schilke, Hu, & Helfat (2018), Academy of Management Annals

Strength. Schilke, Hu, and Helfat's content-analytic review of more than 240 empirical Dynamic Capability studies in the *Academy of Management Annals* identified integration as the specific under-theorized micro-foundation relative to Sensing. The identification is corpus-level and quantitatively visible: it is not a theoretical conjecture about what might be missing from DC theory but a measurement of what is missing from the empirical literature. The methodological move: rendering a theoretical gap quantitatively visible through systematic corpus-level analysis: is the immediate methodological precursor to the present paper's gap analysis (Appendix J). Boundary. Schilke et al. identified the integration gap within Dynamic Capability theory, not within the broader innovation-theory literature. The gap they diagnosed is real and load-bearing, but the analytical scope at which they operated is narrower than the AI-era phenomenon requires:

the AI substitution-vulnerability that motivates the present paper concerns the firm's capacity to integrate across structurally heterogeneous domains (mathematical, cognitive, institutional), not only across the within-DC micro-foundations Schilke et al. catalogued. Extension. The present paper extends Schilke et al. in two respects. First, the gap-diagnosis methodology is generalized from Dynamic Capability theory to the broader 122-theory innovation catalog, with the same content-analytic apparatus refined into the thirteen coding positions of §C.6.1. Second, the integration gap is operationalized at the structural-heterogeneity level through Dimension 5 (Pushout Cardinality), with the finding that 9% and 8% of the catalog engage Cardinality 3+ in the two layers, none of them placing the integration in a firm's architecture (Appendix I Table I.2), supplying the corpus-level evidence Schilke et al.'s diagnosis predicted at the meta-theoretic level.

### L.4.5 P5: Beaty, Benedek, Silvia, & Schacter (2016, 2018), Trends in Cognitive Sciences / PNAS

Strength. Beaty, Benedek, Silvia, and Schacter's identification of Default Mode × Executive Control × Salience network coupling as the neural substrate of creative cognition supplies the cognitive-neuroscience grounding that no management-literature precedent supplies. Their *Trends in Cognitive Sciences* review is methodologically distinctive in identifying cross-network coupling: rather than activation within any single network: as the load-bearing neural property of creativity; their 2018 *PNAS* validation through connectome-based predictive modeling on 163 fMRI participants supplies the empirical corroboration. The neural-coupling framing is critical because it specifies that creativity is not localized to a single brain region but emerges from a dynamic coupling across networks that normally exhibit an antagonistic relationship: a structural property for which current AI architectures, single-network in their dominant Transformer instantiation, have no direct counterpart. Boundary. Beaty et al.'s contribution is at the individual-cognition level; their argument concerns the neural substrate of creativity, not the organizational substrate of innovation. The translation from neural register to firm-architecture register is not in their paper. Extension. The present paper extends Beaty et al. by retaining their cognitive-neuroscience grounding as the load-bearing anchor for D3 Cognitive Ontological Constraint and D8a C-Dimension Primary while translating the cross-network-coupling property to the firm-architecture level through the Integrative Capacity candidate (Appendix H §H.3.1). The translation is a structural homology claim rather than a mechanism-import claim: the property of cross-domain integration at the firm architecture level is structurally analogous to the property of cross-network coupling at the neural level, and both are read, on the cited literature, as capacities that current AI substrates do not directly supply.

### L.4.6 P6: Pescher & Tellis (2025), Journal of Product Innovation Management

Strength. Pescher and Tellis supply the most recent *Journal of Product Innovation Management* treatment of artificial intelligence in the front end, decomposing the ideation funnel into three stages: opportunity identification, idea generation, and idea screening and selection, and mapping where AI applies within each. The decomposition is valuable because it refuses a single undifferentiated claim about "AI and creativity" and instead locates AI's contribution stage by stage, which is the same analytic move the present paper makes at the level of theory rather than of process.

Boundary. The stage decomposition maps AI's effect on a process. It does not map the inherited theory that the process is conducted within, and it therefore cannot register whether a venture's ideation advantage rests on an external model substrate or on firm-architecture capability. The cell (Q1 × Post-AI × firm-architecture) cannot be reached from the ideation-stage layer: no arrangement of the three stages distinguishes model-dependent novelty from durable innovation, because that distinction is a property of the theory vocabulary, not of the funnel.

Extension. The present cartography is orthogonal to Pescher and Tellis in the same way it is orthogonal to Verganti et al. (§L.4.2): it maps the cartographic landscape of inherited innovation theory itself, and the absence within that landscape of structural vocabulary distinguishing model-dependent novelty from durable firm-architecture innovation (§L.2). The two AI-era precedents therefore bracket the present contribution rather than contain it: P2 at the design-practice layer, P6 at the ideation-stage layer, and the cartography at the theory layer beneath both.

## L.5 Research Agenda of an Earlier Version: Five Domains and Seven Per-Domain Specifications

An earlier version of the main text stated five agenda domains and two further directions, the Constellation firm (§L.5.4) and reverse-engineering theories (§L.5.5). The present main text asks four questions instead (Section 7); its first, second, and fourth questions revisit A1, A3, and A5 of Table L.2. The domain statements and the agenda table follow (§L.5.0, Table L.2), then the full methodological specification, anchor literatures, validation protocols, timeline estimates, and target-venue guidance for each of the seven per-domain specifications.

### L.5.0 The Five Agenda Domains as the Earlier Main Text Stated Them

The gap analysis of Appendix J identifies sparse cells that are not merely empty positions in a classification scheme. They are research addresses: locations where a future theory can specify its unit of analysis, temporal stratum, integration depth, override mechanism, and human-usefulness orientation. I organize these addresses into five agenda domains. The purpose is not to prescribe a single research program, but to show how the cartography converts diagnostic absence into theory-building opportunities for the field. (§8.0 of earlier versions of the main text.)

The first agenda domain is re-specifying disruption under foundation-model conditions. Classical disruption theory assumes that entrants and incumbents possess or lack capabilities within a competitive architecture. Foundation-model markets alter that premise, because part of an entrant's apparent capability may be supplied by an external substrate. No post-2020 framework in the catalog codes Disruptive, in either layer (Appendix J §J.2); future theory must therefore distinguish disruptive labels from firm-controlled structural novelty.

The second agenda domain is measuring cross-domain integration depth. Cardinality 3+ integration is rare in the catalog (11 and 10 entries in the two layers), and no entry places it in a firm's architecture (Appendix I Table I.2). This opens a measurement problem: how can researchers identify whether a firm merely combines tools within one domain or synthesizes heterogeneous mathematical, cognitive, institutional, and normative domains into a coherent architecture? An instrument would need to capture team composition, decision-rights allocation across domain boundaries, and the knowledge systems that connect or silo those domains.

The third agenda domain is firm-architecture control under substrate substitution. The thirty-firm stress test shows that individual faces of the cell are observable but not jointly configured (§C.6.3). This is where the persistence test of Section 6 needs an instrument. Future work can compare firms that rely primarily on externally supplied model capability with firms that build architecture-level capabilities that survive model substitution, developing the Integrative Capacity candidate construct (Appendix H §H.3.1) into psychometric instruments at individual, team, and firm levels.

The fourth agenda domain is human-useful innovation. Under the strict coding rule, deep human-centered orientation is rare in the catalog and absent at the venture-architecture level in the firm corpus. This does not imply that current firms lack social value; it indicates that innovation theory needs sharper criteria for distinguishing human-useful value creation from automation, attention capture, or model-dependent efficiency gains.

The fifth agenda domain is venture and portfolio diagnostics. The two tests of Section 6, with the Updated Satell Matrix as context, can be developed into a screening tool for venture due diligence, product-innovation portfolio review, and public R&D funding. Such a tool would help managers and investors distinguish model-dependent novelty from structurally durable innovation before capital, organizational attention, or public legitimacy are committed, including diagnostics for capability-immunity zones and for substrate-dependent versus capability-building investment composition.

Table L.2. Research Agenda Generated by the Sparse-Cell Analysis (Table 8 of earlier versions of the main text, with its research-opportunity column)

| Agenda domain | Sparse-cell basis | Core question | Illustrative research opportunity |
| --- | --- | --- | --- |
| **A1. Re-specifying disruption under foundation-model conditions** | Disruptive × Post-AI cells unpopulated at the firm-architecture level | What counts as disruption when core capability is partly supplied by external foundation-model infrastructure? | An AI-era disruption theory separating disruptive labels from firm-controlled structural novelty |
| **A2. Measuring cross-domain integration depth** | Cardinality 3+ cells rare, and in the Post-AI stratum present only in AI ethics and governance entries | How can firms' ability to integrate three or more heterogeneous knowledge domains be measured? | Instruments for cross-domain integration in teams, decision rights, product architecture, and knowledge systems |
| **A3. Firm-architecture control and substrate vulnerability** | Q1 firms and Post-AI firms satisfy different faces of the cell profile but do not combine them | What forms of firm-level control make AI-era innovation durable under substrate substitution? | Comparison of firms relying on external model capability with firms building architecture-level capability across domains |
| **A4. Human-useful innovation under substitution pressure** | Deep Human-Centric orientation rare and absent at the venture-architecture level under strict coding | How can AI-era innovation preserve human-useful value rather than merely automate or repackage model capability? | Criteria for human-centered usefulness in AI venture evaluation and product-innovation governance |
| **A5. Venture and** | Q3 and Q4 positions | How can managers and | Screening tools for |

| Agenda domain | Sparse-cell basis | Core question | Illustrative research opportunity |
| --- | --- | --- | --- |
| **portfolio diagnostics** | differ in their exposure to model substitution and capability diffusion | investors distinguish model-dependent novelty from structurally durable innovation? | venture due diligence, NPD portfolio review, and public R&D funding |

### L.5.1 Domain 1: A Unified Theory of Disruptive Innovation in the AI Era

The first priority follows from Appendix J §J.2: a disruption theory operating across the thirteen coding positions, not only on Satell's two-axis matrix. Such a theory must specify (i) how disruption is triggered when the underlying capability boundary is mathematical (Convex-Hull Bound / Manifold-Crossing / Topology-Shifting / Multi-Regime, the D2 levels of Appendix F §F.2) rather than organizational (incumbent inertia); (ii) how disruption proceeds when the entrant operates within an LLM-saturated market where most adjacent solutions are already convex hull interpolations of training data; (iii) how the disruptor preserves competitive advantage when the LLM substrate itself is available to competitors. Methodological recommendation: conceptual article design (Whetten 1989; Jaakkola 2020) supplemented by case analysis of post-2020 ventures that have plausibly executed AI-era disruption. Substantial space remains across the full gap inventory for follow-on contributions.

### L.5.2 Domain 2: Operationalizing Pushout Cardinality as Venture Capability

The second priority addresses the gap on multi-domain integration at the firm-architecture level (Appendix J §J.4). Current literature treats "integration" as either an outcome (organizational integration), a leadership trait (integrative thinking), or an ecosystem property (open innovation). What is missing is a venture-capability construct specifying how Pushout Cardinality 3+ can be designed into firm architecture: through team composition, knowledge management protocols, decision rights allocation, and information system design: such that the firm's outputs systematically integrate across heterogeneous domains in ways individual leaders or external ecosystems alone cannot. Both conceptual development (defining the construct) and measurement-instrument development required.

### L.5.3 Domain 3: Cross-Disciplinary Integrative Capacity (IC) Measurement

The third priority is psychometric. If Integrative Capacity (IC) is to function as a competitive variable in the strategy literature alongside Absorptive Capacity and Dynamic Capability, it must be measurable through validated instruments at three levels: (i) individual cognition (extending Root-Bernstein & Root-Bernstein's 1999 thirteen integrative tools); (ii) team composition (extending the literature on cognitive diversity and team mental models); (iii) firm capability (a new instrument requiring development). Each level requires independent psychometric validation: factor structure, convergent and discriminant validity against adjacent constructs (notably Absorptive Capacity and creativity measures), test-retest reliability, and predictive validity against entrepreneurial outcomes.

### L.5.4 Domain 4: The Constellation Firm as a New Entity Type

The fourth priority concerns Dimension 7 (Entity-Type Compatible). The catalog reveals that Hierarchical and Networked entity types dominate existing innovation theory; Constellation and Hyperbolic entity types are absent. The Constellation Firm: a venture architecture composed of distributed Small Language Model (SLM) experts orchestrated by a human curator and borrowing metaphorically from hyperbolic-geometry representations (mathematical foundation in Nickel-Kiela 2017; see the Pillar 5 mathematical layer, Appendix H §H.5.1): represents a candidate construct addressing the empty territory at Dimension 7. This domain requires both theoretical specification (what differentiates a Constellation Firm from a Networked firm of independent SLMs?) and case-work (which existing ventures, if any, instantiate this architecture?).

### L.5.5 Domain 5: Reverse-Engineering Theories (Anti-Forward Bias)

The fifth priority addresses the catalog's bias toward forward framing (Dimension 6: Success framing in 71 theories; Non-failure framing in 14, none of them an innovation-type, diffusion, or strategy theory) suggests that systematic theoretical attention to reverse-engineering: starting from impossibility and working backward to opportunity: could constitute a methodologically distinctive program. Domain appropriate for follow-on contributions across multiple research traditions (philosophy of innovation, cognitive science of creativity, strategic management).

### L.5.6 Domain 6: Immune Zone Identification Methodologies

The sixth priority operationalizes the immunity metaphor of Dimension 4 (Appendix F §F.4). If immunity status is to function as a venture diagnostic, methodologies are needed to map which markets, jobs, and capability regions are LLM-immune (not performable by current models on the coding's reading), LLM-vulnerable (partly performable but defensible), and LLM-susceptible (saturated). Immediate practitioner relevance: VC firms and corporate strategy units need such diagnostics: and longer-term theoretical relevance for the connection between institutional override capacity (Ostrom 1990 on boundary / monitoring / sanction rules; Acemoglu-Robinson 2012 on inclusive vs extractive institutions) and venture-level competitive immunity.

### L.5.7 Domain 7: Euclidean-Bound vs Euclidean-Escape Investment Composition Diagnostics (with Human-Centric Screen)

The seventh priority extends the macro-level distinction between adoption-spending (I_A) and capacity-developing (I_C) investment to the venture capital industry. If a VC fund allocates 90% of capital to ventures that operationalize as Cardinality 1, Susceptible, Convex-Hull Bound positions on the framework (i.e., I_A-heavy "AI agent" investments), the fund's portfolio is structurally over-exposed to substitution by frontier-model improvements. A validated I_A/I_C diagnostic for venture portfolios would constitute both a research contribution (testing whether the macro-level prediction holds at the meso-level of VC portfolios) and a practitioner contribution (a new dimension of fund-level due diligence). Domain particularly requires collaboration with practicing investors and access to portfolio-level data, suggesting industry-academic partnerships as the appropriate institutional vehicle.

## L.6 Four Practitioner Moves: Full VC Implementation Guidance (Body §6.3 Detail)

The body (§6.3) points here for worked firm-level examples. The managerial, NPD, and portfolio statements come first (§L.6.0), then four practitioner moves with firm examples and a trajectory warning (§L.6.1 to §L.6.5).

### L.6.0 Main-Text Statement of the Managerial, NPD, and Portfolio Implications

Managers and investors (main text §6.3).

The main text states two tests: the locus test, which asks where the capability that makes an offering valuable sits (in the firm, in a supplied model, or in their combination), and the persistence test, which asks whether that capability would remain value-creating if the model underneath were improved, diffused, or replaced. Earlier versions applied the Updated Satell Matrix through four screening questions, stated below; the second of them is the locus test and the fourth the persistence test, while the first and third (the quadrant, and the number of domains integrated beyond what model access reproduces) add the context of the map, which, as Section 4 shows, does not follow model sourcing.

For managers, investors, and innovation-portfolio decision makers, the Updated Satell Matrix converts an abstract typological problem into a screening diagnostic. The central practical question is not whether a venture uses AI, or whether its interface appears novel. The question is whether the firm controls a durable capability that can survive changes in the foundation-model substrate on which it currently depends.

The diagnostic can be applied through four questions. First, where does the firm or product sit in the Novelty by Human-Usefulness matrix? Second, is its apparent novelty generated by firm-level architecture or by externally supplied model capability? Third, how many distinct domains does the firm integrate in a way that competitors cannot easily reproduce through model access alone? Fourth, does the offering create human-useful value that remains meaningful if the underlying model substrate improves, diffuses, or is substituted?

These questions help distinguish three strategic positions. A model-dependent position may still be commercially attractive, but its differentiation is exposed to upstream model diffusion. A sustaining-excellence position may be valuable and defensible, but it should not be mistaken for AI-era true innovation. A position adjacent to the cell combines some but not all of the conditions required for structurally durable post-AI innovation. The managerial value of the matrix lies in making these differences explicit before capital, product-development resources, or strategic attention are committed. Worked firm-level examples, including quadrant-exposure scoring and Q1-crossing analysis, are in Appendix L §L.6.

New product development (main text §6.3).

For new-product-development teams, the framework provides a way to audit whether an AI-enabled product is an adoption-layer feature, a capability-layer innovation, or a candidate for structurally durable innovation. A product team can use D2 to assess substrate dependence, D5 to assess integration depth, D4 and D9 to assess substitution vulnerability and override capacity, and M3 to assess whether the product's value proposition remains human-useful rather than merely automating an existing task.

This matters because AI features can create the appearance of innovation without changing the underlying product architecture. A B2B software firm, for example, may add a generative-AI interface that improves usability but remains vulnerable to upstream model substitution; the framework helps assess defensibility under upstream foundation-model advances. By contrast, a product architecture that integrates domain expertise, workflow control, proprietary data, institutional trust, and human-centered outcomes may occupy a more durable position even if its surface interface appears less novel. The framework therefore helps NPD teams distinguish interface novelty from architecture-level innovation.

Portfolio governance (main text §6.3).

The cartography also supports portfolio-level governance. Firms and investors can map projects or ventures across the four quadrants and examine whether the portfolio is concentrated in model-dependent positions, sustaining positions, or structurally durable positions. The relevant managerial issue is not to avoid all model-dependent projects, which may be strategically useful, but to recognize their exposure to substrate substitution and to avoid treating every AI-labeled initiative as equally innovative or equally defensible.

The framework's distinctive, non-obvious implication concerns which face of the cell binds first, stated as a conjecture in §L.6.0. Under the strict coding used here, the most constraining face is not cross-domain integration or firm-architecture control (the capabilities a resource-based or dynamic-capability lens screens for) but a deep human-centered orientation (M3): integration and architectural control are individually observable across the corpus, yet M3 is met by zero of thirty firms. The conjecture rests on my M3 coding of the firms, which no external coder has rated; on the 40-entry theory sample, author–coder agreement on M3 was $\kappa = .44$ and .47, below the .60 criterion, while the two coders agreed with each other at .90 and coded Deep Human-Centric more often than I did (§C.6.2; Appendix C §C.4). If it holds under independent coding, investors and portfolio managers who conventionally evaluate integration and control first may find it informative to screen the human-centered face first. The non-trivial content of the signal is that the binding constraint, on this corpus and under these rules, is the dimension that standard capability vocabularies do not foreground; the firm-level M3 codes are the first place an extended replication should look.

### L.6.1 Move 1: Portfolio Concentration Risk

The six Q3 AI-Unicorn residents (Databricks, Perplexity, Cursor, Character.AI, Scale AI, xAI), together with the Q3 Big-Tech residents Meta and Alphabet/Google, are prominent AI-sector holdings. A fund whose AI exposure concentrates in Q3 positions should put the locus and persistence tests of Section 6 to each holding, because the quadrant does not say whose model a venture runs: the four identically coded Q3 ventures differ in model sourcing by their own documents (Appendix E §E.7). The concrete practitioner recommendation is a **quadrant-weighted portfolio score**, reported alongside the conventional IRR and TVPI metrics, that flags concentration above an explicitly stated Q3 threshold (40% is a starting trigger, to be tested against AI-sector benchmark data), paired with the locus test for each Q3 holding. The distribution of Figure E.0 (Appendix E) shows where such concentration would sit.

### L.6.2 Move 2: Target Identification at the Q4-Q1 Boundary

The sixteen Q4 residents (OpenAI and Anthropic among them, analytically distinct per Appendix E §E.6.2) include firms whose dimensional profiles place them near the Q1 boundary, where targeted Cardinality-3+ extensions could plausibly cross them into Q1. **Anthropic worked example**: the Post-AI firm closest to the Novelty boundary ($N = 4.32$), it would cross into Q1 through a specific Cardinality 3+ agentic extension ($N = 5.82$). **Mistral worked example**: positioned high on Usefulness ($U = 8.68$) but low on Novelty ($N = 1.32$); a Cardinality 3+ European-sovereignty product-architecture program would lift Novelty to 4.32, and completing the Q1 profile would also require a coded C-Dimension or an escape-level D2. The matrix supports a crossing-analysis practice: for each Q4 firm in a VC portfolio or a corporate development pipeline, identify the specific dimensional move (Cardinality increase, Euclidean-escape engagement, or C-Dimension activation) that would produce quadrant transition. The analysis is contestable and specified; Appendix E provides the dimension-by-dimension evidence supporting each firm's current position.

### L.6.3 Move 3: Q1 Archetype Emulation

The four Q1 residents, NVIDIA, Tesla, SpaceX, and 3M, share a Cardinality 3+ multi-domain profile combined with Immune or Strong-Override capability regions. Founders who build mono-domain products on supplied models (Cardinality 1) stay below the novelty threshold whatever their rhetoric, in Q3 or, with a human-centered and defensible profile, in Q4 (as OpenAI and Mistral do); founders who build Cardinality 3+ architectures that integrate mathematical, cognitive, and institutional boundaries, the integrated register of Pillar 5, build toward the Q1 territory where the four Q1 firms sit. The matrix does not prescribe which Cardinality 3+ integration to pursue; it specifies the structural condition any path into Q1 must satisfy.

### L.6.4 Move 4: M3 Binding Constraint and Talent Acquisition

The Appendix E §E.5 six-face audit finds that, under my codes, no firm in the corpus meets the M3 Deep Human-Centric face, even among the four Q1 residents. Conditional on that coding (§L.6.0), the managerial reading is a capability-development priority with two parts. The first is the orientation of products to substantive human problems, human utility, and long-horizon harmony, which M3 codes. The second is the integrative cognition (D8a C4 Integrative; Appendix F §F.8) that joins mathematical, cognitive, and institutional registers in product-architecture decisions, which the catalog shows to be rare (Cardinality 3+ in 11 and 10 of 122 entries). On this reading the scarce capacity at the AI-era frontier is not engineering throughput, capital, or scale, and the talent question changes: rather than competing only for large-language-model engineers, whose substitutability is itself rising under capability diffusion, a firm can recruit and develop cross-domain integrative cognition and a human-centered product orientation. This managerial implication speaks to what van Heerde, Moorman, Moreau, and Palmatier (2021) call ecological value: research judged not only by theoretical depth and empirical rigor but by its consequential reach into the decisions practitioners actually make.

### L.6.5 Q2 Trajectory Warning

The Q2 High-Novelty/Low-Human-Value attractor holds no firm in the current corpus (two Post-AI entries occupy it at the catalog level under the adjudicated codes, and one under the revised codebook). The practical import of Q2 is therefore as a trajectory warning: a firm whose Novelty rises faster than its Usefulness is moving toward High-Novelty/Low-Human-Value territory, a dynamic that NVIDIA's and Tesla's histories show can be reversed and that the matrix can flag as it happens. The matrix supplies the diagnostic; the Q1-crossing strategies belong to the research agenda (Section 7; §L.5).

## L.8 Policy Implications: Full Per-Implication Instrument Design (Body §6.3 Detail)

The body (§6.3) states the policy implication in one sentence. The full per-implication policy-instrument design follows.

### L.8.0 Main-Text Statement of the Education and Policy Implications

For educators, the 122-theory catalog and dimensional framework offer a way to teach innovation theories relationally rather than as isolated frameworks. Students can compare theories by shared dimensions, historical strata, sparse cells, and unit-of-analysis assumptions, which is particularly useful for AI-era innovation education where tool literacy alone is insufficient.

For policy makers, the framework suggests that public support for AI innovation should distinguish AI-tool adoption from durable capability formation. Grants, tax credits, and public R&D programs can reward cross-domain integration, human-centered usefulness, and firm- or ecosystem-level capability development rather than the mere presence of AI in a product or process. The policy implication is not that every funded project must occupy the cell, but that public innovation policy should be able to distinguish model-dependent novelty from structurally durable innovation.

### L.8.1 Capital-Allocation Signaling Under Public-Sector Scrutiny

Sovereign wealth funds, public pension systems, and national R&D agencies whose AI-sector exposure concentrates in the Q3 cluster (six of the eight AI Unicorns) bear the same diffusion-vulnerability as private-sector VC funds: but with public-fiduciary accountability. The thirteen-dimensional cartography supplies a quadrant-weighted exposure metric that public investors can apply alongside ESG and concentration-risk frameworks, reducing systemic exposure to the Cardinality 1 positions whose differentiation is most exposed to capability diffusion, and paired with the locus test of Section 6 for each such holding. **Worked example: Norwegian Government Pension Fund Global**: applying the quadrant-weighted exposure metric of §L.6.1 to GPFG's AI-sector holdings would generate a Q3-concentration signal alongside conventional ESG/concentration-risk scores, allowing portfolio rebalancing toward Q1/Q4 firms ahead of the capability-diffusion cycle.

### L.8.2 Innovation-Policy and R&D Tax-Credit Calibration

The D9 Override Capacity dimension, anchored in the institutional layer of Pillar 5 (North 1990; Ostrom 1990; Acemoglu and Robinson 2012), and the D8a C4 Integrative code, anchored in its cognitive layer, are the positions that bear on which capability investments survive substitution and which are absorbed; tax-credit and R&D-grant criteria that reward Cardinality 3+ cross-domain integration (not merely AI-tool adoption) align public investment with structurally durable capability formation. **Worked example: South Korean R&D tax-credit reform**: replacing the current AI-tool-adoption credit with a Cardinality 3+ cross-domain integration credit would shift incentives from I_A-heavy "AI agent" deployment toward I_C-heavy capability-formation programs, aligning national innovation policy with the distinction between AI-tool adoption and durable capability formation drawn in §6.3 of the main text.

### L.8.3 AI-Governance Regulatory Framing

The catalog result bears directly on AI governance: the only documents that reach the cell are AI ethics and governance documents, which state the distinction between a model made and a model obtained as a duty or a sourcing or supply relation for whoever builds or integrates a model (§3.2). Governance frameworks therefore already carry the distinction that innovation labels lack; what the present framework adds is a vocabulary that lets the same distinction be read in innovation claims. **Worked example: EU AI Act high-risk classification refinement**: the D2 Euclidean-Escape × D5 Pushout × M3 Deep-Human-Centric faces supply candidate criteria for which AI applications warrant closer review, and the locus test of Section 6 supplies a check that regulators and public funders can apply to an applicant's claim of innovation. The mathematical and cognitive anchors of Pillar 5 (Berglund 2024 on reversal failures; Geirhos 2020 on shortcut learning; Bisk 2020 on grounded language; Merrill and Sabharwal 2023 on expressivity bounds) supply a boundary-condition vocabulary for such review, not a claim about the ultimate limits of AI (Appendix H §H.7). The cartography thus speaks to what van Heerde, Moorman, Moreau, and Palmatier (2021) call ecological value at the policy level as well as at the firm level.

## L.9 Reference List for the Appendices

*Scope: works cited in Appendices A through L. The main reference list carries the works the body cites; for sources used in both the article and the appendices, consult the main reference list as well. This section sits in Appendix L so that the appendix bundle carries one reference home rather than a separate file. Counting unit: reference entries. (The counts in §L.3 are author-year citations inside the funnel table and are a different unit.)*

Abernathy, W. J., and J. M. Utterback. 1978. "Patterns of Industrial Innovation." *Technology Review* 80, no. 7: 40–47.

Abernathy, W. J., and K. B. Clark. 1985. "Innovation: Mapping the Winds of Creative Destruction." *Research Policy* 14, no. 1: 3–22.

Abramovitz, M. 1956. "Resource and Output Trends in the United States since 1870." *American Economic Review* 46, no. 2: 5–23.

Acemoglu, D. 2025. "The Simple Macroeconomics of AI." *Economic Policy* 40, no. 121: 13–58.

Acemoglu, D., and J. A. Robinson. 2012. *Why Nations Fail: The Origins of Power, Prosperity, and Poverty*. Crown Business.

Acemoglu, D., and P. Restrepo. 2018. "The Race between Man and Machine: Implications of Technology for Growth, Factor Shares, and Employment." *American Economic Review* 108, no. 6: 1488–1542.

Acemoglu, D., and P. Restrepo. 2019. "Automation and New Tasks: How Technology Displaces and Reinstates Labor." *Journal of Economic Perspectives* 33, no. 2: 3–30.

Acemoglu, D., and P. Restrepo. 2022. "Tasks, Automation, and the Rise in US Wage Inequality." *Econometrica* 90, no. 5: 1973–2016.

Adner, R. 2006. "Match Your Innovation Strategy to Your Innovation Ecosystem." *Harvard Business Review* 84, no. 4: 98–107.

Adner, R. 2017. "Ecosystem as Structure: An Actionable Construct for Strategy." *Journal of Management* 43, no. 1: 39–58.

Agrawal, A., J. Gans, and A. Goldfarb. 2018. *Prediction Machines: The Simple Economics of Artificial Intelligence*. Harvard Business Review Press.

Agrawal, A., J. Gans, and A. Goldfarb. 2019. "Artificial Intelligence: The Ambiguous Labor Market Impact of Automating Prediction." *Journal of Economic Perspectives* 33, no. 2: 31–50.

Amabile, T. M. 1983. "The Social Psychology of Creativity: A Componential Conceptualization." *Journal of Personality and Social Psychology* 45, no. 2: 357–376.

Amabile, T. M. 1996. *Creativity in Context: Update to the Social Psychology of Creativity*. Westview Press.

Amodei, D., C. Olah, J. Steinhardt, P. Christiano, J. Schulman, and D. Mané. 2016. "Concrete Problems in AI Safety." arXiv:1606.06565.

Anthropic. 2024. "Building Effective Agents." By E. Schluntz and B. Zhang. *Anthropic*, December 19, 2024. Archived copy of December 20, 2024.

Argyris, C., and D. Schön. 1978. *Organizational Learning: A Theory of Action Perspective*. Addison-Wesley.

Autor, D. 2024. "Applying AI to Rebuild Middle Class Jobs." NBER Working Paper No. 32140. National Bureau of Economic Research.

Avolio, B. J., and W. L. Gardner. 2005. "Authentic Leadership Development." *Leadership Quarterly* 16, no. 3: 315–338.

Bahoo, S., M. Cucculelli, and D. Qamar. 2023. "Artificial Intelligence and Corporate Innovation: A Review and Research Agenda." *Technological Forecasting and Social Change* 188: 122264.

Bailey, D. E., S. Faraj, P. J. Hinds, P. M. Leonardi, and G. von Krogh. 2022. "We Are All Theorists of Technology Now: A Relational Perspective on Emerging Technology and Organizing." *Organization Science* 33, no. 1: 1–18.

Baker, M. 2016. "1,500 Scientists Lift the Lid on Reproducibility." *Nature* 533, no. 7604: 452–454.

Balestriero, R., J. Pesenti, and Y. LeCun. 2021. "Learning in High Dimension Always Amounts to Extrapolation." arXiv:2110.09485.

Barney, J. 1991. "Firm Resources and Sustained Competitive Advantage." *Journal of Management* 17, no. 1: 99–120.

Barreto, I. 2010. "Dynamic Capabilities: A Review of Past Research and an Agenda for the Future." *Journal of Management* 36, no. 1: 256–280.

Barsalou, L. W. 2008. "Grounded Cognition." *Annual Review of Psychology* 59: 617–645.

Bass, B. M. 1985. *Leadership and Performance beyond Expectations*. Free Press.

Beaty, R. E., M. Benedek, P. J. Silvia, and D. L. Schacter. 2016. "Creative Cognition and Brain Network Dynamics." *Trends in Cognitive Sciences* 20, no. 2: 87–95.

Beaty, R. E., Y. N. Kenett, A. P. Christensen, M. D. Rosenberg, M. Benedek, Q. Chen, et al. 2018. "Robust Prediction of Individual Creative Ability from Brain Functional Connectivity." *Proceedings of the National Academy of Sciences* 115, no. 5: 1087–1092.

Berglund, L., M. Tong, M. Kaufmann, M. Balesni, A. C. Stickland, T. Korbak, and O. Evans. 2024. "The Reversal Curse: LLMs Trained on 'A Is B' Fail to Learn 'B Is A'." In *International Conference on Learning Representations (ICLR 2024)*. arXiv:2309.12288.

Bisk, Y., A. Holtzman, J. Thomason, J. Andreas, Y. Bengio, J. Chai, M. Lapata, et al. 2020. "Experience Grounds Language." In *Proceedings of the 2020 Conference on Empirical Methods in Natural Language Processing (EMNLP)*, 8718–8735.

Boden, M. A. 2004. *The Creative Mind: Myths and Mechanisms*. 2nd ed. Routledge.

Boyatzis, R. E., and A. McKee. 2005. *Resonant Leadership*. Harvard Business School Press.

Brown, M. E., and L. K. Treviño. 2006. "Ethical Leadership: A Review and Future Directions." *Leadership Quarterly* 17, no. 6: 595–616.

Brynjolfsson, E., D. Li, and L. Raymond. 2023. "Generative AI at Work." NBER Working Paper No. 31161. National Bureau of Economic Research.

Brynjolfsson, E., D. Rock, and C. Syverson. 2021. "The Productivity J-Curve: How Intangibles Complement General Purpose Technologies." *American Economic Journal: Macroeconomics* 13, no. 1: 333–372.

Burns, J. M. 1978. *Leadership*. Harper & Row.

Chesbrough, H. 2003. *Open Innovation: The New Imperative for Creating and Profiting from Technology*. Harvard Business School Press.

Chesbrough, H. 2006. *Open Business Models: How to Thrive in the New Innovation Landscape*. Harvard Business School Press.

Chesbrough, H., and R. S. Rosenbloom. 2002. "The Role of the Business Model in Capturing Value from Innovation." *Industrial and Corporate Change* 11, no. 3: 529–555.

Chin, T., Z. Li, L. Huang, and X. Li. 2025. "How Artificial Intelligence Promotes New Quality Productive Forces of Firms: A Dynamic Capability View." *Technological Forecasting and Social Change* 216: 124128.

Christensen, C. M., and M. E. Raynor. 2003. *The Innovator's Solution*. Harvard Business School Press.

Cialdini, R. B. 1984. *Influence: The Psychology of Persuasion*. Morrow.

Collins, J. 2001. "Level 5 Leadership." *Harvard Business Review* 79, no. 1: 66–76.

Cooper, R. G. 2008. "Perspective: The Stage-Gate® Idea-to-Launch Process: Update, What's New, and NexGen Systems." *Journal of Product Innovation Management* 25, no. 3: 213–232.

Csikszentmihalyi, M. 1996. *Creativity: Flow and the Psychology of Discovery and Invention*. Harper Perennial.

Curley, M., and B. Salmelin. 2013. "Open Innovation 2.0: A New Paradigm." *OISPG White Paper*.

Davenport, T. H. 1993. *Process Innovation: Reengineering Work through Information Technology*. Harvard Business School Press.

Davenport, T. H. 2018. *The AI Advantage: How to Put the Artificial Intelligence Revolution to Work*. MIT Press.

Davis, F. D. 1989. "Perceived Usefulness, Perceived Ease of Use, and User Acceptance of Information Technology." *MIS Quarterly* 13, no. 3: 319–340.

Dosi, G. 1982. "Technological Paradigms and Technological Trajectories." *Research Policy* 11, no. 3: 147–162.

Dwivedi, Y. K., A. Sharma, N. P. Rana, M. Giannakis, P. Goel, and V. Dutot. 2023. "Evolution of Artificial Intelligence Research in *Technological Forecasting and Social Change*: Research Topics, Trends, and Future Directions." *Technological Forecasting and Social Change* 192: 122579.

Dyer, J. H., H. B. Gregersen, and C. M. Christensen. 2011. *The Innovator's DNA: Mastering the Five Skills of Disruptive Innovators*. Harvard Business Review Press.

Dziri, N., X. Lu, M. Sclar, X. L. Li, L. Jiang, B. Y. Lin, et al. 2023. "Faith and Fate: Limits of Transformers on Compositionality." *Advances in Neural Information Processing Systems* 36.

Eisenhardt, K. M., and J. A. Martin. 2000. "Dynamic Capabilities: What Are They?" *Strategic Management Journal* 21, no. 10–11: 1105–1121.

European Commission. 2021. *Proposal for a Regulation of the European Parliament and of the Council Laying Down Harmonised Rules on Artificial Intelligence (Artificial Intelligence Act) and Amending Certain Union Legislative Acts*. COM(2021) 206 final. Brussels: European Commission.

European Parliament and Council. 2024. *Regulation (EU) 2024/1689 of the European Parliament and of the Council of 13 June 2024 Laying Down Harmonised Rules on Artificial Intelligence (Artificial Intelligence Act)*. Official Journal of the European Union, L series, 12 July 2024.

Evanschitzky, H., M. Eisend, R. J. Calantone, and Y. Jiang. 2012. "Success Factors of Product Innovation: An Updated Meta-Analysis." *Journal of Product Innovation Management* 29, no. S1: 21–37.

Felin, T., N. J. Foss, K. H. Heimeriks, and T. L. Madsen. 2012. "Microfoundations of Routines and Capabilities: Individuals, Processes, and Structure." *Journal of Management Studies* 49, no. 8: 1351–1374.

Fenn, J., and M. Raskino. 2008. *Mastering the Hype Cycle*. Harvard Business Press.

Fisher, R., W. Ury, and B. Patton. 1981. *Getting to Yes: Negotiating Agreement without Giving In*. Houghton Mifflin.

Flavell, J. H. 1979. "Metacognition and Cognitive Monitoring: A New Area of Cognitive-Developmental Inquiry." *American Psychologist* 34, no. 10: 906–911.

Floridi, L., J. Cowls, M. Beltrametti, R. Chatila, P. Chazerand, V. Dignum, C. Luetge, et al. 2018. "AI4People: An Ethical Framework for a Good AI Society: Opportunities, Risks, Principles, and Recommendations." *Minds and Machines* 28, no. 4: 689–707.

Fossen, F. M., T. McLemore, and A. Sorgner. 2024. "Artificial Intelligence and Entrepreneurship." *Foundations and Trends in Entrepreneurship* 20, no. 5: 461–589.

Foster, R. N. 1986. *Innovation: The Attacker's Advantage*. Summit Books.

Freeman, C. 1974. *The Economics of Industrial Innovation*. Penguin.

Frey, C. B., and M. A. Osborne. 2017. "The Future of Employment: How Susceptible Are Jobs to Computerisation?" *Technological Forecasting and Social Change* 114: 254–280.

Geirhos, R., J.-H. Jacobsen, C. Michaelis, R. Zemel, W. Brendel, M. Bethge, and F. A. Wichmann. 2020. "Shortcut Learning in Deep Neural Networks." *Nature Machine Intelligence* 2, no. 11: 665–673.

Google. 2018. "AI at Google: Our Principles." By S. Pichai. *Google Blog*, June 7, 2018.

Govindarajan, V., and C. Trimble. 2012. *Reverse Innovation: Create Far from Home, Win Everywhere*. Harvard Business Review Press.

Graen, G. B., and M. Uhl-Bien. 1995. "Relationship-Based Approach to Leadership." *Leadership Quarterly* 6, no. 2: 219–247.

Grant, R. M. 1996. "Toward a Knowledge-Based Theory of the Firm." *Strategic Management Journal* 17, no. S2: 109–122.

Green, A. E., D. J. M. Kraemer, J. A. Fugelsang, J. R. Gray, and K. N. Dunbar. 2012. "Neural Correlates of Creativity in Analogical Reasoning." *Journal of Experimental Psychology: Learning, Memory, and Cognition* 38, no. 2: 264–272.

Greenleaf, R. K. 1977. *Servant Leadership*. Paulist Press.

Greif, A. 2006. *Institutions and the Path to the Modern Economy: Lessons from Medieval Trade*. Cambridge University Press.

Gupta, V., I. C. MacMillan, and G. Surie. 2004. "Entrepreneurial Leadership: Developing and Measuring a Cross-Cultural Construct." *Journal of Business Venturing* 19, no. 2: 241–260.

Hadfield-Menell, D., A. Dragan, P. Abbeel, and S. J. Russell. 2016. "Cooperative Inverse Reinforcement Learning." In *Advances in Neural Information Processing Systems 29 (NIPS 2016)*.

Haefner, N., J. Wincent, V. Parida, and O. Gassmann. 2021. "Artificial Intelligence and Innovation Management: A Review, Framework, and Prospects for Future Research." *Technological Forecasting and Social Change* 162: 120392.

Hannan, M. T., and J. Freeman. 1984. "Structural Inertia and Organizational Change." *American Sociological Review* 49, no. 2: 149–164.

Harnad, S. 1990. "The Symbol Grounding Problem." *Physica D* 42, no. 1–3: 335–346.

Heifetz, R. A., M. Linsky, and A. Grashow. 2009. *The Practice of Adaptive Leadership*. Harvard Business Press.

Helfat, C. E., S. Finkelstein, W. Mitchell, M. A. Peteraf, H. Singh, D. J. Teece, and S. G. Winter. 2007. *Dynamic Capabilities: Understanding Strategic Change in Organizations*. Blackwell.

Hersey, P., and K. H. Blanchard. 1969. "Life Cycle Theory of Leadership." *Training and Development Journal* 23, no. 5: 26–34.

High-Level Expert Group on AI. 2019. *Ethics Guidelines for Trustworthy AI*. Brussels: European Commission.

Iansiti, M., and R. Levien. 2004. *The Keystone Advantage*. Harvard Business School Press.

Jo, H., and D.-H. Park. 2025. "The Fear of Being Replaced by Generative AI: An Examination of Influential Factors among Office Workers." *Technological Forecasting and Social Change* 220: 124326.

Jobin, A., M. Ienca, and E. Vayena. 2019. "The Global Landscape of AI Ethics Guidelines." *Nature Machine Intelligence* 1, no. 9: 389–399.

Kadavath, S., T. Conerly, A. Askell, T. Henighan, D. Drain, E. Perez, N. Schiefer, et al. 2022. "Language Models (Mostly) Know What They Know." arXiv:2207.05221.

Kane, G. C., A. N. Phillips, J. R. Copulsky, and G. R. Andrus. 2019. *The Technology Fallacy: How People Are the Real Key to Digital Transformation*. MIT Press.

Kaufman, J. C., and R. J. Sternberg, eds. 2019. *The Cambridge Handbook of Creativity*. 2nd ed. Cambridge University Press.

Kim, W. C., and R. Mauborgne. 2005. *Blue Ocean Strategy: How to Create Uncontested Market Space and Make the Competition Irrelevant*. Harvard Business School Press.

Knaflic, C. N. 2015. *Storytelling with Data*. Wiley.

Koestler, A. 1964. *The Act of Creation*. Macmillan.

Kogut, B., and U. Zander. 1992. "Knowledge of the Firm, Combinative Capabilities, and the Replication of Technology." *Organization Science* 3, no. 3: 383–397.

Korinek, A., and J. Suh. 2024. "Scenarios for the Transition to AGI." NBER Working Paper No. 32255. National Bureau of Economic Research.

Kotter, J. P. 1995. "Leading Change: Why Transformation Efforts Fail." *Harvard Business Review* 73, no. 2: 59–67.

Landis, J. R., and G. G. Koch. 1977. "The Measurement of Observer Agreement for Categorical Data." *Biometrics* 33, no. 1: 159–174.

Lane, P. J., B. R. Koka, and S. Pathak. 2006. "The Reification of Absorptive Capacity: A Critical Review and Rejuvenation of the Construct." *Academy of Management Review* 31, no. 4: 833–863.

Leifer, R., G. C. O'Connor, and M. Rice. 2000. *Radical Innovation: How Mature Companies Can Outsmart Upstarts*. Harvard Business School Press.

Lencioni, P. 2002. *The Five Dysfunctions of a Team*. Jossey-Bass.

Lewis, P., E. Perez, A. Piktus, F. Petroni, V. Karpukhin, N. Goyal, H. Küttler, et al. 2020. "Retrieval-Augmented Generation for Knowledge-Intensive NLP Tasks." In *Advances in Neural Information Processing Systems 33 (NeurIPS 2020)*, 9459–9474.

Long, D., and B. Magerko. 2020. "What Is AI Literacy? Competencies and Design Considerations." In *Proceedings of the 2020 CHI Conference on Human Factors in Computing Systems*, 1–16. New York: ACM.

Lu, C., C. Lu, R. T. Lange, J. Foerster, J. Clune, and D. Ha. 2024. "The AI Scientist: Towards Fully Automated Open-Ended Scientific Discovery." arXiv:2408.06292.

Maak, T., and N. M. Pless. 2006. "Responsible Leadership in a Stakeholder Society." *Journal of Business Ethics* 66, no. 1: 99–115.

Manz, C. C., and H. P. Sims. 1980. "Self-Management as a Substitute for Leadership." *Academy of Management Review* 5, no. 3: 361–367.

March, J. G. 1991. "Exploration and Exploitation in Organizational Learning." *Organization Science* 2, no. 1: 71–87.

Mariani, M. M., I. Machado, V. Magrelli, and Y. K. Dwivedi. 2023. "Artificial Intelligence in Innovation Research: A Systematic Review, Conceptual Framework, and Future Research Directions." *Technovation* 122: 102623.

McNeese, N. J., M. Demir, N. J. Cooke, and C. Myers. 2018. "Teaming with a Synthetic Teammate: Insights into Human-Autonomy Teaming." *Human Factors* 60, no. 2: 262–273.

Merrill, W., and A. Sabharwal. 2023. "The Parallelism Tradeoff: Limitations of Log-Precision Transformers." *Transactions of the Association for Computational Linguistics* 11: 531–545.

Merrill, W., and A. Sabharwal. 2024. "The Expressive Power of Transformers with Chain of Thought." In *International Conference on Learning Representations (ICLR 2024)*.

Moore, G. A. 1991. *Crossing the Chasm: Marketing and Selling High-Tech Products to Mainstream Customers*. HarperBusiness.

Moore, J. F. 1996. *The Death of Competition: Leadership and Strategy in the Age of Business Ecosystems*. HarperBusiness.

Mulgan, G. 2006. "The Process of Social Innovation." *Innovations* 1, no. 2: 145–162.

Nagji, B., and G. Tuff. 2012. "Managing Your Innovation Portfolio." *Harvard Business Review* 90, no. 5: 66–74.

Nickel, M., and D. Kiela. 2017. "Poincaré Embeddings for Learning Hierarchical Representations." *Advances in Neural Information Processing Systems* 30: 6341–6350.

NIST. 2019. *U.S. Leadership in AI: A Plan for Federal Engagement in Developing Technical Standards and Related Tools*. Gaithersburg, MD: National Institute of Standards and Technology.

Nonaka, I., and H. Takeuchi. 1995. *The Knowledge-Creating Company*. Oxford University Press.

North, D. C. 1990. *Institutions, Institutional Change and Economic Performance*. Cambridge University Press.

Noy, S., and W. Zhang. 2023. "Experimental Evidence on the Productivity Effects of Generative Artificial Intelligence." *Science* 381, no. 6654: 187–192.

NVIDIA Corporation. 2026. *Form 10-K: Annual Report for the Fiscal Year Ended January 25, 2026*. Filed with the U.S. Securities and Exchange Commission, February 25, 2026. https://www.sec.gov/Archives/edgar/data/1045810/000104581026000021/nvda-20260125.htm.

Obschonka, M., and D. B. Audretsch. 2022. "Artificial Intelligence and Big Data in Entrepreneurship: A New Era Has Begun." *Journal of Business Venturing* 37, no. 4: 106240.

OECD. 2019. *Recommendation of the Council on Artificial Intelligence*. OECD/LEGAL/0449 (amended 2024). Paris: Organisation for Economic Co-operation and Development.

Osterwalder, A., and Y. Pigneur. 2010. *Business Model Generation*. Wiley.

Ostrom, E. 1990. *Governing the Commons: The Evolution of Institutions for Collective Action*. Cambridge University Press.

Patterson, K., J. Grenny, R. McMillan, and A. Switzler. 2002. *Crucial Conversations*. McGraw-Hill.

Pearce, C. L., and J. A. Conger. 2003. *Shared Leadership: Reframing the Hows and Whys of Leadership*. Sage.

Pescher, C., and G. J. Tellis. 2025. "The Role of Artificial Intelligence in the Ideation Process." *Journal of Product Innovation Management* 42, no. 5: 958–982.

Puccio, G. J., M. Mance, and M. C. Murdock. 2011. *Creative Leadership: Skills That Drive Change*. 2nd ed. SAGE.

Radjou, N., and J. Prabhu. 2014. *Frugal Innovation: How to Do More with Less*. The Economist.

Raisch, S., and S. Krakowski. 2021. "Artificial Intelligence and Management: The Automation-Augmentation Paradox." *Academy of Management Review* 46, no. 1: 192–210.

Recht, B., R. Roelofs, L. Schmidt, and V. Shankar. 2019. "Do ImageNet Classifiers Generalize to ImageNet?" In *Proceedings of the 36th International Conference on Machine Learning (ICML 2019)*.

Ries, E. 2011. *The Lean Startup*. Crown Business.

Rock, D. 2008. "SCARF: A Brain-Based Model for Collaborating with and Influencing Others." *NeuroLeadership Journal* 1: 1–9.

Rogers, E. M. 2003. *Diffusion of Innovations*. 5th ed. Free Press.

Root-Bernstein, R., and M. Root-Bernstein. 1999. *Sparks of Genius: The 13 Thinking Tools of the World's Most Creative People*. Houghton Mifflin.

Rosing, K., M. Frese, and A. Bausch. 2011. "Explaining the Heterogeneity of the Leadership-Innovation Relationship: Ambidextrous Leadership." *The Leadership Quarterly* 22, no. 5: 956–974.

Runco, M. A., and G. J. Jaeger. 2012. "The Standard Definition of Creativity." *Creativity Research Journal* 24, no. 1: 92–96.

Sawyer, R. K. 2012. *Explaining Creativity: The Science of Human Innovation*. 2nd ed. Oxford University Press.

Schaeffer, R., B. Miranda, and S. Koyejo. 2023. "Are Emergent Abilities of Large Language Models a Mirage?" *Advances in Neural Information Processing Systems* 36.

Schein, E. H. 1985. *Organizational Culture and Leadership*. Jossey-Bass.

Schumpeter, J. A. 1942. *Capitalism, Socialism and Democracy*. Harper & Brothers.

Senge, P. M. 1990. *The Fifth Discipline: The Art and Practice of the Learning Organization*. Doubleday.

Simonton, D. K. 1999. *Origins of Genius: Darwinian Perspectives on Creativity*. Oxford University Press.

Smith, W. K., and M. W. Lewis. 2011. "Toward a Theory of Paradox: A Dynamic Equilibrium Model of Organizing." *Academy of Management Review* 36, no. 2: 381–403.

Solow, R. M. 1956. "A Contribution to the Theory of Economic Growth." *Quarterly Journal of Economics* 70, no. 1: 65–94.

Solow, R. M. 1957. "Technical Change and the Aggregate Production Function." *Review of Economics and Statistics* 39, no. 3: 312–320.

SpaceX. 2026. "Starship." SpaceX website, archived June 3, 2026. https://web.archive.org/web/20260603042729/https://www.spacex.com/vehicles/starship.

Spillane, J. P. 2005. "Distributed Leadership." *The Educational Forum* 69, no. 2: 143–150.

Tesla, Inc. 2026. *Form 10-K: Annual Report for the Fiscal Year Ended December 31, 2025*. Filed with the U.S. Securities and Exchange Commission, January 29, 2026. https://www.sec.gov/Archives/edgar/data/1318605/000162828026003952/tsla-20251231.htm.

Todorova, G., and B. Durisin. 2007. "Absorptive Capacity: Valuing a Reconceptualization." *Academy of Management Review* 32, no. 3: 774–786.

Trammell, P., and A. Korinek. 2023. "Economic Growth under Transformative AI." NBER Working Paper No. 31815. National Bureau of Economic Research.

Tulving, E. 2002. "Episodic Memory: From Mind to Brain." *Annual Review of Psychology* 53: 1–25.

Tushman, M. L., and C. A. O'Reilly. 1996. "Ambidextrous Organizations: Managing Evolutionary and Revolutionary Change." *California Management Review* 38, no. 4: 8–30.

Tushman, M. L., and E. Romanelli. 1985. "Organizational Evolution: A Metamorphosis Model of Convergence and Reorientation." *Research in Organizational Behavior* 7: 171–222.

Uhl-Bien, M., R. Marion, and B. McKelvey. 2007. "Complexity Leadership Theory." *Leadership Quarterly* 18, no. 4: 298–318.

Ulwick, A. W. 2005. *What Customers Want: Using Outcome-Driven Innovation to Create Breakthrough Products and Services*. McGraw-Hill.

Uzzi, B., S. Mukherjee, M. Stringer, and B. Jones. 2013. "Atypical Combinations and Scientific Impact." *Science* 342, no. 6157: 468–472.

Varadarajan, R. 2024. "Mitigating the Definitional Quagmire in Innovation Research: An Inclusive Definition of Innovation as a Template for Defining Various Types of Innovations Uniformly." *Journal of Product Innovation Management* 41, no. 4: 703–723.

Varela, F. J., E. Thompson, and E. Rosch. 1991. *The Embodied Mind*. MIT Press.

Vaswani, A., N. Shazeer, N. Parmar, J. Uszkoreit, L. Jones, A. N. Gomez, Ł. Kaiser, and I. Polosukhin. 2017. "Attention Is All You Need." *Advances in Neural Information Processing Systems* 30: 5998–6008.

Venkatesh, V., M. G. Morris, G. B. Davis, and F. D. Davis. 2003. "User Acceptance of Information Technology: Toward a Unified View." *MIS Quarterly* 27, no. 3: 425–478.

Verganti, R., L. Vendraminelli, and M. Iansiti. 2020. "Innovation and Design in the Age of Artificial Intelligence." *Journal of Product Innovation Management* 37, no. 3: 212–227.

Volberda, H. W., N. J. Foss, and M. A. Lyles. 2010. "Absorbing the Concept of Absorptive Capacity: How to Realize Its Potential in the Organization Field." *Organization Science* 21, no. 4: 931–951.

Wei, J., X. Wang, D. Schuurmans, M. Bosma, B. Ichter, F. Xia, E. Chi, et al. 2022. "Chain-of-Thought Prompting Elicits Reasoning in Large Language Models." In *Advances in Neural Information Processing Systems 35 (NeurIPS 2022)*, 24824–24837.

Wertheimer, M. 1945. *Productive Thinking*. Harper & Brothers.

Whetten, D. A. 1989. "What Constitutes a Theoretical Contribution?" *Academy of Management Review* 14, no. 4: 490–495.

Wilkinson, M. D., M. Dumontier, I. J. Aalbersberg, G. Appleton, M. Axton, A. Baak, N. Blomberg, et al. 2016. "The FAIR Guiding Principles for Scientific Data Management and Stewardship." *Scientific Data* 3: 160018.

Winter, S. G. 2003. "Understanding Dynamic Capabilities." *Strategic Management Journal* 24, no. 10: 991–995.

Wooldridge, M., and N. R. Jennings. 1995. "Intelligent Agents: Theory and Practice." *The Knowledge Engineering Review* 10, no. 2: 115–152.

Zahra, S. A., and G. George. 2002. "Absorptive Capacity: A Review, Reconceptualization, and Extension." *Academy of Management Review* 27, no. 2: 185–203.

*L.1 (122-entry condensed table on both layers), L.2 (the literature review and introduction of the September 2026 version), L.3 (Funnel × References matrix of that version), L.4 (six precedents deep analysis and the prior-typology comparison, Table L.4), L.5 (research agenda: five domains and seven per-domain specifications), L.6 (managerial, NPD, and portfolio implications with four practitioner moves), L.8 (policy implications with worked examples), L.9 (the appendix reference list).*